\documentclass[11pt,a4paper]{article}
\pdfoutput=1
\usepackage{jheppub} % loads amsmath, amssymb, graphicx, natbib and hyperref
\usepackage{amsfonts,amsthm,bm,longtable,multirow,xcolor,array,tikz,float}

\newcommand{\be}{\begin{equation}}
\newcommand{\ee}{\end{equation}}
\newcommand{\ba}{\begin{aligned}}
\newcommand{\ea}{\end{aligned}}

\newcommand{\mc}{\mathcal}
\newcommand{\mb}{\mathbb}
\newcommand{\mbf}{\mathbf}
\newcommand{\mk}{\mathfrak}
\newcommand{\ptl}{\partial}
\newcommand{\bp}{\begin{pmatrix}}
\newcommand{\ep}{\end{pmatrix}}
\newcommand{\tX}{\widetilde{X}}
\newcommand{\Fl}{\mbf{F}}
\newcommand{\AS}{\mbf{AS}}
\newcommand{\Spec}{\operatorname{Spec}}
\newcommand{\Proj}{\operatorname{Proj}}
\newcommand{\Bl}{\operatorname{Bl}}
\newcommand{\gr}{\operatorname{gr}}
\newcommand{\vol}{\operatorname{vol}}
\newcommand{\mult}{\operatorname{mult}}
\newcommand{\ed}{\operatorname{e.d.}}
\newcommand{\Def}{\operatorname{Def}}
\newcommand{\Pf}{\operatorname{Pf}}

\newcommand{\Cox}{\operatorname{Cox}}

\theoremstyle{plain}
\newtheorem{proposition}{Proposition}[section]
\newtheorem*{repeatedprop}{Proposition~\ref{\repeatedproplabel}}
\newenvironment{restatedproposition}[1]
  {\def\repeatedproplabel{#1}\begin{repeatedprop}}
  {\end{repeatedprop}}
\newtheorem{lemma}[proposition]{Lemma}

\theoremstyle{definition}

\newtheorem{algorithm}[proposition]{Algorithm}
\theoremstyle{remark}
\newtheorem{remark}[proposition]{Remark}

\renewcommand{\arraystretch}{1.15}

\title{From 5d Coulomb branch to isolated singularities: rank two and three SCFTs}
\author[a,b]{Yi-Nan Wang}
\affiliation[a]{School of Physics, Peking University, Beijing 100871, China}
\affiliation[b]{Center for High Energy Physics, Peking University, Beijing 100871, China}
\emailAdd{ynwang@pku.edu.cn}
\abstract{In this paper, we present an algorithm that derives, case by case, the equations of the isolated canonical threefold singularity of a 5d $\mc{N}=1$ superconformal field theory (SCFT) in M-theory from its Coulomb branch data, i.e.\ the triple intersection numbers and the topology of the compact divisors and their gluing curves of a crepant resolution. After flopping to a phase at zero mass, we choose a ray of its closed chamber on which a single divisor survives. Along this ray, the singularity degenerates to a cone over this divisor, whose Hilbert series follows from the triple intersection numbers and whose equations follow from the positions of the gluing curves and blown-up points. When no such ray is suitable, we instead use the diagonal ray, along which the singularity degenerates to the cone over the anticanonical model of the union of all compact divisors. If the resulting cone is not isolated, we deform it by higher-weight terms constrained by its blow-up to obtain an isolated singularity. Applying the algorithm to 5d SCFTs of rank two and three, we obtain explicit isolated singularity equations for 64 rank-two and 264 rank-three SCFTs, far beyond the cases of complete intersection and toric singularities. The crepant resolutions of these singularities do not have any compact 3-cycles, hence they correspond to actual 5d Coulomb branches. We give the flavor symmetries of the 5d SCFTs, as well as a partial analysis of Higgs branch dimensions of these SCFTs from the deformation of the isolated singularities.}
\keywords{}

\begin{document}
\maketitle
\flushbottom

\section{Introduction}
\label{sec:intro}

M-theory on a canonical threefold singularity $X$ engineers a five-dimensional (5d) $\mc{N}=1$ superconformal field theory (SCFT) $\mc{T}_X$~\cite{Seiberg:1996bd,Morrison:1996xf,Intriligator:1997pq,Douglas:1996xp,Katz:1996fh,Xie:2017pfl,Jefferson:2018irk,Closset:2018bjz,Closset:2020scj}. A large number of 5d SCFTs have been constructed and studied with M-theory on local Calabi-Yau threefolds~\cite{Diaconescu:1998cn,DelZotto:2017pti,Xie:2017pfl,Jefferson:2017ahm,Jefferson:2018irk,Bhardwaj:2018yhy,Bhardwaj:2018vuu,Apruzzi:2018nre,Closset:2018bjz,Apruzzi:2019vpe,Apruzzi:2019opn,Apruzzi:2019enx,Bhardwaj:2019jtr,Bhardwaj:2019fzv,Saxena:2020ltf,Bhardwaj:2019xeg,Apruzzi:2019kgb,Closset:2019juk,Eckhard:2020jyr,Morrison:2020ool,Albertini:2020mdx,Hubner:2020uvb,Collinucci:2020jqd,Closset:2020scj,Bhardwaj:2020phs,Bhardwaj:2020ruf,Bhardwaj:2020avz,Closset:2020afy,Apruzzi:2021vcu,Collinucci:2021ofd,Tian:2021cif,Closset:2021lwy,Cvetic:2022imb,Collinucci:2022rii,DeMarco:2022dgh,Xie:2022aad,Nam:2023kwx,DeMarco:2023irn,Mu:2023uws,Xie:2023wqx,DelZotto:2024tae,Arias-Tamargo:2024fjt,Alexeev:2024bko,DeMarco:2025ugw,DeMarco:2025pza,Collinucci:2025rrh,Dramburg:2025tlb,Najjar:2026mhi,Bourget:2026ono,DeMarco:2026tnc,DeMarco:2026jyj,Bourget:2026hsg,DelZotto:2026muu,Arias-Tamargo:2026rrf,Bourget:2026cll,Arguz:2026qno} and with $(p,q)$ 5-brane webs in type IIB superstring theory~\cite{Aharony:1997ju,Aharony:1997bh,Leung:1997tw,DeWolfe:1999hj,Benini:2009gi,Bao:2013pwa,Bergman:2013aca,Bergman:2014kza,Kim:2015jba,Hayashi:2015fsa,Gaiotto:2015una,Bergman:2015dpa,Zafrir:2015rga,Hayashi:2015zka,Zafrir:2015ftn,Hayashi:2018bkd,Hayashi:2018lyv,Cabrera:2018jxt,Hayashi:2019yxj,Bourget:2019rtl,Bourget:2020gzi,Bourget:2020asf,Akhond:2020vhc,vanBeest:2020kou,VanBeest:2020kxw,Akhond:2021ffo,Arias-Tamargo:2022qgb,Akhond:2022jts,Bourget:2023wlb,Akhond:2023vlb,Franco:2023mkw,CarrenoBolla:2024fxy,Akhond:2024nyr,CarrenoBolla:2025rkv,Collinucci:2026kom,Franco:2026bie,Franco:2026hiz,Akhond:2026dov,Franco:2026gnm,Garavaglia:2026kcc,Garavaglia:2026qgw}. It has long been known that one can read off the Coulomb branch of $\mc{T}_X$ from a crepant resolution $\pi\colon\tX\to X$: the compact exceptional divisors $S_1,\dots,S_r$ give the $r$ abelian vector multiplets, their triple intersection numbers $S_iS_jS_k$ give the prepotential, and the resolutions on which the K\"ahler class $J=-\sum_i\varphi_iS_i$ is nef (i.e. holomorphic curves have non-negative volume) for an open set of $\varphi$ give the phases of the extended Coulomb branch~\cite{Intriligator:1997pq,Jefferson:2018irk,Closset:2018bjz}. In this language, a 5d SCFT is specified by a collection of compact surfaces glued along curves, such as a Hirzebruch surface blown up at a few points and glued to another one along a section, and the classification of 5d SCFTs of low rank by shrinkable geometries~\cite{Jefferson:2017ahm,DelZotto:2017pti,Jefferson:2018irk,Bhardwaj:2018yhy,Bhardwaj:2018vuu,Apruzzi:2019vpe,Apruzzi:2019opn,Apruzzi:2019enx,Bhardwaj:2019jtr} is formulated entirely in terms of these data\footnote{For the cases of $X$ whose crepant resolution is singular or contains singular divisors, the resulting 5d SCFT was conjectured to be a known theory possibly coupled to twisted hypermultiplets, see \cite{Closset:2020afy} and the recent study of Gopakumar-Vafa invariants for the case of $x^3+y^3+z^3+w^4=0$~\cite{Huang:2026mwe}.}\footnote{The Coulomb branch of the ``non-geometric'' cases~\cite{Bhardwaj:2019jtr,Bhardwaj:2019fzv}, such as the $\mb{P}^2+1\mathbf{adj}$ theory engineered by $(p,q)$ 5-brane webs with $\mathrm{O7}^+$ planes~\cite{Bergman:2015dpa,Zafrir:2015ftn,Hayashi:2018lyv}, has an M-theory description over a local space with self-glued complex surfaces; we do not give isolated singularities for such cases.}

On the other hand, the defining equations of the isolated singularity $X$ itself are fundamentally important: $\mc{T}_X$ is defined by M-theory on $X$ (whereas numerical gluing of shrinkable surfaces $S_i$ alone does not guarantee that an isolated contractible singularity exists), and several physical observables are encoded in $X$ rather than in its resolution or triple intersection numbers alone. First, the Higgs branch is related to the complex structure deformations of an isolated $X$, which pair with the periods of the M-theory three-form into hypermultiplets~\cite{Closset:2020scj,Closset:2021lwy,Collinucci:2021ofd,Collinucci:2022rii,Mu:2023uws}, providing an independent check on magnetic quivers and type IIB 5-brane webs; for isolated hypersurface and complete intersection singularities its quaternionic dimension is $d_H=(\mu+f)/2$, where $\mu=b_3(\widehat X)$ is the Milnor number of a smooth deformation $\widehat X$ of $X$ and $f$ is the flavor rank~\cite{Closset:2020scj}. Second, when $X$ is quasi-homogeneous, type IIB superstring theory on $X$ gives a 4d $\mc{N}=2$ SCFT whose Coulomb branch spectrum is read off from the same deformations~\cite{Shapere:2008zf,Xie:2015rpa,Closset:2020scj}. Third, the topology of the 5-manifold link $L_5$ of $X$ determines the higher-form symmetries~\cite{Morrison:2020ool,Albertini:2020mdx}, and the equations of $X$ distinguish discrete $\theta$-angles that are invisible in $S_iS_jS_k$. For toric $X$ the equations follow from the toric diagram~\cite{Saxena:2020ltf,Tian:2021cif}, and the components of the Higgs branch correspond to the Minkowski decompositions of the polygon, or equivalently to the decompositions of the $(p,q)$ 5-brane web into sub-webs~\cite{Aharony:1997ju,Aharony:1997bh,Altmann:1997,Cabrera:2018jxt,vanBeest:2020kou}. For hypersurfaces and complete intersections, the equations are the natural starting point~\cite{Xie:2017pfl,Closset:2020scj,Closset:2021lwy,Mu:2023uws}. Beyond these cases, however, most singularities are not complete intersections---even in rank two, only 16 out of 64 geometric theories admit complete intersection models---and for a general shrinkable geometry the equations are not known. It is then natural to ask the following question:
\begin{quote}
\emph{Given the triple intersection numbers and the topology of the compact divisors on the crepant resolution $\tX$, how does one write down the algebraic equations of the isolated singularity $X$?}
\end{quote}

In this paper, we present an algorithm that answers this question case by case, and we apply it to all known 5d SCFTs of rank two and three. Mathematically, this is a fundamental higher-rank generalization of the well known algebraic descriptions of the local del Pezzo $dP_n$ singularities.

Starting with the Coulomb branch data, we first flop the curves of negative volume at zero mass, which gives a phase of the Coulomb branch together with its chamber of Coulomb branch parameters. Then we consider a ray of the closed chamber on which all compact divisors but one, $V=S_k$, have zero volume, i.e.\ the 5d monopole strings of all other divisors become tensionless. Along such a ray, the other divisors collapse onto curves of $V$ or onto points, and the ray defines a grading of the singularity by the vanishing orders along the divisors. With respect to this grading, $X$ degenerates to a cone $X_0$ over $V$, which we call the \emph{Seifert cone}, with the coordinate ring
\be
\label{intro-RVDelta}
R(V,\Delta)=\bigoplus_{n\geq0}H^0\Big(V,\,-nK_V-\sum_{j\neq k}\lceil na_j\rceil C_{kj}\Big)\,,\qquad \Delta=\sum_{j\neq k}a_j\,C_{kj}\,.
\ee
Here $C_{kj}=S_k\cap S_j$ are the gluing curves of $V$, and $a=(a_1,\dots,a_r)$, normalized to $a_k=1$, is the point on the ray. The coefficients of $\Delta$ record how the other divisors collapse; for example, $m-1$ divisors that collapse onto the same curve give it the coefficient $1-\frac1m$ and an $SU(m)$ gauge symmetry along the ray. The singularity $X$ is a deformation of $X_0$ by terms of higher weight, and the algorithm determines it in three stages, each of which uses more of the data (section~\ref{sec:algorithm}):
\begin{enumerate}
\item The triple intersection numbers determine the rays, as the solutions of $\vol(S_j)=0$ for $j\neq k$, and the Hilbert series of $X_0$, through the Riemann-Roch formula on $V$. They constrain the presentation; minimal generators and relations must also be computed.
\item The topology of $V$ and of its gluing curves determines the form of the equations of $X_0$, and the positions of the blown-up points fix their coefficients, i.e.\ the member of the family. Indeed, $V$ is a blow-up of $\mb{P}^2$ or of a Hirzebruch surface, and the graded pieces of $R(V,\Delta)$ are spaces of polynomials with prescribed vanishing orders at the blown-up points and along the gluing curves, so the equations follow from linear algebra.
\item An isolated $X_0$ gives a quasi-homogeneous member of the family when the local resolutions of its weighted blow-up glue projectively with the markings of the phase. Otherwise, $X_0$ is singular along the $\mb{C}^*$-orbits over finitely many \emph{special points} of $\Delta$, such as the nodes of $\Delta$ that arise where a collapsed divisor is glued to itself or where two divisors are glued along several curves. Then $X$ is a deformation of $X_0$ of positive weight, whose terms are constrained by the requirement that the blow-up of $X$ reproduces the phase over the special points.
\end{enumerate}
When no such ray is suitable, we use the ray through $(1,\dots,1)$ instead, along which $X$ degenerates to its tangent cone, the cone over the anticanonical model of $E=\bigcup_iS_i$. Then $X$ is a deformation of this cone whose blow-up has the singularities predicted by the phase.

The algorithm does not require the divisors of the phase to be smooth or to meet along single curves. It needs a usable single-surface vertex, at which the surviving divisor is normal and the curves of $\Delta$ that are not contracted to points have coefficients less than one, or the ray through $(1,\dots,1)$. Which of its branches, i.e.\ quasi-homogeneous Seifert cones, deformed Seifert cones and deformed tangent cones, are available only depends on how the divisors collapse along these rays. In particular, phases with non-normal divisors (i.e. divisors glued to themselves along a curve) or with two divisors glued along several curves, which occur for many well-known theories such as the rank-two $E_n$ theories $SU(3)_{6-n/2}+n\Fl$~\cite{Bergman:2015dpa,Hayashi:2018lyv}, are treated in the same way as phases with smooth divisors glued along single curves\footnote{We do not consider the 5d Kaluza-Klein (KK) theories.}. Thus the algorithm has high generality and is ready to apply to higher-rank cases as well, although here we use the known lists of rank-two and rank-three SCFTs. We now summarize the main results and the structure of this paper.

\paragraph{The 5d SCFTs of rank two and three.} We apply the algorithm to the classification of ref.~\cite{Bhardwaj:2019jtr}. Altogether, we consider 68 rank-two theories (\#1--\#68) and 270 rank-three theories (\#1--\#270). The models constructed here with an isolated singularity have labels \#1--\#64 and \#1--\#264, respectively (appendix~\ref{app:summary}). 

\paragraph{Class I: quasi-homogeneous Seifert cones.} For 43 rank-two and 129 rank-three theories, the Seifert cone is isolated (section~\ref{sec:qh}). This gives quasi-homogeneous singularities, whose equations follow from the Cox ring of $V$ by linear algebra. In section~\ref{sec:examples}, we first illustrate this with the rank-one cones over del Pezzo surfaces, showing how local $\mb{F}_0$ ($E_1$) and local $\mb{F}_1$ ($\widetilde E_1$) share the same triple intersection number and Hilbert series yet yield distinct singularities (section~\ref{sec:rank1}). We then work out the rank-two hypersurface of $Sp(2)+7\Fl$ (\#45) and the complete intersection of $[4]-SU(2)-SU(2)_0$ (\#39), as well as the rank-three  complete intersection labeled as \#142 (section~\ref{sec:ex-qh}). Finally, we carry out all steps for the toric rank-three theory \#1, whose model $\mb{C}^3/\mb{Z}_7(1,1,5)$ has codimension eleven and three gradings, one for each vertex of its chamber (section~\ref{sec:toric1}).

\paragraph{Class II: deformed Seifert cones.} For 16 rank-two and 86 rank-three theories, we use the Seifert cone of a single-surface vertex with special points, e.g. from the contraction of compact surfaces with nodal fibers. We show that an isolated deformation of positive weight, whose weighted blow-up has the appropriate local models at the special points, realizes the phase when the local resolutions satisfy the gluing hypothesis of section~\ref{sec:algorithm} (proposition~\ref{prop:deformation}). Its weighted blow-up has the exceptional divisor $\bar V$, the image of $V$, and the resolution of its singularities along the image of the gluing curves on $V$ gives back the other divisors, including the non-normal and multiply glued ones. We construct such deformations by cyclic covers, smoothing families, Pfaffians, parallel Kustin-Miller unprojection and normalization (section~\ref{sec:constructions} and appendix~\ref{app:dsc}). 

One notable example, worked out in section~\ref{sec:E6}, is the rank-two $E_6$ theory (\#55) with gauge theory description $Sp(2)+1\AS+5\Fl$, from our new algorithm the isolated singularity equation is
\be
\label{intro-E6}X=\big\{x^3+y^3+xyz+(w^2-z^2)z^2+(w^2-z^2)^3=0\big\}\subset\mb{C}^4\,,
\ee
whose resolution contains two compact surfaces intersecting at a nodal curve. The geometry gives the correct flavor rank $f=7$ and Higgs branch dimension $d_H=24$, which is an improvement from the previous proposal $x^3+y^3+z^3+w^6=0$~\cite{Closset:2020scj}. In fact, the equation $x^3+y^3+z^3+w^6=0$ is the naive one derived from the Hilbert series analogous to the Class I examples, but its crepant resolution leads to a smooth local CY3 with 3-cycles,  describing a mixed branch rather than a pure Coulomb branch.

Not all of these singularities are complete intersections.
For example we also discuss in detail $Sp(2)_0+2\AS$ (\#64), whose singularity is, as for local $\mb{F}_0$ (section~\ref{sec:rank1}), a $\mb{Z}_2$-quotient of a hypersurface, and not a complete intersection, and we show how the class~II double and triple covers over $\bar V=\mb{F}_0$ vs.\ $\mb{F}_1$ (for $Sp(N)_{0,\pi}+1\AS$ in rank two and three) and the parity of the branch curve $C'$ distinguish discrete $\theta$-angles (sections~\ref{sec:rank1} and~\ref{sec:Sp2}). As another example, the singularity of $Sp(3)+\frac12\Lambda^3+\frac92\Fl$, \#214, whose phase at zero mass contains two surfaces glued along two curves, is a Pfaffian of codimension three, obtained from its Seifert cone by a deformation of weight $+1$ at the two $A_1$ points of $\bar V$ onto which these curves are contracted (section~\ref{sec:214}), and the descendants of the KK theory of $\mk{so}(8)^{(3)}$ on a $-1$ curve give a Gorenstein singularity of codimension four with nine equations for \#264, which needs a deformation that does not lift to the natural $\mb{Z}_2$-cover of its Seifert cone, and a deformed triple-cover hypersurface over the same nodal quartic pair $(\bar V,C')$ as $Sp(2)_0+2\AS$ for \#263 (section~\ref{sec:59}).

\paragraph{Class III: deformed tangent cones.} For the remaining 5 rank-two and 49 rank-three theories, we use the ray through $(1,\dots,1)$, along which the graded ring is the anticanonical ring of $E$ (section~\ref{sec:tangent}). A simple example worked out in section~\ref{sec:169} is the rank-three theory \#169, i.e. the 5d trinion $T_4$ theory~\cite{Eckhard:2020jyr} with IR quiver $[4]-SU(3)_0-SU(2)-[2]$, for which the anticanonical model of $E$ consists of three planes and the singularity is
\be
\label{intro-169}
X=\{xyz+g_4(x,y,z,w)=0\}\subset\mb{C}^4\,,
\ee
where $g_4$ is a general quartic. The blow-up of the origin has 12 ordinary double points, four on each double line, whose ordered projective small resolutions recover the unique chamber of $T_4$ (section~\ref{sec:169}), and this 5d SCFT has $f=9$, $\mk{g}_F=\mk{su}(4)^{\oplus3}$ and $d_H=21$. In codimension at least four, a flat deformation of the cone needs more structure. We obtain it by \emph{parallel Kustin-Miller unprojection}~\cite{Kustin:1983,Papadakis:2004,Neves:2013}: unprojecting $k$ smooth surfaces through the origin from a model of low codimension decouples $k$ flavors at once, and raises the multiplicity by $k$ (section~\ref{sec:unprojection}). This gives the singularities of 27 rank-three theories. Interestingly, for one rank-three theory with $f=9$, \#166, the class $-E$ is not nef on the phases with smooth divisors, and a flop of two curves to a phase in which two divisors meet along two curves predicts a hypersurface of multiplicity two,
\be
\label{intro-166}
X=\{w^2-x^2\big(xz-y^2+x\,\ell_1(x,y,z)\big)+h(x,y,z,w)=0\}\subset\mb{C}^4\,,
\ee
with a general $h$ of high enough order with respect to three weight vectors. Its Milnor number is $\mu=85$, and its flavor symmetry algebra is $\mk{e}_7\oplus\mk{su}(2)^{\oplus2}$ (appendix~\ref{app:special} and section~\ref{sec:rank3}).

\paragraph{Results.} Altogether, we obtain explicit isolated canonical singularities for the 64 rank-two and 264 rank-three theories (sections~\ref{sec:rank2} and~\ref{sec:rank3}) with a good M-theory geometric description. We check isolatedness and the predicted local blow-up singularities; reconstruction of the full marked phase uses the hypotheses of section~\ref{sec:algorithm}. We give all equations in the ancillary files on the Zenodo webpage \href{https://doi.org/10.5281/zenodo.24784080}{https://doi.org/10.5281/zenodo.24784080}, summarize these numbers in table~\ref{t:summary}, and list every theory with its invariants in appendix~\ref{app:summary}. 

One notable case in which we failed to obtain an isolated canonical singularity is the $SU(3)_8$ theory, numbered as the \#68 rank-2 theory. 

\begin{table}[tbp]
\centering
\small
\begin{tabular}{|l|c|c|}
\hline
 & rank two & rank three\\
\hline\hline
explicit isolated singularity & 64 & 264\\
\quad class I: quasi-homogeneous Seifert cone & 43 & 129\\
\quad class II: deformed Seifert cone & 16 & 86\\
\quad class III: deformed tangent cone & 5 & 49\\
\hline
hypersurfaces / complete intersections & 10 / 6 & 33 / 25\\
Pfaffians / free quotients & 5 / 3 & 19 / 12\\
other models of codimension $\geq4$ & 40 & 175\\
toric & 10 & 17\\
\hline
\end{tabular}
\caption{Summary of the rank-two and rank-three 5d SCFTs and of their singularities. The three classes of models correspond to the three branches of the algorithm (section~\ref{sec:procedure}). ``Complete intersections'' are those of codimension two, and ``free quotients'' are the singularities that we give as quotients of a hypersurface or a complete intersection by a cyclic group acting freely away from the origin. }
\label{t:summary}
\end{table}

\paragraph{Invariants.} From the equations, we compute the Milnor numbers of the hypersurfaces and complete intersections, the graded deformations of the quasi-homogeneous singularities and the Higgs branch dimensions, and the 1-form symmetries of the 5d SCFTs (section~\ref{sec:invariants}). 

In all quasi-homogeneous models for which we compute the graded first-order deformations, the deformations of weight one have dimension $f$, as expected for the mass parameters. The 16 rank-two and 58 rank-three hypersurfaces and complete intersections that are not quotients all satisfy $\mu\equiv f\pmod2$, and those that are deformed Seifert cones have Tjurina number $\tau=\dim T^1(X)<\mu$ (where $T^1(X)$ is the space of first-order deformations), i.e.\ they are not quasi-homogeneous.  For the quasi-homogeneous singularities that are not complete intersections, we compute the Higgs branch dimensions from the irreducible components of the reduced negative-weight part of the versal deformation. Among the 43 quasi-homogeneous rank-two models, the Higgs branch is zero-dimensional for 8, has one positive-dimensional component for 25 and two for 10, e.g.\ $7\cup6$ for $Sp(2)+4\Fl$. Among the 119 quasi-homogeneous rank-three models that are not complete intersections, 18 have a zero-dimensional branch, 59 have one positive-dimensional cone, 33 have two cones and 9 have three. In codimension four there are always exactly two deformation components, reminiscent of the Tom and Jerry deformation families of codimension-four Fano threefolds~\cite{Brown:2012}. The Higgs branch dimensions agree in many cases with those of the magnetic quivers of refs.~\cite{Cabrera:2018jxt,Bourget:2020gzi,vanBeest:2020kou,VanBeest:2020kxw,Akhond:2022jts} and of the hypersurface and complete intersection models of refs.~\cite{Closset:2020scj,Mu:2023uws} for the same theories, e.g.\ the dimensions for 48 rank-two and 52 rank-three theories with the quivers of ref.~\cite{VanBeest:2020kxw}. For the discrepant cases, e.g. $G_2+4\Fl$ and $G_2+5\Fl$, our complete-intersection models give $(\mu+f)/2=20$ and 38 respectively, while the quivers in ref.~\cite{VanBeest:2020kxw} violate lower bounds from the classical Higgs branch dimension. The models of refs.~\cite{Closset:2020scj,Mu:2023uws} that differ from ours, e.g. the rank-two and rank-three $E_n$ theories, have $b_3(\widetilde{X})>0$, and for the $E_n$ theories their dimensions match centered instanton moduli spaces, while ours match the dimensions including the center of mass and have geometric flavor rank $f=n+1$. This does not establish a free hypermultiplet factor. 

Moreover, for every theory in our rational subclass with a phase whose divisors are smooth and glued along single curves, we determine the UV flavor symmetry algebra from the gauge-neutral flavor charges. In these chambers the compact-lattice test uses the $(-2)$-classes orthogonal to the canonical and gluing classes on each surface. A flavor fiber can split across several surfaces in a different phase (section~\ref{sec:flavor}). The criterion reproduces the known flavor symmetries of the rank-two theories, and in rank three the largest algebra is $\mk{so}(24)$, for the hypersurface \#181 with $f=12$. Finally, for the 16 rank-two and 83 rank-three deformed Seifert cones \#49--\#64 and \#182--\#264, the 1-form symmetry computed from the geometry is non-trivial exactly when our construction gives the singularity as a quotient by a cyclic group acting freely away from the origin, and this group is the 1-form symmetry (section~\ref{sec:oneform}).

The structure of this paper is as follows. In section~\ref{sec:setup}, we review the dictionary between M-theory on $X$ and the 5d SCFT, the Coulomb branch data and our conventions. In section~\ref{sec:algorithm}, we present the algorithm: the phases at zero mass, the graded rings of the rays of a chamber, the Seifert cones and their Hilbert series, the deformations of positive weight at special points, the deformations of tangent cones by normal forms and by parallel unprojection, and the checks. In section~\ref{sec:examples}, we work out examples, starting with the rank-one theories, where local $\mb{F}_0$ and $\mb{F}_1$ have the same cubic prepotential and Hilbert series but different singularities, and continuing with quasi-homogeneous and deformed Seifert cones. We end with the deformed tangent cone of the rank-three trinion (section~\ref{sec:169}). In section~\ref{sec:theories}, we describe the input: an enumeration of the phases with smooth divisors glued along single curves, the phases of the geometries of ref.~\cite{Bhardwaj:2019jtr} and the numbering of all theories. In section~\ref{sec:invariants}, we describe the computation of the invariants, and we present the results for all rank-two and rank-three theories in sections~\ref{sec:rank2} and~\ref{sec:rank3}. We summarize our results and discuss open questions in section~\ref{sec:discussion}. In appendix~\ref{app:proofs}, we prove the propositions of section~\ref{sec:algorithm}, and in appendix~\ref{app:constructions}, we give the details of the constructions and of the checks of section~\ref{sec:algorithm}. In appendix~\ref{app:summary}, we list all rank-two and rank-three theories with their phases at zero mass, triple intersection numbers, flavor symmetries, Higgs branches and singularities. In appendix~\ref{app:nonqh}, we give the equations of selected singularities. We describe the ancillary files, which contain all equations, the chambers and the data of the Higgs branches, in appendix~\ref{app:files}.

\section{M-theory on canonical singularities}
\label{sec:setup}

In this section, we review the dictionary between M-theory on a canonical threefold singularity $X$ and the 5d SCFT (section~\ref{sec:dictionary}), the Coulomb branch data of a crepant resolution, i.e.\ the topology of the compact divisors and their triple intersection numbers (section~\ref{sec:triple}), and our conventions for the surfaces (section~\ref{sec:conventions}). Good introductions to the geometric engineering of 5d SCFTs can be found in refs.~\cite{Intriligator:1997pq,Jefferson:2018irk,Closset:2018bjz,Closset:2020scj,Eckhard:2020jyr}.

\subsection{The 5d SCFT and its moduli spaces}
\label{sec:dictionary}

Let $X\ni0$ be an isolated Gorenstein canonical threefold singularity, which is then rational, and let $\pi\colon\tX\to X$ be a crepant resolution, $K_{\tX}=\pi^*K_X=0$, with exceptional locus
\be
E=\pi^{-1}(0)=S_1\cup\dots\cup S_r\,.
\ee
M-theory on $\tX$ is the 5d SCFT $\mc{T}_X$ on its extended Coulomb branch. The compact divisors $S_i$ give $r$ abelian vector multiplets, so $r$ is the rank of $\mc{T}_X$, and the non-compact divisors give the mass parameters. The geometric flavor rank is
\be
\label{flavor-rank}
f=b_2(\tX)-r\,,
\ee
which is also the rank of the class group of $X$ and the second Betti number of its link $L_5$. Identifying it with the full UV flavor rank requires separate treatment of any free sectors. The K\"ahler class is $J=-\sum_i\varphi_iS_i+\sum_am_aN_a$, where $N_a$ are non-compact divisors, $\varphi_i$ are the Coulomb branch parameters and $m_a$ the masses. As we are finding the isolated singularity descriptions, in this paper we always set $m_a=0$, so that $J=-\sum_i\varphi_iS_i$. The prepotential is given by the triple intersection numbers~\cite{Intriligator:1997pq},
\be
\label{prepotential}
6\mc{F}=\sum_{i,j,k}S_iS_jS_k\,\varphi_i\varphi_j\varphi_k\,.
\ee
from which one reads off the effective gauge couplings $G_{ij}=\ptl^2\mc{F}/\ptl\varphi_i\ptl\varphi_j$ and the Chern-Simons couplings $c_{ijk}=\ptl^3\mc{F}/\ptl\varphi_i\ptl\varphi_j\ptl\varphi_k$. When $\mc{T}_X$ admits an IR description as a 5d gauge theory with gauge group $G$, inverse coupling $1/g_{\rm YM}^2$, Chern-Simons level $k$ and hypermultiplets in a representation $R$, matching eq.~\eqref{prepotential} against the one-loop exact gauge-theory prepotential~\cite{Intriligator:1997pq}
\be
\label{IMS-prepotential}
\mc{F}_{\rm gauge}=\frac{1}{2g_{\rm YM}^2}h_{ij}\varphi_i\varphi_j+\frac{k}{6}d_{ijl}\varphi_i\varphi_j\varphi_l+\frac{1}{12}\Big(\sum_{\alpha\in\Phi_G}|\alpha\cdot\varphi|^3-\sum_{w\in R}|w\cdot\varphi+m_f|^3\Big)
\ee
at $g_{\rm YM}\to\infty$ and $m_f=0$ identifies the gauge algebra, matter content and Chern-Simons level. Geometrically, such an IR gauge phase arises when the $S_i$ admit compatible $\mb{P}^1$-rulings whose general fibers shrink to give the W-bosons of $G$. M2-branes wrapping holomorphic curves $\Gamma\subset E$ give BPS particles of mass proportional to $\vol(\Gamma)=J\cdot\Gamma$ and electric charges $S_i\cdot\Gamma$ under the $i$-th $U(1)$, and M5-branes wrapping $S_i$ give monopole strings of tension $\ptl\mc{F}/\ptl\varphi_i=\vol(S_i)$, with $\vol(S_i)=\frac12J^2\cdot S_i$. A crepant resolution is a \emph{phase} of the Coulomb branch at zero mass if $J$ is nef, i.e.\ all curves have non-negative volume, for all $\varphi$ in a non-empty open subset of $\mb{R}^r_{>0}$, and the interior of the cone of such $\varphi$ is its \emph{chamber}. On a chamber, the prepotential is the cubic polynomial~\eqref{prepotential} with the triple intersection numbers of the phase. Two phases of the same singularity are related by flops of curves that become massless on their common wall. On the other walls of a chamber, a surface collapses to a curve (such as a Weyl wall where W-bosons become massless) or a point (where a monopole string becomes tensionless); these walls are the boundaries of the extended Coulomb branch.

On the other hand, the complex structure deformations of $X$ pair with the periods of the M-theory three-form into hypermultiplets, and enter the geometric description of the hyper-K\"ahler Higgs branch, which can receive quantum corrections~\cite{Closset:2020scj}. For the quasi-homogeneous models with a crepant grading considered here, we identify the quaternionic dimension of a Higgs branch component $\mc H_\alpha$ with the complex dimension of the corresponding irreducible component $Z_\alpha$ of the reduced negative-weight deformation base,
\be
\label{HB-dictionary}
d_{H,\alpha}=\dim_{\mb H}\mc H_\alpha=\dim_{\mb C}Z_\alpha\,.
\ee
When $X$ is quasi-homogeneous with a crepant weighted blow-up and the type IIB SCFT construction applies, the grading normalizes the deformations: a first-order deformation whose parameter has weight $k$ has scaling dimension $k$ in the 4d $\mc{N}=2$ SCFT of type IIB superstring on $X$~\cite{Shapere:2008zf,Xie:2015rpa,Closset:2020scj}. The parameters of weight one are the mass parameters, those of weight greater than one are the Coulomb branch parameters of the 4d theory, those of weight zero are marginal couplings and those of negative weight are irrelevant couplings. The deformations considered here are then the deformations of negative weight in the sense of Pinkham~\cite{Pinkham:1974}, i.e.\ those whose parameters have positive weight. For an isolated complete intersection singularity (including the hypersurface cases, as a complete intersection of one equation) the versal deformation is smooth. The standard geometric-engineering dictionary predicts the Higgs branch dimension
\be
\label{dH-CI}
d_H=\frac{\mu+f}{2}\,,
\ee
where $\mu$ is the Milnor number~\cite{Closset:2020scj}, under the normalizability assumptions of this dictionary.

Moreover, for a small representative $\tX$ retracts to $E$; assuming $b_1(E)=0$,
\be
\label{euler}
\chi(\tX)=\chi(E)=f+2r+1-b_3(E)\,,\qquad b_2(E)=f+r\,,\quad b_4(E)=r\,.
\ee
For $\tX$ to describe a pure 5d Coulomb branch without extra decoupled hypermultiplets from compact 3-cycles, the compact divisors $S_i$ must be rational so that $b_3(\tX)=b_3(E)=0$. Finally, the 1-form symmetry of $\mc{T}_X$ is the torsion group~\cite{Morrison:2020ool,Albertini:2020mdx}
\be
\label{Gamma}
\Gamma^{(1)}=H_1(L_5,\mb{Z})\cong\mb{Z}^r\big/\big\langle(S_1\cdot C,\dots,S_r\cdot C)\ :\ C\in H_2(E,\mb{Z})\big\rangle\,,
\ee
which can be computed from any crepant resolution via the Smith normal form of the curve-divisor intersection matrix.

\subsection{Coulomb branch data}
\label{sec:triple}

The Coulomb branch data are the topology of the divisors $S_i$ and of the curves $C_{ij}=S_i\cap S_j$ along which they are glued. For smooth surfaces meeting properly, every gluing divisor has a self-intersection number on each surface, and the Calabi-Yau triple intersection numbers are
\be
\label{triple}
S_i^3=K_{S_i}^2\,,\qquad S_i^2S_j=(C_{ij}^2)_{S_j}\,,\qquad S_iS_j^2=(C_{ij}^2)_{S_i}\,,\qquad S_iS_jS_k=\deg(S_i\cap S_j\cap S_k)\,,
\ee
with $S_i^2S_j=S_iS_j^2=0$ if $S_i\cap S_j=\emptyset$, and $(C_{ij}^2)_{S_i}+(C_{ij}^2)_{S_j}=2g(C_{ij})-2$ for a smooth gluing curve\footnote{For a singular curve, the arithmetic genus is used. For a non-normal surface with normalization $\nu$ and conductor $B$, one shall use instead $\nu^*K_S=K_{S^\nu}+B$.}. In rank two we record them as $T=(S_1^3,S_1^2S_2,S_1S_2^2,S_2^3)$, and in rank three as
\be
\label{T-vector}
T=(S_1^3,\ S_1^2S_2,\ S_1^2S_3,\ S_1S_2^2,\ S_1S_2S_3,\ S_1S_3^2,\ S_2^3,\ S_2^2S_3,\ S_2S_3^2,\ S_3^3)\,.
\ee
By adjunction, $S_i|_{S_i}=K_{S_i}$, so that the K\"ahler class restricted to a surface is
\be
\label{J-restricted}
J|_{S_i}=\varphi_i(-K_{S_i})-\sum_{j\neq i}\varphi_jC_{ij}\,.
\ee
Hence $J$ is $\pi$-nef ($\pi$-ample) if and only if every $J|_{S_i}$ is nef (ample), which only depends on $S_i$, its gluing curves and the ratios $\varphi_j/\varphi_i$, and a chamber is an open convex cone, polyhedral in our recorded configurations, in $\mb{R}^r_{>0}$. We record it as a polytope in the slice $\varphi_2=1$: an interval in $s=\varphi_1/\varphi_2$ for $r=2$, and a polygon in the $(x,y)=(\varphi_1/\varphi_2,\varphi_3/\varphi_2)$-plane for $r=3$. For a point $a$ of the closure of a chamber we write $J_a=-\sum_ia_iS_i$ and
\be
\label{volume}
\vol_j(a)=\tfrac12J_a^2\cdot S_j=\tfrac12\sum_{i,l}a_ia_l\,S_iS_lS_j=\tfrac12\big(J_a|_{S_j}\big)^2=\frac{\ptl\mc{F}}{\ptl\varphi_j}\Big|_{\varphi=a}
\ee
for the volume of $S_j$ at $a$. On a wall the volume of some curves vanishes, and a surface collapses only when its volume $\vol_j(a)$ also vanishes and the nef class defines the corresponding contraction.

The simplest walls inside the extended Coulomb branch are flop walls on which a set of disjoint $(-1)$-curves $\Gamma\subset S_i$, each meeting exactly one gluing curve $C_{ij}$ once, shrinks at $\varphi_i=\varphi_j$. After the flop, $\Gamma$ lies in $S_j$: the surface $S_i$ is blown down, $S_j$ is blown up at a point of $C_{ij}$, and in the form of rank-3 tensor
\be
\label{flop}
T\ \longmapsto\ T-\sum_\Gamma v_\Gamma\otimes v_\Gamma\otimes v_\Gamma\,,\qquad v_\Gamma=(S_1\cdot\Gamma,\dots,S_r\cdot\Gamma)\,.
\ee
Starting from any crepant resolution, e.g.\ a geometry of the classifications of refs.~\cite{Jefferson:2018irk,Bhardwaj:2019jtr}, one reaches the phases at zero mass by flopping the curves of negative volume, see section~\ref{sec:phases}. Other flops change the dual complex of $E$, and some flops lead to phases in which a surface is non-normal, i.e.\ glued to itself along a curve, or in which two surfaces meet along several curves. The algorithm of section~\ref{sec:algorithm} applies to all of them in the same way. Finally, the triple intersection numbers determine
\be
\label{E3}
E^3=\Big(\sum_iS_i\Big)^3=\sum_{i,j,k}S_iS_jS_k\,,
\ee
which is the multiplicity of $X$ when $-E$ is nef and $E^3\geq3$, see section~\ref{sec:tangent}.

\subsection{Conventions for the surfaces}
\label{sec:conventions}

$\mb{F}_n$ is the Hirzebruch surface with negative section $e$ ($e^2=-n$), fiber $f$ and positive section $h=e+nf$ ($h^2=n$); on $\mb{F}_0=\mb{P}^1\times\mb{P}^1$, $e$ and $f$ are the two rulings. On $\mb{P}^2$, $d\ell$ denotes the degree-$d$ curve class. For the phases of our enumeration of section~\ref{sec:chambers}, in which every surface is smooth and any two surfaces meet along at most one smooth rational curve, we use the following notation.

Each surface of such a phase is written as
\be
\label{surface-notation}
B[\gamma_1^{a_1},\gamma_2^{a_2}]^{+k}_{b}\,,
\ee
which means the base $B\in\{\mb{P}^2,\mb{F}_n\}$ with the smooth rational curves $\gamma_1,\gamma_2$ that become the gluing curves, blown up at $a_1$ general points of $\gamma_1$, at $a_2$ general points of $\gamma_2$, at $b$ general points of $B$ and, if $k>0$, at the $k$ intersection points of $\gamma_1$ and $\gamma_2$. The last option is used for the middle surface of a chain, whose two gluing curves must be disjoint. Exponents $0$ are omitted. In rank two, each surface carries one curve, and a phase is written $S_1\cup S_2$, e.g.\ $\mb{P}^2[\ell]\cup\mb{F}_3[e]$. In rank three, for $S_1$ in a triangle the curves are listed in the order $(C_{12},C_{13})$, for $S_2$ in the order $(C_{12},C_{23})$ and for $S_3$ in the order $(C_{13},C_{23})$, and the end surfaces of a chain carry one curve. ``General'' means that the only curves of negative self-intersection on $S_i$ other than the gluing curves are $(-1)$-curves. The classes on a surface are written in terms of the pull-backs $\ell$ or $e,f$ of the classes of the base and of the exceptional curves $x_1,x_2,\dots$, numbered in the order of the notation~\eqref{surface-notation}: first $k$ intersection points, then the points on $\gamma_1$, on $\gamma_2$, and finally the general points.

For the geometries of the classification of ref.~\cite{Bhardwaj:2019jtr} we use the notation of that reference: $\mb{F}_n^b$ is the Hirzebruch surface $\mb{F}_n$ blown up at $b$ points, where $b=b_1+b_2+\dots$ indicates that the points lie on different curves, $\mathrm{dP}^b$ is $\mb{P}^2$ blown up at $b$ points, and a surface with a superscript $1+1$ in a rank-two geometry, or listed as ``self-glued'', is glued to itself. In rank three, we use the frame $S_L-S_M-S_R$ of ref.~\cite{Bhardwaj:2019jtr}, i.e.\ $(S_1,S_2,S_3)=(S_L,S_M,S_R)$ in eq.~\eqref{T-vector}, and ``$k$ L--R curves'' means that $S_L$ and $S_R$ are glued along $k$ curves. We number the rank-two theories \#1--\#68 (64 are geometric) and the rank-three theories \#1--\#270 (264 are geometric). The theories with a phase in which every surface is smooth and any two surfaces meet along at most one smooth rational curve come first, \#1--\#48 and \#1--\#181, by increasing flavor rank, and we label the chambers of these phases of the theory \#$N$ by $N$a, $N$b, \dots\ The other theories, \#49--\#68 and \#182--\#270, follow, grouped into the series of ref.~\cite{Bhardwaj:2019jtr}, and we use the parameters $m$, $n$, $p$ of that reference for the members of a series. The notations were used in the summary of rank-2 and rank-3 SCFTs in tables \ref{t:rank2-summary} and \ref{t:rank3-summary}.

\section{The algorithm}
\label{sec:algorithm}

In this section, we present the algorithm that derives the equations of an isolated canonical singularity $X$ from a phase of the Coulomb branch of $\mc{T}_X$. 

\subsection{Overview}
\label{sec:procedure}

The input of the algorithm is a 5d SCFT of rank $r$, given by a collection of compact surfaces $S_1,\dots,S_r$ with their gluing curves. The output is an isolated canonical singularity $X$ with a crepant resolution that reproduces a phase of the theory. Such singularities form a deformation family, which we call the \emph{family} of the theory, and we call its members \emph{models} of the theory. The algorithm consists of the following steps.
\begin{enumerate}
\item \emph{Phase.} Starting from the triple intersection numbers from eq.~\eqref{triple}, we flop the curves of negative volume at zero mass, eq.~\eqref{flop}, until all curves have non-negative volume on an open cone of $\varphi$. This gives a phase $\tX\to X$ and its chamber (section~\ref{sec:phases}).
\item \emph{Ray.} Find the single-surface vertices $a$ of the closed chamber, at which all divisors but one, $V=S_k$, have zero volume, eq.~\eqref{single-surface}, and read off $V$ and the divisor $\Delta=\sum_ja_jC_{kj}$ on it, eq.~\eqref{Delta}. Choose a usable vertex, i.e.\ one at which $V$ is normal and the curves of $\Delta$ that are not contracted by $V\to\bar V$ have coefficients less than one (section~\ref{sec:filtration}).
\item \emph{Seifert cone.} Compute the Hilbert series of the ring $R(V,\Delta)$ of eq.~\eqref{intro-RVDelta} from the triple intersection numbers, eq.~\eqref{RR}, with the required cohomology vanishing; minimal generators and relations must also be computed. Then compute its generators and relations from the Cox ring of $V$, eq.~\eqref{Rn}. This gives the Seifert cone $X_0=\Spec R(V,\Delta)$ (section~\ref{sec:seifert}).
\item \emph{Special points.} If the collapsed divisors together with their gluing curves satisfy (Q2) over every point of $\bar V$, the image of $V$, then $X_0$ is isolated, and under the gluing hypothesis above it gives a quasi-homogeneous member of the family (section~\ref{sec:qh}). Otherwise, find the special points of $(\bar V,\Delta)$, at which this fails, and the local models of the weighted blow-up of $X$ that the phase requires there (section~\ref{sec:nc-special}).
\item \emph{Deformation.} Construct a deformation of $X_0$ of positive weight whose weighted blow-up has these local models (sections~\ref{sec:deformation} and~\ref{sec:constructions}).
\item \emph{Checks.} Check that $X$ is isolated and that the singularities of its (weighted) blow-up are resolved by the collapsed surfaces and reproduce the phase, and compare the Milnor number and $H_1(L_5)$ with the flavor rank and the 1-form symmetry (section~\ref{sec:checks}).
\end{enumerate}
If no single-surface vertex is usable, or if the deformation of step 5 is not easily found, steps 2--5 are replaced by the ray through $(1,\dots,1)$, when it lies in the closure of the chamber of the phase or of a phase reached by further flops. Its graded ring is the anticanonical ring of $E$, and $X$ is a deformation of the cone over the anticanonical model of $E$ whose blow-up has the nodes and the transverse $A_m$ singularities predicted by the phase. We construct such deformations in normal form in low codimension, and by parallel Kustin-Miller unprojection in high codimension (section~\ref{sec:tangent}).

The algorithm is applied case by case, and it has three branches, which give three classes of models:
\begin{itemize}
\item[I.] quasi-homogeneous Seifert cones (steps 1--4, section~\ref{sec:qh});
\item[II.] deformed Seifert cones (steps 1--5, sections~\ref{sec:nc-special}--\ref{sec:constructions});
\item[III.] deformed tangent cones (section~\ref{sec:tangent}).
\end{itemize}
Which branches are available only depends on how the divisors collapse along the rays of the chamber, and not on whether the divisors of the phase are smooth or glued along single curves; when several are available, we use the one whose deformation is easiest to construct. Steps 1 and 2 and the Hilbert series of step 3 only use the triple intersection numbers and the classes of the gluing curves, and can be carried out by hand, while the equations of $X_0$ in step 3 and steps 4--6 need computer algebra in general. We list the class of the model of every rank-two and rank-three theory in tables~\ref{t:rank2-summary} and~\ref{t:rank3-summary}.

\subsection{Phases at zero mass}
\label{sec:phases}
\label{sec:obstructions}

The first step is to find a phase. Starting from a shrinkable geometry, we compute its triple intersection numbers~\eqref{triple} and flop the curves of negative volume at a point $\varphi$ with all masses zero, until all curves have non-negative volume. The flops that occur are those of
\begin{itemize}
\item $(-1)$-curves that meet one gluing curve once, which move a blow-up to the neighboring surface, eq.~\eqref{flop};
\item $(-1)$-curves that meet two different surfaces, which turn a chain into a triangle or create a new gluing curve;
\item $(-1,-1)$-gluing curves that meet a third surface once;
\item $(-1)$-curves that meet a gluing curve twice, or three times, whose flop makes a surface non-normal.
\end{itemize}
Hence a phase at zero mass can contain non-normal surfaces, two surfaces glued along several curves, and curves of zero volume on the whole chamber. We write $T_0$ and $S_i'$ for the triple intersection numbers and the surfaces of the phase at zero mass that we use.

As an example, consider the rank-two geometry $S_1\cup S_2$ with $S_1=\mb{F}_7^n$, the Hirzebruch surface $\mb{F}_7$ blown up at $n$ general points $x_1,\dots,x_n$, and $S_2=\mb{F}_1$, glued along the curve $C$ that is $e$ on $S_1$ and $h+2f$ on $S_2$. Here $0\le n\le8$, the flavor rank is $f=n+1$ and
\be
\label{T-EN}
T=(8-n,\ 5,\ -7,\ 8)\,.
\ee
These are the theories $SU(3)_{6-n/2}+n\Fl$, \#49--\#57, which are dual to $Sp(2)_\pi+1\AS$ for $n=1$ and to $Sp(2)+1\AS+(n-1)\Fl$ for $n\geq2$~\cite{Hayashi:2018lyv}, i.e.\ the rank-two $E_n$ theories~\cite{Bergman:2015dpa,Hwang:2014uwa}, with $\widetilde E_1$ for $n=1$. Let $s=\varphi_1/\varphi_2$. The curves $f-x_i\subset S_1$ have $\vol(f-x_i)=\varphi_1-\varphi_2$, so for $s<1$ they are flopped into $S_2$ with $v=(-1,1)$, which moves the blow-ups onto $S_2$. Then the $(-1)$-curve $e\subset S_2$ has $\vol(e)=\varphi_2-2\varphi_1<0$ for $s>\frac12$, but it meets the gluing curve twice, $e\cdot(h+2f)=2$. Its flop, with $v=(2,-1)$, replaces $e$ by a curve $e^+\subset S_1'$, and $S_1'$ is the blow-up of $S_1$ at the two points of $e\cap C$ with the two exceptional curves identified: $S_1'$ is non-normal along $e^+$. By eq.~\eqref{flop}, the resulting phase at zero mass has
\be
\label{T-EN-zero}
T_0=(0,\ 9-n,\ n-9,\ 9-n)\,,\qquad \tfrac12<s<1\,,
\ee
with $S_2'=\Bl_n\mb{P}^2$ and $C'=S_1'\cap S_2'$ an anticanonical curve with one node. At $s=1$, $S_2'$ collapses to a point, and at $s=\frac12$, $S_1'$ collapses onto $C'$. For $n=6$, the phase consists of the cubic surface $S_2'$ and the non-normal surface $S_1'$, glued along a nodal plane section of the cubic surface. Every phase at zero mass with $\frac12<s<1$ contains $e^+$, and hence a non-normal surface. Moreover, the normalization of $S_1'$ is $\Bl_{p,q}\mb{F}_{|7-n|}$, and the strict transforms $f-E_p$ and $f-E_q$ of the fibers through the two blown-up points have $S_1'\cdot(f-E_p)=S_2'\cdot(f-E_p)=0$,\footnote{On the normalization $\nu\colon\widetilde S\to S_1'$, $\nu^*K_{S_1'}=K_{\widetilde S}+E_p+E_q$, and the gluing curve with $S_2'$ is $e-E_p-E_q$.} and similarly for $f-E_q$. Hence they have zero volume on the entire zero-mass Coulomb branch, so that $J$ is nef but not ample on the phase. In the gauge theory description $Sp(2)+1\AS+(n-1)\Fl$, they correspond to the zero weight of the antisymmetric representation, which is massless on the whole Coulomb branch at zero mass.

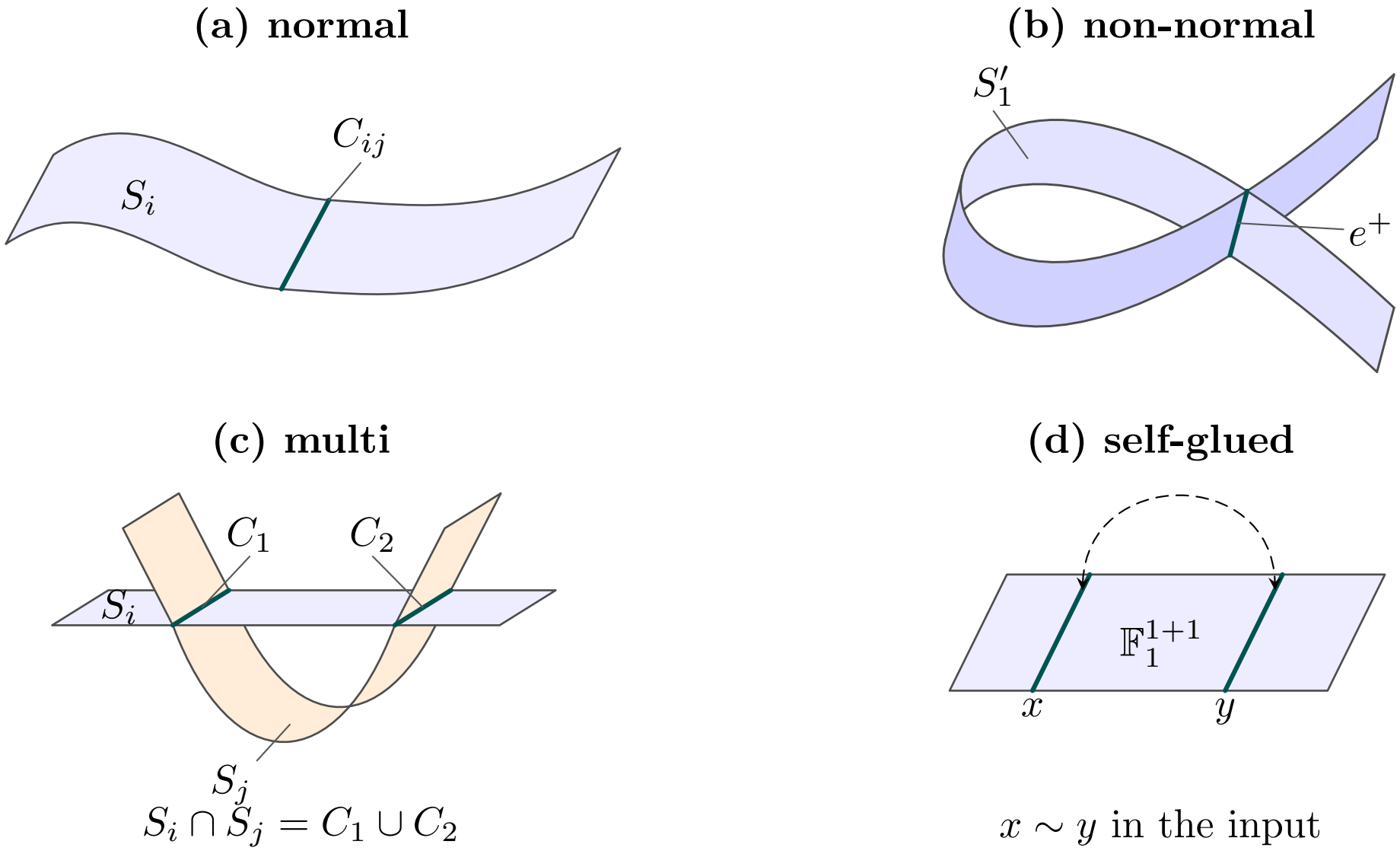
\begin{figure}[H]
\centering
\begin{tikzpicture}[
    x=1.06cm, y=.98cm, font=\small, line cap=round, line join=round,
    sheet/.style={draw=black!70, line width=.5pt, fill=blue!7!white},
    other sheet/.style={sheet, fill=orange!15!white},
    curve/.style={draw=teal!65!black, line width=1.15pt},
    guide/.style={draw=black!65, line width=.4pt},
    panel title/.style={font=\small\bfseries},
    tag/.style={inner sep=1pt}]
  % The top row shows a single embedded divisor in each panel.
  \begin{scope}
    \node[panel title] at (2.60,3.04) {(a) normal};
    \draw[sheet]
      (.18,1.12) .. controls (.98,1.70) and (1.61,.78) .. (2.44,.72)
      .. controls (3.25,.66) and (3.88,.56) .. (4.83,1.18)
      -- (5.22,1.97) .. controls (4.27,1.35) and (3.64,1.45) .. (2.83,1.51)
      .. controls (2.00,1.57) and (1.37,2.49) .. (.57,1.91) -- cycle;
    \draw[curve] (2.44,.72) -- (2.83,1.51);
    \draw[guide] (2.83,1.51) -- (3.09,1.84) node[above,tag] {$C_{ij}$};
    \node[tag] at (1.27,1.53) {$S_i$};
  \end{scope}
  % Translate a nodal plane curve along the rulings of one connected strip.
  % Its rulings at t=-1 and t=1 coincide along the double curve e^+.
  \begin{scope}[shift={(7.05,0)}, declare function={
      rimx(\t)=3.17+2.35*(\t*\t-1);
      rimy(\t)=1.02+1.64*\t*(\t*\t-1);}]
    \node[panel title] at (2.60,3.04) {(b) non-normal};
    \tikzset{rim/.style={draw=black!70,line width=.55pt},
             profile/.style={variable=\t,samples=26}}
    \def\rulingx{.14}
    \def\rulingy{.57}
    \newcommand{\divisorpatch}[3]{%
      \fill[fill=#3]
        plot[profile,domain=#1:#2] ({rimx(\t)},{rimy(\t)})
        -- plot[profile,domain=#2:#1] ({rimx(\t)+\rulingx},{rimy(\t)+\rulingy}) -- cycle;
      \foreach \z in {0,1} {
        \draw[rim] plot[profile,domain=#1:#2]
          ({rimx(\t)+\rulingx*\z},{rimy(\t)+\rulingy*\z});
      }
    }
    \divisorpatch{-1}{-.084}{blue!11!white}
    \divisorpatch{1}{1.23}{blue!18!white}
    \divisorpatch{-.084}{1}{blue!18!white}
    \divisorpatch{-1.23}{-1}{blue!11!white}
    \foreach \t in {-1.23,-.084,1.23} {
      \draw[rim] ({rimx(\t)},{rimy(\t)}) -- ++(\rulingx,\rulingy);
    }
    \draw[curve] (3.17,1.02) -- ++(\rulingx,\rulingy);
    \draw[guide] (3.24,1.305) -- (4.10,1.25) node[right,tag] {$e^+$};
    \draw[guide] (1.51,1.88) -- (1.23,2.30) node[above,tag] {$S'_1$};
  \end{scope}
  % (c) The curved sheet crosses the flat sheet along two distinct curves.
  \begin{scope}[shift={(.55,-3.62)}]
    \node[panel title] at (2.05,2.98) {(c) multi};
    \draw[other sheet]
      (1.00,1.36) .. controls (1.48,-.02) and (2.34,-.02) .. (2.82,1.36)
      -- (3.28,1.67) .. controls (2.80,.29) and (1.94,.29) .. (1.46,1.67)
      -- cycle;
    \draw[sheet] (.01,1.36) -- (3.68,1.36) -- (4.14,1.67) -- (.47,1.67) -- cycle;
    \draw[other sheet] (.59,2.22) -- (1.00,1.36) -- (1.46,1.67) -- (1.05,2.53) -- cycle;
    \draw[other sheet] (2.82,1.36) -- (3.23,2.22) -- (3.69,2.53) -- (3.28,1.67) -- cycle;
    \draw[curve] (1.00,1.36) -- (1.46,1.67);
    \draw[curve] (2.82,1.36) -- (3.28,1.67);
    \draw[guide] (1.24,1.52) -- (1.63,1.97) node[above,tag] {$C_1$};
    \draw[guide] (3.05,1.52) -- (2.64,1.97) node[above,tag] {$C_2$};
    \node[tag] at (.56,1.52) {$S_i$};
    \draw[guide] (1.96,.48) -- (1.69,.16) node[below left,tag] {$S_j$};
    \node at (2.05,-.43) {$S_i\cap S_j=C_1\cup C_2$};
  \end{scope}
  % (d) The loop records an identification in the input curve data.
  \begin{scope}[shift={(7.66,-3.62)}]
    \node[panel title] at (1.99,2.98) {(d) self-glued};
    \draw[sheet] (.26,.78) -- (3.36,.78) -- (3.83,1.81) -- (.73,1.81) -- cycle;
    \draw[curve] (.94,.78) -- (1.41,1.81);
    \draw[curve] (2.52,.78) -- (2.99,1.81);
    \node[below,tag] at (.94,.75) {$x$};
    \node[below,tag] at (2.52,.75) {$y$};
    \draw[<->,>=stealth,densely dashed]
      (1.35,1.67) .. controls (1.39,2.77) and (2.90,2.77) .. (2.93,1.67);
    \node[tag] at (2.00,1.20) {$\mb F_1^{1+1}$};
    \node at (1.99,-.43) {$x\sim y$ in the input};
  \end{scope}
\end{tikzpicture}
\caption{Compact divisors in the four types of zero-mass phase. In (a) the marked curve $C_{ij}$ is the trace of a neighboring divisor on the smooth surface $S_i$. In (b) the two local branches of the single irreducible divisor $S'_1$ meet along its double curve $e^+$ after the flop. In (c) two distinct smooth divisors meet along $C_1$ and $C_2$. In (d) the dashed arrow pairs the exceptional classes $x,y$ in the starting geometry of rank-two \#65, such theory does not have a corresponding isolated singularity.}
\label{f:phase-gluings}
\end{figure}

For the 5d SCFTs of rank two and three, we find the following kinds of phases at zero mass (section~\ref{sec:theories}):
\begin{itemize}
\item all surfaces are smooth, and any two of them meet transversally along at most one smooth rational curve;
\item \emph{non-normal}: a surface is non-normal, since a $(-1)$-curve that meets a gluing curve twice has to be flopped, as in the example above;
\item \emph{multi}: two surfaces meet along several curves. These curves carry the same charges, so they cannot be flopped one at a time;
\item \emph{self-glued}: the starting geometry of ref.~\cite{Bhardwaj:2019jtr} already identifies two curve classes on the same surface. This is essentially a non-geometric model.
\end{itemize}
Figure~\ref{f:phase-gluings} illustrates these four configurations. We apply the algorithm to the first three kinds of phases, for which the gluing data are realized on a crepant resolution.

\subsection{The graded ring of a ray}
\label{sec:filtration}
\label{sec:rays}

A ray of the closed chamber defines a grading of the singularity, by the vanishing orders along the compact divisors. Precisely, let $\bar{\mc{C}}$ be the closure of a chamber, and let $a\in\bar{\mc{C}}$ be a rational point with all $a_i>0$, so that $J_a=-\sum_ia_iS_i$ is $\pi$-nef. With $\mathfrak{D}_a=\sum_ia_iS_i$ we define
\be
\label{filtration}
I_n(a)=\pi_*\mc{O}_{\tX}\big(-\lceil n\mathfrak{D}_a\rceil\big)\subset\mc{O}_X\,,\qquad \gr_a\mc{O}_X=\bigoplus_{n\geq0}I_n(a)/I_{n+1}(a)\,,\qquad X_a=\Spec\gr_a\mc{O}_X\,.
\ee
Since $\lceil m\mathfrak{D}_a\rceil+\lceil n\mathfrak{D}_a\rceil\geq\lceil(m+n)\mathfrak{D}_a\rceil$, this is a filtration by ideals with $I_mI_n\subset I_{m+n}$. Since $K_{\tX}=0$ and $J_a$ is $\pi$-nef, $J_a$ is $\pi$-semiample by the basepoint-free theorem~\cite{Kollar:1998}, so the Rees algebra $\bigoplus_nI_n(a)$ is finitely generated. The extended Rees algebra $\bigoplus_{n\in\mb{Z}}I_n(a)\,t^{-n}$, with $I_n=\mc{O}_X$ for $n\le0$, is flat over $\mb{C}[t]$, with special fiber $X_a$ and general fiber $X$. Hence every $X$ is a deformation of the $\mb{C}^*$-equivariant singularity $X_a$ by terms of higher weight: in coordinates in which $X_a$ is graded, the equations of $X$ are those of $X_a$ plus terms of higher weight. We use two kinds of rays: the single-surface vertices, which we describe now, and the ray through $(1,\dots,1)$ of section~\ref{sec:tangent}.

\paragraph{Single-surface vertices.} We call a point $a$ of the closure of a chamber, with all $a_i>0$, a \emph{single-surface vertex} with surviving surface $V=S_k$ if
\be
\label{single-surface}
\vol_j(a)=0\quad\text{for all }j\neq k\,,\qquad \vol_k(a)>0\,,
\ee
i.e.\ if the monopole strings of all divisors but one are tensionless. In the slice $\varphi_k=1$, such a point is a vertex of the closed chamber, and in the Coulomb branch it spans a ray on its boundary. By eq.~\eqref{volume}, the conditions~\eqref{single-surface} are quadratic equations in $a$ with the triple intersection numbers as coefficients, so the single-surface vertices are found directly from $T$ and the shape of the chamber.

At a single-surface vertex, every $S_j$ with $j\neq k$ collapses: $J_a|_{S_j}$ is nef but not big, so $S_j$ is either contracted onto a curve, along a ruling, or contracted to a point. Physically, along the ray through $a$ the theory has a single abelian vector multiplet whose monopole string has non-zero tension, and the collapsed divisors give additional massless states. M2-branes on the fibers of the ruled surfaces give massless W-bosons: $m-1$ ruled surfaces that collapse onto the same curve $C\subset V$ give an $SU(m)$ gauge theory supported on $C$, i.e.\ a transverse $A_{m-1}$ singularity along $C$. Divisors that collapse to a point give a strongly coupled sector at that point, i.e.\ an isolated singular point, which is a cyclic quotient singularity in the toric case of section~\ref{sec:qh}.

We normalize $a_k=1$ and define on $V$ the divisors
\be
\label{Delta}
\Delta=\sum_{j\neq k}a_j\,C_{kj}\,,\qquad D=-K_V-\Delta=J_a|_V\,,
\ee
where the second equality is eq.~\eqref{J-restricted}. The coefficients of $\Delta$ record how the other divisors collapse. For $m-1$ ruled surfaces over a curve $C$, the coefficients are $\frac{m-1}m,\dots,\frac1m$, and only the surface with coefficient $1-\frac1m$ meets $V$, so that $C$ has the coefficient $1-\frac1m$ in $\Delta$, e.g.\ $\frac12$ for $SU(2)$ and $\frac23$ for $SU(3)$. Divisors that collapse to a cyclic quotient singularity $\frac{1}{n}(w_1,w_2,w_3)$ (meaning $\mb{C}^3/\mb{Z}_n$ with diagonal weights $(w_1,w_2,w_3)$) have coefficients fixed by the quotient, e.g.\ $\frac13$ for $\mb{P}^2$ collapsing to a $\frac13(1,1,1)$ point (proposition~\ref{prop:vertex} and table~\ref{t:patterns}). All the intersection numbers of $V$ that we need are triple intersection numbers: with $C_j=C_{kj}$,
\be
\label{V-data}
K_V^2|_V=S_k^3\,,\qquad K_V\cdot C_j|_V=S_k^2S_j\,,\qquad C_j^2|_V=S_kS_j^2\,,\qquad C_j\cdot C_l|_V=S_kS_jS_l\quad(j\neq l)\,,
\ee
and in particular
\be
\label{D2}
D^2=2\vol_k(a)=\sum_{i,l}a_ia_l\,S_iS_lS_k\,.
\ee
The divisor $D$ is nef and big, and we write $V\to\bar V$ for the contraction of the curves on which $D$ is trivial. We denote the images of $D$ and $\Delta$ on $\bar V$ by the same letters, so that $D$ is ample on $\bar V$\footnote{Note that $V$ is smooth while $\bar V$ can be a surface with quotient singularities.}.

At a single-surface vertex, $J_a$ defines a contraction $g\colon\tX\to Y_a$ over $X$, which contracts every $S_j$ with $j\neq k$ onto a curve or a point and maps $S_k$ birationally onto $\bar V=g(S_k)$. Here $Y_a$ is the partial resolution where $\bar{V}$ is the only compact divisor. The induced morphism $Y_a\to X$ is projective with exceptional divisor $\bar V$, the divisor $\bar V$ is $\mb{Q}$-Cartier with $-\bar V$ relatively ample, and $g^*\bar V=\mathfrak{D}_a$ (lemma~\ref{lem:contraction}).

\begin{proposition}
\label{prop:vertex}
Let $a$ be a single-surface vertex with surviving surface $V=S_k$, let $C_j=C_{kj}$ be the gluing curves of $V$, and put $\Delta=\sum_ja_jC_j$.
\begin{enumerate}
\item Restriction to $V$ defines an injective homomorphism of graded rings from $\gr_a\mc{O}_X$ to the ring $R(V,\Delta)$ of eq.~\eqref{intro-RVDelta}.
\item Suppose that the pair $(Y_a,\bar V)$ is, locally analytically along $\bar V$, a cyclic quotient of $(\mb{C}^3,\{x_3=0\})$; i.e.\ $Y_a$ has only cyclic quotient singularities and transverse $A_{m-1}$ singularities along $\bar V$, and $\bar V$ is the image of a coordinate hyperplane in every local quotient chart. Then $\gr_a\mc{O}_X=R(V,\Delta)$. In particular, $X_a=\Spec R(V,\Delta)$ is a normal Gorenstein singularity with $a$-invariant~\cite{Goto:1978} $-1$, and $\Proj R(V,\Delta)=\bar V$.
\item Under the assumption of item 2, let $P\in\bar V$ be a point of type $\frac1n(w_1,w_2,w_3)$ with $\bar V=\{x_3=0\}$. The surfaces $S_j$ over $P$ correspond to the junior elements $g^l=\frac1n(\overline{lw_1},\overline{lw_2},\overline{lw_3})$ of $\mu_n$ (i.e.\ those with $\sum_{c=1}^3\overline{lw_c}=n$)~\cite{Ito:1994zx,Reid:1987}, where $\overline{m}=m\ (\mathrm{mod}\ n)$, and the coefficient of $S_j$ is $a_j=\overline{lw_3}/n$. Along a curve of transverse $A_{m-1}$ singularities, the $m-1$ ruled surfaces have coefficients $\frac{m-1}m,\frac{m-2}m,\dots,\frac1m$, starting from the one adjacent to $V$.
\end{enumerate}
\end{proposition}

We prove proposition~\ref{prop:vertex} in appendix~\ref{app:proof-vertex}. For instance, by item~3, $\frac13(1,1,1)$ gives one surface $\mb{P}^2$ with coefficient $\frac13$; $\frac15(1,1,3)$ gives the junior elements $\frac15(1,1,3)$ and $\frac15(2,2,1)$, i.e.\ two surfaces with coefficients $\frac35$ and $\frac15$; and a transverse $A_1$ gives one ruled surface with coefficient $\frac12$.

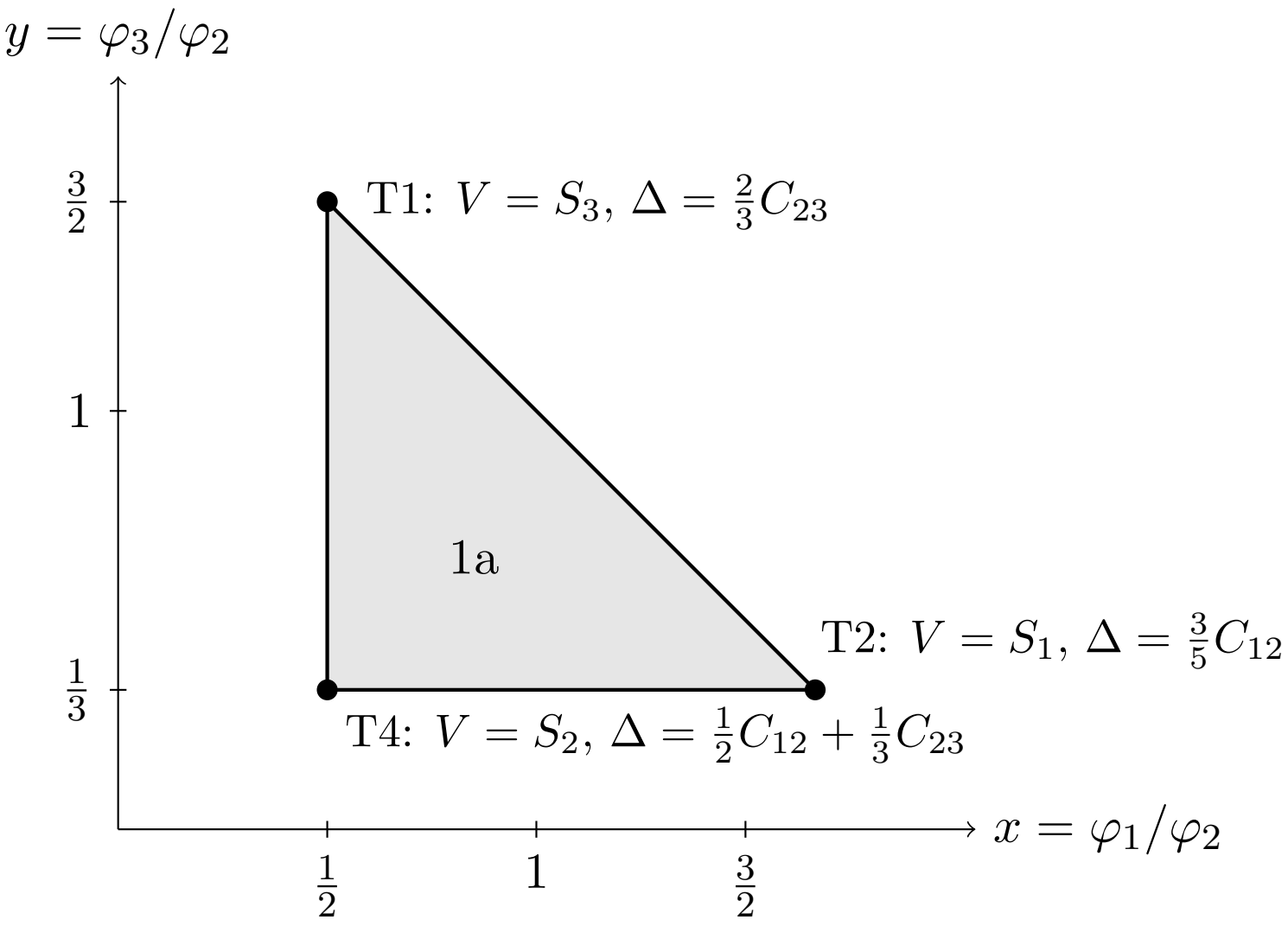
\begin{figure}[t]
\centering
\begin{tikzpicture}[scale=3.2]
\draw[->] (0,0) -- (2.05,0) node[right] {$x=\varphi_1/\varphi_2$};
\draw[->] (0,0) -- (0,1.8) node[above] {$y=\varphi_3/\varphi_2$};
\foreach \x/\l in {0.5/\frac12, 1/1, 1.5/\frac32} \draw (\x,0.02) -- (\x,-0.02) node[below] {$\l$};
\foreach \y/\l in {0.3333/\frac13, 1/1, 1.5/\frac32} \draw (0.02,\y) -- (-0.02,\y) node[left] {$\l$};
\filldraw[fill=gray!20, draw=black, thick] (0.5,1/3) -- (5/3,1/3) -- (0.5,1.5) -- cycle;
\fill (0.5,1/3) circle (0.025);
\fill (5/3,1/3) circle (0.025);
\fill (0.5,1.5) circle (0.025);
\node[below right] at (0.5,1/3) {\small T4: $V=S_2$, $\Delta=\frac12C_{12}+\frac13C_{23}$};
\node[above right] at (5/3-0.03,1/3+0.01) {\small T2: $V=S_1$, $\Delta=\frac35C_{12}$};
\node[right] at (0.55,1.5) {\small T1: $V=S_3$, $\Delta=\frac23C_{23}$};
\node at (0.85,0.65) {1a};
\end{tikzpicture}
\caption{The chamber 1a of the toric rank-three theory \#1 in the $(x,y)$-plane. At each vertex two surfaces collapse, and the surviving surface $V$ with the boundary $\Delta$ read off from the coordinates of the vertex gives a quasi-homogeneous presentation $R(V,\Delta)$, of the pattern indicated (table~\ref{t:patterns}).}
\label{f:chamber1}
\end{figure}

As an example, consider the toric rank-three theory \#1, with the single chamber
\be
S_1=\mb{F}_5[e]\,,\quad S_2=\mb{F}_3[h,e]\,,\quad S_3=\mb{P}^2[\ell]\,,\qquad T=(8,3,0,-5,0,0,8,1,-3,9)\,,
\ee
whose closure is the triangle with vertices $(\frac12,\frac13)$, $(\frac53,\frac13)$ and $(\frac12,\frac32)$ in the $(x,y)$-plane. At each of the three vertices exactly one surface survives:
\begin{itemize}
\item at $a=(\frac12,1,\frac13)$, $V=S_2$ and $\Delta=\frac12C_{12}+\frac13C_{23}$: the surface $S_1=\mb{F}_5$ collapses onto $C_{12}$ (a transverse $A_1$ singularity) and $S_3=\mb{P}^2$ to a $\frac13(1,1,1)$ point;
\item at $a\propto(1,\frac35,\frac15)$, $V=S_1$ and $\Delta=\frac35C_{12}$: the surfaces $S_2\cup S_3$ collapse to a $\frac15(1,1,3)$ point, with the coefficients $\frac35,\frac15$ of proposition~\ref{prop:vertex};
\item at $a\propto(\frac13,\frac23,1)$, $V=S_3$ and $\Delta=\frac23C_{23}$: the surfaces $S_1\cup S_2$ collapse onto $C_{23}$ (a transverse $A_2$ singularity).
\end{itemize}
Hence this toric singularity has three quasi-homogeneous presentations $R(V,\Delta)$, one for each vertex of its chamber, given by three one-parameter subgroups of the torus. We show the chamber and its vertices in figure~\ref{f:chamber1}, and we carry out all steps of the algorithm for this example in section~\ref{sec:toric1}.

\paragraph{Usable vertices.}
\label{sec:vertex}
We call a single-surface vertex \emph{usable} if $V$ is normal and every curve of $\Delta$ that is not contracted by $V\to\bar V$ has coefficient less than one. If two surfaces $S_k$ and $S_j$ meet along several curves, then $C_{kj}=S_k\cap S_j$ consists of several curves with the same coefficient $a_j$ in $\Delta$, and if a surface is non-normal, we use vertices at which it collapses. When all surfaces are smooth and glued pairwise along at most one smooth curve, every vertex with $0<a_j<1$ for all $j\neq k$ is usable.

\subsection{The Seifert cone and its Hilbert series}
\label{sec:seifert}

In other words, a function $h$ on $X$ has weight at least $n$ with respect to the ray through $a$ if its pull-back vanishes to order at least $na_i$ along every $S_i$, and $X$ degenerates to the singularity $X_a$ of the associated graded ring. At a single-surface vertex, restriction to $V=S_k$ maps the functions of weight $n$, modulo those of weight $n+1$, injectively to the sections of $\lfloor nD\rfloor$ on $V$, i.e.\ to the degree-$n$ part of the ring $R(V,\Delta)$ of eq.~\eqref{intro-RVDelta},
\be
\label{RVDelta-2}
R(V,\Delta)=\bigoplus_{n\geq0}R_n\,,\qquad R_n=H^0\big(V,\lfloor nD\rfloor\big)=H^0\Big(V,\,-nK_V-\sum_{j\neq k}\lceil na_j\rceil C_{kj}\Big)\,,
\ee
and this map is an isomorphism when the collapsed surfaces with their gluing curves satisfy (Q2) (proposition~\ref{prop:vertex}). We call $X_0=\Spec R(V,\Delta)$ the \emph{Seifert cone} of the vertex, and we look for $X$ as a deformation of $X_0$ by terms of higher weight, i.e.\ with $X_a=X_0$. It is a cone over $\bar V$: $X_0\setminus\{0\}$ is a Seifert $\mb{C}^*$-bundle over $\bar V$~\cite{Kollar:2004}, whose orbifold structure along the curves of $\Delta$ is prescribed by the fractional part of $D$. The weighted blow-up of $X_0$ at its vertex, with the weights of the generators of $R(V,\Delta)$, has the exceptional divisor $\bar V$. Near the points of $\bar V$ where the collapsed surfaces with their gluing curves satisfy (Q2), it has a transverse $A_{m-1}$ singularity along the curves of $\Delta$ with coefficient $1-\frac1m$ and cyclic quotient singularities at the points onto which surfaces collapse, and resolving these singularities gives back the collapsed surfaces. Moreover, at a usable vertex, $K_{X_0}$ is Cartier with $a$-invariant $-1$~\cite{Demazure:1988,Watanabe:1981}, and $X_0$ is Gorenstein if all $a_j<1$ and the support of $\Delta$ has normal crossings (lemma~\ref{lem:seifert}).

The \emph{Hilbert series} of the Seifert cone $X_0$ is the formal power series
\[
H_{X_0}(t)
=\sum_{n\geq0}\bigl(\dim_{\mb{C}}R_n\bigr)t^n
=\sum_{n\geq0}h^0\!\left(V,\mc O_V(\lfloor nD\rfloor)\right)t^n\,.
\]
Here $t$ records the weight, and the sections are taken on the surviving surface $V=S_k$ with $D=-K_V-\Delta$. The constant term is one since $R_0=H^0(V,\mc O_V)=\mb{C}$. In each degree $n$ for which $H^i(V,\mc O_V(\lfloor nD\rfloor))=0$ for $i>0$, the coefficient of $t^n$ equals the Euler characteristic $\chi(V,\lfloor nD\rfloor)$. Riemann--Roch and eq.~\eqref{V-data} give
\be
\label{RR}
\begin{aligned}
\chi(V,\lfloor nD\rfloor)&=1+\frac12\Big[(n^2+n)S_k^3+(2n+1)\sum_jm_jS_k^2S_j+\sum_{j,l}m_jm_lS_kS_jS_l\Big]\,,\\
m_j&=\lceil na_j\rceil\,,
\end{aligned}
\ee
with $j,l\neq k$. The Hilbert series constrains the presentation, but the minimal generators and relations require the multiplication maps and syzygies. For a weighted complete intersection with coordinate weights $w_i$ and equation degrees $d_l$, the Hilbert series has the product form
\[
H_{X_0}(t)=\frac{\prod_l(1-t^{d_l})}{\prod_i(1-t^{w_i})}\,.
\]
The degree of $\bar V$ with respect to $D$ is $D^2=\lim_{t\to1}(1-t)^3H_{X_0}(t)$. Evaluating this limit and using the Gorenstein condition with $a$-invariant $-1$ gives
\be
\label{degree-check}
D^2=\frac{\prod_ld_l}{\prod_iw_i}\,,\qquad \sum_iw_i-\sum_ld_l=1\,.
\ee
The simplest example is rank one, with a single del Pezzo surface $V=S_1$, $a=(1)$ and $\Delta=0$. Then $R(V,0)$ is the anticanonical ring of $V$, and eq.~\eqref{RR} gives $\dim R_n=1+\frac12n(n+1)K_V^2$. For $K_V^2=3,2,1$ one finds a cubic in $\mb{C}^4$, a quartic in $\mb{C}^4_{(1,1,1,2)}$ and a sextic in $\mb{C}^4_{(1,1,2,3)}$, the singularities of the rank-one $E_6$, $E_7$ and $E_8$ theories~\cite{Morrison:1996xf,Douglas:1996xp}, in agreement with eq.~\eqref{degree-check}. We discuss all rank-one theories with more details in section~\ref{sec:rank1}.

The equations of $X_0$ depend on more than the triple intersection numbers: they depend on the surface $V$ and on the positions of its gluing curves and blown-up points, i.e.\ on the topology of the divisor and on its moduli. We compute them in the Cox ring of $V$. We realize $V$ as the blow-up $\beta\colon V\to B$ of $B=\mb{P}^2$ (Cox coordinates $x,y,z$) or $B=\mb{F}_n$ (Cox coordinates $u_0,u_1,v,w$ with $e=\{v=0\}$) at points $p_1,\dots,p_N$ with small rational coordinates, which lie on the prescribed curves as dictated by the notation~\eqref{surface-notation} and are otherwise general. Every gluing curve $C_j$ is either the strict transform of an explicit curve $\Gamma_j=\{g_j=0\}\subset B$ or an exceptional curve of $\beta$. Let $\mu_{jp}$ be the multiplicity of $\Gamma_j$ at $p$, so that $C_j=\beta^*\Gamma_j-\sum_p\mu_{jp}E_p$, and let $m_j=\lceil na_j\rceil$. Since $-K_V=\beta^*(-K_B)-\sum_pE_p$, the graded piece of degree $n$ is
\be
\label{Rn}
R_n\cong\Big\{\,\prod_jg_j^{m_j}\cdot H\ :\ H\in\mathrm{Cox}(B)_{n(-K_B)-\sum_jm_j[\Gamma_j]}\,,\ \ \mult_p(H)\geq n-\sum_jm_j\mu_{jp}\ \text{for all } p\,\Big\}\,.
\ee
The displayed rule assumes strict transforms on $B$; an exceptional gluing component $C_j=E_p$ adds $+m_j$ to the required vanishing order at $p$. The multiplicity conditions are linear in the coefficients of $H$, so a basis of $R_n$ is obtained by exact linear algebra over $\mb{Q}$, or over a finite field. The minimal generators are found degree by degree, as a basis of $R_n$ modulo the products of generators of lower degree, and the relations are the kernel of $\mb{Q}[Y_1,\dots,Y_e]\to\mathrm{Cox}(B)[T]$, computed by elimination or degree by degree by linear algebra. Different choices of the points give different members of the same family, and equality of the full Hilbert series with the explicitly embedded subalgebra certifies that no generator is missing.

\subsection{Isolated Seifert cones}
\label{sec:qh}
\label{sec:special-overview}

The Seifert cone $X_0$ is the singularity that we are looking for if it is isolated. Every $\mb{C}^*$-orbit of $X_0\setminus\{0\}$ lies over a point of $\bar V$, so $X_0$ is isolated if and only if, near every point of $\bar V$, its weighted blow-up is a cyclic quotient of a smooth germ in which $\bar V$ is the image of a coordinate hyperplane and the stabilizer acts faithfully in the normal direction. Under a mild generality condition, (Q3) below, this holds exactly when, near every point of $\bar V$, the collapsed surfaces form the toric crepant resolution of a cyclic quotient singularity, i.e.\ the curves of $\Delta$ are locally coordinate axes with coefficients fixed by the quotient. This is the toric condition (Q2) below. Under (Q1)--(Q3) and the gluing hypothesis of section~\ref{sec:algorithm}, the cone $X=X_0$ realizes the phase (proposition~\ref{prop:qh}), and the algorithm ends here.

Precisely, let $a$ be a single-surface vertex of a chamber with surviving surface $V=S_k$, $\Delta=\sum_ja_jC_j$ and Seifert cone $X_0=\Spec R(V,\Delta)$ (section~\ref{sec:seifert}). We impose:
\begin{itemize}
\item[(Q1)] $0<a_j<1$ for all $j\neq k$;
\item[(Q2)] (\emph{toric condition}) at every point in the image of a collapsed surface, the germ of $(\tX,V)$ along the contracted fiber is analytically isomorphic to the corresponding germ of a toric crepant resolution of $(\mb C^3/\mu_n,\{x_3=0\}/\mu_n)$, with $\mu_n\subset SL(3,\mb C)$ acting diagonally. This includes the transverse $A_{m-1}$ model along a curve;
\item[(Q3)] (\emph{generality}) the only curves on which $D=-K_V-\Delta$ is trivial are curves $C_j$, i.e.\ $V$ has no $(-2)$-curves other than curves $C_j$, and $\Delta\cdot\Gamma<1$ for every $(-1)$-curve $\Gamma\subset V$.
\end{itemize}

\begin{proposition}
\label{prop:qh}
Under (Q1)--(Q3), $X_0=\Spec R(V,\Delta)$ is an isolated Gorenstein singularity with $a$-invariant $-1$. Its weighted blow-up, with the weights of a minimal set of homogeneous generators, is crepant, has exceptional divisor $\bar V=\Proj R(V,\Delta)$, and has the quotient germs of (Q2) along $\bar V$. If their toric resolutions satisfy the gluing hypothesis of section~\ref{sec:algorithm}, $X_0$ realizes the prescribed phase, and we call the family \emph{quasi-homogeneous}. Conversely, suppose that a quasi-homogeneous member has a crepant weighted blow-up dominated by a projective crepant resolution giving a zero-mass phase of the theory. The chamber of that phase has a single-surface vertex satisfying (Q1) and (Q2).
\end{proposition}
We prove proposition~\ref{prop:qh} in appendix~\ref{app:proof-qh}.

The patterns of single-surface vertices that satisfy (Q1) and (Q2) in ranks two and three are listed in table~\ref{t:patterns}. We find them by enumerating the configurations of quotient singularities along $\bar V$ whose junior elements give $r-1$ smooth surfaces glued along single curves.

\begin{table}[t]
\centering
\small
\begin{tabular}{|l|>{\raggedright\arraybackslash}p{2.9cm}|>{\raggedright\arraybackslash}p{3.3cm}|>{\raggedright\arraybackslash}p{4.9cm}|}
\hline
pattern & $\Delta$ on $V$ & local model & surfaces (coefficient)\\
\hline\hline
$r=2$, $c=\frac12$ & $\frac12C$ & transverse $A_1$ along $C$ & ruled surface glued along a section ($\frac12$)\\
$r=2$, $c=\frac13$ & $\frac13C$, $C^2=-3$ & $\frac13(1,1,1)$ & $\mb{P}^2[\ell]$ ($\frac13$)\\
\hline
T1 & $\frac23C$ & transverse $A_2$ along $C$ & two ruled surfaces ($\frac23,\frac13$)\\
T2 & $\frac35C$, $C^2=-5$ & $\frac15(1,1,3)$ & $\mb{F}_3[h,e]$ ($\frac35$), $\mb{P}^2[\ell]$ ($\frac15$)\\
T3 & $\frac12C_1+\frac12C_2$ & two disjoint transverse $A_1$ curves & two ruled surfaces ($\frac12,\frac12$)\\
T4 & $\frac12C_1+\frac13C_2$, $C_2^2=-3$ & transverse $A_1$ and $\frac13(1,1,1)$ & ruled surface ($\frac12$), $\mb{P}^2[\ell]$ ($\frac13$)\\
T5 & $\frac13C_1+\frac13C_2$, $C_i^2=-3$ & two points $\frac13(1,1,1)$ & $\mb{P}^2[\ell]$, $\mb{P}^2[\ell]$ ($\frac13,\frac13$)\\
T6 & $\frac12C_1+\frac14C_2$, $C_2^2=-2$ & $\frac14(1,1,2)$ on a transverse $A_1$ curve & ruled surface ($\frac12$), $\mb{F}_2[e,f]$ ($\frac14$)\\
T7 & $\frac25C_1+\frac15C_2$, $C_1^2=-3$, $C_2^2=-2$ & $\frac15(1,2,2)$ & $\mb{P}^2[\ell,\ell]$ ($\frac25$), $\mb{F}_3[e,f]$ ($\frac15$)\\
\hline
\end{tabular}
\caption{The patterns of single-surface vertices that satisfy (Q1) and (Q2) in ranks two and three. ``Local model'' is the singularity of the weighted blow-up along $\bar V$, and the last column lists the surfaces that resolve it, with their coefficients in $\mathfrak{D}_a$.}
\label{t:patterns}
\end{table}

The toric condition (Q2) is essential. In rank two, a $\mb{P}^2$ glued along a conic collapses at $\varphi_1/\varphi_2=\frac23$ to a $\frac13(1,1,1)$ point, but $\bar V$ passes through it as the image of a quadric cone; the graded ring is then the anticanonical ring of $\bar V$ with a $\frac16(1,1)$ point, whose cone is not isolated. In the same way, an $\mb{F}_0$ glued along a $(1,1)$-curve collapses to a point at a vertex with coefficient $\frac12$, and $\bar V$ acquires a $\frac14(1,1)$ point. In rank two, the 71 chambers have 142 end points, 90 of which are single-surface vertices; 55 of them satisfy (Q1) and (Q2), and they cover exactly the 43 rank-two theories of class I. In rank three, the 508 chambers have 544 single-surface vertices, 489 of which satisfy (Q1); only 191 also satisfy (Q2), and they cover the 129 rank-three theories of class I.

\paragraph{Normal forms.} For hypersurfaces and complete intersections, the family contains all quasi-smooth weighted complete intersections of the given weights and degrees, which are isolated with the same Milnor number, and we print a sparse member. For Pfaffians, i.e.\ Gorenstein singularities of codimension three~\cite{Buchsbaum:1977}, the equations are the $4\times4$ Pfaffians of a skew-symmetric $5\times5$ matrix of weighted homogeneous forms. In codimension $c\geq4$, the ideal typically has $\frac{(c+2)(c-1)}{2}$ generators, the number of quadrics that define a del Pezzo surface of degree $c+2$ in $\mb{P}^{c+2}$.

\subsection{Special points}
\label{sec:nc-special}
\label{sec:construction}

The toric condition fails at finitely many \emph{special points} on $\bar V$, such as nodes of the boundary curve $C'=\mathrm{supp}\,\Delta$, singular points on $C'$ incompatible with the coefficients of $\Delta$, and images of contracted gluing chains. They are forced by the geometry of the phase. A node of $C'$ appears where a collapsed surface is glued to itself, i.e.\ is non-normal, where two curves along which the same two surfaces are glued meet each other, or where the gluing curves of two collapsed surfaces meet. Over every special point, $X_0$ is singular along the $\mb{C}^*$-orbit. In this case $X$ is a deformation of $X_0$ by terms of positive weight, as for every vertex, and the deformation terms are fixed by the resolution: at each special point, the weighted blow-up of $X$ must have a local singularity whose crepant resolution inserts the curves and surfaces of the phase over that point (proposition~\ref{prop:deformation}). The local models are simple, e.g.\ a $\mb{Z}_2$-quotient of the conifold, denoted conifold$/\mb{Z}_2$, whose crepant resolutions add curves but no compact divisor, and the weight of the leading deformation term follows from the local model (table~\ref{t:local}). We construct these deformations in section~\ref{sec:constructions}.

The special points that we encounter in rank two and three are the following. For the models of class II, the vertices that we use are usable, but (Q2) fails at finitely many points in the image of the gluing curves on $V$. These points are of the following kinds:
\begin{itemize}
\item a node of $C'$, where two gluing curves of a multiple gluing meet, over which a surface becomes non-normal, or where the gluing curves of the two collapsed surfaces meet;
\item a singular point of $\bar V$ on $C'$, such as an $A_1$ point on a curve with coefficient $\frac23$;
\item a node of $C'$ at an $A_1$ point of $\bar V$;
\item a cyclic quotient point of $\bar V$ onto which both other surfaces collapse;
\item a triple or quadruple point of $C'$ at a smooth point of $\bar V$.
\end{itemize}
For example, near a node $\{c_1c_2=0\}$ of a curve with coefficient $\frac12$, an orbifold chart of $(\bar V,\Delta)$ would need the non-cyclic group $\mb{Z}_2\times\mb{Z}_2$, while the isotropy groups of the $\mb{C}^*$-action are cyclic, and $X_0$ is locally $\{w^2=c_1c_2\}\times\mb{C}$, a transverse $A_1$ singularity along the orbit; near a node of a curve with coefficient $\frac23$, it is $\{w^3=c_1c_2\}\times\mb{C}$, a transverse $A_2$ singularity. We list the special points and the local models that we use in table~\ref{t:local}.

\begin{table}[tbp]
\centering
\small
\setlength{\tabcolsep}{3pt}
\begin{tabular}{|>{\raggedright\arraybackslash}p{4.3cm}|>{\raggedright\arraybackslash}p{4.7cm}|>{\raggedright\arraybackslash}p{3.5cm}|}
\hline
special point of $(\bar V,\Delta)$ & theories & local model of $Y$ \\
\hline\hline
node of $C'$, coefficient $\frac12$ & \#49--\#64; type A; \#32 & conifold$/\mb{Z}_2$ \\
node of $C'$, coefficient $\frac23$ & rank-three $E_n$; type B & conifold$/\mb{Z}_3$ \\
$A_1$ point of $\bar V$ on $C'$, coefficient $\frac23$ & \#212--\#218, \#260--\#262, \#264; \#3, \#16 & $A_2\times\mb{C}$ \\
node of $C'$ at an $A_1$ point of $\bar V$ & \#182--\#189, \#206 & cone over a $dP_5$ with $2A_1$ \\
$\frac1{20}(1,11)$ point, two surfaces collapse onto it & \#210 & $\frac15(1,2,2)$ \\
$\frac1{12}(1,7)$ point, two surfaces collapse onto it & \#211 & $Y_{211}$ of eq.~\eqref{Y211}\\
$\frac18(1,5)$ point, two surfaces collapse onto it & \#219 & conifold$/\mb{Z}_4$ \\
triple point of $C'$, coefficient $\frac12$ & \#238--\#241 & cone over a $dP_7$ with $3A_1$ \\
quadruple point of $C'$, coefficient $\frac12$ & \#259 & $\mb Z_2$ quotient in eq.~\eqref{259-chart} \\
\hline
\end{tabular}
\caption{The special points of the pairs $(\bar V,\Delta)$, the local models of the weighted blow-up $Y$ of the deformed singularity $X$ at these points, and the weight of the leading deformation term relative to the Seifert cone $X_0$, in the grading of $X_0$. Over each special point, $X_0$ itself is singular along the $\mb{C}^*$-orbit; ``type A'' and ``type B'' refer to the constructions of section~\ref{sec:constructions}.}
\label{t:local}
\end{table}

\subsection{Deformations of positive weight}
\label{sec:deformation}

When $X_0$ has special points, we look for a deformation of $X_0$ of positive weight. Let $Y_1,\dots,Y_e$ be homogeneous generators of the coordinate ring $R$ of $X_0$ of weights $w_1,\dots,w_e$, so that $X_0=\{F_1^{(0)}=\dots=F_m^{(0)}=0\}\subset\mb{C}^e$ with weighted homogeneous $F_j^{(0)}$. A \emph{deformation of positive weight} of $X_0$ is a germ $X=\{F_1=\dots=F_m=0\}\subset\mb{C}^e$ with $F_j=F_j^{(0)}+(\text{terms of higher weight})$, such that the lowest-weight forms of all elements of the ideal of $X$ generate the ideal of $X_0$. Equivalently, as in section~\ref{sec:filtration}, the extended Rees algebra of the weight filtration on $\mc{O}_X$ is flat over $\mb{C}[t]$ with special fiber $X_0$, i.e.\ $X_0$ is the weighted tangent cone of $X$.

\begin{proposition}
\label{prop:deformation}
Let $X_0$ be the Seifert cone of a usable vertex, suppose that $X_0$ is Gorenstein (lemma~\ref{lem:seifert}), let $X$ be a deformation of positive weight of $X_0$, and let $Y\to X$ be the weighted blow-up with the weights $w_1,\dots,w_e$. Then:
\begin{enumerate}
\item $Y\to X$ is crepant, and its exceptional divisor is $\bar V$;
\item near every point of $\bar V$ that is not special, $Y$ has the same singularity as the weighted blow-up $Y_0$ of $X_0$, i.e.\ a transverse $A_{m-1}$ singularity along the curves of $\Delta$ with coefficient $1-\frac1m$ and cyclic quotient singularities at the contracted points;
\item suppose that $X$ is isolated and choose, at each special point, a crepant resolution of the local model with the prescribed curves and surfaces. If these resolutions and the toric resolutions of item~2 satisfy the gluing hypothesis of section~\ref{sec:algorithm}, they give a projective crepant resolution of $X$ realizing the zero-mass phase. In particular, the triple intersection numbers and the geometric flavor rank agree with those of the phase.
\end{enumerate}
\end{proposition}

We prove proposition~\ref{prop:deformation} in appendix~\ref{app:proof-deformation}. To identify the phase, one must check the local models of table~\ref{t:local} and the gluing in item~3. For isolatedness it suffices to check that the charts over the special points are smooth away from $\bar V$, since item~2 gives smoothness away from $\bar V$ in the other charts.

\subsection{Constructions of the deformations}
\label{sec:constructions}

The weight of the leading deformation term at a special point follows from its local model (table~\ref{t:local}), and the construction depends on the type of the special point. Here we describe the two basic constructions, which apply at the nodes of $C'$, and we describe the other ones in appendix~\ref{app:dsc}. We write the vertices as integer vectors, up to scaling, so that $V$ is the surface with the largest entry, and we list the number of rank-three theories realized by each construction in table~\ref{t:constructions}.

\paragraph{Type A: perturbed Demazure rings.}
\label{sec:typeA}
At the vertex $(1,2,1)$ in rank three, or at $s=\frac12$ in rank two, $\Delta=\frac12C'$, where $C'$ is the gluing curve of $V$, or the sum $C_{LM}+C_{RM}$ of the two gluing curves of the middle surface. Write $C'=\{\sigma_{C'}=0\}$ in the Cox ring of $\bar V$. The Seifert cone is the invariant ring of the double cover of the Cox ring branched along $C'$, and we deform it as
\be
\label{typeA}
X=\Spec\Big(\mb{C}\big[\Cox(\bar V),T,u\big]\big/\big(u^2-\sigma_{C'}-\eta\,T^2\big)\Big)^G\,,\qquad G=\mathrm{Hom}\big(\mathrm{Cl}(\bar V),\mb{C}^*\big)\times\mb{Z}_2\,,
\ee
where $\deg u=\frac12C'$ and $\deg T=K_{\bar V}+\frac12C'$, the $\mb{Z}_2$ acts by $(T,u)\mapsto(-T,-u)$, and $\eta$ is a section of $-2K_{\bar V}$. Setting $\eta=0$ gives $X_0$, and $\eta$ adds terms of weight $+2$. In the weighted blow-up chart at a node of $C'$, the strict transform is $\{ab+w'^2+\eta(\text{node})\,t^2=0\}/\mb{Z}_2$, with $\mb{Z}_2$ acting by $(w',t)\mapsto(-w',-t)$, i.e.\ conifold$/\mb{Z}_2$ when $\eta$ does not vanish at the node. Its toric diagram is the $2\times1$ rectangle, with no internal lattice points, so its crepant resolutions add curves but no compact divisor. When $C'$ is anticanonical, eq.~\eqref{typeA} is the double cover
\be
\label{double-cover}
X=\big\{(p,w)\in W\times\mb{C}\ :\ w^2=\sigma_{C'}(p)+\eta(p)\big\}\,,\qquad \eta\in H^0(\bar V,-2K_{\bar V})\,,\quad \eta(\text{nodes})\neq0\,,
\ee
of the cone $W$ over $(\bar V,-K_{\bar V})$, i.e.\ of a rank-one singularity, where $\sigma_{C'}\in H^0(\bar V,-K_{\bar V})$ defines $C'$. This covers the rank-two $E_n$ theories \#49--\#57, $Sp(2)_0+1\AS$ (\#63) and, in rank three, \#190--\#205 and \#207--\#209. When $C'$ is not anticanonical, e.g.\ for the $G_2$ theories and $Sp(2)_0+2\AS$, we compute the invariant ring degree by degree from the Cox ring, as in eq.~\eqref{Rn} (appendix~\ref{app:typeA}).

\paragraph{Type B: triple covers.}
\label{sec:typeI}
At the vertex $(1,3,2)$, the surviving surface $\bar V$ is a del Pezzo surface, of degree $m$ for the rank-three $E_{9-m}$ theories \#220--\#228 ($1\le m\le9$) and $\mb{F}_0$ for \#229, and $\Delta=\frac23C'$ with $C'\in|-K_{\bar V}|$ a nodal curve of arithmetic genus one. The Seifert cone is the cyclic triple cover $X_0=\{w^3=\sigma_{C'}\}\subset W\times\mb{C}$ of the rank-one cone $W$, which has a transverse $A_2$ singularity along the orbit over the node. The deformation is
\be
\label{typeI}
X=\big\{(p,w)\in W\times\mb{C}\ :\ w^3+b(p)\,w=\sigma_{C'}(p)\big\}\,,\qquad b\in H^0(\bar V,-K_{\bar V})\,,\quad b(\text{node})\neq0\,,
\ee
and the term $bw$ has weight $+1$. In the weighted blow-up chart at the node, the strict transform becomes $\{xy=w'(w'^2+\lambda b)\}/\mb{Z}_3$, i.e.\ conifold$/\mb{Z}_3$ (appendix~\ref{app:typeB}). For a double cover, the same deformation $w^2+bw=\sigma_{C'}$ is eq.~\eqref{double-cover} with $\eta=b^2/4$, so that the models of the rank-two and rank-three $E_n$ theories are deformed double and triple covers of the rank-one $E_n$ cones.

\paragraph{Other special points.} The other special points of table~\ref{t:local} need other constructions, which we describe in appendix~\ref{app:dsc}:
\begin{itemize}
\item for a triple or a quadruple point of $C'$ (\#238--\#241, \#259), or an additional $\frac13(1,1)$ or $A_1$ point of $\bar V$ (\#246--\#253), we adapt the deformation~\eqref{typeA} to the extra special point, and for \#254 and \#255, we deform the quadric relation of the Cox ring of $\bar V$ instead (``quadric trick'');
\item for \#32, the node of $C'$ is the intersection point of the two gluing curves of the surviving surface, and we lift the unique first-order deformation of its graded ring to all orders, which gives the local model conifold$/\mb{Z}_2$ of type A;
\item for a node of $C'$ at an $A_1$ point of $\bar V$ (\#182--\#189, \#206), we use \emph{smoothing families}: we smooth $\bar V$ in a one-parameter family and replace the parameter by the square of a coordinate of weight two, which adds terms of weight $+4$;
\item for $A_1$ points of $\bar V$ on a curve with coefficient $\frac23$ (\#212--\#218, \#260--\#262, \#264, \#3, \#16), the local model is $A_2\times\mb{C}$, and we add terms of weight $+1$ to hypersurfaces, complete intersections and Pfaffians, or construct the deformation by parallel unprojection (section~\ref{sec:unprojection}), by normalization, by lifting a first-order deformation to all orders, or by substitution in a family of negative weight;
\item for cyclic quotient points onto which two surfaces collapse (\#210, \#211 and \#219), the leading deformation terms have weights $+1$, $+1$ and $+2$, respectively. The local models are $\frac15(1,2,2)$ for \#210, $Y_{211}$ of eq.~\eqref{Y211} for \#211 and conifold$/\mb{Z}_4$ for \#219. Their compact exceptional divisors are described in appendix~\ref{app:dsc}.
\end{itemize}
The smoothing families and the model of \#264 are instances of a general mechanism: substituting the parameters of a flat family of negative weight over $X_0$ by functions of higher weight gives a deformation of positive weight (appendix~\ref{app:negative}).

\begin{table}[tbp]
\centering
\small
\begin{tabular}{|>{\raggedright\arraybackslash}p{6.3cm}|>{\raggedright\arraybackslash}p{6.6cm}|r|}
\hline
construction & rank-three theories & \#\\
\hline\hline
type A, anticanonical: double cover of a rank-one cone & \#190--\#205, \#207--\#209 & 19\\
type A, general: perturbed Demazure ring & \#230--\#237, \#242--\#245, \#256--\#258; \#32 & 16\\
type A with a triple point, a $\frac13$-point or an $A_1$ point & \#238--\#241, \#246--\#253 & 12\\
type B: deformed triple cover & \#220--\#229, \#263 & 11\\
quadric trick; quadruple point & \#254, \#255; \#259 & 3\\
smoothing family & \#182--\#189, \#206 & 9\\
$A_1$ point on a $\frac23$-curve & \#212--\#218, \#260--\#262, \#264; \#3, \#16 & 13\\
$\frac1{20}(1,11)$ point & \#210 & 1\\
$\frac1{12}(1,7)$ point & \#211 & 1\\
$\frac18(1,5)$ point & \#219 & 1\\
\hline
total & & 86\\
\hline
\end{tabular}
\caption{The constructions of the 86 rank-three deformed Seifert cones, with the number of theories for each construction in the last column. In rank two, the 16 deformed Seifert cones, of the rank-two $E_n$ theories, $Sp(2)_0+1\AS$, $Sp(2)_0+2\AS$ and the $G_2$ theories, are all of type A.}
\label{t:constructions}
\end{table}

\subsection{Deformed tangent cones}
\label{sec:tangent}

A second kind of ray is useful when no single-surface vertex gives an isolated or manageable Seifert cone. If none of the chambers under consideration has a vertex satisfying (Q1) and (Q2), proposition~\ref{prop:qh} excludes a quasi-homogeneous member whose crepant weighted blow-up is dominated by one of these phases. Unless a deformed Seifert cone is available, as for \#3, \#16 and \#32, we then use the ray through $(1,\dots,1)$. If it lies in the closure of a chamber, i.e.\ $-E$ is nef with $E=\sum_iS_i$, the graded ring is the anticanonical ring of $E$, and $X$ is a deformation of its (weighted) tangent cone whose blow-up has the singularities predicted by the phase.

\begin{proposition}
\label{prop:tangent}
Suppose that $(1,\dots,1)$ lies in the closure of a chamber, i.e.\ $-E$ is $\pi$-nef, and put $d=E^3$. Then:
\begin{enumerate}
\item $\omega_E=\mc{O}_E(E)$, and $\gr_{(1,\dots,1)}\mc{O}_X=\bigoplus_nH^0(E,\omega_E^{-n})$ is the anticanonical ring of the Gorenstein surface $E$;
\item $Y=\Proj_X\bigoplus_n\pi_*\mc{O}(-nE)$ is obtained from $\tX$ by contracting the curves $\Gamma$ with $E\cdot\Gamma=0$. A surface on which $-E$ is not big is contracted onto a curve, along the fibers of a fibration, or to a point. On a smooth surface $S_i$ on which $-E$ is big, these curves are the $(-1)$-curves that meet exactly one gluing curve once, the $(-2)$-curves that do not meet the gluing curves and the gluing curves $C$ with $E\cdot C=0$. Under the conditions (A0)--(A3) of section~\ref{sec:enumeration}, no $(-2)$-curve occurs, and a gluing curve occurs if and only if it passes through two triple points. If $-E$ is big on all surfaces that meet such a gluing curve, it is a $(-1)$-curve on the two surfaces that contain it, and $Y$ has an ordinary double point at its image. In rank two and three, no gluing curve passes through two triple points, so that only the $(-1)$-curves occur. The exceptional divisor $E'$ of $Y$ is the anticanonical model of $E$, a Gorenstein del Pezzo surface of degree $d$, which is reducible if at least two surfaces survive and non-normal where two gluing curves are identified through a contracted surface;
\item if $d\geq3$, then $\pi_*\mc{O}(-nE)=\mathfrak{m}^n$, $Y=\Bl_0X$, the tangent cone of $X$ is the affine cone over $E'\subset\mb{P}^d$, $\mult_0X=d$ and the embedding dimension is $\ed X=\dim\mathfrak{m}/\mathfrak{m}^2=d+1$. For $d=2$ ($d=1$), the weighted blow-up with weights $(1,1,1,2)$ (resp.\ $(1,1,2,3)$) plays the role of $\Bl_0X$, and $X$ is a hypersurface of multiplicity two.
\end{enumerate}
\end{proposition}

We prove proposition~\ref{prop:tangent} in appendix~\ref{app:proof-tangent}. By item 2, $\Bl_0X$ is obtained from $\tX$ by contracting the curves with $E\cdot\Gamma=0$, so its singularities along $E'$ are known in advance. Along a double curve of $E'$, the blow-up is locally
\be
\label{local-model}
uv=r^{m+1}\,g\,,
\ee
where $r$ is a local equation of $E'$ in the blow-up. For $m=0$ there are ordinary double points at the zeros of $g$. They are the images of the contracted $(-1)$-curves, and the two small resolutions of each node put the curve into one or the other surface, which is the flop between the chambers. For $m=1,2,3$ there is a transverse $A_m$ singularity along the curve, which is resolved by the $m$ surfaces contracted onto it; we call the points where $g$ vanishes on an $A_m$ curve its \emph{degenerations}. They correspond to the reducible fibers of the contracted surfaces and to the $(-1)$-curves that meet the glued curves. The number of nodes on each double curve, the type $A_m$ of each double curve and the number of its degenerations are read off from the chamber.

\paragraph{Normal forms.} In low codimension, we deform the equations of the tangent cone in their format, impose the local models~\eqref{local-model} in normal form, and compare the singular locus of the charts of the blow-up with this prediction (appendix~\ref{app:tangent}). For example, the single chamber of the rank-three theory \#169 is a triangle of three surfaces that are all mapped to planes, so that $E'=\{xyz=0\}\subset\mb{P}^3$, and the blow-up of the hypersurface~\eqref{intro-169} has four nodes on each double line, at the zeros of $g_4$, as required by the chamber. In rank three, 52 of the theories \#1--\#181 have no model of class I. For 21 of them, the deformations in normal form give 10 hypersurfaces, 6 complete intersections and 5 Pfaffians, which we list in table~\ref{t:nonqh}. For 29 others, $E'$ has codimension at least four, and for the remaining two, $(1,1)$ lies outside the closures of all chambers. Of these 31 theories, \#3, \#16 and \#32 are deformed Seifert cones (appendix~\ref{sec:vertexrings}), 27 are obtained by parallel unprojection, and \#166 is a hypersurface of multiplicity two; we list them in table~\ref{t:new31}.

\paragraph{Parallel unprojection.}
\label{sec:unprojection}
In codimension at least four, where the number of quadrics cutting out $E'$ grows as $\frac12d(d-3)$, a flat deformation of the tangent cone needs more structure, and we decouple flavors by Kustin-Miller unprojection~\cite{Kustin:1983,Papadakis:2004}, which constructs a Gorenstein ring of codimension $c+1$ from a Gorenstein ring of codimension $c$ and a Gorenstein divisor in it. The anticanonical models of $E$ fall into a few series (appendix~\ref{app:tangent}), and from one member of a series to the next, $f$ decreases by one, $d=E^3$ increases by one, and one blow-up of the exceptional surfaces disappears. We start from a hypersurface or a complete intersection $X_{\rm anc}$ in the series, the \emph{ancestor}. A flavor of $X_{\rm anc}$ is decoupled by a smooth surface $D\subset X_{\rm anc}$ through the origin whose tangent plane is the cone over a line $L$ of the exceptional divisor $E_0'$ of $\Bl_0X_{\rm anc}$ through a node or a degeneration: unprojecting $D$ contracts $L$, raises the degree of the component of $E'$ that contains $L$ by one and removes the node or the degeneration, i.e.\ the $(-1)$-curve or the reducible fiber over it. The parallel unprojection~\cite{Neves:2013} of $k$ such surfaces $D_1,\dots,D_k$ with $D_i\cap D_j=\{0\}$ adds one variable for each surface and one quadratic relation for each pair, and it decouples $k$ flavors at once. This gives the models of 27 rank-three theories, from ancestors of degrees 4 to 10; we give the formulas, the ancestors and the surfaces in appendix~\ref{app:unprojection}.

\paragraph{A hypersurface of multiplicity two.}
\label{sec:special}
The ray through $(1,\dots,1)$ need not lie in the closure of the chamber of a phase with smooth divisors glued along single curves, and a flop can bring it into the closure of the chamber of another phase. This happens for the rank-three theory \#166: $-E$ is negative on two disjoint $(-1)$-curves of its unique chamber, and their flop leads to a phase with $E^3=2$ in which $S_1'$ and $S_3'$ meet along the two flopped curves. There, $|-E|$ contracts $S_2'$ to a point and $S_1'$ onto a curve, and maps $S_3'$ two-to-one onto a plane. Hence $X$ is a hypersurface of multiplicity two, and we find the model~\eqref{intro-166}, whose weighted blow-ups with respect to three weight vectors are crepant and reproduce the phase after the flop (appendix~\ref{app:special}).

\subsection{Checks}
\label{sec:checks}
\label{sec:nc-checks}

We check every singularity that we construct, with Macaulay2~\cite{M2} and \textsc{Singular}~\cite{Singular}, over $\mb{Q}$ or over $\mb{F}_{32\,003}$. For a quasi-homogeneous Seifert cone, if the Hilbert series of $\mb{Q}[Y]/I$ equals $\sum_n\dim R_n\,t^n$ with $\dim R_n$ of eq.~\eqref{RR}, the computed generators generate $R(V,\Delta)$, provided that the computed ring is explicitly included in the section ring. Finite coefficient comparisons alone are consistency checks. For every model, we check that it is isolated and that its (weighted) blow-up has the singularities predicted by the phase. Moreover, we compare the Milnor numbers and $H_1(L_5)$ with the flavor ranks and the 1-form symmetries. We summarize these checks in appendix~\ref{app:checks}.

\section{Examples}
\label{sec:examples}

We illustrate the three classes of section~\ref{sec:procedure}, using the notation of table~\ref{t:patterns} for the rank-three vertex patterns T1--T7. In section~\ref{sec:rank1}, we start with rank one, where local $\mb{F}_0$ and $\mb{F}_1$ have the same Coulomb branch data but different singularities, a difference that also separates the two theta angles of $Sp(N)$ in rank two and three. In section~\ref{sec:ex-qh}, we construct quasi-homogeneous singularities in rank two and three, and in section~\ref{sec:toric1}, we carry out all steps of the algorithm for the toric rank-three theory \#1. In sections~\ref{sec:E6} and~\ref{sec:Sp2}, we construct the deformed Seifert cones of the rank-two $E_6$ theory and of $Sp(2)_0+2\AS$, whose phases at zero mass contain non-normal surfaces. In sections~\ref{sec:214} and~\ref{sec:59}, we construct those of two rank-three theories whose singularities are not complete intersections: a Pfaffian of codimension three, for a phase in which two surfaces meet along two curves, and a Gorenstein singularity of codimension four. These examples contain the special points of the first three rows of table~\ref{t:local}, and we treat the other ones in appendix~\ref{app:dsc}. In section~\ref{sec:169}, we work out the deformed tangent cone of the rank-three trinion $T_4$. Further examples are given in section~\ref{sec:tangent} and appendix~\ref{app:tangent}.

\subsection{Rank one: distinction of local $\mb{F}_0$ and $\mb{F}_1$}
\label{sec:rank1}

In rank one, the phase is a single del Pezzo surface $V=S_1$, i.e.\ $\mb{P}^2$, $\mb{F}_0$ or $dP_n=\Bl_n\mb{P}^2$ with $1\le n\le8$, where $dP_1=\mb{F}_1$, and $T=(S_1^3)=(d)$ with $d=K_V^2$. The chamber is $\varphi_1>0$, and its only ray $a=(1)$ has $\Delta=0$ and $D=-K_V$, which is ample, so that (Q1)--(Q3) hold trivially. The algorithm therefore ends at step~4 with the class~I cone $X=X_0$ over the anticanonical model of $V$, i.e.\ the singularity of the rank-one $E_n$ theory with $n=9-d$, where $\mb{F}_0$ gives $E_1=SU(2)_0$ and $\mb{F}_1$ gives $\widetilde E_1=SU(2)_\pi$~\cite{Morrison:1996xf,Douglas:1996xp}. Eq.~\eqref{RR} reduces to $\dim R_n=1+\frac12n(n+1)d$, i.e.\
\be
\label{rank1-H}
H_X(t)=\frac{1+(d-2)t+t^2}{(1-t)^3}\,,
\ee
of degree $d$. 

For $d=1$, we can rewrite
\be
H_X(t)=\frac{(1-t^6)}{(1-t^3)(1-t^2)(1-t)^2}\,,
\ee
the denominator shows four complex variables with weights $(1,1,2,3)$, and the numerator is translated to having a single equation with degree 6.

For $d=2$, we have
\be
H_X(t)=\frac{(1-t^4)}{(1-t)^3(1-t^2)}\,,
\ee
translated to have a single degree-4 equation with 4 variables of weight $(1,1,1,2)$.

For $d=3$, we can rewrite
\be
H_X(t)=\frac{(1-t^3)}{(1-t)^4}\,,
\ee
the denominator shows four complex variables with weight 1, and the numerator is translated to having a single equation with degree 3.

For $d=4$, we rewrite
\be
H_X(t)=\frac{(1-t^2)^2}{(1-t)^5}\,,
\ee
corresponding to the complete intersection of two quadratic equations with degree 2, in five complex variables with weight 1.

The cases with $d\geq 5$, the equations are not complete intersections, for example the $d=5$ case gives
\be
H_X(t)=\frac{1-5t^2+5t^3-t^5}{(1-t)^6}\,,
\ee
translates to six complex variables, five quadratic equations (from the term $-5t^2$), five degree-3 syzygies between the five quadratics, and one further degree-5 relation between the syzygies. We list all the rank-1 cases in table~\ref{t:rank1}. 

\begin{table}[t]
\centering
\small
\setlength{\tabcolsep}{4pt}
\begin{tabular}{|l|c|l|l|c|l|c|}
\hline
$V$ & $d$ & theory & $X$ & $f$ & $\mk{g}_F$ & $\Gamma^{(1)}$\\
\hline\hline
$\mb{P}^2$ & 9 & $E_0$ & $\mb{C}^3/\mb{Z}_3$ & 0 & -- & $\mb{Z}_3$\\
$\mb{F}_0$ & 8 & $E_1$ & conifold$/\mb{Z}_2$ & 1 & $\mk{su}(2)$ & $\mb{Z}_2$\\
$\mb{F}_1$ & 8 & $\widetilde E_1$ & toric & 1 & $\mk{u}(1)$ & 0\\
$dP_2$ & 7 & $E_2$ & toric & 2 & $\mk{su}(2)\oplus\mk{u}(1)$ & 0\\
$dP_3$ & 6 & $E_3$ & toric & 3 & $\mk{su}(3)\oplus\mk{su}(2)$ & 0\\
$dP_4$ & 5 & $E_4$ & Pfaffian & 4 & $\mk{su}(5)$ & 0\\
$dP_5$ & 4 & $E_5$ & c.i., $\mu=9$ & 5 & $\mk{so}(10)$ & 0\\
$dP_6$ & 3 & $E_6$ & hyp., $\mu=16$ & 6 & $\mk{e}_6$ & 0\\
$dP_7$ & 2 & $E_7$ & hyp., $\mu=27$ & 7 & $\mk{e}_7$ & 0\\
$dP_8$ & 1 & $E_8$ & hyp., $\mu=50$ & 8 & $\mk{e}_8$ & 0\\
\hline
\end{tabular}
\caption{The rank-one theories, with the surface $V$, $d=K_V^2$ and the cone $X$ over the anticanonical model of $V$: the quotient singularity $\frac13(1,1,1)$, the free quotient of the conifold of eq.~\eqref{rank1-F0F1}, toric singularities with $\frac12d(d-3)$ quadratic equations, a Pfaffian of codimension three, a complete intersection of two quadrics and the hypersurfaces of section~\ref{sec:seifert}, with their Milnor numbers $\mu$. $f=\rho(V)-1$; $\mk{g}_F$ from the roots of $K_V^\perp$; $\Gamma^{(1)}$ from eq.~\eqref{rank1-Gamma}.}
\label{t:rank1}
\end{table}

The other invariants only depend on $V$. The flavor rank is $f=\rho(V)-1$ by eq.~\eqref{euler}. Every curve lies in $V$ and has the charge $S_1\cdot C=K_V\cdot C$, so that eq.~\eqref{Gamma} gives
\be
\label{rank1-Gamma}
\Gamma^{(1)}=\mb{Z}\big/\big\langle K_V\cdot C\ :\ C\subset V\big\rangle=\mb{Z}_m\,,
\ee
where $m$ is the divisibility of $K_V$ in $\mathrm{Pic}(V)$, since the intersection form of $V$ is unimodular. Hence $\Gamma^{(1)}=\mb{Z}_3$ for $\mb{P}^2$, $\Gamma^{(1)}=\mb{Z}_2$ for $\mb{F}_0$, where $-K_V=2(e+f)$, and $\Gamma^{(1)}=0$ for $dP_n$ with $n\geq1$, where $K_V$ is primitive~\cite{Morrison:2020ool,Albertini:2020mdx}. For these rank-one surfaces, the flavor roots found by algorithm~\ref{alg:flavor} are the $(-2)$-classes in $K_V^\perp$. There are none for $\mb{P}^2$. For $\mb{F}_0$, $K_V^\perp$ is spanned by the root $e-f$, which gives $\mk{su}(2)$, while for $\mb{F}_1$ it is spanned by $2e-f$, with $(2e-f)^2=-8$, so that $\mk{g}_F=\mk{u}(1)$. For $dP_n$ with $n\geq2$, the roots form the root systems $A_1$, $A_2A_1$, $A_4$, $D_5$, $E_6$, $E_7$ and $E_8$.

\paragraph{Local $\mb{F}_0$ and $\mb{F}_1$.} The two surfaces of degree eight show what the Coulomb branch data do not see. They have the same $T=(8)$, i.e.\ the same prepotential $6\mc{F}=8\varphi^3$, the same chamber and the same Hilbert series $(1+6t+t^2)/(1-t)^3$, and both cones are toric, with embedding dimension nine and 20 quadratic equations. However, $-K_{\mb{F}_0}=2\cdot\mc{O}(1,1)$, so that $R(\mb{F}_0,0)$ is the part of even degree of the coordinate ring of the cone over $\mb{P}^1\times\mb{P}^1\subset\mb{P}^3$, i.e.\ of the conifold, while $\mb{F}_1=\Bl_p\mb{P}^2$ has $-K_{\mb{F}_1}=3\ell-E_p$, and eq.~\eqref{Rn} gives the cubics through $p=(0{:}0{:}1)$:
\be
\label{rank1-F0F1}
X_{\mb{F}_0}=\{xy=zw\}/\mb{Z}_2\,,\qquad X_{\mb{F}_1}=\Spec\mb{C}\big[x^3,\,x^2y,\,x^2z,\,xy^2,\,xyz,\,xz^2,\,y^3,\,y^2z,\,yz^2\big]\,,
\ee
where the $\mb{Z}_2$ acts by $-1$ on $(x,y,z,w)$. Hence $X_{\mb{F}_0}$ is the quotient of the conifold by a $\mb{Z}_2$ that acts freely away from the origin, with $H_1(L_5,\mb{Z})=\mb{Z}_2$, while the link of $X_{\mb{F}_1}$ is simply connected.

\paragraph{Rank two and three.} The same distinction separates the two theta angles of $Sp(N)$ in rank two and three, where the Coulomb branch data do not see it either.
\begin{itemize}
\item In rank two, $Sp(2)_0+1\AS$ (\#63) and $Sp(2)_\pi+1\AS$ (\#50) have the same zero-mass phase data, i.e.\ $T_0=(0,8,-8,8)$ of eq.~\eqref{T-EN-zero} with $n=1$, the same chamber and the same Hilbert series of the Seifert cone at $s=\frac12$, but $\bar V=\mb{F}_0$ and $\bar V=\mb{F}_1$, respectively. Their class~II models are the type~A double covers~\eqref{double-cover} of $X_{\mb{F}_0}$ and $X_{\mb{F}_1}$, branched along the cone over a nodal anticanonical curve. Hence the first one is a free $\mb{Z}_2$-quotient with $\Gamma^{(1)}=\mb{Z}_2$, and the second one is not, with $\Gamma^{(1)}=0$ (table~\ref{t:rank2-models}).
\item In rank three, $Sp(3)_0+1\AS$ (\#229) and $Sp(3)_\pi+1\AS$ (\#227) both have $T=(0,0,8,0,0,-8,8,-8,8,0)$, and the vertex $(1,3,2)$ has $\bar V=\mb{F}_0$ and $\bar V=\mb{F}_1$, respectively. Their class~II models are the type~B triple covers~\eqref{typeI} of $X_{\mb{F}_0}$ and $X_{\mb{F}_1}$, with $\Gamma^{(1)}=\mb{Z}_2$ and $\Gamma^{(1)}=0$.
\item When the branch curve $C'$ is not anticanonical, its parity plays the role of the parity of $K_V$, as for $Sp(2)_0+2\AS$ and $G_2+2\Fl$ in section~\ref{sec:Sp2}.
\end{itemize}
In all these cases, the Coulomb branch data have to be supplemented by the topology of $\bar V$, which enters the algorithm through the Cox ring in eq.~\eqref{Rn}, and the theta angle decides whether the singularity is a free quotient. In the same way, the $\mb{Z}_3$ of $\mb{P}^2$ reappears for $SU(3)_6$ (\#49) and for \#228, whose models are the type~A and type~B covers of $\mb{C}^3/\mb{Z}_3$, respectively.

\subsection{Quasi-homogeneous Seifert cones}
\label{sec:ex-qh}

These three class~I examples realize both rank-two cases of table~\ref{t:patterns}, $c=\frac12$ for \#45 and $c=\frac13$ for \#39, and the rank-three pattern T7 for \#142.

\paragraph{$Sp(2)+7\Fl$.} The rank-two theory $Sp(2)+7\Fl$, i.e.\ $SU(3)_{3/2}+7\Fl$, has the phase $\mb{F}_1[h]\cup\mb{F}_3[e]_7$, i.e.\ $S_1=\mb{F}_1$ and $S_2$ the blow-up of $\mb{F}_3$ at seven general points, glued along the curve $C$ that is the section $h$ of $\mb{F}_1$ and the curve $e$ with $e^2=-3$ of $S_2$. Eq.~\eqref{triple} gives
\be
T=(S_1^3,S_1^2S_2,S_1S_2^2,S_2^3)=(8,-3,1,1)\,.
\ee
With $s=\varphi_1/\varphi_2$, eq.~\eqref{J-restricted} gives $J|_{S_1}=\varphi_1\big((2-s^{-1})e+(3-s^{-1})f\big)$ on $\mb{F}_1$, and the chamber is $\frac12<s<1$; at $s=1$ the seven curves $f-x_i$ of $S_2$ shrink. The volumes~\eqref{volume} are
\be
\vol_1=\tfrac12\varphi_2^2\,(2s-1)(4s-1)\,,\qquad \vol_2=\tfrac12\varphi_2^2\,(1+2s-3s^2)\,.
\ee
At $s=\frac12$, $\vol_1$ vanishes: the fibers $f$ of $\mb{F}_1$ have volume $J\cdot f=\varphi_2(2s-1)=0$, so $\mb{F}_1$ collapses onto $C$, and the M2-branes on $f$ give the W-bosons of an $SU(2)$. Hence $a=(\frac12,1)$ is a single-surface vertex with $V=S_2$ and $\Delta=\frac12C$, with $K_V^2=1$, $K_V\cdot C=1$, $C^2=-3$ and $D^2=2\vol_2(a)=\frac54$. With $m=\lceil n/2\rceil$, eq.~\eqref{RR} reads $\dim R_n=1+\frac12(n^2+n+2nm+m-3m^2)$, so that
\be
\sum_{n\geq0}\dim R_n\,t^n=1+2t+5t^2+8t^3+14t^4+19t^5+\dots=\frac{1-t^5}{(1-t)^2(1-t^2)^2}\,.
\ee
The Hilbert series shows that $R(V,\Delta)$ has two generators $y_1,y_2$ of weight one and two generators $z_1,z_2$ of weight two, with a single relation of degree five, in agreement with eq.~\eqref{degree-check}: $D^2=\frac5{1\cdot1\cdot2\cdot2}$ and $1+1+2+2-5=1$. To find the relation, we use eq.~\eqref{Rn}: for instance, $R_1=H^0(V,e+5f-\sum_ix_i)$ consists of the sections of $\mc{O}_{\mb{F}_3}(e+5f)$ through the seven points, and it has dimension two. The relation is a quintic of the form
\be
\label{example-eqs}
X_{45}:\quad y_1A(z)+y_2B(z)+\sum_{|\alpha|=3}y^\alpha\lambda_\alpha(z)+p_5(y)=0\,,
\ee
with weights $(y_1,y_2,z_1,z_2)=(1,1,2,2)$, where $A,B$ are quadratic and $\lambda_\alpha$ linear in $z$, and $p_5$ is a binary quintic. All points of $\Delta$ satisfy the toric condition, so $X_{45}$ is isolated, and it is a quasi-homogeneous member of the family of \#45. Its weighted blow-up has a transverse $A_1$ singularity along $\{y_1=y_2=0\}$, the image of $C$, which is resolved by a ruled surface over $C$, the collapsed $\mb{F}_1$. The Milnor number is $\mu=(5-1)^2(\frac52-1)^2=36$~\cite{Milnor:1970}.

\paragraph{The same surface with a different collapse.} The surface $\mb{F}_3[e]_7$ also appears in the phase $\mb{P}^2[\ell]\cup\mb{F}_3[e]_7$ of the rank-two theory \#39, whose IR quiver is $[4]-SU(2)-SU(2)_0$, with $T=(9,-3,1,1)$. Now $\vol_1=\frac12\varphi_2^2(3s-1)^2$, and at $s=\frac13$ the plane collapses to a $\frac13(1,1,1)$ point, so that $\Delta=\frac13C$. With $m=\lceil n/3\rceil$, eq.~\eqref{RR} gives
\be
1+2t+5t^2+9t^3+14t^4+21t^5+\dots=\frac{(1-t^4)^2}{(1-t)^2(1-t^2)^2(1-t^3)}\,,
\ee
i.e.\ a new generator $w$ of weight three and two relations of degree four. The singularity is the complete intersection
\be
\label{example-eqs-39}
X_{39}:\quad w\,\ell_i(y)+q_i(z)+z_1s_{i1}(y)+z_2s_{i2}(y)+p_i(y)=0\quad(i=1,2)\,,
\ee
with weights $(y_1,y_2,z_1,z_2,w)=(1,1,2,2,3)$, where $\ell_i$ are linear, $q_i$ quadratic in $z$, $s_{ik}$ binary quadrics and $p_i$ binary quartics. Its weighted blow-up has a $\frac13(1,1,1)$ point, which is resolved by the plane, $D^2=\frac{4\cdot4}{1\cdot1\cdot2\cdot2\cdot3}=\frac43$ and $\mu=29$. The two theories share the surviving surface, but the different ways in which the other surface collapses give different coefficients in $\Delta$, and hence different singularities.

\paragraph{A complete intersection in rank three.} The rank-three theory \#142 has a single chamber, the triangle
\be
S_1=\mb{F}_1[f^3,e^1]_4\,,\quad S_2=\mb{P}^2[\ell,\ell]\,,\quad S_3=\mb{F}_3[f,e]\,,\qquad T=(0,1,0,-3,1,-2,9,-3,1,8)\,,
\ee
whose closure has the vertex $(x,y)=(\frac52,\frac12)$, i.e.\ $a\propto(1,\frac25,\frac15)$. There $S_2\cup S_3$ collapses to a $\frac15(1,2,2)$ point (pattern T7), and $V=S_1$ survives with $\Delta=\frac25C_{12}+\frac15C_{13}$, where $C_{12}=f-x_1-x_2-x_3$ and $C_{13}=e-x_4$ are a $(-3)$-curve and a $(-2)$-curve on $\mb{F}_1$ blown up at eight points. The ring $R(V,\Delta)$ has generators of weights $(1,2,3,4,5)$ and two relations of degrees six and eight, with Hilbert series $(1+t^3+t^4+t^7)/\big((1-t)(1-t^2)(1-t^5)\big)$. Hence the family consists of the quasi-homogeneous complete intersections of these weights and degrees, for instance
\be
\label{X142}
\ba
&Y_3^2-Y_1^2Y_2^2+2Y_2^3+2Y_1Y_5-Y_1Y_2Y_3+Y_1^4Y_2=0\,,\cr
&Y_2^4+3Y_2Y_3^2+Y_4^2+3Y_1^4Y_2^2-Y_1^4Y_4-Y_3Y_5=0\,.
\ea
\ee
The weighted blow-up has a $\frac15(1,2,2)$ point, whose crepant resolution inserts $\mb{P}^2[\ell,\ell]$ and $\mb{F}_3[f,e]$, which reproduces the chamber. This 5d SCFT has $f=7$ and the flavor symmetry algebra $\mk{e}_7$, and the Milnor number is $\mu=\tau=59$ (sections~\ref{sec:milnor} and~\ref{sec:flavor}). We list all 129 quasi-homogeneous rank-three models in table~\ref{t:rank3-summary}.

\subsection{The toric rank-three theory \texorpdfstring{\#1}{\#1}, $\mb{C}^3/\mb{Z}_7(1,1,5)$}
\label{sec:toric1}

The rank-three theory \#1 of section~\ref{sec:filtration} has $f=0$ and the single chamber 1a,
\be
\label{toric1-phase}
S_1=\mb{F}_5[e]\,,\quad S_2=\mb{F}_3[h,e]\,,\quad S_3=\mb{P}^2[\ell]\,,\qquad T=(8,3,0,-5,0,0,8,1,-3,9)\,,
\ee
which realizes the toric orbifold $\mb{C}^3/\mb{Z}_7(1,1,5)$~\cite{Saxena:2020ltf,Tian:2021cif}. We use it to illustrate how the Coulomb branch data alone produce a codimension-eleven model cut out by 65 equations, with three gradings corresponding to the three vertices of figure~\ref{f:chamber1}.

\paragraph{Chamber and Seifert cone at T4.} On the slice $\varphi_2=1$ with $(x,y)=(\varphi_1,\varphi_3)$, nefness of $J|_{S_i}$ in eq.~\eqref{J-restricted} cuts out the triangle $x\geq\frac12$, $y\geq\frac13$, $x+y\le2$ of figure~\ref{f:chamber1}. All three vertices $(\frac12,\frac13)$, $(\frac53,\frac13)$ and $(\frac12,\frac32)$ satisfy (Q1)--(Q3) with patterns T4, T2 and T1, and since $(1,1)$ lies on $x+y=2$ with $E^3=13$, proposition~\ref{prop:tangent} gives $\mult_0X=13$ and $\ed X=14$. At the vertex T4, $a=(\frac12,1,\frac13)$, $V=S_2=\mb{F}_3$ survives with $\Delta=\frac12h+\frac13e$ and $D=\frac76h$ ($D\cdot e=0$, contracting $e$ so that $\bar V=\mb{P}(1,1,3)$ and $D^2=\frac{49}{12}$), while $S_1$ collapses onto $C_{12}$ and $S_3$ to a $\frac13(1,1,1)$ point. With $m_1=\lceil n/2\rceil$ and $m_3=\lceil n/3\rceil$, eq.~\eqref{RR} gives
\be
\label{toric1-H}
H_{X_0}(t)=1+3t+15t^2+22t^3+45t^4+57t^5+\dots=\frac{1+3t+13t^2+15t^3+13t^4+3t^5+t^6}{(1-t^2)^2(1-t^3)}\,.
\ee

\paragraph{Generators and relations.} Writing $\Cox(\mb{F}_3)=\mb{C}[u_0,u_1,v,w]$ with classes $(f,f,e,h)$, $C_{23}=\{v=0\}$ and $C_{12}=\{w=0\}$ (up to automorphism, $(V,\Delta)$ has no moduli), eq.~\eqref{Rn} gives $R_n=\langle u_0^\alpha u_1^\beta v^\gamma w^\delta : \gamma+\delta=2n,\ \alpha+\beta+3\delta=5n,\ \delta\geq\lceil n/2\rceil\rangle$. Degree by degree, we find 14 minimal generators of weights $(1^3,2^{10},3)$:
\be
\ba
\label{toric1-gens}
&y_i=u_0^{2-i}u_1^i\,vw\ \ (0\le i\le2)\,,\qquad z_j=u_0^{7-j}u_1^j\,v^3w\ \ (0\le j\le7)\,,\cr
&s_k=u_0^{1-k}u_1^k\,vw^3\ \ (k=0,1)\,,\qquad r=vw^5\,.
\ea
\ee
The kernel of $\mb{C}[y_i,z_j,s_k,r]\to\Cox(\mb{F}_3)$ is generated by 65 binomials (1, 16, 40 and 8 in weights 2, 3, 4 and 5):
\be
\label{toric1-eqs}
\ba
&\operatorname{rank}\bp y_0&y_1&z_0&z_1&\cdots&z_6&s_0\\ y_1&y_2&z_1&z_2&\cdots&z_7&s_1\ep\le1\,,\cr
&y_0^{4-k}y_1^k=s_0z_k\ \ (0\le k\le4)\,,\qquad y_1^{8-k}y_2^{k-4}=s_0z_k\ \ (5\le k\le7)\,,\qquad y_2^4=s_1z_7\,,\cr
&r\,y_0=s_0^2\,,\qquad r\,y_1=s_0s_1\,,\qquad r\,y_2=s_1^2\,,\cr
&r\,z_j=s_0y_0^{3-j}y_1^j\ \ (0\le j\le3)\,,\qquad r\,z_j=s_0y_1^{6-j}y_2^{j-3}\ \ (4\le j\le6)\,,\qquad r\,z_7=s_1y_2^3\,,
\ea
\ee
consisting of the 45 $2\times2$ minors fixing the ratio $u_0:u_1$ and 20 relations from $(vw)^4=(v^3w)(vw^3)$, $(vw)(vw^5)=(vw^3)^2$ and $(v^3w)(vw^5)=(vw)^3(vw^3)$; its quotient reproduces eq.~\eqref{toric1-H}.

\paragraph{Resolution and three toric gradings.} By proposition~\ref{prop:qh}, $X=X_0$ is isolated, and the $(1^3,2^{10},3)$-weighted blow-up $Y\to X$ has exceptional divisor $\bar V\cong\mb{P}(1,1,3)$, a $\frac13(1,1,1)$ point in the chart $r=\lambda^3$ (resolved by $S_3=\mb{P}^2$) and a transverse $A_1$ curve along $\bar h$ in the charts $z_0=\lambda^2$ and $z_7=\lambda^2$ (resolved by $S_1=\mb{F}_5$), recovering chamber 1a. Pairing with $f\subset S_1$, $C_{12}$, $f\subset S_2$ and $C_{23}$ in eq.~\eqref{Gamma} gives
\be
\label{toric1-Gamma}
\Gamma^{(1)}=\mb{Z}^3\big/\big\langle(-2,1,0),\,(3,-5,0),\,(1,-2,1),\,(0,1,-3)\big\rangle\cong\mb{Z}_7\,.
\ee
Indeed, sending $u_0^\alpha u_1^\beta v^\gamma w^\delta\mapsto U_0^\alpha U_1^\beta W^{2\delta-n}$ identifies $R(V,\Delta)$ with $\mb{C}[U_0,U_1,W]^{\mb{Z}_7}$ for weights $(1,1,5)$, mapping eq.~\eqref{toric1-gens} to the Hilbert basis
\be
\label{toric1-Z7}
y_i=U_0^{2-i}U_1^iW\,,\qquad z_j=U_0^{7-j}U_1^j\,,\qquad s_k=U_0^{1-k}U_1^kW^4\,,\qquad r=W^7\,.
\ee
The junior elements $\frac17(1,1,5)$, $\frac17(2,2,3)$ and $\frac17(3,3,1)$ are collinear in the toric triangle with vertices $(1,0),(0,1),(-3,-3)$, giving the unique chamber 1a, and each vertex grades $X$ by $\mathrm{ord}_{S_k}$, assigning $(y_i,z_j,s_k,r)$ weights $(1,2,2,3)$, $(1,1,3,5)$ and $(1,3,1,1)$ at T4, T2 and T1 for the same 65 binomials~\eqref{toric1-eqs} (table~\ref{t:toric1}). By Schlessinger's theorem~\cite{Schlessinger:1971}, $\mb{C}^3/\mb{Z}_7$ is rigid ($f=0$), with $H_1(L_5,\mb{Z})=\mb{Z}_7$. 

By contrast, theory \#5 realizes $\mb{C}^3/\mb{Z}_7(1,2,4)$ (pattern T6), whose non-collinear junior elements form a cyclic triangle of three $\mb{F}_2$ surfaces.

\begin{table}[t]
\centering
\small
\setlength{\tabcolsep}{3.3pt}
\begin{tabular}{|c|c|c|c|c|c|}
\hline
vertex & $V\to\bar V$ & $D^2$ & weights & relations & Hilbert series\\
\hline\hline
T4: $(\frac12,\frac13)$ & $\mb{F}_3\to\mb{P}(1,1,3)$ & $\frac{49}{12}$ & $(1^3,2^{10},3)$ & $2,3^{16},4^{40},5^8$ & $\dfrac{1+3t+13t^2+15t^3+13t^4+3t^5+t^6}{(1-t^2)^2(1-t^3)}$\rule[-2.4ex]{0pt}{6.2ex}\\
T2: $(\frac53,\frac13)$ & $\mb{F}_5\to\mb{P}(1,1,5)$ & $\frac{49}5$ & $(1^{11},3^2,5)$ & $2^{36},4^{18},6^{11}$ & $\dfrac{1+9t+9t^2+11t^3+9t^4+9t^5+t^6}{(1-t)^2(1-t^5)}$\rule[-2.4ex]{0pt}{6.2ex}\\
T1: $(\frac12,\frac32)$ & $\mb{P}^2\to\mb{P}^2$ & $\frac{49}9$ & $(1^6,3^8)$ & $2^6,4^{38},6^{21}$ & $\dfrac{1+5t+9t^2+19t^3+9t^4+5t^5+t^6}{(1-t)(1-t^3)^2}$\rule[-2.4ex]{0pt}{6.2ex}\\
\hline
\end{tabular}
\caption{The three quasi-homogeneous presentations $R(V,\Delta)$ of the singularity $\mb{C}^3/\mb{Z}_7$ of the theory \#1, one for each vertex $(x,y)$ of the chamber 1a (figure~\ref{f:chamber1}): the surviving surface $V$ and its image $\bar V$, the degree $D^2=2\vol_k(a)$ of $\bar V$, the weights of the 14 generators $(y_i,z_j,s_k,r)$ of eq.~\eqref{toric1-Z7}, the weights of the 65 relations~\eqref{toric1-eqs} and the Hilbert series.}
\label{t:toric1}
\end{table}

\subsection{The rank-two \texorpdfstring{$E_6$}{E6} theory}
\label{sec:E6}

The rank-two $E_6$ theory $SU(3)_3+6\Fl\cong Sp(2)+1\AS+5\Fl$, \#55, has $f=7$ and the UV flavor symmetry algebra $\mk{e}_6\oplus\mk{su}(2)$~\cite{Bergman:2015dpa,Hayashi:2018lyv}. Its geometry is $\mb{F}_7^6\cup\mb{F}_1$ of eq.~(3.68) of ref.~\cite{Bhardwaj:2019jtr}, with the triple intersection numbers $T=(2,5,-7,8)$ of eq.~\eqref{T-EN}. As described in section~\ref{sec:phases}, at zero mass we first flop the six curves $f-x_i$, which gives $T'=(8,-1,-1,2)$ with $S_1=\mb{F}_1$ and $S_2=\Bl_7\mb{P}^2$, and then the curve $e\subset S_2$, which meets the gluing curve twice. The zero-mass phase has
\be
\label{T-E6}
T_0=(0,\,3,\,-3,\,3)\,,\qquad \tfrac12<s<1\,,
\ee
where $S_2'$ is the blow-up of $\mb{P}^2$ at six points, i.e.\ a cubic surface, $S_1'$ is non-normal with normalization $\Bl_{p,q}\mb{F}_1$, and $C'=S_1'\cap S_2'$ is a plane section of the cubic surface with one node.

At the vertex $s=\frac12$, $S_1'$ collapses onto $C'$, so that $V=\bar V=S_2'$, $\Delta=\frac12C'$ and $D=-\frac12K_V$. Since $C'$ is anticanonical, this is the type~A double-cover case of class~II (section~\ref{sec:typeA}). Eq.~\eqref{RR} with $K_V^2=3$, $K_V\cdot C'=-3$ and $C'^2=3$ gives the Hilbert series
\be
1+t+4t^2+4t^3+10t^4+10t^5+19t^6+\dots=\frac{1-t^6}{(1-t)(1-t^2)^3}\,,
\ee
i.e.\ the Seifert cone is a hypersurface of degree six with weights $(2,2,2,1)$. Note that the naive hypersurface equation $x^3+y^3+z^3+w^6=0$, read off from the Hilbert series, is invalid as its crepant resolution contains an elliptic ruled surface with 3-cycles in it (so that the crepant resolution does not describe a pure Coulomb branch).

\begin{figure}[htbp]
\centering
\begin{tikzpicture}[x=1.22cm,y=1.14cm,font=\small,line cap=round,line join=round,
    rim/.style={draw=black!65,line width=.48pt},
    glue/.style={draw=teal!65!black,line width=1.05pt},
    double curve/.style={draw=red!55!black,line width=1.0pt},
    guide/.style={draw=black!65,line width=.38pt},
    tag/.style={inner sep=1.1pt},
    declare function={
      cubx(\t)=3.65+2.16*(\t*\t-1)+.12*\t*(\t*\t-1);
      cuby(\t)=1.38+1.26*\t*(\t*\t-1);}]
  % Put U=4(x+y)/(z-3x-3y), V=4(x-y)/(z-3x-3y) in the plane u=0.
  % The cubic becomes V^2=U^2(1+U), with (U,V)=(t^2-1,t(t^2-1)).
  \begin{scope}
    \tikzset{profile/.style={variable=\t,samples=28}}
    \draw[rim,fill=orange!12!white]
      (.06,.00) -- (5.90,.00) -- (7.06,2.91) -- (1.22,2.91) -- cycle;
    % The faint lower rim continues the ruled sheet through the cubic surface.
    \draw[black!32,densely dashed,line width=.34pt]
      plot[profile,domain=-1.31:1.31,samples=85]
        ({cubx(\t)+.05},{cuby(\t)-.29});
    \newcommand{\cubicwall}[3]{%
      \fill[#3] plot[profile,domain=#1:#2] ({cubx(\t)},{cuby(\t)})
        -- plot[profile,domain=#2:#1] ({cubx(\t)-.12},{cuby(\t)+.84}) -- cycle;
      \draw[rim] plot[profile,domain=#1:#2] ({cubx(\t)-.12},{cuby(\t)+.84});}
    \cubicwall{1}{1.31}{blue!11!white}
    \cubicwall{-1}{0}{blue!11!white}
    \cubicwall{0}{1}{blue!19!white}
    \cubicwall{-1.31}{-1}{blue!19!white}
    \foreach \t in {-1.31,0,1.31}
      \draw[rim] ({cubx(\t)},{cuby(\t)}) -- ++(-.12,.84);
    \draw[glue] plot[profile,domain=-1.31:1.31,samples=100] ({cubx(\t)},{cuby(\t)});
    \draw[double curve] (3.65,1.38) -- ++(-.12,.84);
    \filldraw[draw=white,line width=.4pt,fill=black] (3.65,1.38) circle (1.8pt);
    \draw[guide] (2.21,2.43) -- (1.86,3.02) node[above,tag] {$S'_1$};
    \node[tag] at (.91,.43) {$S'_2$};
    \draw[guide] (3.57,1.91) -- (3.16,3.04) node[above,tag] {$e^+$};
    \draw[guide] (3.65,1.34) -- (3.50,.73) node[below,tag] {$p$};
    \draw[guide] ({cubx(-1.26)},{cuby(-1.26)}) -- (5.58,.69) node[right,tag] {$C'$};
  \end{scope}
\end{tikzpicture}
\caption{The ruled surface $S'_1$ and the smooth cubic surface $S'_2$ of the rank-two $E_6$ theory intersect along the nodal plane section $C'=S'_2\cap\{u=0\}$. The double curve $e^+\subset S'_1$ meets $C'$ at its node $p$.}
\label{f:E6-nodal-gluing}
\end{figure}
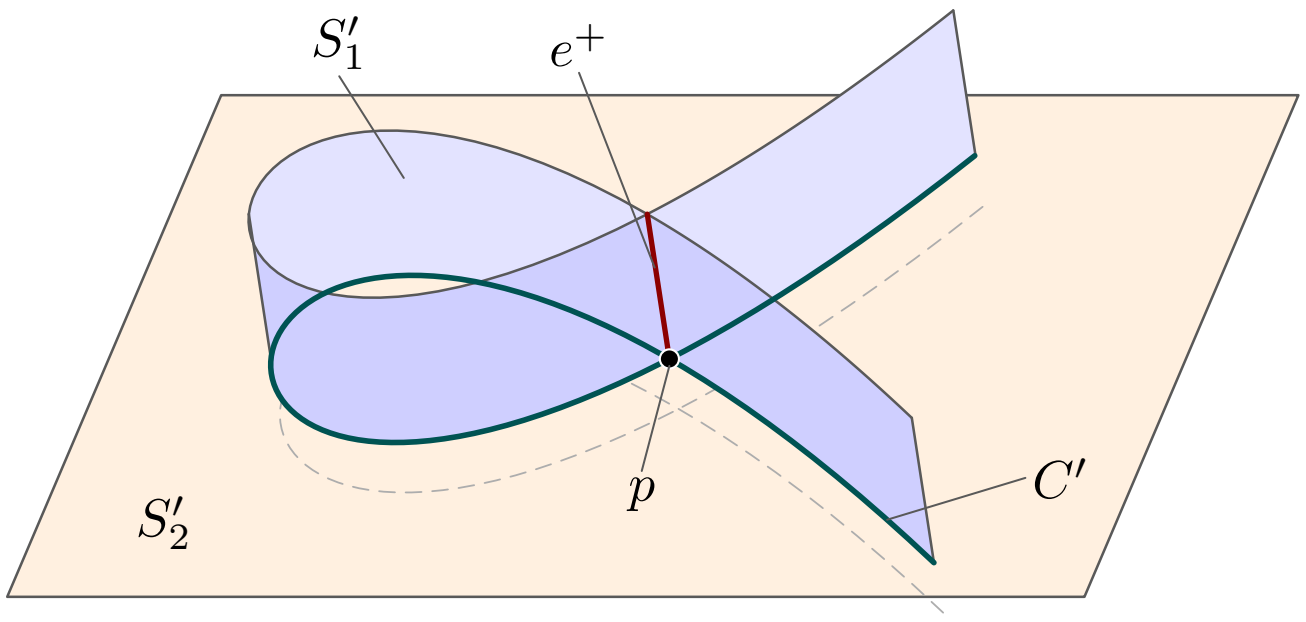

Instead we take the cubic surface and its plane section
\be
\label{E6-V}
V=\{G=0\}\subset\mb{P}^3\,,\qquad G(x,y,z,u)=x^3+y^3+xyz+uz^2+u^3\,,\qquad C'=V\cap\{u=0\}\,,
\ee
where $C'=\{x^3+y^3+xyz=0\}$ has its node at $p=(0{:}0{:}1{:}0)$ (figure~\ref{f:E6-nodal-gluing}). The rank-one $E_6$ singularity is the cone $W=\{G=0\}\subset\mb{C}^4$, with $\mu(W)=16$. Since $C'$ is anticanonical, the Seifert cone is the double cover of $W$ branched along $\{u=0\}$, i.e.\ it is generated by $x,y,z$ of weight two and an element $w$ of weight one with $w^2=u$:
\be
\label{E6-X0}
X_0=\big\{G(x,y,z,w^2)=0\big\}\subset\mb{C}^4\,,
\ee
with the weights $(2,2,2,1)$ of $(x,y,z,w)$. It is singular along the $z$-axis, the $\mb{C}^*$-orbit over $p$, where it is locally $\{xy+w^2=0\}\times\mb{C}$, as described in section~\ref{sec:nc-special}.

In eq.~\eqref{double-cover}, the section cutting out $C'$ is $\sigma_{C'}=u$, so the deformed cover is given by $G=0$ and $w^2=u+\eta$. Since $\mc O_V(-2K_V)\cong\mc O_V(2)$, we take $\eta$ to be a quadric. At $p$ only $z^2$ is nonzero among the quadratic monomials, so the choice $\eta=z^2$ satisfies $\eta(p)\ne0$. Substituting $u=w^2-z^2$ into $G$ replaces $uz^2+u^3$ by $(w^2-z^2)z^2+(w^2-z^2)^3$, giving eq.~\eqref{intro-E6}. The new terms have weight at least eight, two more than the weight of $G(x,y,z,w^2)$, so that $X_0$ is the weighted tangent cone of $X$. Equivalently, $X$ is the double cover of $W$ branched along the cusp singularity $B=W\cap\{u=-z^2\}\cong\{x^3+y^3+xyz-z^4-z^6=0\}\subset\mb{C}^3$ ($T_{3,3,4}$, whose minimal resolution is a nodal $(-3)$-curve; similarly $T_{2,3,7}$ and $T_{2,4,5}$ for $n=8,7$).

We find that $X$, described by eq.~\eqref{intro-E6}, is isolated with Milnor number $\mu=41=\mu(W)+2h^\vee(E_6)+1$ and Tjurina number $\tau=38$. Its Steenbrink singularity spectrum (recording the Hodge-filtration weights on the vanishing cohomology~\cite{Steenbrink:1977}) contains 7 integer spectral numbers, matching $f=7$, and eq.~\eqref{dH-CI} gives $d_H=(41+7)/2=24=2h^\vee(E_6)$. By contrast, the naive sextic $x^3+y^3+z^3+w^6=0$ has $\mu=40$, $f=6$, $b_3(\tX)=2$ and $d_H=23$~\cite{Closset:2020scj}.

\paragraph{Resolution.} Let $Y\to X$ be the weighted blow-up with weights $(2,2,2,1)$. Its exceptional divisor is $V$, and $Y$ has a transverse $A_1$ singularity along $C'$. In the orbifold chart $(x,y,z,w)=(\lambda^2x',\lambda^2y',\lambda^2,\lambda w')$, the strict transform of $X$ is
\be
\label{E6-chart}
x'^3+y'^3+x'y'+\big(w'^2-\lambda^2\big)+\big(w'^2-\lambda^2\big)^3=0\,,
\ee
modulo the $\mb{Z}_2$ that acts by $(w',\lambda)\mapsto(-w',-\lambda)$, and the exceptional divisor is $\{\lambda=0\}$. Near the origin, which lies over $p$, eq.~\eqref{E6-chart} is the conifold $x'y'+(w'-\lambda)(w'+\lambda)=0$ up to higher-order terms, and the $\mb{Z}_2$ fixes the two lines $\{w'=\lambda=0,\ x'y'=0\}$, which are the two branches of $C'$ at $p$. Hence $Y$ has a conifold$/\mb{Z}_2$ point over $p$. Its toric diagram is the $2\times1$ rectangle, which has no interior lattice point, and the two lattice points in the interior of its long edges correspond to the transverse $A_1$ singularities along the two branches of $C'$. Therefore, its crepant resolutions add three curves but no compact divisor. Together with the blow-up of the transverse $A_1$ singularity along $C'$, we obtain the zero-mass phase of eq.~\eqref{T-E6}: the surface over $C'$ is ruled over the normalization of $C'$ and is the non-normal surface $S_1'$, which is glued to itself along the curve $e^+$ over $p$, and the other two curves over $p$ are $f-E_p$ and $f-E_q$, which have zero volume. By proposition~\ref{prop:deformation}, $X$ is a member of the family of the rank-two $E_6$ theory.

\subsection{\texorpdfstring{$Sp(2)_0+2\AS$}{Sp(2)0+2AS}}
\label{sec:Sp2}

The theory $Sp(2)_0+2\AS$, \#64, has $f=3$, and since the center $\mb{Z}_2$ of $Sp(2)$ acts trivially on the antisymmetric representation, it has the 1-form symmetry $\Gamma^{(1)}=\mb{Z}_2$~\cite{Morrison:2020ool,Albertini:2020mdx}. Its geometry is $\mb{F}_6\cup\mb{F}_1^2$ of eq.~(3.87) of ref.~\cite{Bhardwaj:2019jtr}, glued along $e\subset\mb{F}_6$ and $2h\subset\mb{F}_1^2$, with $T=(8,4,-6,6)$. At zero mass, the two curves $f-x_1$ and $f-x_2$ of $S_2=\mb{F}_1^2$ meet the gluing curve twice and have to be flopped, each with $v=(2,-1)$. This leaves $S_2\cong\mb{F}_1$, whose gluing curve has two nodes and meets the $(-1)$-curve $e$ of this $S_2$ twice, so that $e$ is flopped as well. The zero-mass phase has
\be
\label{T-Sp2}
T_0=(-16,\,16,\,-12,\,9)\,,\qquad\tfrac12<s<\tfrac34\,,
\ee
where $S_2'=\mb{P}^2$, the gluing curve $C'$ is a quartic with three nodes, and $S_1'$ is $\mb{F}_6$ blown up at three pairs of points, with the two exceptional curves of each pair identified. Hence $S_1'$ is non-normal along three curves, and every phase at zero mass contains them.

At the vertex $s=\frac12$, $S_1'$ collapses onto $C'$, so that $V=\bar V=\mb{P}^2$, $\Delta=\frac12C'$ and $D=-K_V-\frac12C'=\ell$. With $K_V^2=9$, $K_V\cdot C'=-12$, $C'^2=16$ and $m=\lceil n/2\rceil$, eq.~\eqref{RR} gives $\dim R_n=\binom{n+2}{2}$ for even $n$ and $\dim R_n=\binom{n}{2}$ for odd $n$, i.e.\
\be
\label{Sp2-Hilbert}
H_{X_0}(t)=1+6t^2+3t^3+15t^4+10t^5+28t^6+\dots=\frac{1+3t^2+3t^3+t^5}{(1-t^2)^3}\,,
\ee
whose degree is $1=D^2$. In contrast to the previous examples, $R(V,\Delta)$ has no element of weight one: it has six generators of weight two and three of weight three, and 20 relations of weights $4^6$, $5^8$ and $6^6$, so that $X_0$ has codimension six. We take
\be
\label{Sp2-q4}
C'=\{q_4=0\}\,,\qquad q_4(x,y,z)=y^2z^2+x^2z^2+x^2y^2+xyz(x+y+z)\,,
\ee
whose three nodes are the coordinate points of $\mb{P}^2$. Since $C'\in|4\ell|$ and $-K_V=3\ell$, we use the general type~A construction for this class~II model and compute the invariant ring in eq.~\eqref{typeA} directly. With $\Cox(\mb{P}^2)=\mb{C}[x,y,z]$, $\deg u=2\ell$ and $\deg T=-\ell$, the elements $Tx$, $Ty$, $Tz$ and $T^2u$ have weights $(1,1,1,2)$, i.e.\ their degrees in $T$, and are odd under the $\mb{Z}_2$, while $(T^2u)^2=T^4q_4(x,y,z)+T^6\eta(x,y,z)$ with $\eta\in H^0(\mb{P}^2,6\ell)$. Renaming these elements $x,y,z,w$, we obtain
\be
\label{X-Sp2}
X=\big\{w^2=y^2z^2+x^2z^2+x^2y^2+xyz(x+y+z)+x^6+y^6+z^6\big\}\big/\mb{Z}_2\,,
\ee
where the $\mb{Z}_2$ acts by $-1$ on all four coordinates, and $\eta=x^6+y^6+z^6$ does not vanish at the nodes. The Seifert cone $X_0$ is the quotient of $\{w^2=q_4\}$, which is singular along the three lines over the nodes of $C'$, and the sextic adds terms of weight $+2$.

The cover $\widehat X=\{w^2=q_4+x^6+y^6+z^6\}\subset\mb{C}^4$ is isolated, with $\mu=33$ and $\tau=28$, and the $\mb{Z}_2$ acts freely on $\widehat X\setminus\{0\}$ and preserves the holomorphic volume form of $\widehat X$. Hence $X$ is an isolated Gorenstein singularity, and since the link of $\widehat X$ is simply connected~\cite{Milnor:1968}, $H_1(L_5,\mb{Z})=\mb{Z}_2$, in agreement with $\Gamma^{(1)}=\mb{Z}_2$. As for $X_0$, the invariant ring is generated by the nine monomials of degree two other than $w^2$, i.e.\ the six monomials $x^2,xy,\dots,z^2$ of weight two and $xw$, $yw$ and $zw$ of weight three, so that $X\subset\mb{C}^9$ has codimension six, and it is cut out by 20 equations, which state that the symmetric $4\times4$ matrix of the monomials of degree two has rank one, with $w^2$ replaced by $q_4+\eta$. In particular, $X$ is not a complete intersection, which also follows from $\Gamma^{(1)}\neq0$, since the link of an isolated complete intersection singularity of dimension three is simply connected~\cite{Hamm:1971}.

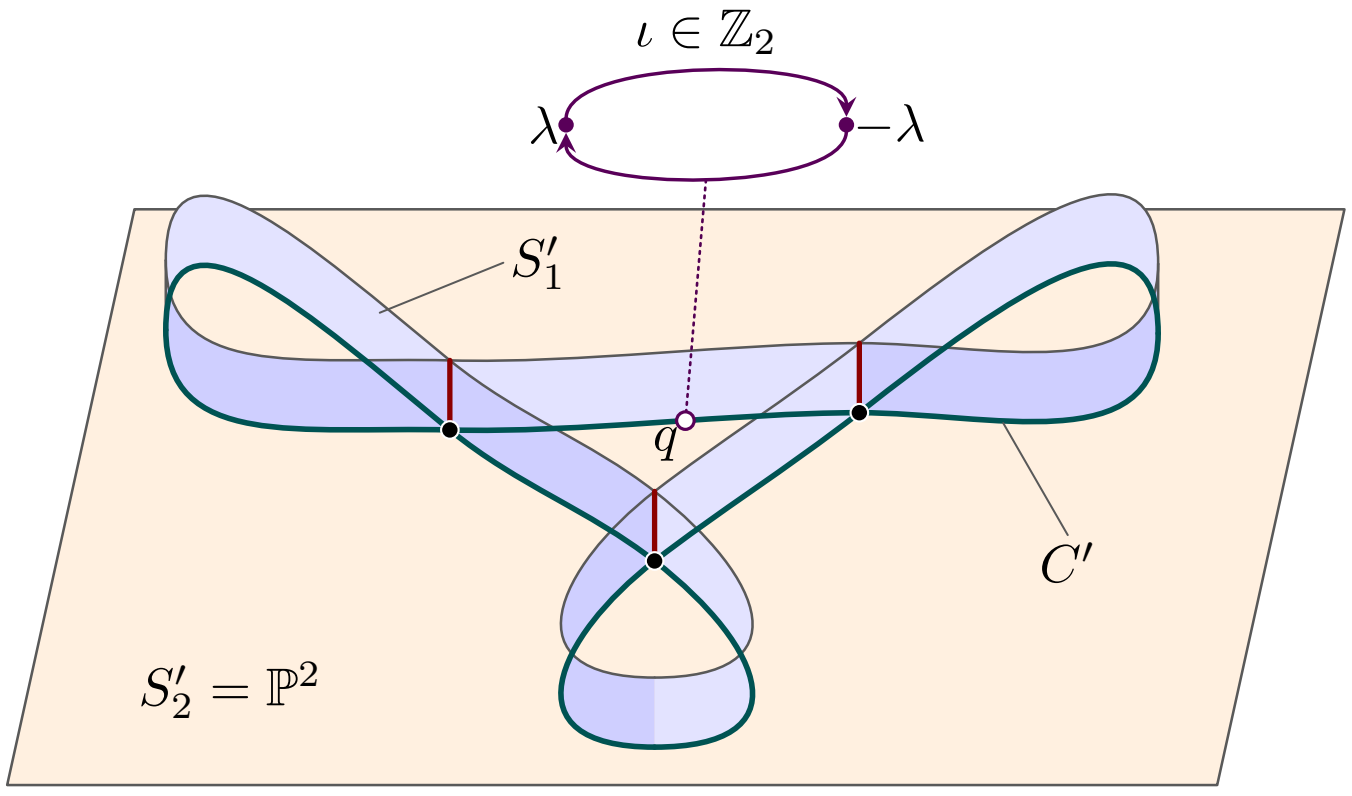
\begin{figure}[htbp]
\centering
\begin{tikzpicture}[x=1.22cm,y=1.14cm,font=\small,line cap=round,line join=round,
    rim/.style={draw=black!65,line width=.48pt},
    glue/.style={draw=teal!65!black,line width=1.05pt},
    double curve/.style={draw=red!55!black,line width=1pt},
    guide/.style={draw=black!65,line width=.38pt},
    far face/.style={fill=blue!11!white},near face/.style={fill=blue!19!white},
    tag/.style={inner sep=1.1pt},
    fiber guide/.style={draw=violet!65!black,densely dotted,line width=.5pt},
    half turn/.style={->,>=stealth,draw=violet!70!black,line width=.65pt,shorten <=1.1pt,shorten >=1.5pt}]
  \begin{scope}
    \draw[rim,fill=orange!12!white]
      (-.16,-.51) -- (6.40,-.51) -- (7.09,2.83) -- (.53,2.83) -- cycle;
    \coordinate (L) at (2.24,1.55);
    \coordinate (R) at (4.46,1.65);
    \coordinate (B) at (3.35,.79);
    \coordinate (Ltip) at (.70,2.13);
    \coordinate (Rtip) at (6.08,2.11);
    \coordinate (Btip) at (3.35,-.29);
    % A schematic of the complex branches of one quartic through three nodes.
    % Extruding each arc gives the two local surface branches at each node.
    \newcommand{\quarticarcs}{%
      \quarticsegment{L}{1.49,2.21}{.70,2.98}{Ltip}{far face}%
      \quarticsegment{Rtip}{6.08,2.94}{5.28,2.34}{R}{far face}%
      \quarticsegment{L}{2.95,1.53}{3.77,1.65}{R}{far face}%
      \quarticsegment{Ltip}{.70,1.43}{1.43,1.57}{L}{near face}%
      \quarticsegment{R}{5.16,1.65}{6.08,1.37}{Rtip}{near face}%
      \quarticsegment{B}{2.99,1.09}{2.62,1.22}{L}{near face}%
      \quarticsegment{R}{4.05,1.31}{3.70,1.08}{B}{far face}%
      \quarticsegment{Btip}{4.15,-.29}{3.96,.28}{B}{far face}%
      \quarticsegment{B}{2.82,.35}{2.54,-.29}{Btip}{near face}}
    \newcommand{\quarticsegment}[5]{%
      \fill[#5] (#1) .. controls (#2) and (#3) .. (#4)
        -- ([yshift=4.6mm]#4) .. controls ([yshift=4.6mm]#3)
        and ([yshift=4.6mm]#2) .. ([yshift=4.6mm]#1) -- cycle;
      \draw[rim] ([yshift=4.6mm]#1) .. controls ([yshift=4.6mm]#2)
        and ([yshift=4.6mm]#3) .. ([yshift=4.6mm]#4);}
    \quarticarcs
    \foreach \a in {Ltip,Rtip}
      \draw[rim] (\a) -- ([yshift=4.6mm]\a);
    \renewcommand{\quarticsegment}[5]{\draw[glue] (#1) .. controls (#2) and (#3) .. (#4);}
    \quarticarcs
    \foreach \a in {L,R,B}{
      \draw[double curve] (\a) -- ([yshift=4.6mm]\a);
      \filldraw[draw=white,line width=.4pt,fill=black] (\a) circle (1.65pt);}
    \draw[guide] (1.86,2.23) -- (2.53,2.52) node[right,tag] {$S'_1$};
    \node[tag] at (1.05,.04) {$S'_2=\mb P^2$};
    \draw[guide] (5.24,1.59) -- (5.59,.94) node[below,tag] {$C'$};
    % A smooth point of C' and a circle in its punctured-cone fiber.
    \path (L) .. controls (2.95,1.53) and (3.77,1.65) ..
      coordinate[pos=.57] (q) (R);
    \draw[fiber guide] (q) -- (3.63,3.02);
    \draw[draw=violet!70!black,fill=white,line width=.6pt] (q) circle (1.65pt);
    \node[below left,tag] at (q) {$q$};
    \begin{scope}[shift={(3.63,3.32)}]
      \coordinate (plus) at (-.76,0);
      \coordinate (minus) at (.76,0);
      \draw[half turn] (plus) .. controls (-.76,.40) and (.76,.40) .. (minus);
      \draw[half turn] (minus) .. controls (.76,-.40) and (-.76,-.40) .. (plus);
      \foreach \lift in {plus,minus}
        \fill[violet!70!black] (\lift) circle (1.45pt);
      \node[left,tag] at (plus) {$\lambda$};
      \node[right,tag] at (minus) {$-\lambda$};
      \node[above,tag] at (0,.37) {$\iota\in\mb Z_2$};
    \end{scope}
  \end{scope}
\end{tikzpicture}
\caption{The non-normal surface $S'_1$ for $Sp(2)_0+2\AS$ meets $S'_2$ along the quartic $C'$, drawn schematically. Each vertical segment is a double curve of $S'_1$ over a node of $C'$. Over the smooth point $q\in C'$, the generator $\iota(x,y,z,w)=(-x,-y,-z,-w)$ acts by a half-turn on the circle drawn in the $\mb C^*$-fiber of $\widehat X_0\setminus\{0\}$.}
\label{f:Sp2-nodes-quotient}
\end{figure}

\paragraph{The origin of the $\mb{Z}_2$.} At the vertex, the coefficient $\frac12$ of $C'$ in $\Delta$ means that the Seifert $\mb{C}^*$-bundle $X_0\setminus\{0\}\to\bar V$ has fibers of multiplicity two over $C'$. Since $C'\in|4\ell|$ is divisible by two, the double cover of $\mb{P}^2$ branched along $C'$ exists,
\be
\label{Sp2-S}
S=\{w^2=q_4(x,y,z)\}\subset\mb{P}(1,1,1,2)\,,\qquad -K_S=\mc{O}_S(1)\,,
\ee
which is a degree-two del Pezzo surface with an $A_1$ point over each node of $C'$. By the Hurwitz formula, $K_S$ pulls back $K_{\mb{P}^2}+\frac12C'=-\ell=-D$, so the cover $\widehat X_0=\{w^2=q_4\}\subset\mb{C}^4$ is the anticanonical cone over $S$ with $\mb{C}^*$-weights $(1,1,1,2)$. The $\mb{Z}_2$ of eq.~\eqref{X-Sp2} is the covering involution $w\mapsto-w$ composed with $-1\in\mb{C}^*$, acting freely on $\widehat X_0\setminus\{0\}$ by unwinding the multiplicity-two fibers over $C'$ (figure~\ref{f:Sp2-nodes-quotient}), and $R(V,\Delta)$ consists of the monomials of even total exponent and their linear combinations, with the inherited weighted grading. In particular $w$ changes sign, while $xw,yw,zw$ give the three invariants of weight three in eq.~\eqref{Sp2-Hilbert}. Since $\eta$ has even degree, the deformation~\eqref{X-Sp2} commutes with this $\mb{Z}_2$.

The quotient is also forced by the 1-form symmetry. In the zero-mass phase, the fibers of $S_1'$ and the three flopped curves have the charges $(S_1'\cdot\gamma,S_2'\cdot\gamma)=(-2,1)$, the strict transforms of the fibers through the six blown-up points of $S_1'$ have zero charges, and a curve $\gamma\subset V$ has the charges $(C'\cdot\gamma,K_V\cdot\gamma)$. Since $(a,b)\mapsto a+2b$ identifies $\mb{Z}^2/\langle(-2,1)\rangle$ with $\mb{Z}$, eq.~\eqref{Gamma} gives
\be
\label{Sp2-Gamma}
\Gamma^{(1)}\cong\mb{Z}\big/\big\langle(C'+2K_V)\cdot\gamma\ :\ \gamma\subset V\big\rangle=\mb{Z}_m\,,
\ee
where $m$ is the divisibility of the integral class $2D=-2K_V-C'$ in $\mathrm{Pic}(V)$. Here $2D=2\ell$, so that $\Gamma^{(1)}=\mb{Z}_2$. Hence, by the argument above, no model of $Sp(2)_0+2\AS$ is a hypersurface or a complete intersection. Moreover, $m$ is even exactly when $C'$ is divisible by two in $\mathrm{Pic}(V)$, i.e.\ when the double cover of $V$ branched along $C'$ exists, which is the origin of the $\mb{Z}_2$ above.

\paragraph{Resolution.} In the chart $z=\lambda$, $(x,y,w)=(\lambda x',\lambda y',\lambda^2w')$ of the weighted blow-up of $\widehat X$, the strict transform is
\be
\label{Sp2-chart}
w'^2=q_4(x',y',1)+\lambda^2\big(x'^6+y'^6+1\big)\,,
\ee
and the $\mb{Z}_2$ acts by $(w',\lambda)\mapsto(-w',-\lambda)$. At the node $x'=y'=0$, $q_4(x',y',1)=x'^2+x'y'+y'^2+\dots$, so that eq.~\eqref{Sp2-chart} is the conifold $w'^2-\lambda^2=x'^2+x'y'+y'^2+\dots$, and $Y$ has a conifold$/\mb{Z}_2$ point over each node of $C'$, as in table~\ref{t:local}. As in section~\ref{sec:E6}, the crepant resolution of $Y$ reproduces the zero-mass phase of eq.~\eqref{T-Sp2}, with $V=\mb{P}^2$ and the surface over $C'$, which is non-normal along the three curves over the nodes.

By contrast, the Hilbert series~\eqref{Sp2-Hilbert} depends only on $T_0$ and does not see the nodes of $C'$: replacing $q_4$ by a smooth quartic gives an isolated quotient $\widehat X_0/\mb{Z}_2$ with the same Hilbert series, whose cover is the rank-one $E_7$ cone ($\mu=27$) and whose resolution contains a ruled surface of genus three rather than rational surfaces.

Note that $(\bar V,C')$ also appears for the rank-three theory \#263, with the coefficient $\frac23$ instead of $\frac12$ (section~\ref{sec:59}). Moreover, eq.~\eqref{Sp2-Gamma} distinguishes the two theta angles of $Sp(2)$. The theory $G_2+2\Fl$, which is also described by $Sp(2)+2\AS$ with the other value of the theta angle~\cite{Hayashi:2018lyv}, has $f=3$ as well, but its zero-mass phase has $\bar V=\mb{F}_0$ with a $(2,3)$-curve $C'$ with two nodes, so that $2D=(2,1)$ is primitive and $\Gamma^{(1)}=0$. In the same way, $Sp(2)_0+1\AS$ has $\bar V=\mb{F}_0$ with $C'\in|(2,2)|$, so that $2D=(2,2)$ and $\Gamma^{(1)}=\mb{Z}_2$, while $Sp(2)_\pi+1\AS$ has $\bar V=\mb{F}_1$ with $C'\in|-K_{\bar V}|$, so that $2D=2e+3f$ is primitive and $\Gamma^{(1)}=0$. Hence, for these theories, the theta angle of $Sp(2)$ is encoded in the parity of the class of $C'$. More generally, eq.~\eqref{Sp2-Gamma} reproduces the 1-form symmetries of all the rank-two theories \#49--\#64 in table~\ref{t:rank2-models}, e.g.\ $\Gamma^{(1)}=\mb{Z}_3$ for $SU(3)_6$, \#49, where $V=\mb{P}^2$ and $2D=3\ell$.

\subsection{A Pfaffian model of codimension three}
\label{sec:214}

The theories \#211--\#218 are the members $\mb{F}_{11}^{(9-m)+1}-\mb{F}_5-\mb{F}_2^1$, $2\le m\le9$, of a series of ref.~\cite{Bhardwaj:2019jtr} in which $S_L$ and $S_R$ are glued along two curves, with the gauge theory descriptions $Sp(3)+\frac12\Lambda^3+\frac{19-2m}{2}\Fl$ and $f=10-m$ (table~\ref{t:rank3-summary}). We construct the class~II model of \#214, i.e.\ of $Sp(3)+\frac12\Lambda^3+\frac92\Fl$ with $f=5$, by a weight-$+1$ deformation of a codimension-three Pfaffian ideal. In contrast to section~\ref{sec:E6}, the special points are not nodes of $C'$ but $A_1$ points of $\bar V$ on the $\frac23$-curve $C'$ of table~\ref{t:constructions}, and they come from the two curves along which $S_L$ and $S_R$ are glued.

At zero mass, the phase has
\be
\label{T-214}
T_0=(8,5,-4,-7,2,0,8,-1,-1,2)
\ee
in the frame $(S_L,S_M,S_R)$, where $S_L=\mb{F}_7$ and $S_M=\mb{F}_1$ are ruled over $C'=S_M\cap S_R$, the $(-1)$-curve of $\mb{F}_1$, and $S_L\cap S_M$ is the curve $e$ of $\mb{F}_7$ and $h+2f$ of $\mb{F}_1$. The surface $S_R$ has $K_{S_R}^2=2$ and $K_{S_R}\cdot C'=C'^2=-1$, and it meets $S_L$ along two fibers $E_1$ and $E_2$ of $\mb{F}_7$, which are disjoint $(-2)$-curves of $S_R$ with $C'\cdot E_i=1$. At the vertex $\varphi=(1,2,3)$ of the zero-mass Coulomb branch, $V=S_R$ survives, while $S_L$ and $S_M$ collapse onto $C'$ and resolve a transverse $A_2$ singularity along it. Hence
\be
\label{214-Delta}
\Delta=\tfrac13(E_1+E_2)+\tfrac23C'\,,\qquad D\cdot E_1=D\cdot E_2=0\,,\qquad D^2=\tfrac23\,,
\ee
so that $E_1$ and $E_2$ are contracted to two $A_1$ points of $\bar V$ on $C'$, which are the special points of table~\ref{t:local}.

\paragraph{The Seifert cone.} With $m_L=\lceil n/3\rceil$ and $m_M=\lceil 2n/3\rceil$, eq.~\eqref{RR} gives $\dim R_n=1,2,6,7,9,17,\dots$ for $n=1,2,\dots$, i.e.\
\be
\label{214-Hilbert}
H_{X_0}(t)=\frac{1+t^2+2t^3+t^4+t^6}{(1-t)(1-t^3)^2}=\frac{1-2t^5-3t^6+3t^8+2t^9-t^{14}}{(1-t)(1-t^2)(1-t^3)^4}\,,
\ee
whose degree is $\frac69=D^2$. Hence $R(V,\Delta)$ is generated by $v$, $A$ and $\Phi_1,\dots,\Phi_4$ of weights one, two and three, with relations of weights $5,5,6,6,6$ and syzygies of weights $8,8,8,9,9$, which is the numerical type of a Gorenstein ring of codimension three, i.e.\ of a Pfaffian~\cite{Buchsbaum:1977}.

Realizing $V$ explicitly as the blow-up of a six-ray toric surface $V_9$ at four points $p_1,\dots,p_4\in C'$ and computing the kernel of eq.~\eqref{Rn} into $\Cox(V_9)$ (using $3D=F-K_V$, where $F$ is the conic-bundle fiber class on $V$ containing $E_1$ and $E_2$ in a reducible fiber), we find that $X_0$ is the $4\times4$ Pfaffian of a skew-symmetric $5\times5$ matrix $N_0$ (writing its upper triangle):
\be
\label{214-N}
X_0=\big\{\Pf_4(N_0)=0\big\}\,,\qquad
N_0=\bp
0&A^2+\frac53Av^2&\Phi_2-\Phi_3+\frac53\Phi_4-\frac53v^3&\Phi_4&\Phi_3\\
&0&\frac34v^3-\frac12\Phi_4&\Phi_2&\Phi_1\\
&&0&v^2&A\\
&&&0&0\\
&&&&0
\ep\,.
\ee
Three of its five Pfaffians are the $2\times2$ minors of $\bp v^2&\Phi_2&\Phi_4\\ A&\Phi_1&\Phi_3\ep$, and the other two are $G(v^2,\Phi_2,\Phi_4)=0$ and $G(A,\Phi_1,\Phi_3)=0$, where
\be
\label{214-G}
G(z_1,z_2,z_3)=A\big(A+\tfrac53v^2\big)z_1+\big(\Phi_3-\Phi_2-\tfrac53\Phi_4+\tfrac53v^3\big)z_2+\big(\tfrac34v^3-\tfrac12\Phi_4\big)z_3\,.
\ee
Their quotient reproduces the Hilbert series~\eqref{214-Hilbert}, certifying that $v$, $A$ and $\Phi_1,\dots,\Phi_4$ generate $R(V,\Delta)$. The singular locus of $X_0$ consists of the $\Phi_1$-axis and the $\Phi_3$-axis (the $\mb{C}^*$-orbits over the two $A_1$ points of $\bar V$), along which $X_0$ has transverse $A_1$ singularities $\{v^2=A\Phi_2\}$ and $\{v^2=A\Phi_4\}$.

\paragraph{The model.} At the points over the two $A_1$ rays, the weighted blow-up of $X$ must have the local model $A_2\times\mb{C}$ of table~\ref{t:local}, which requires terms of weight $+1$ that do not vanish on these rays. Replacing the entry $v^2$ of $N_0$ by $v^2+\Phi_1+\Phi_3$ gives the five Pfaffian equations
\be
\label{X214}
\ba
&\Phi_1\big(v^2+\Phi_1+\Phi_3\big)=A\Phi_2\,,\qquad \Phi_3\big(v^2+\Phi_1+\Phi_3\big)=A\Phi_4\,,\qquad \Phi_1\Phi_4=\Phi_2\Phi_3\,,\\
&G\big(v^2+\Phi_1+\Phi_3,\,\Phi_2,\,\Phi_4\big)=0\,,\qquad G\big(A,\,\Phi_1,\,\Phi_3\big)=0\,,
\ea
\ee
with $G$ of eq.~\eqref{214-G}. Hence $X$ remains Gorenstein of codimension three with weighted tangent cone $X_0$, is not a complete intersection (since its quadratic parts are linearly independent), and has an isolated singular point at the origin by the Jacobian criterion.

In the chart $\Phi_1=\lambda^3$ of the weighted blow-up, with $(v,A,\Phi_i)=(\lambda v',\lambda^2A',\lambda^3\Phi_i')$ for $i=2,3,4$, the first equation of eq.~\eqref{X214} becomes $\lambda(1+\Phi_3')=A'\Phi_2'-v'^2$, while the third and fifth eliminate $\Phi_4'$ and $\Phi_3'$ at the point over the $\Phi_1$-axis. Thus $Y$ has local coordinates $(v',A',\Phi_2')$ with $\mb{Z}_3$-weights $(-1,-2,0)$, giving the local model $A_2\times\mb{C}$ in which $\bar V=\{\lambda=0\}$ is $\{v'^2=A'\Phi_2'\}$, and similarly over the $\Phi_3$-axis. Its toric crepant resolution inserts $S_M$ glued to $V$ along $C'$ and $S_L$ glued to $V$ along the two fibers $E_1$ and $E_2$, reproducing the phase~\eqref{T-214} by proposition~\ref{prop:deformation}. Since $S_L\cap S_R=E_1\sqcup E_2$ has two components, $X$ is not toric, and the curves on $V$ generate the full charge lattice $\mb{Z}^3$, giving $\Gamma^{(1)}=0$ (section~\ref{sec:oneform}).

\subsection{A Gorenstein model of codimension four}
\label{sec:59}

The theories \#263 and \#264 are the descendants $\mb{F}_{12}^{2-m}-\mb{F}_4-\mb{F}_0^{2+2}$, $m=1,2$, of the KK theory $\mk{so}(8)^{(3)}$ on a $-1$ curve, with three L--R curves and $f=4-m$ (table~\ref{t:rank3-summary}). Both models belong to class~II (table~\ref{t:constructions}). We first consider \#264, with $m=2$ and $f=2$, whose model is not a complete intersection.

At the vertex $\varphi=(1,2,3)$ of the zero-mass Coulomb branch, the surviving surface is $V=\mb{F}_2$. The surface with $\varphi_j=1$ meets $V$ along the $(-2)$-curve $e_0$, and the surface with $\varphi_j=2$ meets $V$ along a curve $C'\in|2e_0+5f|$, which has arithmetic genus two, two nodes, and meets $e_0$ once. Hence
\be
\label{59-Delta}
\Delta=\tfrac13e_0+\tfrac23C'\,,\qquad D=-K_V-\Delta=\tfrac13e_0+\tfrac23f\,.
\ee
Since $D\cdot e_0=0$, the curve $e_0$ is contracted: $\bar V=\mb{P}(1,1,2)$, with an $A_1$ point at the image of $e_0$, $C'$ becomes a quintic $\{\Phi(a,b,d)=0\}$ through the $A_1$ point, where $(a,b,d)$ have weights $(1,1,2)$, and $D=\frac23\mc{O}(1)$. Computing the ring $\bigoplus_nH^0(V,\lfloor nD\rfloor)$ in the Cox ring of $\mb{F}_2$, we find that the Seifert cone is the $\mb{Z}_2$-quotient
\be
\label{59-X0-cover}
X_0=\big\{c^3+\Phi(a,b,d)=0\big\}\big/\mb{Z}_2\,,\qquad (a,b,c,d)\mapsto(-a,-b,-c,d)\,,
\ee
with weights $(\frac32,\frac32,\frac52,3)$, where $\Phi=\Phi_5(a,b)+d\,\Phi_3(a,b)+d^2\,\Phi_1(a,b)$ is odd in $(a,b)$. In terms of the invariants
\be
\label{59-Z}
(Z_1,\dots,Z_7)=(a^2,\,ab,\,b^2,\,d,\,ac,\,bc,\,c^2)
\ee
of weights $(3,3,3,3,4,4,5)$, $X_0\subset\mb{C}^7$ is cut out by the six $2\times2$ minors of the symmetric matrix
\be
\label{59-matrix}
\bp Z_1&Z_2&Z_5\\Z_2&Z_3&Z_6\\Z_5&Z_6&Z_7\ep
\ee
and by the three equations $aF$, $bF$ and $cF$, with $F=c^3+\Phi$, written in terms of the $Z_i$. In total, $X_0$ has codimension four and is cut out by nine equations. It is Gorenstein with $a$-invariant $-1$ and Hilbert series
\be
\label{59-Hilbert}
H_{X_0}(t)=1+4t^3+2t^4+t^5+9t^6+\dots=\frac{1+t^3+2t^4+t^5+t^8}{(1-t^3)^3}\,,
\ee
with Betti numbers $1,9,16,9,1$~\cite{Brown:2012}; eq.~\eqref{RR} with $m_{e_0}=\lceil n/3\rceil$ and $m_{C'}=\lceil 2n/3\rceil$ reproduces eq.~\eqref{59-Hilbert} of degree $D^2=\frac6{27}$. The singular locus of $X_0$ consists of three rays: the $d$-axis over the $A_1$ point of $\bar V$ (fixed by $\mb{Z}_2$, with a transverse $A_1$ singularity) and the two rays over the nodes of $C'$ (with transverse $A_2$ singularities).

\paragraph{A deformation that does not lift to the cover.} Every $\mb{Z}_2$-equivariant deformation of the cover keeps the $d$-axis in the fixed locus of $\mb{Z}_2$, so removing the $A_1$ ray requires a deformation of $X_0$ that does not lift to the cover. Taking $\Phi=b(d-b^2)^2+a^2(a-b)^2(a+2b)$ with nodes at $(a{:}b{:}d)=(0{:}1{:}1)$ and $(1{:}1{:}1)$, we compute the negative-weight deformations~\cite{Pinkham:1974} of $X_0$ with the package of ref.~\cite{Ilten:2012}: $T^1_{-2}$ contains a unique non-equivariant direction $\Psi$, which spans an unobstructed flat line $t_\Psi=\lambda$ (with $\lambda$ of weight two) in the versal deformation base.

\paragraph{The model.} Substituting the weight-three coordinate $Z_4$ for $\lambda$ in the flat family over $t_\Psi=\lambda$ gives a weight-$+1$ deformation of $X_0$ (appendix~\ref{app:negative}), cut out over $\mb{Q}$ by
\be
\label{X59m2}
\ba
&Z_2^2-Z_1Z_3+Z_4Z_6\,,\qquad Z_3Z_5-Z_2Z_6+Z_1Z_4^2\,,\qquad Z_2Z_5-Z_1Z_6+Z_4Z_7+3Z_2Z_4^2\,,\\
&Z_6^2-Z_3Z_7+Z_4(Z_1Z_2-3Z_2Z_3)\,,\qquad Z_5Z_6-Z_2Z_7+Z_4(Z_1^2-3Z_1Z_3)+3Z_4^2Z_6\,,\\
&Z_5^2-Z_1Z_7-Z_4\big(2Z_1Z_3+Z_3^2-2Z_3Z_4+Z_4^2\big)+6Z_4^2Z_5\,,\\
&Z_1^2Z_2-3Z_1Z_2Z_3+2Z_1Z_3^2+Z_3(Z_3-Z_4)^2+Z_6Z_7+Z_4(Z_1Z_5-3Z_2Z_6)+6Z_1Z_4^3\,,\\
&Z_1^3-3Z_1^2Z_3+2Z_1Z_2Z_3+Z_2(Z_3-Z_4)^2+Z_5Z_7+3Z_4^2Z_7+9Z_2Z_4^3\,,\\
&Z_1^2Z_5-3Z_1Z_2Z_6+2Z_1Z_3Z_6+(Z_3-Z_4)^2Z_6+Z_7^2+6Z_1^2Z_4^2-9Z_2^2Z_4^2\,.
\ea
\ee
Dropping the deformation terms with an explicit factor $Z_4$ (outside $(Z_3-Z_4)^2$ in $\Phi$) recovers the six minors of eq.~\eqref{59-matrix} and $bF,aF,cF$ of $X_0$. One checks directly that $X_0$ is the weighted tangent cone of $X$, that $X$ has an isolated singularity at the origin, and that in the weighted blow-up chart $Z_4=1$ the strict transform is smooth over the $A_1$ ray (giving the local model $A_2\times\mb{C}$) and has ordinary double points over the two nodes of $C'$ (giving conifold$/\mb{Z}_3$ points, as for type~B), reproducing the zero-mass phase by proposition~\ref{prop:deformation}.

\paragraph{The theory \#263.} For \#263, i.e.\ $m=1$, $\mb{F}_2$ is replaced by its blow-up at a point of $C'$, and the strict transform of the fiber through this point and $e_0$ form a $D$-trivial chain of self-intersections $(-1,-2)$. In the zero-mass phase, both curves of the chain are flopped, since the chambers in which they have positive volume are empty (appendix~\ref{app:summary}), so that $V=\bar V=\mb{P}^2$, $C'$ is a quartic with three nodes, the third at the image of the chain, and $D=-K_{\bar V}-\frac23C'=\frac13\ell$. Hence $X_0=\{w^3=q_4(x,y,z)\}$ with weights $(3,3,3,4)$, and the type~B triple cover of section~\ref{sec:typeI} with a cubic $b$ gives the hypersurface
\be
\label{X59m1}
w^3+(x^3+y^3+z^3)\,w+x^2y^2+y^2z^2+z^2x^2+xyz(x+y+z)=0\,,
\ee
with $\mu=57$, $\tau=47$ and 3 integer spectral numbers, in agreement with $f=3$. The quartic is that of eq.~\eqref{Sp2-q4}, so that \#263 and $Sp(2)_0+2\AS$ (\#64) have the same pair $(\bar V,C')$, with the coefficients $\frac23$ and $\frac12$ of $C'$, respectively.

\subsection{The rank-three trinion \texorpdfstring{$T_4$}{T4}}
\label{sec:169}

The rank-three trinion $T_4$~\cite{Eckhard:2020jyr} is theory \#169, with $f=9$, UV flavor symmetry algebra $\mk{g}_F=\mk{su}(4)^{\oplus3}$ and IR gauge theory description $[4]-SU(3)_0-SU(2)-[2]$ (table~\ref{t:rank3-summary}). Up to permuting the three compact divisors, it has a single chamber at zero mass, 169a, given in the notation of eqs.~\eqref{T-vector} and~\eqref{surface-notation} by the triangle
\be
\label{169-phase}
S_1=\mb{F}_1[f^3,e^2]_2\,,\quad S_2=\mb{P}^2[\ell,\ell^4]\,,\quad S_3=\mb{P}^2[\ell,\ell]\,,\qquad T=(1,1,1,-3,1,-3,5,1,-3,9)\,.
\ee
In the $(x,y)=(\varphi_1/\varphi_2,\varphi_3/\varphi_2)$-plane, the closed chamber is the triangle cut out by $x\geq1$, $y\le1$ and $3y\geq x+1$, with vertices $(2,1)$, $(1,\frac23)$ and $(1,1)$. At the single-surface vertex $(2,1)$, $V=S_1$ survives while $S_2\cup S_3$ collapses to a point, violating the toric condition~(Q2) because of the four $(-1)$-curves on $S_2$, so that \#169 has no quasi-homogeneous model of class~I. Since $(1,1)$ is itself a vertex of the chamber, we use the diagonal ray $a=(1,1,1)$ to construct $X$ as a class~III deformed tangent cone (section~\ref{sec:tangent}).

\paragraph{The anticanonical model of $E$.} Let $E=S_1+S_2+S_3$. From $T$, eq.~\eqref{E3} gives $E^3=3$, together with $(-E|_{S_i})^2=E^2S_i=1$, $-E\cdot C_{ij}=1$ and $S_1S_2S_3=1$. In the numbering of section~\ref{sec:conventions}, the gluing curves are $C_{12}=f-x_1-x_2-x_3$ and $C_{13}=e-x_4-x_5$ on $S_1$, $C_{12}=\ell$ and $C_{23}=\ell-x_1-x_2-x_3-x_4$ on $S_2$, and two lines $C_{13},C_{23}\in|\ell|$ on $S_3$. At $\varphi=(1,1,1)$, eq.~\eqref{J-restricted} reads
\be
\label{169-E}
-E|_{S_1}=e+2f-x_6-x_7\,,\qquad -E|_{S_2}=\ell\,,\qquad -E|_{S_3}=\ell\,.
\ee
On $S_1$, $|-E|_{S_1}|$ contracts eight disjoint $(-1)$-curves onto smooth points of a plane $P_1\cong\mb{P}^2$ (four meeting $C_{12}$ once and four meeting $C_{13}$ once); likewise, $|-E|_{S_2}|$ contracts the four $(-1)$-curves $x_1,\dots,x_4$ meeting $C_{23}$ onto $P_2\cong\mb{P}^2$, while $|-E|_{S_3}|$ maps $S_3$ isomorphically onto $P_3\cong\mb{P}^2$. Setting $P_1=\{x=0\}$, $P_2=\{y=0\}$ and $P_3=\{z=0\}$ in $\mb{P}^3$ with coordinates $(x{:}y{:}z{:}w)$, the anticanonical model of $E$ is the reducible cubic
\be
\label{169-Eprime}
E'=\{xyz=0\}\subset\mb{P}^3\,,
\ee
whose three double lines $L_{ij}=P_i\cap P_j$ meet at $p=(0{:}0{:}0{:}1)$. By proposition~\ref{prop:tangent}, $X$ has multiplicity three and embedding dimension four, and $Y=\Bl_0X$ must have twelve ordinary double points along the double locus of $E'$, four on each $L_{ij}$.

\paragraph{The deformed tangent cone and its blow-up.} Deforming the affine cone $\{xyz=0\}\subset\mb{C}^4$ in normal form by a general homogeneous quartic $g_4(x,y,z,w)$ gives the hypersurface of eq.~\eqref{intro-169},
\be
\label{169-X}
X=\big\{xyz+g_4(x,y,z,w)=0\big\}\subset\mb{C}^4\,.
\ee
For general $g_4$, $g_4(p)\neq0$, and $g_4|_{L_{ij}}$ vanishes at four simple zeros $Z_{ij}\subset L_{ij}\setminus\{p\}$. In the $z$-chart $(x,y,z,w)=(ru,rv,r,rs)$ of $Y=\Bl_0X$, where $E'=\{r=0\}$, the strict transform of $X$ is
\be
\label{169-chart}
uv+r\,g_4(u,v,1,s)=0\,,
\ee
which has the local form~\eqref{local-model} with $m=0$ and ordinary double points $uv+rt=0$ (with $t=g_4(u,v,1,s)$) at the four zeros $Z_{12}\subset L_{12}$, and by symmetry at $Z_{13}\subset L_{13}$ and $Z_{23}\subset L_{23}$, while $Y$ is smooth at $p$ since $g_4(p)\neq0$. Hence $X$ has an isolated singularity at the origin with $\mu=33$ and $\tau=30$ (not quasi-homogeneous since $\tau<\mu$, section~\ref{sec:milnor}), and eq.~\eqref{dH-CI} gives $d_H=(\mu+f)/2=21$. This matches the star-shaped 3d $\mc{N}=4$ unitary magnetic quiver of $T_4$~\cite{Benini:2009gi,Eckhard:2020jyr}.

\begin{figure}[t]
\centering
\begin{tikzpicture}[x=1.09cm,y=1.04cm,font=\small,line cap=round,line join=round,
  plane edge/.style={draw=black!47,line width=.45pt},
  double line/.style={draw=black!83,line width=.72pt},
  first exceptional/.style={draw=teal!65!black,line width=1.2pt},
  second exceptional/.style={draw=orange!63!black,line width=1.2pt}]
  % Each shared ray represents one double line. The strokes extend into the
  % component containing the exceptional curve of the surface point blow-up.
  \foreach \stage/\offset in {0/0,1/4.32,2/8.64}{
    \begin{scope}[shift={(\offset,0)}]
      \draw[plane edge,fill=teal!10]   (0,0)--(0,1.44)--(-1.28,.78)--(-1.28,-.66)--cycle;
      \draw[plane edge,fill=orange!12] (0,0)--(1.28,-.66)--(1.28,.78)--(0,1.44)--cycle;
      \draw[plane edge,fill=black!5]   (0,0)--(-1.28,-.66)--(0,-1.32)--(1.28,-.66)--cycle;
      \draw[double line] (0,1.44)--(0,0)--(-1.28,-.66);
      \draw[double line] (0,0)--(1.28,-.66);
      \foreach \a in {.22,.42,.62,.82}{
        \ifnum\stage=0
          \fill (0,{1.44*\a}) circle[radius=1.55pt];
          \fill ({-1.28*\a},{-.66*\a}) circle[radius=1.55pt];
        \else
          \draw[first exceptional] (0,{1.44*\a}) to[bend right=15] ++(-.25,.03);
          \draw[first exceptional] ({-1.28*\a},{-.66*\a}) to[bend right=15] ++(-.08,.22);
        \fi
        \ifnum\stage<2
          \fill ({1.28*\a},{-.66*\a}) circle[radius=1.55pt];
        \else
          \draw[second exceptional] ({1.28*\a},{-.66*\a}) to[bend left=15] ++(.08,.22);
        \fi
      }
      \draw[double line,fill=white] (0,0) circle[radius=1.6pt];
      \node at (-.82,.40) {$\ifnum\stage=0 P_1\else S_1\fi$};
      \node at ( .82,.40) {$\ifnum\stage=0 P_2\else\ifnum\stage=1 \widetilde P_2\else S_2\fi\fi$};
      \node at (0,-.85) {$\ifnum\stage<2 P_3\else S_3\fi$};
      \ifnum\stage=0
        \node[font=\footnotesize,anchor=south west,inner sep=1pt] at (.03,1.42) {$L_{12}$};
        \node[font=\footnotesize,anchor=east,inner sep=2pt] at (-1.28,-.66) {$L_{13}$};
        \node[font=\footnotesize,anchor=west,inner sep=2pt] at (1.28,-.66) {$L_{23}$};
        \node[font=\footnotesize,anchor=north,inner sep=1.5pt] at (0,-.065) {$p$};
      \fi
    \end{scope}
  }
  \draw[->,>=stealth,line width=.65pt] (1.53,.18)--(2.78,.18);
  \draw[->,>=stealth,line width=.65pt] (5.85,.18)--(7.10,.18);
  \node at (0,-1.69) {$Y=\Bl_0X$};
  \node at (4.32,-1.69) {Blow up $P_1$};
  \node at (8.64,-1.69) {Blow up $\widetilde P_2$};
\end{tikzpicture}
\caption{Ordered small resolutions of $Y=\Bl_0X$ producing chamber 169a of the $T_4$ theory. Each black dot is one of the twelve ordinary double points on the double lines $L_{ij}$, and the open circle is the triple point $p$. In the middle and right panels, each short stroke represents an exceptional $(-1)$-curve on the surface that contains it: eight on $S_1$ over $Z_{12}\cup Z_{13}$, and four on $S_2$ over $Z_{23}$.}
\label{f:169-small-resolutions}
\label{fig:169-small-resolutions}
\end{figure}
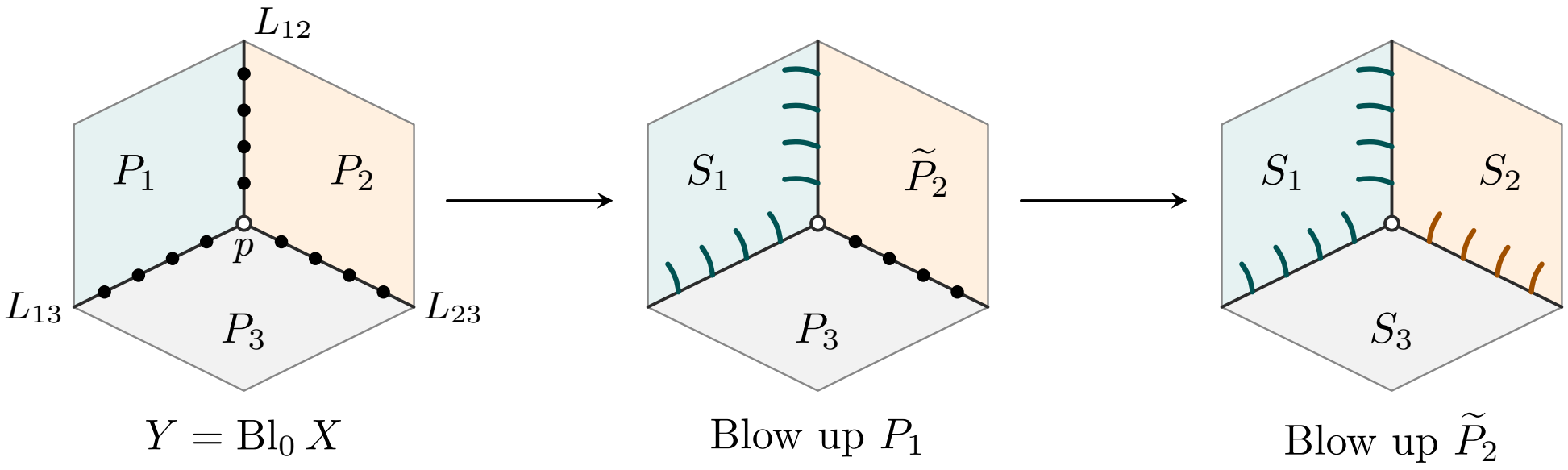

\paragraph{Small resolutions and chamber 169a.} For any projective small resolution $\tX\to Y$ with $\pi$-ample class $J=-\sum_{i=1}^3\varphi_iS_i$, an exceptional $\mb{P}^1$ curve $\Gamma\subset S_i$ over a node on $L_{ij}$ satisfies $J\cdot\Gamma=\varphi_i-\varphi_j>0$. Thus $\varphi_1,\varphi_2,\varphi_3$ are pairwise distinct (ruling out a cyclic resolution with four curves on each surface): for $\varphi_1>\varphi_2>\varphi_3$, blowing up the Weil divisor $P_1$ in $Y$ and then the strict transform $\widetilde P_2$ of $P_2$ (figure~\ref{f:169-small-resolutions}) resolves the eight nodes of $Z_{12}\cup Z_{13}$ into $S_1$ and the four of $Z_{23}$ into $S_2$, giving
\be
\label{169-surfaces}
S_1=\Bl_{Z_{12}\cup Z_{13}}P_1\cong\mb{F}_1[f^3,e^2]_2\,,\qquad S_2=\Bl_{Z_{23}}P_2=\mb{P}^2[\ell,\ell^4]\,,\qquad S_3=P_3=\mb{P}^2[\ell,\ell]\,,
\ee
with $(S_1^3,S_2^3,S_3^3)=(1,5,9)$ and $(C_{12}^2)_{S_1}=(C_{13}^2)_{S_1}=(C_{23}^2)_{S_2}=-3$, recovering chamber~169a and eq.~\eqref{169-phase}.

\section{The 5d SCFTs of rank two and three}
\label{sec:theories}
\label{sec:chambers}

In this section, we describe the input of the algorithm, i.e.\ the phases at zero mass of the known 5d SCFTs of rank two and three, and we number the theories. We take the list of ref.~\cite{Bhardwaj:2019jtr}, which describes the 5d SCFTs of rank at most three that descend from 5d KK theories by integrating out matter in terms of shrinkable geometries~\cite{Jefferson:2018irk,Bhardwaj:2018yhy,Bhardwaj:2018vuu,Bhardwaj:2019fzv}, and we refer to that reference for the gluing rules, the KK parents and the gauge theory descriptions. Here we only describe what we add: a cross-check of the known configurations by enumerating rational marked phases whose surfaces are smooth and glued along single curves (section~\ref{sec:enumeration}), and the phases at zero mass of the geometries of ref.~\cite{Bhardwaj:2019jtr}, including those with non-normal or multiply glued surfaces, together with the numbering of all theories (section~\ref{sec:comparison}). Completeness is understood in the scope of the cited classification by KK descendants, not as a classification of all canonical threefold singularities.

\subsection{Phases with smooth surfaces glued along single curves}
\label{sec:enumeration}
\label{sec:class-rank2}

We organize the rational marked configurations used in the known list by the following conditions:
\begin{itemize}
\item[(A0)] the exceptional surfaces and their nonempty gluing curves are rational;
\item[(A1)] the exceptional divisors $S_1,\dots,S_r$ are smooth;
\item[(A2)] they meet with simple normal crossings, and any two of them meet in a single smooth curve or not at all;
\item[(A3)] $J=-\sum_i\varphi_iS_i$ is $\pi$-ample for some $\varphi_1,\dots,\varphi_r>0$.
\end{itemize}
Let us clarify which of (A0)--(A3) are needed beyond the enumeration of this subsection:
\begin{itemize}
\item Condition (A0), understood on normalizations when a surface or a gluing curve is singular, is required for all geometric 5d SCFT phases (classes~I, II and~III). Rationality must be imposed, not deduced from positivity: a ruled surface over a positive-genus curve can have big anticanonical divisor and appear in the crepant resolution of an isolated canonical singularity with 3-cycles on $E$ (section~\ref{sec:E6}).
\item Condition (A3) is slightly stronger than the zero-mass phase condition of section~\ref{sec:dictionary}, which only requires $J$ to be $\pi$-nef with $\vol(S_i)>0$ on a non-empty open cone: (A3) excludes curves $\Gamma\subset E$ with $S_i\cdot\Gamma=0$ for all $i$, which have zero volume on the whole chamber, such as the curves $f-E_p$ and $f-E_q$ of section~\ref{sec:phases}.
\item Only the class~I models require the full (A0)--(A3): by proposition~\ref{prop:qh} and table~\ref{t:patterns}, conditions (Q1)--(Q3) produce smooth rational surfaces meeting with simple normal crossings along at most one smooth rational curve per pair, with no $J$-trivial curves. By contrast, the algorithm of section~\ref{sec:algorithm} does not require (A1) or (A2), and the class~II examples can violate both: a collapsed surface can be non-normal along double curves, violating (A1), with nodal or higher-multiplicity gluing curves, violating (A2) (and relaxing (A3) to $\pi$-nefness when zero-volume curves appear), or two smooth surfaces can meet along several curves, also violating (A2) (sections~\ref{sec:phases} and~\ref{sec:nc-special}). Class~II only requires (A0) on normalizations, the $\pi$-nef phase condition, and a usable single-surface vertex whose surviving surface $V$ is normal. All class~III theories also admit a chamber satisfying (A0)--(A3), although for \#166 we flop across a wall violating (A2) to make $-E$ nef (section~\ref{sec:special}).
\end{itemize}
A flop class of resolutions satisfying (A0)--(A3) defines an enumerated theory, and we label the chambers of the theory \#$N$ by $N$a, $N$b, \dots

Under (A0)--(A3), since $X$ is rational and $E$ has simple normal crossings, $H^q(E,\mc{O}_E)=0$ for $q>0$, and the spectral sequence of the covering of $E$ by its components together with (A0) shows that the dual complex of $E$, with a vertex for each $S_i$, an edge for each $C_{ij}$ and a triangle for each triple point, is acyclic. Hence the Calabi-Yau condition reads $(C_{ij}^2)_{S_i}+(C_{ij}^2)_{S_j}=-2$~\cite{Jefferson:2018irk,Bhardwaj:2019jtr}, and for $r=3$, $E$ is either a chain $S_1\cup S_2\cup S_3$ with $S_1\cap S_3=\emptyset$, or a triangle with a single triple point. The flavor rank and $E^3$ of eq.~\eqref{E3} are
\be
\label{invariants}
f=\sum_i\rho(S_i)-\#\{C_{ij}\}-r\,,\qquad E^3=\sum_iK_{S_i}^2-6\,\#\{C_{ij}\}+6\,\#\{\text{triple points}\}\,,
\ee
where $\rho(S_i)=10-K_{S_i}^2$ is the Picard number of $S_i$. The formula for $f$ uses the surjectivity of the degree-difference map $\bigoplus_iH^2(S_i,\mb Q)\to\bigoplus_{i<j}H^2(C_{ij},\mb Q)$ in these chain and triangle configurations.

To cross-check the known list, we enumerate blow-ups of the marked rational models appearing in its geometries, such as $\mb{P}^2[\ell]$, $\mb{P}^2[2\ell]$, $\mb{P}^2[\ell,\ell]$, $\mb{F}_n[e]$, $\mb{F}_n[e,f]$ or $\mb{F}_n[h,e]$, at points of the marked curves and at general points. On each surface, the ampleness of $-K_{S_i}-\sum_j(\varphi_j/\varphi_i)C_{ij}$ gives the recorded open polyhedral cone of ratios $\varphi_j/\varphi_i$, which we compute exactly by the Nakai-Moishezon criterion on the gluing curves, the $(-1)$-curves and finitely many further classes bounded by the Hodge index theorem. We retain the configurations whose chamber, the intersection of these cones, is non-empty and compare them with the geometric realizations in the reference. Numerical gluing and positivity alone do not construct a Calabi-Yau neighborhood or prove the existence of its contraction. On every facet of a chamber, we determine the curves that shrink, classify the facet as a flop wall, a boundary wall or a wall that leads outside (A2), and match every flop wall with the neighboring chamber, in which $T$ has changed as in eq.~\eqref{flop}. The connected components of the recorded flop graph organize their phases. This is a check of the known list, not a completeness proof for arbitrary surface configurations.

\paragraph{Rank two.} For $r=2$, $E=S_1\cup_CS_2$, and a chamber is an interval of $s=\varphi_1/\varphi_2$. The enumeration gives 71 chambers in 48 flop classes, which reproduce the rank-two geometries of refs.~\cite{Jefferson:2018irk,Bhardwaj:2019jtr} that have a phase satisfying (A0)--(A3). We number them \#1--\#48 by increasing flavor rank $f=\rho(S_1)+\rho(S_2)-3$. Every wall between two chambers lies at $s=1$, where $k$ disjoint $(-1)$-curves that meet $C$ once flop together and $T\mapsto T\pm k(-1,1,-1,1)$. At the other ends of the chambers, $\mb{P}^2$ shrinks to a point, a surface collapses onto the base of a ruling of which $C$ is a section, a bisection or a trisection, i.e.\ an $SU(3)$, $Sp(2)$ or $G_2$ Weyl wall, or, for one theory, a $(-1)$-curve that meets $C$ twice shrinks, beyond which a surface is non-normal. For the chambers with a ruling, matching the triple intersection numbers with the cubic prepotential~\cite{Intriligator:1997pq} gives the gauge theory descriptions of ref.~\cite{Jefferson:2018irk}: $SU(3)_k+N_f\Fl$ with $N_f+2|k|\le10$ and $N_f\le9$ (35 theories, of which those with $N_f+2|k|=10$ are $Sp(2)+N_f\Fl$), pure $SU(3)_7\cong G_2$, pure $Sp(2)_0$, and 11 theories outside these simple-group families. Seven of the latter have $SU(2)\times SU(2)$ quiver descriptions, listed in table~\ref{t:rank2-summary}~\cite[eqs.~(7)--(9)]{Apruzzi:2019vpe}\cite[section~5.6 and tables~10, 21]{VanBeest:2020kxw}. For \#3, $SU(2)$ gauges the enhanced instanton symmetry of the rank-one $E_1$ SCFT~\cite[table~4(c)]{Jefferson:2018irk}. Ten of the theories are toric, and they correspond to the ten lattice polygons with two interior points and primitive edges~\cite{Saxena:2020ltf} (table~\ref{t:toric2}).

\paragraph{Rank three.} For $r=3$, the minimal marked models also include $\mb{P}^2[3\ell]$, $\mb{F}_n[e,h+f]$, $\mb{F}_0[f,e+kf]$, $\mb{F}_n[f,f]$ and $\mb{F}_n[f,e]^{+1}$. A gluing curve with $C^2=-n$ on one side forces $\varphi_j/\varphi_i<n+2$, and the marked search is performed in the boxes $\varphi_j/\varphi_i\in(\frac13,3)$ for chains and $(\frac1{14},14)$ for triangles. For one candidate, $\mb{F}_0$ blown up at eight points of a fiber and at four points of a curve of class $e+3f$, the exact computation does not finish, and we exclude it by hand: its neighbor along the fiber would need $J^2>0$ with a gluing curve of self-intersection $6$, which is impossible for $K^2\le9$. The output consists of 508 chambers, 183 chains and 325 triangles, in 181 flop classes, which we number \#1--\#181 by increasing flavor rank. All flop walls have a verified neighboring chamber, and 22 walls lead to phases in which two surfaces meet along two curves. We do not continue past them, but such phases appear among the geometries of ref.~\cite{Bhardwaj:2019jtr}, and we use one for \#166 in section~\ref{sec:special}. As checks, the same programs return the 71 chambers of rank two; the 17 lattice polygons with three interior points and primitive edges have 48 fine triangulations that satisfy (A0)--(A3), and all of them are among our chambers, in 17 theories; and the equations of section~\ref{sec:algorithm} reproduce the chambers through the singularities of the blow-up of $X$. All chambers, with their surfaces, triple intersection numbers and vertices or ranges of $s$, are given in the ancillary files \texttt{rank2\_chambers.m2} and \texttt{rank3\_chambers.m2} (appendix~\ref{app:files}).

\subsection{Comparison with the known classification}
\label{sec:comparison}

For every geometry of ref.~\cite{Bhardwaj:2019jtr}, we write the Picard lattices of the surfaces, with the blow-up points on the prescribed curves, the gluing curves, including multiple ones, and the irreducible curves that we track: the exceptional curves, the members of the pencils through the blow-up points and the sections $h+cf$ through $n+1+2c$ points. The resulting triple intersection numbers reproduce the prepotentials of ref.~\cite{Bhardwaj:2019jtr} in all cases. At a point with all masses zero, we flop the tracked curves of negative volume until all of them have positive volume. The flopped curves are the $(-1)$-curves that meet one gluing curve once or two different surfaces, and the $(-1,-1)$-gluing curves that meet the third surface once; a $(-1)$-curve that meets a gluing curve twice would make a surface non-normal, and we record it instead of flopping it. A theory of ref.~\cite{Bhardwaj:2019jtr} is matched numerically with an entry of section~\ref{sec:enumeration} if, for every chamber of the latter, these flops at a point of that chamber end in a phase that satisfies (A1) and (A2) with the same triple intersection numbers, up to relabeling. The candidates follow from a prepotential test: the difference of the two $T$-vectors must be an integer combination of $v\otimes v\otimes v$ for the flop charges $v$ above. For the other theories, no phase that satisfies (A1) and (A2) is found on a logarithmic grid of 1\,296 points with $\varphi_L/\varphi_M,\varphi_R/\varphi_M\in[\frac18,8]$, and the prepotential test finds none of the enumerated theories, even with curves that meet a gluing curve twice as flop charges; we find their phases at zero mass, with non-normal or multiply glued surfaces violating (A1) or (A2), as in section~\ref{sec:phases}. Marked gluing data and the known geometric realizations are also needed for identification. This is a computer search rather than a proof: only the listed curves are tracked, non-normal phases are not continued, and the four rank-three series with a self-glued surface are only checked by the prepotential test.

\paragraph{Rank two.} 48 of the 68 rank-two theories of ref.~\cite{Bhardwaj:2019jtr} have a phase satisfying (A0)--(A3) and are identified with \#1--\#48 (43 of class~I and 5 of class~III). The phases at zero mass of the other 20 violate (A1) and (A2), containing a non-normal surface or a surface glued to itself, and we number them \#49--\#68 (table~\ref{t:rank2-summary}): the rank-two $E_n$ theories of eq.~(3.68) of ref.~\cite{Bhardwaj:2019jtr} with $n=0,\dots,8$ are \#49--\#57, $G_2+N_f\Fl$ of eq.~(3.85) with $N_f=1,\dots,5$ are \#58--\#62, $Sp(2)_0+1\AS$ of eq.~(3.72) and $Sp(2)_0+2\AS$ of eq.~(3.87) are \#63 and \#64, which together give all 16 rank-two models of class~II; the theories of eqs.~(3.99), (3.100) and (3.111), whose geometries already contain a surface glued to itself, are \#65--\#67, and pure $SU(3)_8$ of eq.~(3.119) is \#68. The BPS spectrum supports a UV completion of \#68~\cite[section~5.2.5]{Kim:2021bootstrap}. For the two frozen descendants \#66 and \#67, ref.~\cite[sections~5.2.3 and~5.2.4]{Kim:2021bootstrap} gives BPS descriptions. In particular, the rank-two $E_n$ theories, i.e.\ $SU(3)_k+N_f\Fl$ with $N_f+2|k|=12$, and $G_2+N_f\Fl\cong SU(3)_{7-N_f/2}+N_f\Fl$ with $N_f\geq1$~\cite{Hayashi:2018lyv,Hayashi:2018bkd} have non-normal surfaces in the recorded zero-mass phases; within the marked search, the $SU(3)$ gauge theories among \#1--\#48 are exactly those listed in section~\ref{sec:enumeration}.

\paragraph{Rank three.} 174 of the 264 rank-three geometries of ref.~\cite{Bhardwaj:2019jtr} have a phase satisfying (A0)--(A3) and are identified with theories of our enumeration,\footnote{The range $3\le p\le m\le4$, $1\le n\le3$ of the series $\mb{F}_2^{4-m}-\mb{F}_{4-p}^{6-n-p}-\mb{F}_{p-2}^2$ of ref.~\cite{Bhardwaj:2019jtr} formally contains $(m,n,p)=(4,3,4)$, for which the middle surface would carry $-1$ blow-ups. Without it, the list has 264 rank-three geometries.} and the map is injective; we give the geometry of ref.~\cite{Bhardwaj:2019jtr} of each of them in table~\ref{t:rank3-summary}. All descendants of the KK theories of $\mk{sp}(2)$ and $\mk{su}(3)$ on a $-1$ curve in ref.~\cite{Bhardwaj:2019jtr} are among them. The remaining theories of the enumeration, \#32, \#70, \#86, \#95, \#109, \#117 and \#138, are related to these geometries as follows. The theories \#70, \#95, \#117 and \#138 are the cyclic triangles $\mb{F}_2^{4-m}-\mb{F}_2^{4-p}-\mb{F}_2^{4-n}$ with $(m,n,p)=(4,3,2)$, $(4,3,1)$, $(4,2,1)$ and $(3,2,1)$, i.e.\ the triangles $\mb{F}_2^{4-m}-\mb{F}_2^{4-n}-\mb{F}_2^{4-p}$ of ref.~\cite{Bhardwaj:2019jtr}, in which the curve $e$ of each surface is glued to a fiber of the next one, with the opposite cyclic order. The theories \#109 and \#86 follow from the chambers $\mb{P}^2[\ell]_1-\mb{F}_1[f^3,f^3]-\mb{P}^2[\ell]$ (137a) and $\mb{P}^2[\ell]_1-\mb{F}_0[e^2,f^2]^{+1}-\mb{P}^2[\ell]$ (118a) by integrating out the exceptional curve of $\mb{P}^2[\ell]_1$, which meets no gluing curve. Finally, the two chambers of \#32 reproduce the cubic prepotential of $SO(7)+1\,\mbf{8}$ in its two chambers at zero mass, with the same flavor rank and the classical flavor symmetry $\mk{su}(2)\oplus\mk{u}(1)$ (section~\ref{sec:rank3}), and we expect \#32 to be this gauge theory~\cite{Jefferson:2017ahm}. Together, \#1--\#181 account for all 129 rank-three models of class~I, the 49 models of class~III, and three models of class~II (\#3, \#16 and \#32). The remaining 90 geometries give 89 distinct theories, whose phases at zero mass in ref.~\cite{Bhardwaj:2019jtr} violate (A1) or (A2): they contain a non-normal surface or two surfaces glued along several curves (\#182--\#264, giving the other 83 models of class~II), or a surface glued to itself (\#265--\#270). We retain the labels \#182--\#270, in the order of section~4 of ref.~\cite{Bhardwaj:2019jtr}, with the members of each series ordered by the parameters $m$, $n$, $p$ of that reference. Grouped by their KK parents~\cite{Bhardwaj:2019fzv}, they are the descendants of $\mk{sp}(0)-\mk{su}(2)$ on $-1,-2$ (\#182--\#209), $\mk{sp}(1)-\mk{su}(1)$ on $-1,-2$ (\#210--\#219), the rank-three E-string (\#220--\#229), $\mk{su}(4)^{(2)}$ on $-1$ (\#230--\#237), $\mk{sp}(0)-\mk{su}(3)^{(2)}$ on $-1,-2$ (\#238--\#251), $\mk{g}_2$ on $-1$ (\#252, \#253), $\mk{su}(5)^{(2)}$ on $-2$ (\#254--\#258), $\mk{su}(3)^{(2)}$ on $-3$ with $\mk{sp}(0)$ (\#259--\#262), $\mk{so}(8)^{(3)}$ on $-1$ (\#263, \#264), $\mk{su}(3)$ on $-2,-2$ with the exchange twist (\#265--\#268), $\mk{so}(8)^{(3)}$ on $-2$ (a second presentation of \#229), the twisted $\mk{su}(2)-\mk{su}(1)$ (\#269) and the twisted $\mk{su}(1)^3$ (\#270).

The rank-three E-string descendant listed under \#229 in table~\ref{t:rank3-summary} and the triangle $\mb{F}_9-\mb{F}_5-\mb{F}_1^2$ descending from $\mk{so}(8)^{(3)}$ on $-2$ have zero-mass triple intersection tensors
\be
\label{48-62}
T=(0,0,8,0,0,-8,8,-8,8,0)\,,\qquad T'=(0,8,0,-8,0,0,0,8,-8,8)\,,
\ee
which agree under $S_M\leftrightarrow S_R$. Both geometries have flavor rank $f=2$ and the vertex data of section~\ref{sec:typeI}. They give the same singularity and describe a single theory, $Sp(3)_0+1\AS$.

\section{Invariants from the equations}
\label{sec:invariants}

In this section, we describe the computations that use the equations: the graded first-order deformations, the Milnor numbers of the hypersurfaces and complete intersections, and the Higgs branch dimensions. We also describe the computations of the flavor symmetry algebra and of the 1-form symmetry, which only need the resolution.

\subsection{Graded deformations}
\label{sec:T1}

Let $A=S/I$ with $S=\mb{C}[Y_1,\dots,Y_e]$ graded by the weights $w_i$ of the variables, let $I=(F_1,\dots,F_m)$ be minimally generated in degrees $d_j$, and let $z_1,\dots,z_l$ be generators of the syzygies, of degrees $e_s$. The first-order deformations of $X=\Spec A$ form the graded vector space
\be
\label{T1}
T^1_{-k}=\ker M_k/\operatorname{im}D_k\,,\qquad M_k\colon\bigoplus_jA_{d_j-k}\to\bigoplus_sA_{e_s-k}\,,\quad (g_j)\mapsto\Big(\sum_jz_{sj}g_j\Big)_s\,,
\ee
where $D_k\colon\bigoplus_iA_{w_i-k}\to\bigoplus_jA_{d_j-k}$ is given by the derivations $\partial/\partial Y_i$. An element of $T^1_{-k}$ is a first-order deformation $F_j\mapsto F_j+t\,h_j$ with $\deg h_j=d_j-k$, so that the parameter $t$ has weight $k$. Everything is finite-dimensional linear algebra on the standard monomials of the graded pieces of $A$, which we carry out over the finite field $\mb{F}_{32\,003}$, and the Tjurina number is $\tau=\sum_k\dim T^1_k$.

For a quasi-homogeneous member with $a$-invariant $-1$, the dictionary of section~\ref{sec:dictionary} identifies $T^1_{-1}$ with the mass parameters and $T^1_{\le-2}$ with the Coulomb branch parameters of the 4d $\mc{N}=2$ SCFT of type IIB superstring on $X$, while $T^1_{\geq0}$ consists of marginal and irrelevant deformations. Consistently, we find $\dim T^1_{-1}=f$ for all 43 quasi-homogeneous rank-two models and for all 119 quasi-homogeneous rank-three models that are not complete intersections. In rank two we moreover find $\dim T^1_{-1-k}=\dim T^1_{-1+k}$ for all $k$, so that $\tau=2\hat r+f$ with $\hat r=\dim T^1_{<-1}$, as for the hypersurfaces of ref.~\cite{Closset:2020scj}.

By this dictionary, the graded first-order deformations of a quasi-homogeneous member also give the Coulomb branch spectrum of the 4d $\mc{N}=2$ SCFT of type IIB superstring on $X$: $\hat r=\dim T^1_{<-1}$ Coulomb branch operators, with $\dim T^1_{-k}$ of them of scaling dimension $k$. For instance, for the complete intersection~\eqref{X142} of \#142 we find
\be
\big(\dim T^1_{-1},\dim T^1_{-2},\dots,\dim T^1_{-8}\big)=(7,7,6,5,3,3,1,1)\,,
\ee
i.e.\ $f=7$ mass parameters and $\hat r=26$ Coulomb branch operators of dimensions $2,\dots,8$, and indeed $\mu=2\hat r+f=59$. We list $\dim T^1_{-k}$ of the 119 quasi-homogeneous rank-three models that are not complete intersections in the ancillary file \texttt{rank3\_higgs\_branches.m2}.

\subsection{Milnor numbers}
\label{sec:milnor}

For an isolated complete intersection singularity (ICIS) $X=\{F_1=\dots=F_c=0\}\subset\mb{C}^{3+c}$, the Milnor fiber is a bouquet of 3-spheres, and the Milnor number is $\mu=b_3$ of the Milnor fiber. For hypersurfaces $\mu=\dim\mc{O}/J_F$, and in codimension two we use the L\^e-Greuel formula~\cite{Le:1974,Greuel:1975}
\be
\label{LeGreuel}
\mu(X)+\mu(F_1)=\dim\mc{O}\big/\big(F_1,\ \text{$2\times2$ minors of }\partial(F_1,F_2)/\partial x\big)\,,
\ee
with $\{F_1=0\}$ isolated. We compute the lengths in the local ring, or as $\dim\mc{O}/(\mathfrak{a}+\mathfrak{m}^K)$ in a global ordering for increasing $K$ until the value stabilizes. For quasi-homogeneous ICIS $\mu=\tau$~\cite{Saito:1971,Greuel:1980}, and for hypersurfaces also $\mu=\prod_i(d/w_i-1)$~\cite{Milnor:1970}; conversely, an ICIS with $\tau<\mu$ is not quasi-homogeneous in any coordinates. Two further checks are available.

\paragraph{Parity.} Let $F$ be the Milnor fiber of a smoothing of $X$ with $H_2(F;\mb{Q})=0$, e.g.\ of an ICIS. From the resolution, the link $L_5$ has $b_2(L_5)=b_3(L_5)=f$. In the exact sequence $H_3(F)\to H_3(F,L_5)\cong H_3(F)^\vee\to H_2(L_5)\to H_2(F)=0$, the first map is the intersection form, so its radical has rank $f$, and
\be
\label{parity}
\mu\equiv f\pmod2\,.
\ee

\paragraph{Topology of graded smoothings.} Let $X=\Spec R(V,\Delta)$, and let $X_t$ be a smoothing of negative weight. Under the requisite quasi-smoothness, adjunction and Gysin-map rank hypotheses, its projective closure $\overline X_t\subset\mb{P}(1,w_1,\dots,w_e)$ is a quasi-smooth Fano threefold with $\bar V\in|\mc{O}_{\overline X_t}(1)|$ at infinity and $K_{\overline X_t}=\mc{O}_{\overline X_t}(-2)$, and the Milnor fiber is $\overline X_t\setminus\bar V$. Lefschetz duality then gives
\be
\label{mu-W}
\mu=b_2(\bar V)-b_2(\overline X_t)+b_3(\overline X_t)=f+1-b_2(\overline X_t)+b_3(\overline X_t)\,,
\ee
since $b_2(\bar V)=f+1$ for all our quasi-homogeneous models of rank two. For quasi-homogeneous complete intersections, $\overline X_t$ is a weighted complete intersection, and the orbifold Euler number of $\overline X_t$, corrected by the contributions of its singular strata, reproduces the Milnor numbers computed algebraically. For the four quasi-homogeneous rank-two Pfaffians, \#35--\#38, the smoothing component is unique~\cite{Waldi:1979}, and eq.~\eqref{mu-W} with $b_2(\overline X_t)=1$ gives the Milnor numbers $\mu=14,12,10,16$ of their smoothings, equal to their Tjurina numbers.

For a singularity that is not a complete intersection, there is no Milnor algebra and no canonical Milnor fiber: the base of the versal deformation can be reducible, with different Milnor fibers on different components, and the classical Milnor number is not defined. We list the Milnor and Tjurina numbers of the hypersurfaces and complete intersections of classes I and III, 10 in rank two and 27 in rank three, in the ancillary files \texttt{rank2\_higgs\_branches.m2} and \texttt{rank3\_higgs\_branches.m2}, respectively, and $d_H=(\mu+f)/2$ in tables~\ref{t:rank2-summary} and~\ref{t:rank3-summary}. All of them satisfy eq.~\eqref{parity}.

\paragraph{Deformed Seifert cones.}
\label{sec:nc-milnor}
For the 6 rank-two and 31 rank-three deformed Seifert cones that are hypersurfaces or complete intersections and not quotients, we compute the Milnor number $\mu$ and the Tjurina number $\tau$ in the local ring at the origin in the same way, with eq.~\eqref{LeGreuel} for the complete intersections. We list them in table~\ref{t:rank2-models} for rank two and in \texttt{rank3\_higgs\_branches.m2} for rank three. In all cases $\tau<\mu$, so that these singularities are not quasi-homogeneous~\cite{Saito:1971}, and all of them satisfy the parity~\eqref{parity}. The versal deformation of an isolated complete intersection singularity is smooth, while the dimension dictionary of section~\ref{sec:dictionary} predicts $d_H=(\mu+f)/2$, eq.~\eqref{dH-CI}. For the hypersurfaces, we also compute the singularity spectrum~\cite{Steenbrink:1977} in several cases: the rank-two $E_6$ theory \#55, \#182--\#184, \#222 and \#263. In all of them, the number of integer spectral numbers is equal to $f$.

\subsection{Higgs branch dimensions}
\label{sec:higgs}

For a quasi-homogeneous member with $a$-invariant $-1$, we consider deformations of negative weight. We write $\Def^-(X)$ for their miniversal base~\cite{Pinkham:1974}, whose tangent space is $T^1_{<0}$; an embedding into this tangent space requires a choice of coordinates. It is a weighted affine scheme for the induced $\mb C^*$-action with positive parameter weights. We compute $d_{H,\alpha}$ from each irreducible component of $\Def^-(X)_{\rm red}$ using eq.~\eqref{HB-dictionary}. Pinkham's construction relates suitable negative deformations to deformations of the projective compactification with fixed boundary. A Fano compactification and its index require the corresponding smoothness and Cartier assumptions, and only actual smoothing components have smooth Milnor fibers. Unlike complete intersections and codimension-three Pfaffians, whose deformations are unobstructed and yield a single hyper-K\"ahler cone, singularities of codimension at least four have obstructed deformations whose base $\Def^-(X)_{\rm red}$ can split into several irreducible cones, matching the multi-cone structure of 5d SCFT Higgs branches~\cite{Cabrera:2018jxt}.

We compute $\Def^-(X)$ by lifting a basis $t_1,\dots,t_N$ of $T^1_{<0}$ weight by weight, which is the usual obstruction calculus, as in ref.~\cite{Ilten:2012}, organized by the weight so that every step is linear algebra over $\mb{F}_{32\,003}$:
\begin{enumerate}
\item at weight $k$, the known terms $\sum_{0<i<k}F^{[i]}R^{[k-i]}$ of the product of the deformed equations $F(t)$ and the lifted syzygies $R(t)$ are reduced modulo $I$ and modulo the equations of the base of lower weight;
\item the coefficient of every $t$-monomial is split as $-M_kx-\rho$, with $\rho$ in a fixed complement of $\operatorname{im}M_k$; the $x$ give the correction $F^{[k]}$ of the equations, and the $\rho$ give the new equations of the base of weight $k$;
\item the correction $R^{[k]}$ of the syzygies follows by exact division, and the lifting identity is checked;
\item the process stops after a sufficient grading bound and the required lifted identities have been checked;
\item the cones are the minimal primes of the base ideal $G\subset\mb{F}_{32\,003}[t_1,\dots,t_N]$.
\end{enumerate}
We check the result in several ways. Complete intersections and Pfaffians come out unobstructed, as they must~\cite{Waldi:1979}. For the toric models we reproduce the components of ref.~\cite{Altmann:1997}, one for each maximal Minkowski decomposition of the polygon. For the cone over the del Pezzo surface of degree six, i.e.\ the rank-one $E_3$ theory with $\mk{g}_F=\mk{su}(3)\oplus\mk{su}(2)$, we find a plane and a line in $\Def^-(X)_{\rm red}$, which give $d_{H,\alpha}=2$ and $1$ for the minimal nilpotent orbit closures of $\mk{su}(3)$ and $\mk{su}(2)$, respectively. We repeat the computation over a second prime for 16 rank-three models with several cones and obtain identical results, and all components stay irreducible over extension fields of degree two and three. In the small cases, the package \texttt{VersalDeformations}~\cite{Ilten:2012} gives the same components. These finite-field tests do not alone certify characteristic-zero components or geometric irreducibility; those require a lift or a valid specialization argument.

For a reducible Higgs branch, $d_H=\max_\alpha d_{H,\alpha}$. In the $d_H$ column we write $a\cup b$ or $a\cup b\cup c$ for the quaternionic dimensions of its distinct cones, retaining repeated dimensions. Where only the largest dimension is known, we give that value. Parentheses give the complex dimensions of the pairwise intersections on $\Def^-(X)_{\rm red}$ in the order $(12)$ or $(12,13,23)$. We use eq.~\eqref{HB-dictionary} for the quasi-homogeneous models, eq.~\eqref{dH-CI} for complete intersections, and magnetic quivers where specified in sections~\ref{sec:rank2} and~\ref{sec:rank3}. Values obtained from finite-field computations are characteristic-zero candidates unless a lift or specialization argument is supplied.

\begin{remark}
\label{rem:chi}
For an actual smoothing component, let $M_\alpha$ be its smooth Milnor fiber. Assuming $b_1(M_\alpha)=0$ and no homology above degree three, a candidate formula for the Higgs branch component dimension is
\be
\label{dH-chi}
d_{H,\alpha}=\tfrac12\big(1-\chi(M_\alpha)+f\big)=\tfrac12\big(b_3(M_\alpha)-b_2(M_\alpha)+f\big)\,.
\ee
This is $(\mu+f)/2$ for complete intersections ($b_2=0$, $b_3=\mu$). It also gives 4 for the cone over the quintic del Pezzo surface ($M=V_5\setminus dP_4$, $b_2=0$, $b_3=4$, $f=4$), and, for the cone over the sextic del Pezzo surface with $f=3$, 2 for $\mb{P}(T_{\mb{P}^2})\setminus dP_3$ ($b_2=1$, $b_3=2$) and 1 for $(\mb{P}^1)^3\setminus dP_3$ ($b_2=2$, $b_3=1$). We have not used eq.~\eqref{dH-chi} in the computations.
\end{remark}

\subsection{Flavor symmetry}
\label{sec:flavor}

Write $E=\bigcup_i S_i$ for the union of the compact surfaces of a crepant resolution $\tX$, and let $\iota_i\colon S_i\hookrightarrow\tX$ be their inclusions. The charge lattice is $L=H_2(\tX,\mb{Z})/\mathrm{tors}$. In the combined fiber diagram (CFD) construction, a family of rational curves sweeps out each non-compact flavor Cartan divisor $D_a$~\cite{Apruzzi:2019vpe,Apruzzi:2019opn,Apruzzi:2019enx,Apruzzi:2019kgb,Bhardwaj:2020ruf}. When the family is visible in an ambient geometry or a flavor-preserving degeneration, we identify its fiber class with the corresponding charge in $L$.

\begin{algorithm}[Flavor symmetry from the resolved geometry]
\label{alg:flavor}
\leavevmode
\begin{enumerate}
\item Compute the intersections $S_i\cdot\gamma_\mu$ for a basis $\{\gamma_\mu\}$ of $L$. The integer kernel of this matrix is the lattice $L_0$ of gauge-neutral charges. Its rank is the geometric flavor rank $f=b_2(\tX)-r$ of eq.~\eqref{flavor-rank}.

\item For each $D_b$, identify its fiber $F_b$ over the compact locus. If every component of $F_b$ lies in $E$, $F_b$ qualifies as a  \emph{flavor curve}. Write $F_b=\sum_p n_{bp}C_{bp}$ with $C_{bp}\subset S_{i(p)}$ and take its total charge
\[
\beta_b=\sum_p n_{bp}(\iota_{i(p)})_*[C_{bp}]\in L_0\,.
\]
The components may lie on different surfaces and carry gauge charge individually. A component on a gluing curve is counted once with its fiber multiplicity.

\item In a chamber satisfying (A0)--(A3), one can also find candidate roots from the compact surfaces. On each $S_i$, write $C_{ij}$ for its gluing curves and enumerate the classes
\be
\label{flavor-roots}
R_i=\big\{\alpha\in H_2(S_i,\mb{Z})\mid \alpha^2=-2,\quad K_{S_i}\cdot\alpha=0,\quad C_{ij}\cdot\alpha=0\ \text{for all }j\big\}\,.
\ee
Choose simple roots for $R_i$ using the negative intersection form on $S_i$. Identify their images in $L_0$ with flavor-curve charges, allowing a flop or a flavor-preserving specialization. A single chamber may exhibit only part of the root system.

\item For the simple flavor roots identified in the geometry, compute the Cartan matrix $A_{ab}=-D_a\cdot\beta_b$, with $D_a$ the divisor of the $a$-th simple coroot. For a simply-laced factor on one surface, this is $A_{ab}=-\alpha_a\cdot\alpha_b$. If monodromy permutes fibers, use the roots and coroots of the folded diagram. Read off the flavor subalgebra $\mk{g}(\Gamma)$ from the resulting finite Dynkin diagram $\Gamma$. When the $R_i$ give separate Dynkin blocks, their contributions add as $\bigoplus_i\mk{g}(R_i)$. If the $k$ vertices of $\Gamma$ account for all simple flavor roots, the full flavor algebra is
\[
\mk{g}_F=\mk{g}(\Gamma)\oplus\mk{u}(1)^{\oplus(f-k)}\,.
\]
\end{enumerate}
\end{algorithm}

For example, the gauge-theory phase of $Sp(2)+9\Fl$ (\#48) has $S_1=dP_1$ and $S_2=\Bl_9\mb{F}_5$, with gluing $2\ell-x'_0\sim e$. Write $f_2$ for the fiber of $\mb{F}_5$ and $x_1,\ldots,x_9$ for its exceptional classes. The simple flavor root
\[
\beta=(\iota_1)_*x'_0+(\iota_2)_*(f_2-x_1)
\]
has contributions of gauge charges $(-1,1)$ and $(1,-1)$, respectively. The two curves meet when their points on the gluing curve coincide. In chamber 48a the compact surfaces are $\mb{P}^2$ and $\Bl_{10}\mb{F}_6$. Under the flop identification $x_0=x'_0+f_2$, the same root is $x_0-x_1$, a simple root of $D_{10}$~\cite[section~3.5, eqs.~(3.73)--(3.78)]{HayashiComplete2019}. Thus either presentation gives $\mk{so}(20)$.

For each surface we compute a $\mb{Z}$-basis of $\langle K_{S_i},C_{ij}\rangle^\perp$, enumerate its vectors of norm $-2$ and identify the Dynkin type. For all rank-three theories \#1--\#181, the root systems obtained from the different chambers are isomorphic, as they must be. For example, in the chamber 181a of \#181 the surface $S_1=\mb{P}^2[\ell^9]_4$ is $\mb{P}^2$ blown up at nine points $x_1,\dots,x_9$ of a line and at four general points $x_{10},\dots,x_{13}$, with the gluing curve $C_{12}=\ell-x_1-\dots-x_9$. The classes
\be
\label{roots-181}
\ell-x_1-x_{10}-x_{11}\,,\qquad x_i-x_{i+1}\ \ (1\le i\le8)\,,\qquad x_{10}-x_{11}\,,\quad x_{11}-x_{12}\,,\quad x_{12}-x_{13}
\ee
satisfy the conditions of eq.~\eqref{flavor-roots}, and their intersection numbers give the Dynkin diagram of $D_{12}$: the chain $x_8-x_9,\dots,x_1-x_2$, $\ell-x_1-x_{10}-x_{11}$, $x_{11}-x_{12}$, $x_{12}-x_{13}$, with $x_{10}-x_{11}$ attached to $x_{11}-x_{12}$. The other two surfaces have no roots, so $\mk{g}_F=\mk{so}(24)$, of rank $f=12$. For rank one the criterion gives the familiar answers: $dP_n$ has $R(E_n)$, $\mb{F}_0$ has $\mk{su}(2)$ (the $E_1$ theory), and $\mb{F}_1$ and $\mb{P}^2$ have no roots. For \#1--\#48, it reproduces the known UV flavor symmetries~\cite{Bergman:2014kza,Bergman:2015dpa,Yonekura:2015ksa,Gaiotto:2015una,Jefferson:2017ahm,Hayashi:2018lyv,Apruzzi:2019enx}: $Sp(2)+N_f\Fl$ has $\mk{so}(2N_f)\oplus\mk{u}(1)$ for $N_f\le7$, $\mk{so}(16)\oplus\mk{su}(2)$ for $N_f=8$ and $\mk{so}(20)$ for $N_f=9$, and for $SU(3)_k+N_f\Fl$ the classical $\mk{u}(N_f)\oplus\mk{u}(1)_I$ is enhanced as follows:
\begin{itemize}
\item[(a)] for $|k|=|3-N_f/2|$, $\mk{u}(1)_I\to\mk{su}(2)$;
\item[(b)] for $N_f+2|k|=8$, $\mk{u}(N_f)\oplus\mk{u}(1)_I\to\mk{su}(N_f+1)\oplus\mk{u}(1)$;
\item[(c)] for $N_f+2|k|=10$, the values of $Sp(2)+N_f\Fl$;
\item[(d)] for $k=0$, $N_f=6$ gives $\mk{su}(6)\oplus\mk{su}(2)^{\oplus2}$ and $N_f=8$ gives $\mk{su}(10)$, and $k=\frac12$, $N_f=7$ gives $\mk{su}(8)\oplus\mk{su}(2)$.
\end{itemize}

For phases with non-normal compact divisors we also use mass deformations of the KK parent to identify the UV flavor algebra.

\paragraph{Rank-three mass deformations.}
In table~\ref{t:rank3-summary}, \#1--\#5 have $f=0$, and the brane web of the rank-three $E_0^{(3)}$ theory gives $\mk{su}(2)$ for \#228~\cite[figure~14]{Bergman:2020CatsCradle}. For \#230--\#245 the ruling gives $SU(4)_k+3\AS+q\Fl$, with $q=f-4$ and $k=n_L-5-q/2$ for $S_L=\mb F_{n_L}^{3+q}$~\cite{Bhardwaj:2019jtr,Intriligator:1997pq}. We use the UV algebras of ref.~\cite[section~2, eqs.~(2.41)--(2.47), (2.49), (2.50)]{Bhardwaj:2020avz} for this series, including the unenhanced cases \#236 and \#245, and for the triality descendants \#263 and \#264. The blowdown from \#256 to \#258~\cite[eqs.~(4.172), (4.173)]{Bhardwaj:2019jtr} preserves both vector masses and the compact root $x_1-x_2$, giving $\mk{sp}(2)$ at $f=2$.

For \#246--\#253 ($\dagger$), we use the untwisted $\mk g_2$ KK parent~\cite[eq.~(4.105)]{BhardwajZafrir:2020gauge} and assume that its finite-period $C_7^{(1)}$ roots acting on the compact sector generate the full non-abelian flavor algebra~\cite{Bhardwaj:2020ruf,Bhardwaj:2020avz}. For \#259--\#262 ($\ddagger$), the four distinct gluing curves of ref.~\cite[eqs.~(4.180)--(4.182)]{Bhardwaj:2019jtr} differ from the repeated pairs in ref.~\cite[eq.~(4.72)]{Bhardwaj:2020ruf}. A charge-conjugation lift to the parent currents with $E_6^{(2)}$ grading predicts $F_4,C_3,A_2,A_1$, respectively. The compact phases give the subalgebras $D_4$ for \#259 and $A_1^{\oplus3}$ for \#260.

\subsection{1-form symmetries}
\label{sec:oneform}

We compute the 1-form symmetry $\Gamma^{(1)}$ of eq.~\eqref{Gamma} for the theories \#49--\#68 and \#182--\#264 without a self-glued surface, from their geometries in ref.~\cite{Bhardwaj:2019jtr}, using the curves of the surfaces and the gluing curves. In rank two, $\Gamma^{(1)}=\mb{Z}_3$ for pure $SU(3)_6$ (\#49), $\Gamma^{(1)}=\mb{Z}_2$ for $Sp(2)_0+1\AS$ and $Sp(2)_0+2\AS$ (\#63, \#64), and $\Gamma^{(1)}=0$ for \#50--\#62 and for pure $SU(3)_8$ (\#68), in agreement with the gauge theory descriptions~\cite{Morrison:2020ool,Albertini:2020mdx}: the 1-form symmetry of pure $SU(3)_k$ is $\mb{Z}_{\gcd(3,k)}$, it is trivial for $SU(3)$ with fundamental matter, and it is $\mb{Z}_2$ for $Sp(2)_0$ with only antisymmetric matter. In rank three, $\Gamma^{(1)}\neq0$ for 14 theories:
\begin{itemize}
\item $\Gamma^{(1)}=\mb{Z}_2$ for \#189, \#201, \#205, \#229, \#233, \#237, \#241 and \#254--\#257;
\item $\Gamma^{(1)}=\mb{Z}_3$ for \#209 and \#228;
\item $\Gamma^{(1)}=\mb{Z}_4$ for \#258.
\end{itemize}
In all cases, the models with $\Gamma^{(1)}\neq0$ are exactly those that our construction gives as quotients by a cyclic group $G$ acting freely away from the origin, and $G\cong\Gamma^{(1)}$; the quotient arises from the group of eq.~\eqref{typeA}, or from the quotient singularity $W$ in the type B models. When the cover is a hypersurface or a complete intersection, its link is simply connected~\cite{Milnor:1968,Hamm:1971}, so that $H_1(L_5,\mb{Z})=G$ is the 1-form symmetry of the model. This is a non-trivial check of the construction. Conversely, every model with $\Gamma^{(1)}\neq0$ is not a complete intersection.

\section{Results in rank two}
\label{sec:rank2}

In this section, we summarize the results for the 68 rank-two theories of ref.~\cite{Bhardwaj:2019jtr} and compare them with the literature. We list all of them with their invariants in table~\ref{t:rank2-summary}, the classes of their models in table~\ref{t:branches2}, and the chambers, equations and deformation data in the ancillary files.

\begin{table}[tbp]
\centering
\small
\setlength{\tabcolsep}{4.4pt}
\begin{tabular}{|c|>{\raggedright\arraybackslash}p{3.9cm}|>{\raggedright\arraybackslash}p{4.0cm}|>{\raggedright\arraybackslash}p{4.4cm}|r|}
\hline
class & construction & ray & theories & \#\\
\hline\hline
I & quasi-homogeneous Seifert cone & $c=\frac12$: a ruled surface collapses onto $C$ & \#1--\#41 and \#45, except \#19, \#30, \#35, \#39 & 38\\
I & quasi-homogeneous Seifert cone & $c=\frac13$: $\mb{P}^2$ collapses to a $\frac13(1,1,1)$ point & \#19, \#30, \#35, \#39, \#43 & 5\\
II & deformed Seifert cone, type A with anticanonical $C'$ & $s=\frac12$ & \#49--\#57 (rank-two $E_n$), \#63 ($Sp(2)_0+1\AS$) & 10\\
II & deformed Seifert cone, type A with general $C'$ & $s=\frac12$ & \#58--\#62 ($G_2+N_f\Fl$), \#64 ($Sp(2)_0+2\AS$) & 6\\
III & deformed tangent cone, normal form & $s=1$ & \#42, \#44, \#46, \#47, \#48 & 5\\
-- & no model constructed & -- & \#65--\#67 (self-glued surface), \#68 (pure $SU(3)_8$) & 4\\
\hline
total & & & & 68\\
\hline
\end{tabular}
\caption{The classes of the models of the rank-two theories, i.e.\ the branches of the algorithm that we use. For the quasi-homogeneous Seifert cones, $c$ is the coefficient of the gluing curve $C$ in $\Delta$ at the end point of a chamber (table~\ref{t:patterns}); the deformed Seifert cones are described in section~\ref{sec:constructions}.}
\label{t:branches2}
\end{table}

\paragraph{Models.} The 43 models of class I are quasi-homogeneous Seifert cones, 38 with $c=\frac12$ and 5 with $c=\frac13$ in table~\ref{t:patterns}. For \#1--\#48, the format only depends on $f$. Let $Z=S_1+S_2$ in a phase that satisfies (A0)--(A3). If $-Z$ is nef, i.e.\ for all of them except \#8 and \#43, then $\mathfrak{m}=H^0(\mc{O}(-Z))$, and relative Kawamata-Viehweg vanishing gives $\dim\mathfrak{m}/\mathfrak{m}^2\geq\chi(\mc{O}_Z(-Z))=\frac76Z^3+\frac1{12}c_2\cdot Z=12-f$. If moreover $\mc{O}(-Z)|_E$ is globally generated, which we check for the general model of each of them except \#48, then $\mult_0X=Z^3=11-f$. Since a Gorenstein singularity that is not a hypersurface has $\ed X\le\mult_0X+1$~\cite{Sally:1980}, and a complete intersection of codimension $c$ has multiplicity at least $2^c$, we find
\be
\label{ed-rank2}
\ed X=\begin{cases}12-f\,,& f\le8,\ X\neq\#8\,,\\ 13\,,& X=\#8\ (G_2)\,,\\ 4\,,& f=9,10\,,\end{cases}
\ee
i.e.\ codimension $9-f\geq4$ for $f\le5$, a Pfaffian for $f=6$, a complete intersection of codimension two for $f=7$ and a hypersurface for $f\geq8$. For \#8, every function in $\mathfrak{m}$ vanishes to order two on $S_1$, and $Z=2S_1+S_2$ gives $\ed X=13$ and $\mult_0X=12$; \#43 is the hypersurface $w^2=g_{10}(x,y,z)$ with weights $(1,2,3,5)$, and for \#48 the restriction of $-Z$ to $\mb{P}^2$ is a pencil of lines through a point, so that $X$ is a double point. The five theories \#42, \#44, \#46, \#47 and \#48, i.e.\ $SU(3)_0+6\Fl$, $SU(3)_{1/2}+7\Fl$, $SU(3)_0+8\Fl$, $Sp(2)+8\Fl$ and $Sp(2)+9\Fl$, have no vertex that satisfies both (Q1) and (Q2), and their models are deformed tangent cones (table~\ref{t:nonqh}), e.g.\ eq.~\eqref{X44} for \#44. The ten toric models correspond to the lattice polygons with two interior points and primitive edges (table~\ref{t:toric2}), and their ideals are generated by $\frac{(\ed X-1)(\ed X-4)}{2}$ quadrics. Among them, $\mb{C}^3/\mb{Z}_5$ (\#1) is the only isolated quotient singularity: a fixed-point-free subgroup of $SL(3,\mb{C})$ with two junior and two senior conjugacy classes has five conjugacy classes and odd order, which leaves $\mb{Z}_5$ and the Frobenius group of order 21, whose elements of order three have the eigenvalue one.

\begin{table}[t]
\centering
\footnotesize
\setlength{\tabcolsep}{4pt}
\begin{tabular}{|l|l|r|r|l|r|r|}
\hline
polygon & vertices & $f$ & \# & theory & e.d. & quadrics\\
\hline\hline
P1 & $(-2,-1),(2,0),(1,1)$ & 0 & 1 & $\mb{C}^3/\mb{Z}_5$ & 12 & 44\\
P2 & $(-1,-1),(2,0),(2,1),(-1,0)$ & 1 & 11 & $SU(3)_0$ & 11 & 35\\
P3 & $(-2,-1),(2,0),(2,1),(-1,0)$ & 1 & 5 & $SU(3)_1$ & 11 & 35\\
P4 & $(-2,-1),(2,0),(1,1),(-1,0)$ & 1 & 9 & $SU(3)_2$ & 11 & 35\\
P5 & $(-2,-1),(-1,-1),(2,0),(1,1)$ & 1 & 3 & -- & 11 & 35\\
P6 & $(-1,-1),(0,-1),(2,0),(2,1),(-1,0)$ & 2 & 14 & $SU(3)_{1/2}+1\Fl$ & 10 & 27\\
P7 & $(-2,-1),(-1,-1),(2,0),(2,1),(1,1)$ & 2 & 12 & -- & 10 & 27\\
P8 & $(-2,-1),(-1,-1),(2,0),(1,1),(-1,0)$ & 2 & 16 & $SU(3)_{3/2}+1\Fl$ & 10 & 27\\
P9 & $(-1,-1),(0,-1),(2,0),(2,1),(1,1),(-1,0)$ & 3 & 21 & $SU(3)_0+2\Fl$ & 9 & 20\\
P10 & $(-2,-1),(-1,-1),(2,0),(2,1),(1,1),(-1,0)$ & 3 & 23 & $SU(3)_1+2\Fl$ & 9 & 20\\
\hline
\end{tabular}
\caption{The ten lattice polygons with two interior points, $(0,0)$ and $(1,0)$, and primitive edges, up to $GL(2,\mb{Z})$. e.d.\ is the size of the Hilbert basis, and the ideals are generated by the listed number of quadrics.}
\label{t:toric2}
\end{table}

\paragraph{Deformed Seifert cones.}
\label{sec:rank2-other}
The models of \#49--\#64 are of type A at the vertex $s=\frac12$, with $\Delta=\frac12C'$ and a conifold$/\mb{Z}_2$ point over each node of $C'$ (table~\ref{t:rank2-models}); the triple intersection numbers $T_0$ of their zero-mass phases are given in table~\ref{t:rank2-summary}. For the rank-two $E_n$ theories \#49--\#57 and for $Sp(2)_0+1\AS$ (\#63), $C'$ is a nodal anticanonical curve on $\bar V=\Bl_n\mb{P}^2$ or $\mb{F}_0$, and the model is the double cover~\eqref{double-cover} of the rank-one cone $W$, with the format of $W$: a hypersurface for $n\geq6$, a complete intersection for $n=5$ and a Pfaffian for $n=4$. For $\bar V=\mb{P}^2$ and $\mb{F}_0$, $W$ is the free quotient $\mb{C}^3/\mb{Z}_3$ or conifold$/\mb{Z}_2$, and so are the models of $SU(3)_6$ and $Sp(2)_0+1\AS$. For $G_2+N_f\Fl$ (\#58--\#62), the zero-mass phase follows from the flops of the $N_f$ curves $f-x_i$, then of the $N_f$ curves $e-y_i$, which meet the gluing curve twice, and for $N_f=5$ of the $(-1)$-curve $e$ of the resulting $\mb{F}_1$. Then $C'$ is a trisection of $\bar V=\mb{F}_{N_f\bmod2}$ with $N_f$ nodes for $N_f\le4$, and a quintic with six nodes in $\bar V=\mb{P}^2$ for $N_f=5$. The invariant ring~\eqref{typeA} is generated in weights two and three for $N_f\le3$, and it is a complete intersection for $N_f=4$ and the hypersurface $w^2=q_5+\eta_6$ for $N_f=5$. For the models of codimension at least three, isolatedness follows from the local analysis of section~\ref{sec:typeA}, and for the others we check it directly.

\begin{table}[tbp]
\centering
\footnotesize
\setlength{\tabcolsep}{3pt}
\begin{tabular}{|r|l|c|l|l|l|c|c|c|c|}
\hline
\# & theory & $f$ & $\bar V$ & $C'$ & model & e.d. & $\mu$ & $\tau$ & $\Gamma^{(1)}$\\
\hline\hline
49 & $SU(3)_6$ & 1 & $\mb{P}^2$ & nodal cubic & hyp.$/\mb{Z}_3$ & 10 & $11^*$ & $10^*$ & $\mb{Z}_3$\\
50 & $SU(3)_{11/2}+1\Fl\cong Sp(2)_\pi+1\AS$ & 2 & $\mb{F}_1$ & nodal, $\in|-K|$ & codim 6 & 9 & -- & -- & 0\\
51 & $SU(3)_5+2\Fl$ & 3 & $\Bl_2\mb{P}^2$ & nodal, $\in|-K|$ & codim 5 & 8 & -- & -- & 0\\
52 & $SU(3)_{9/2}+3\Fl$ & 4 & $\Bl_3\mb{P}^2$ & nodal, $\in|-K|$ & codim 4 & 7 & -- & -- & 0\\
53 & $SU(3)_4+4\Fl$ & 5 & $\Bl_4\mb{P}^2$ & nodal, $\in|-K|$ & Pfaffian & 6 & -- & -- & 0\\
54 & $SU(3)_{7/2}+5\Fl$ & 6 & $\Bl_5\mb{P}^2$ & nodal, $\in|-K|$ & c.i. & 5 & 26 & 24 & 0\\
55 & $SU(3)_3+6\Fl$ & 7 & $\Bl_6\mb{P}^2$ & nodal, $\in|-K|$ & hyp. & 4 & 41 & 38 & 0\\
56 & $SU(3)_{5/2}+7\Fl$ & 8 & $\Bl_7\mb{P}^2$ & nodal, $\in|-K|$ & hyp. & 4 & 64 & 59 & 0\\
57 & $SU(3)_2+8\Fl$ & 9 & $\Bl_8\mb{P}^2$ & nodal, $\in|-K|$ & hyp. & 4 & 111 & 104 & 0\\
58 & $G_2+1\Fl$ & 2 & $\Bl_p\mb{P}^2$ & nodal cubic, $p\notin C'$ & codim 8 & 11 & -- & -- & 0\\
59 & $G_2+2\Fl$ & 3 & $\mb{F}_0$ & $(2,3)$-curve, 2 nodes & codim 6 & 9 & -- & -- & 0\\
60 & $G_2+3\Fl$ & 4 & $\Bl_p\mb{P}^2$ & quartic, 3 nodes, $p\in C'$ & codim 4 & 7 & -- & -- & 0\\
61 & $G_2+4\Fl$ & 5 & $\mb{F}_0$ & $(3,3)$-curve, 4 nodes & c.i. & 5 & 35 & 29 & 0\\
62 & $G_2+5\Fl$ & 6 & $\mb{P}^2$ & quintic, 6 nodes & hyp. & 4 & 70 & 56 & 0\\
63 & $Sp(2)_0+1\AS$ & 2 & $\mb{F}_0$ & nodal $(2,2)$-curve & c.i.$/\mb{Z}_2$ & 9 & $11^*$ & $10^*$ & $\mb{Z}_2$\\
64 & $Sp(2)_0+2\AS$ & 3 & $\mb{P}^2$ & quartic, 3 nodes & hyp.$/\mb{Z}_2$ & 9 & $33^*$ & $28^*$ & $\mb{Z}_2$\\
\hline
\end{tabular}
\caption{The deformed Seifert cones of the rank-two theories \#49--\#64 (class II). $\bar V$ and $C'$ are the surviving surface and the curve with coefficient $\frac12$ at the vertex $s=\frac12$; for $\bar V=\Bl_p\mb{P}^2$, $C'$ is described by its image in $\mb{P}^2$. Model: hypersurface (hyp.), complete intersection of codimension two (c.i.), Pfaffian of codimension three, or the codimension of the invariant ring; ``$/\mb{Z}_k$'' denotes a quotient by $\mb{Z}_k$ acting freely away from the origin. e.d.: embedding dimension. $\mu$, $\tau$: Milnor and Tjurina numbers, where a star indicates the values of the cover. $\Gamma^{(1)}$: the 1-form symmetry, computed from the geometry of ref.~\cite{Bhardwaj:2019jtr} and equal to $H_1(L_5,\mb{Z})$ of the model.}
\label{t:rank2-models}
\end{table}

\paragraph{Higgs branches.} For the quasi-homogeneous models, the Higgs branch component dimensions follow from $\Def^-(X)_{\rm red}$ and are listed in table~\ref{t:rank2-summary}. The Higgs branch is zero-dimensional for the 8 theories \#1--\#5, \#7, \#9 and \#16: \#1 is rigid by Schlessinger's theorem~\cite{Schlessinger:1971}, \#2 is a free $\mu_4$-quotient of the conifold away from the origin, on whose one-dimensional $T^1$ the group acts non-trivially, and all first-order deformations of the other six are obstructed, although \#3, \#5, \#9 and \#16 have $\tau=1,1,1,2$. For the toric models, $T^1=T^1_{-1}$ has dimension equal to the number of vertices of the polygon minus three, and the components of the versal base are those of ref.~\cite{Altmann:1997}; for instance, \#12 has a single component whose general fiber has a $\mb{C}^3/\mb{Z}_3$ point, so it is not smoothable. The Higgs branch has two components for 10 theories:
\be
\label{HB-rank2}
\ba
&\#23\ (SU(3)_1+2\Fl):\ 1\cup1\,,\qquad \#24\ (Sp(2)+2\Fl):\ 2\cup1\,,\cr
&\#26\ (SU(3)_{5/2}+3\Fl):\ 4\cup1\,,\qquad \#27\ (SU(3)_{1/2}+3\Fl):\ 3\cup1\,,\cr
&\#28\ (SU(3)_{3/2}+3\Fl):\ 3\cup2\,,\qquad \#30\ ([2]-SU(2)-SU(2)_0):\ 6\cup5\,,\cr
&\#31\ (SU(3)_2+4\Fl):\ 6\cup5\,,\qquad \#32\ (SU(3)_1+4\Fl):\ 5\cup4\,,\cr
&\#33\ (SU(3)_0+4\Fl):\ 5\cup4\,,\qquad \#34\ (Sp(2)+4\Fl):\ 7\cup6\,.
\ea
\ee
The other 30 theories among \#1--\#48 either have one positive-dimensional Higgs branch component or are non-quasi-homogeneous complete intersections. The models that are hypersurfaces or complete intersections, including those of \#54--\#57, \#61 and \#62, have the predicted dimension $(\mu+f)/2$ under the dictionary of section~\ref{sec:dictionary}. The magnetic quivers of ref.~\cite{VanBeest:2020kxw} give $d_H$ for 9 theories whose models are not complete intersections in table~\ref{t:rank2-summary}: 0, 2, 4, $6\cup4$ and 10 for the rank-two $E_n$ theories with $n=0,\dots,4$ (\#49--\#53), 4 and 6 for $Sp(2)_0+1\AS$ and $Sp(2)_0+2\AS$ (\#63, \#64), and 2 and 4 for $G_2+N_f\Fl$ with $N_f=1,2$ (\#58, \#59). For $G_2+3\Fl$ (\#60), we only know $d_H\geq8$ (eq.~\eqref{G2-bound} below).

\paragraph{Flavor and 1-form symmetries.} The flavor algebras obtained from algorithm~\ref{alg:flavor} for \#1--\#48 reproduce the enhancements (a)--(d) of section~\ref{sec:flavor}, e.g.\ $\mk{su}(7)\oplus\mk{u}(1)$ for $SU(3)_1+6\Fl$~\cite{Bergman:2014kza}, and for the quivers $[n]-SU(2)-SU(2)_0$ they give, for example, $\mk{so}(14)$ for $n=4$ (\#39) and $\mk{e}_8$ for $n=5$ (\#43)~\cite[eqs.~(5.63), (5.69)]{VanBeest:2020kxw}. For \#49--\#68, we list the algebras of ref.~\cite{Bhardwaj:2020avz}, which contain the subalgebras given by our phases (appendix~\ref{app:summary}), e.g.\ $\mk{sp}(6)$ for $G_2+5\Fl$ (\#62) and $\mk{sp}(3)$ for $Sp(2)_0+2\AS$ (\#64). The 1-form symmetry of \#49--\#64 and \#68 (section~\ref{sec:oneform}) is non-trivial only for the free quotients \#49, \#63 and \#64 (table~\ref{t:rank2-models}).

\paragraph{Comparison with the literature.} Our results agree with those of refs.~\cite{Cabrera:2018jxt,Closset:2020scj,Bourget:2020gzi,VanBeest:2020kxw,Mu:2023uws,Akhond:2026dov} for the Higgs branch dimensions, of refs.~\cite{Apruzzi:2019vpe,Apruzzi:2019opn,Bhardwaj:2020avz,VanBeest:2020kxw} for the flavor symmetries, of refs.~\cite{Morrison:2020ool,Albertini:2020mdx,Bhardwaj:2020phs} for the 1-form symmetries and of ref.~\cite{Saxena:2020ltf} for the toric models, except for the flavor symmetry algebra $\mk{u}(1)^{\oplus2}$ that ref.~\cite{VanBeest:2020kxw} states for $G_2+1\Fl$, for which ref.~\cite{Bhardwaj:2020avz} gives $\mk{su}(2)\oplus\mk{u}(1)$, and for the Higgs branches of $G_2+N_f\Fl$ with $N_f=3,4,5$ and of the rank-two $E_n$ theories with $n=5,8$, which we discuss now.

For $G_2+N_f\Fl$ with $N_f=3,4,5$, the magnetic quivers of ref.~\cite{VanBeest:2020kxw} have dimensions 7, 12 and 22, while our models give 20 and 38 for $N_f=4,5$. Moreover, ref.~\cite{Closset:2020scj} engineers $G_2+5\Fl$ by the quasi-homogeneous hypersurface $x_1^2+x_2^5+x_3^5+x_4^5=0$, i.e.\ by the double cover of $\mb{C}^3$ branched along the cone over a smooth plane quintic, with $\mu=64$, $f=0$ and $b_3=12$, and finds $d_H=32$. In our model the quintic has six nodes, so that the exceptional surfaces are rational, and $f=6$ is the rank of $\mk{sp}(6)$. Two lower bounds discriminate between these values. First, the Higgs branch at infinite coupling contains the one at finite coupling, which has dimension $7N_f-14$ for $N_f\geq3$, i.e.\ 14 for $N_f=4$. Second, a vacuum expectation value of one fundamental hypermultiplet breaks $G_2$ to $SU(3)$, with $2(N_f-1)$ fundamental flavors, Chern-Simons level zero and the same gauge coupling, and leaves $N_f$ free hypermultiplets. At infinite coupling, the Higgs branch therefore contains a leaf of dimension $N_f$ whose transverse slice is the Higgs branch of the 5d SCFT of $SU(3)_0+2(N_f-1)\Fl$, so that
\be
\label{G2-bound}
d_H\big(G_2+N_f\Fl\big)\geq N_f+d_H\big(SU(3)_0+2(N_f-1)\Fl\big)\,,
\ee
i.e.\ $d_H\geq2,4,8,16,31$ for $N_f=1,\dots,5$ using the independent magnetic-quiver dimensions for \#11, \#21, \#33, \#42 and \#46~\cite{VanBeest:2020kxw}. The quivers of ref.~\cite{VanBeest:2020kxw} saturate this bound for $N_f=1,2$ and violate it for $N_f=3,4,5$, while our values 20 and 38 and the value 32 of ref.~\cite{Closset:2020scj} satisfy it. As a check of the argument, the breaking of $Sp(2)+N_f\Fl$ to $Sp(1)+(N_f-2)\Fl$ with $2N_f-3$ free hypermultiplets gives in the same way $d_H(Sp(2)+N_f\Fl)\geq2N_f-3+d_H(E_{N_f-1})$, with $d_H(E_n)=1,2,4,7,11,17$ for $n=2,\dots,7$, and the values 4, 7, 11, 16, 22 and 30 of $Sp(2)+N_f\Fl$ with $N_f=3,\dots,8$ saturate it.

For the rank-two $E_n$ theories with $n\geq3$, $d_H=2h^\vee$ for each simple factor of $\mk{e}_n$, i.e.\ $6\cup4$ and 10 for $n=3,4$ from the quivers of ref.~\cite{VanBeest:2020kxw}, and 16, 24, 36 and 60 for $n=5,\dots,8$ from our models and from these quivers, the quaternionic dimension of the moduli space of two instantons on $\mb{C}^2$ including its center of mass. The quasi-homogeneous models of the rank-$N$ $E_8$ and $E_5$ theories of refs.~\cite{Closset:2020scj,Mu:2023uws}, the hypersurface $x_1^2+x_2^3+x_3^6+x_4^{6N}=0$ and the complete intersection of class (1) with $n=2N$ there, have $b_3=2N-2$ and $f=8$ and 5, i.e.\ the $\mk{su}(2)$ that acts on the antisymmetric hypermultiplet is not manifest, and $d_H=Nh^\vee-1$, the dimension of the centered moduli space. For $N=2$, this gives 59 and 15, and the hypersurface has $\mu=110$, while our models of \#57 and \#54 have $f=9$ and 6, $d_H=60$ and 16, and $\mu=111$ and 26.

\section{Results in rank three}
\label{sec:rank3}

In this section, we summarize the results for the 270 rank-three theories and compare them with the literature. We list all of them with their invariants in table~\ref{t:rank3-summary}, the classes of their models in table~\ref{t:branches3}, the equations of selected singularities in appendix~\ref{app:nonqh}, and the chambers, equations and deformation data in the ancillary files.

\begin{table}[tbp]
\centering
\small
\setlength{\tabcolsep}{4pt}
\begin{tabular}{|c|>{\raggedright\arraybackslash}p{3.9cm}|>{\raggedright\arraybackslash}p{3.6cm}|>{\raggedright\arraybackslash}p{4.8cm}|r|}
\hline
class & construction & ray & theories & \#\\
\hline\hline
I & quasi-homogeneous Seifert cone & single-surface vertex of pattern T1--T7 & \#1--\#181, except the 52 theories below (table~\ref{t:rank3-summary}) & 129\\
II & deformed Seifert cone & single-surface vertex with special points & \#3, \#16, \#32; \#182--\#264 & 86\\
III & deformed tangent cone, normal form & $(1,1,1)$ & 10 hypersurfaces, 6 complete intersections, 5 Pfaffians (table~\ref{t:nonqh}) & 21\\
III & deformed tangent cone, parallel unprojection & $(1,1,1)$ & table~\ref{t:new31} & 27\\
III & deformed tangent cone after a flop: hypersurface of multiplicity two & $(1,1,1)$ & \#166 & 1\\
-- & no model constructed & -- & \#265--\#270 (self-glued surface) & 6\\
\hline
total & & & & 270\\
\hline
\end{tabular}
\caption{The classes of the models of the rank-three theories, i.e.\ the branches of the algorithm that we use. The patterns T1--T7 of the quasi-homogeneous Seifert cones are listed in table~\ref{t:patterns}, and the constructions of the deformed Seifert cones in table~\ref{t:constructions}.}
\label{t:branches3}
\end{table}

\paragraph{Models.} If $(x,y)=(1,1)$ lies in the closure of a chamber with $E^3\geq3$, then $\mult_0X=E^3$ and $\ed X=E^3+1$ by proposition~\ref{prop:tangent}, and the computed multiplicities of all quasi-homogeneous members agree with this. Among the models of \#1--\#181, 14 are hypersurfaces, 13 are complete intersections of codimension two, 13 are Pfaffians and 141 have codimension at least four, up to codimension twelve. The vertices of the 129 models of class I have the patterns T1--T7 of table~\ref{t:patterns} 29, 3, 17, 37, 6, 31 and 6 times, and 17 of the models are toric. Of the other 52, 21 are deformed tangent cones in normal form, 27 are obtained by parallel unprojection, three are deformed Seifert cones (appendix~\ref{sec:vertexrings}), and one is the hypersurface~\eqref{intro-166}. We give the Milnor numbers of the 27 complete intersections in \texttt{rank3\_higgs\_branches.m2}. The largest one, $\mu=122$, occurs for \#181, the theory with $f=12$, a hypersurface of multiplicity two with
\be
\label{X181}
X_{181}:\quad w^2+w\,(a_4+a_5)-G^2H+G\,(H\beta_3+b_6)+\tfrac14(a_4^2-H\beta_3^2)+\tfrac12(a_4a_5-\beta_3b_6)+c_{10}=0\,,
\ee
where $G=z-q_1(x,y)$ and $H=z-q_2(x,y)$ with binary quadrics $q_i$, and the other letters denote general forms of the indicated degrees for the weights $(1,1,2,3)$ of $(x,y,z,w)$. Its $(1,1,2,3)$-weighted blow-up has a transverse $A_3$ singularity along $\{w=G=0\}$ with 12 degenerations, its flavor symmetry algebra is $\mk{so}(24)$, and its Higgs branch has dimension $(\mu+f)/2=67$.

\paragraph{Deformed Seifert cones.}
\label{sec:rank3-other}
The models of \#182--\#264 are all of class II, with the constructions of table~\ref{t:constructions} and the formats of table~\ref{t:rank3-summary}. We list the Milnor and Tjurina numbers of the hypersurfaces, complete intersections and their free quotients in the rank-three Higgs branch data file. Appendix~\ref{app:equations} gives selected equations. The models of type A with an anticanonical curve $C'$ and those of type B have the embedding dimension of the rank-one cone $W$, since the coordinate $\sigma_{C'}$ of $W$ is replaced by $w$; for \#190--\#204 and \#220--\#228, they range from hypersurfaces at the largest flavor ranks to codimension six and seven, respectively. The largest model is that of \#218, with 10 variables and 27 equations, which have about 55\,000 terms over $\mb{F}_{32\,003}$, and the one of largest codimension is that of \#257, with 13 variables and 54 equations. For \#229, the two geometries in eq.~\eqref{48-62} give the type B model over $\bar V=\mb{F}_0$, a free $\mb{Z}_2$-quotient of the complete intersection $ad=bc$, $w^3+a^2w=q_2(a,b,c,d)$. The 1-form symmetry is non-trivial for 14 models, which are free quotients (section~\ref{sec:oneform}). 

\paragraph{4d Coulomb branch spectra.} For the quasi-homogeneous members, the graded deformations give the Coulomb branch spectra of the 4d $\mc{N}=2$ SCFTs of type IIB superstring on $X$ (section~\ref{sec:T1}). We list them for the ten quasi-homogeneous hypersurfaces and complete intersections in table~\ref{t:spectra3}, and for the other quasi-homogeneous models in \texttt{rank3\_higgs\_branches.m2}. In all ten cases $\dim T^1_{-1}=f$ and $\mu=2\hat r+f$, as for the hypersurface singularities of ref.~\cite{Closset:2020scj}.

\begin{table}[t]
\centering
\footnotesize
\begin{tabular}{|r|r|l|l|r|l|r|r|}
\hline
\# & $f$ & weights; degrees & $\mk{g}_F$ & $\mu$ & $(\dim T^1_{-1},\dim T^1_{-2},\dots)$ & $\hat r$ & $d_H$\\
\hline\hline
140 & 7 & $(1,2,2,2,3)$; $4,5$ & $\mk{so}(10)\oplus \mk{su}(2)\oplus \mk{u}(1)$ & 31 & $(7,5,4,2,1)$ & 12 & 19\\
141 & 7 & $(1,2,2,3,3)$; $4,6$ & $\mk{e}_{6}\oplus \mk{su}(2)$ & 39 & $(7,6,4,4,1,1)$ & 16 & 23\\
142 & 7 & $(1,2,3,4,5)$; $6,8$ & $\mk{e}_{7}$ & 59 & $(7,7,6,5,3,3,1,1)$ & 26 & 33\\
143 & 7 & $(1,2,2,3,4)$; $5,6$ & $\mk{e}_{6}\oplus \mk{u}(1)$ & 41 & $(7,6,5,3,2,1)$ & 17 & 24\\
155 & 8 & $(1,2,2,3)$; $7$ & $\mk{e}_{6}\oplus \mk{su}(2)\oplus \mk{u}(1)$ & 50 & $(8,6,6,4,3,1,1)$ & 21 & 29\\
157 & 8 & $(1,2,3,4)$; $9$ & $\mk{e}_{7}\oplus \mk{u}(1)$ & 70 & $(8,7,7,5,5,3,2,1,1)$ & 31 & 39\\
167 & 9 & $(1,1,3,3,3)$; $4,6$ & $\mk{so}(16)\oplus \mk{u}(1)$ & 49 & $(9,7,6,4,2,1)$ & 20 & 29\\
168 & 9 & $(1,1,3,3,5)$; $6,6$ & $\mk{so}(18)$ & 57 & $(9,8,7,4,3,2)$ & 24 & 33\\
172 & 9 & $(1,1,1,3,3)$; $4,4$ & $\mk{su}(9)\oplus \mk{u}(1)$ & 33 & $(9,6,4,2)$ & 12 & 21\\
174 & 10 & $(1,1,3,3)$; $7$ & $\mk{so}(18)\oplus \mk{u}(1)$ & 64 & $(10,8,7,6,3,2,1)$ & 27 & 37\\
\hline
\end{tabular}
\caption{The quasi-homogeneous rank-three hypersurfaces and complete intersections, with the weights of the coordinates and the degrees of the equations; the general member is quasi-smooth and isolated, with $\mu=\tau$, and a sparse member is given in the ancillary files. $\dim T^1_{-k}$ is the number of first-order deformations whose parameter has weight $k$: $\dim T^1_{-1}=f$ mass parameters, and $\hat r=\dim T^1_{<-1}$ Coulomb branch operators of dimension $k\geq2$ of the 4d $\mc{N}=2$ SCFT of type IIB superstring on $X$. In all cases $\mu=2\hat r+f$ and $d_H=\hat r+f=(\mu+f)/2$.}
\label{t:spectra3}
\end{table}

\paragraph{Higgs branches.} For the 119 quasi-homogeneous models that are not complete intersections, the Higgs branch is zero-dimensional for 18 theories. The base $\Def^-(X)$ is a point for \#1, \#2, \#4 and \#5, and its reduction is a point for \#7, \#8, \#9, \#11, \#14, \#17--\#21, \#39, \#40, \#46 and \#47. The Higgs branch has one positive-dimensional component for 59 theories, of dimension $\dim T^1_{<0}$ for the 16 unobstructed ones, among them all 8 quasi-homogeneous Pfaffians. It has two components for 33 theories and three components for 9 theories (table~\ref{t:rank3-summary}). Several cones occur only in codimension four to eight. In codimension four, i.e.\ for the 13 quasi-homogeneous models with nine equations, there are always exactly two Higgs branch components, of dimensions $\dim T^1_{<0}-1$ and $\dim T^1_{<0}-2$. The corresponding components of the deformation base meet in dimension $\dim T^1_{<0}-3$. The base is cut out by two equations of the same weight, as for the cone over the sextic del Pezzo surface. This resembles the two deformation families, ``Tom'' and ``Jerry'', of the Fano threefolds of codimension four of ref.~\cite{Brown:2012}: identifying the corresponding compactifications requires additional geometric input. For the 27 complete intersections among the models of \#1--\#181, including \#166, the dictionary of section~\ref{sec:dictionary} predicts dimension $(\mu+f)/2$. The five class III Pfaffians that are not quasi-homogeneous are unobstructed~\cite{Waldi:1979}, which does not determine their physical Higgs branch dimension or component structure (remark~\ref{rem:chi}), and we leave a calculation from the equations for the other 30 non-complete-intersection models of classes II and III among \#1--\#181 that are not quasi-homogeneous, those of appendices~\ref{sec:vertexrings} and~\ref{app:unprojection}, for future work. The magnetic quivers of ref.~\cite{VanBeest:2020kxw} give $d_H$ for 27 theories for which the equations give no dimension (table~\ref{t:rank3-summary}): \#186--\#189, \#193--\#196, \#198--\#205 and \#214--\#216, and, from general-rank quivers, \#103, \#124, \#125, \#133, \#134, \#145, \#150 and \#152. For the eight theories with one antisymmetric hypermultiplet we use table~15 of ref.~\cite{VanBeest:2020kxw} at $N=4$. For the theories with two antisymmetric hypermultiplets we use its rank-specific table~19 and the gauge dualities of appendix~\ref{app:summary}. Each connected unitary magnetic quiver contributes a cone of quaternionic dimension $\sum_i r_i-1$, where $r_i$ are the gauge-node ranks and the diagonal $U(1)$ decouples. We include the separate cones in table~\ref{t:rank3-summary}, also when the ancillary entry gives only the maximum.

\paragraph{Flavor symmetry and gauge theory descriptions.} 154 of the theories \#1--\#181 have a non-abelian flavor symmetry, and for 21 of them with $f>0$ the algebra $\mk{g}_F$ is semisimple. The largest algebra is $\mk{so}(24)$ (\#181), and exceptional factors occur for \#141 ($\mk{e}_6\oplus\mk{su}(2)$), \#142 ($\mk{e}_7$), \#143 ($\mk{e}_6\oplus\mk{u}(1)$), \#155 ($\mk{e}_6\oplus\mk{su}(2)\oplus\mk{u}(1)$), \#157 ($\mk{e}_7\oplus\mk{u}(1)$) and \#166 ($\mk{e}_7\oplus\mk{su}(2)^{\oplus2}$). To find gauge theory descriptions, we match the triple intersection numbers of all 508 chambers with the cubic prepotential at zero mass~\cite{Intriligator:1997pq} of $SU(4)_k+N_f\Fl+N_a\AS$ with $N_a\le3$, of $Sp(3)$ with fundamental, antisymmetric and $\frac12\Lambda^3$ hypermultiplets, and of $SO(7)+N_v\,\mbf{7}+N_s\,\mbf{8}$, in each of the chambers into which the hypermultiplet weights cut the Weyl chamber. For a subset of the theories, the chambers reproduce all chambers of a gauge theory, and those of no other theory do: $Sp(3)+N_f\Fl$ with $N_f\le10$, pure $SO(7)$ (\#13), $SO(7)+1\,\mbf{8}$ (\#32), 25 theories $SU(4)_k+N_f\Fl$ and 16 theories $SU(4)_k+1\AS+N_f\Fl$. For further theories in the series of ref.~\cite{Bhardwaj:2019jtr} that continue them, $SU(4)_{5-N_f/2}+N_f\Fl$, $SU(4)_{4-N_f/2}+1\AS+N_f\Fl$ and $SU(4)_{5-N_f/2}+1\AS+N_f\Fl$, only some of the chambers of the gauge theory occur at zero mass, but the member of the series has the flavor symmetry algebra of the gauge theory, while the other theories with the same triple intersection numbers in one chamber do not. This simple-group analysis, including \#176, \#179, \#180 and \#181 at the top of these series, gives gauge theory descriptions for 86 theories, which we list in table~\ref{t:rank3-summary}. They include \#8 ($SU(4)_2$), which shares its prepotential with \#17, and \#11 and \#12, which share the prepotential of pure $Sp(3)$ and correspond to the two values of $\theta$. The compact-surface calculation in algorithm~\ref{alg:flavor} gives simply-laced factors throughout this list. The non-simply-laced algebras of ref.~\cite{Bhardwaj:2020avz} in rank three occur for theories without a phase that satisfies (A0)--(A3), among \#182--\#270.

\paragraph{Quiver gauge descriptions.}
Here a link between two gauge nodes denotes one full bifundamental hypermultiplet, and $[p]$ denotes $p$ fundamentals at the adjacent node. A quiver can be weakly coupled in a chamber with nonzero masses even when its gauge rulings are absent in the listed chamber at zero mass. For example, the $(D_6,D_6)$ descendants \#168, \#162, \#148 and \#129 have the three-node $SU(2)$ quiver with $4,3,2,1$ end fundamentals, respectively. Removing the last fundamental gives \#102 and \#106 for the two signs of its mass. The two blowdowns of the left surface are exhibited in ref.~\cite[eqs.~(4.67)--(4.70)]{Bhardwaj:2019jtr}, and the theta angles and flavor algebras are given in refs.~\cite[eqs.~(7)--(9)]{Apruzzi:2019vpe} and~\cite[table~21]{VanBeest:2020kxw}. In several further chambers an extra unmarked blow-up lies on the middle ruled surface. Its exceptional curve has charge under that node only and adds one middle fundamental. This gives, for instance, \#130 and \#141 from \#102, and \#135 and \#140 from \#106, with one and two such blow-ups, respectively.

For the cyclic triangles, the $T_4$ web supplies the frame $[4]-SU(3)_0-SU(2)-[2]$ for \#169~\cite[eq.~(4.5)]{Eckhard:2020jyr}. Integrating out an end fundamental on the $SU(3)$ node shifts its Chern--Simons level by $\pm\frac12$. The two signs remove opposite ends of the corresponding stack in the web. A different ruling of the parent gives three $SU(2)$ nodes with a half-hypermultiplet in $(\mbf2,\mbf2,\mbf2)$ and two fundamentals at each node~\cite[section~4.1]{Eckhard:2020jyr}. The half-hypermultiplet has no independent mass parameter. We retain the cyclic order of the marked curves when following these decouplings.

In particular, removing both ordinary fundamentals at each node gives \#60. For the toric unitary quivers we glue the surface fans along the marked rays, check projectivity, their ten triple intersections and their boundary flavor algebra, and triangulate the polygon in strips~\cite[section~3.4]{Closset:2018bjz}. An internal column of length $n\geq2$ gives an $SU(n)$ node. The end columns supply fundamental matter, with a terminal sequence $2,1,0$ giving two doublets. For upper and lower column heights $t_j,b_j$, the $SU(3)$ level is $\frac12\Delta^2(t+b)_j$, up to conjugation. We orient it to be nonnegative and specify an unflavored $SU(2)$ end angle by decoupling the neighboring length-three stack at its upper endpoint. For example, \#68 and \#73 both give $SU(3)_2-SU(2)$, with end angles $0$ and $\pi$, respectively. The flopping curves and the general ruling fibers persist as the marked points move, since their normal bundles have vanishing $H^1$, in the threefold and on the ruled surface respectively.

Other quivers can be read directly from the marked surfaces. In chambers 116a and 120a, flop one of the three points on the right gluing fiber of the middle $\mb F_0$ to the adjoining plane. On the middle surface the pencil $|e+f-E_R-E_G|$, through a remaining point on that fiber and a general point, meets the left and right gluing curves in degrees $1$ and $0$. With the left ruling and the pencil of lines on the blown-up plane, this gives $[2]-SU(3)_2-SU(2)_0$ and $[3]-SU(3)_{5/2}-SU(2)_0$, respectively. The levels follow from the mixed cubic. In \#131 and \#142 a pencil of conics on the middle surface gives three and four doublets on the $SU(2)$ end of $SU(3)_2-SU(2)$. In 48a the rulings after flopping the point on the right double curve give $Sp(2)\times SU(2)$. The split fiber has weights of $(\mbf4,\mbf2)$. In 123a two flops give $Sp(2)\times SU(2)$ with four $(\mbf4,\mbf1)$, a half $(\mbf5,\mbf2)$ and a half $(\mbf1,\mbf2)$. Here $\mbf5=\Lambda^2_0\mbf4$. Removing successive $(\mbf4,\mbf1)$ gives \#100, \#77 and \#52. The two endpoints \#25 and \#26 reproduce the rank-two $Sp(2)_0$ and $Sp(2)_\pi$ surfaces on decoupling the $SU(2)$ node, fixing the two $Sp(2)$ angles. With $u>v>0$ the $Sp(2)$ Cartan parameters and $R$ the $SU(2)$ parameter, the split curves select $u-v<R<u+v$. The cubic in this chamber distinguishes the weights $0,\pm(u+v),\pm(u-v)$ of the $\mbf5$ from the weights of the $\mbf4$.

In the multiply glued series \#206--\#208 and \#219, the right-hand $\mb F_2$ has two marked fibers, each blown up twice. Denote the points by $x_1,x_2$ and $y_1,y_2$. The pencil $|e+2f-x_1-y_1|$ has square zero and canonical degree $-2$ and pairs trivially with the three gluing curves on this surface. Together with the ordinary rulings of $S_L$ and $S_M$ it gives the Cartan matrix of $Sp(2)\times SU(2)$. The exceptional classes $x_2,y_2$ supply bifundamental weights, and the additional unmarked blow-ups supply $2,1,0,3$ fundamentals of $SU(2)$, respectively~\cite[eqs.~(4.125), (4.135)]{Bhardwaj:2019jtr}. For \#48 and \#208, decoupling $(\mbf4,\mbf2)$ at positive mass gives odd and even Hirzebruch parity on the $SU(2)$ surface, respectively. This fixes the end angles $\pi$ and $0$. For \#230--\#245 we use the $SU(4)$ ruling of section~\ref{sec:flavor}, and for \#263 and \#264 we use the mass deformations of the triality-twisted parent~\cite[eq.~(4.185)]{Bhardwaj:2019jtr}\cite[eqs.~(2.50), (3.97), (3.98)]{Bhardwaj:2020avz}.

For \#24, \#49 and \#246--\#253, flop the two marked exceptional curves on $S_L$ in ref.~\cite[eqs.~(4.162), (4.165)]{Bhardwaj:2019jtr}. On $S_R$ this gives two infinitely near pairs $(x_i,y_i)$. The pencil $e_R+2f_R-x_1-y_1$ pairs trivially with the four gluing curves. Together with $f_L,e_M$ its charges are $(-2,1,0),(3,-2,0),(0,0,-2)$. The resulting $G_2\times SU(2)$ gauge theory has matter
\begin{equation}
\label{eq:g2-su2-matter}
t(\mbf7,\mbf1)+\tfrac12(\mbf7,\mbf2)+(s+\tfrac12)(\mbf1,\mbf2),
\end{equation}
where $t,s$ count the unmarked blow-ups on $S_L,S_R$. The half-hypermultiplicities follow by matching the flopped cubic to the weights $0,\pm a,\pm b,\pm c$ of the $\mbf7$, where $a=b+c$. The independent masses and gauge couplings give $f=t+s+2$. For \#259--\#262 the zero-mass cubic also occurs for $Sp(3)+\Lambda^3+(q+1)\Fl$, $q=3,2,1,0$. This gauge theory has $q+3$ mass parameters, whereas the four distinct gluing curves of ref.~\cite[eq.~(4.182)]{Bhardwaj:2019jtr} give $q+1$. The geometry in ref.~\cite[eqs.~(3.82), (3.83)]{Bhardwaj:2020avz} has two repeated pairs of curves. We leave these four assignments open.

Among the self-glued entries, \#265, \#266 and \#268 descend from the gauge phase $SU(4)_0+\mbf{Sym}+2\Fl$ of the exchange-twisted KK theory~\cite[eqs.~(2.9), (2.111), (4.32)]{BhardwajZafrir:2020gauge}. Removing one fundamental gives $|k|=\frac12$. Removing both with equal or opposite signs gives $|k|=1$ or $k=0$, respectively. The gluings of ref.~\cite[eqs.~(4.188), (4.192)]{Bhardwaj:2019jtr} distinguish the latter two cases. In \#266 the curve charges generate the full compact charge lattice, while in \#268 $S_L+S_R$ pairs evenly with every curve and the lattice has index two. This agrees with the residual one-form symmetry $\mb Z_{\gcd(4,2,k)}$ of $SU(4)_k+\mbf{Sym}$~\cite{Morrison:2020ool}. Their isolated singularity descriptions remain open.

\paragraph{Comparison with the literature.} Our results agree with those of refs.~\cite{Cabrera:2018jxt,Closset:2020scj,Bourget:2020gzi,vanBeest:2020kou,VanBeest:2020kxw,Akhond:2022jts,Mu:2023uws,DeMarco:2026jyj} for the Higgs branch dimensions, of refs.~\cite{Eckhard:2020jyr,Bhardwaj:2020avz,VanBeest:2020kxw} for the flavor symmetries of $T_4$, of the 86 gauge theories among \#1--\#181 and of the gauge theories identified among \#182--\#270, and of ref.~\cite{Bhardwaj:2020phs} for the 1-form symmetries, except for the magnetic quivers of ref.~\cite{VanBeest:2020kxw} for five theories and, as in rank two, for the models of the rank-three $E_8$ and $E_5$ theories of refs.~\cite{Closset:2020scj,Mu:2023uws}, which have $b_3=4$, $f=8$ and 5 and $d_H=3h^\vee-1=89$ and 23, while our models have $f=9$ and 6 and $d_H=3h^\vee=90$ and 24; for $E_8$, $\mu=170$, while ours is 171. For the general-rank quivers of ref.~\cite{VanBeest:2020kxw}, we read off the flavor symmetry from the balanced nodes at $N=4$, e.g.\ $\mk{su}(9)\oplus\mk{u}(1)$ for \#171 instead of the $\mk{su}(8)\oplus\mk{u}(1)^{\oplus2}$ stated for general rank.

We find differences with ref.~\cite{VanBeest:2020kxw} for \#80 ($SU(4)_{3/2}+3\Fl$), \#127 ($SU(4)_{3/2}+5\Fl$) and \#185 ($SU(4)_2+2\AS+4\Fl$). The quivers of \#80 and \#127 are general-rank quivers, which ref.~\cite{VanBeest:2020kxw} derives for large rank. For \#80, our component dimensions agree with ref.~\cite{Cabrera:2018jxt}, since $|k|<4-N_f/2$. For \#127, our dimensions $7\cup6$ (table~\ref{t:rank3-summary}) agree with the quivers at $N_c=4$ in table 7 of ref.~\cite{Cabrera:2018jxt}. At $N=3$, the general-rank quiver of ref.~\cite{VanBeest:2020kxw} gives $4\cup3$ for $SU(3)_{3/2}+3\Fl$, while the rank-two quiver of ref.~\cite{VanBeest:2020kxw} and \#28 give $3\cup2$. Similarly, the general-rank quivers of \#126 and \#146 give smaller cones of dimensions 5 and 9, instead of 6 and 11, and at $N=3$ the quiver of \#146 gives a smaller cone of dimension 4 for $SU(3)_2+4\Fl$, instead of the 5 of the rank-two quiver and of \#31. The quiver of \#185, however, is one of the explicit $SU(4)$ quivers. For \#182--\#189, i.e.\ $SU(4)_{m/2}+2\AS+(8-m)\Fl$ with $1\le m\le8$, these give $d_H=2h^\vee+3$, with $h^\vee$ the dual Coxeter number of the largest simple factor of $\mk{e}_{9-m}$; our values for \#182--\#184 follow this pattern, while our model of \#185, a complete intersection with $\mu=33$, gives one more. We leave this difference open.

\section{Discussion}
\label{sec:discussion}

In this paper, we presented an algorithm that derives the equations of the isolated canonical threefold singularity of a 5d SCFT from its Coulomb branch data, i.e.\ from the triple intersection numbers and the topology of the compact divisors of a crepant resolution, and we applied it case by case to all known 5d SCFTs of rank two and three. The key point is that every ray of the chamber of a phase defines a grading of the singularity, by the vanishing orders along the compact divisors. On a ray on which all divisors but one, $V$, have zero volume, the singularity degenerates to the Seifert cone over $V$. Its Hilbert series follows from the triple intersection numbers by the Riemann-Roch formula~\eqref{RR}, and its equations follow from the positions of the gluing curves and of the blown-up points on $V$. The singularity is a deformation of the Seifert cone by terms of positive weight, which are absent when the collapsed divisors form toric resolutions of quotient singularities, and which are otherwise fixed by the curves and divisors of the phase over finitely many special points. On the ray through $(1,\dots,1)$, when $-E$ is nef, the same argument gives the (weighted) tangent cone, the cone over the anticanonical model of $E$, and the singularity is a deformation of the tangent cone with the blow-up predicted by the phase, which we constructed in normal form in low codimension and by parallel Kustin-Miller unprojection in high codimension. None of these steps requires the divisors of the phase to be smooth or to be glued along single curves: phases with non-normal divisors and with multiply glued divisors lead to special points of the Seifert cone, and they are treated in the same way.

As input, we used the classification of ref.~\cite{Bhardwaj:2019jtr}, which we checked against an independent enumeration of the phases with smooth divisors glued along single curves, with their triple intersection numbers and flavor symmetry algebras, and we found two geometries of that classification that lead to the same singularity. Altogether, we obtained explicit isolated canonical singularities for 64 of the 68 rank-two and 264 of the 270 rank-three theories: 43 and 129 quasi-homogeneous Seifert cones (class I), 16 and 86 deformed Seifert cones (class II), and 5 and 49 deformed tangent cones (class III). The remaining theories are those whose geometries contain a self-glued surface and pure $SU(3)_8$. From the equations, we computed the Milnor numbers of the hypersurfaces and complete intersections, the Higgs branch dimensions of the quasi-homogeneous models, with up to three components, and the 1-form symmetries of the deformed Seifert cones \#49--\#64 and \#182--\#264, and we found that the singularities of the rank-two and rank-three $E_n$ theories are deformed double and triple covers of the rank-one $E_n$ cones. There are a number of open questions for future work.

\begin{itemize}

\item \emph{Higgs branches.} For most of the deformed Seifert cones and deformed tangent cones that are not complete intersections, the singularities that we constructed have no $\mb{C}^*$-action with a crepant weighted blow-up, and for the five Pfaffians of class III we only know that the deformation functor is unobstructed. Without such a grading there is no weight that singles out the relevant deformations. A natural candidate for the Higgs branch component dimension is eq.~\eqref{dH-chi}, which agrees with $(\mu+f)/2$ for complete intersections and with the examples of remark~\ref{rem:chi}. It would be interesting to prove this relation and to compute the Euler numbers of the Milnor fibers of these singularities. For the rank-two and rank-three $E_n$ theories with $n\geq5$, $d_H=(\mu+f)/2=Nh^\vee(E_n)$ with $N=2,3$ is the dimension of the moduli space of $N$ $E_n$-instantons on $\mb{C}^2$ including its center of mass, numerically matching the contribution of the singlet in $\Lambda^2(\mbf{2N})=\AS\oplus\mbf{1}$ of the gauge theory description $Sp(N)+1\AS+(n-1)\Fl$, while the quasi-homogeneous models of refs.~\cite{Closset:2020scj,Mu:2023uws}, which have $b_3=2N-2$, give the centered moduli-space dimension. It would be interesting to understand whether a free hypermultiplet accounts for this dimension difference and the relation between the two kinds of models. Similarly, for $G_2+5\Fl$ our model and that of ref.~\cite{Closset:2020scj} give $d_H=38$ and 32, and both satisfy the lower bound~\eqref{G2-bound}. The remaining comparisons with the literature agree, except for $G_2+N_f\Fl$ with $N_f=3,4,5$, where the quivers of ref.~\cite{VanBeest:2020kxw} violate this bound, for \#185, and for the general-rank quivers of \#80, \#126, \#127 and \#146 evaluated at $N=4$ (sections~\ref{sec:rank2} and~\ref{sec:rank3}). It would be interesting to settle the case of \#185, to determine the intersections of the cones and their Hasse diagrams, e.g.\ from the stratification of the deformations as in ref.~\cite{DeMarco:2026jyj}, and to compare them with the magnetic quivers of all rank-two and rank-three theories~\cite{Cabrera:2018jxt,vanBeest:2020kou,VanBeest:2020kxw,Bourget:2020asf,Bourget:2020gzi}.

\item \emph{Higher rank SCFTs.} There is no fundamental obstacle in applying the algorithm in the paper to higher rank 5d SCFTs with $r>3$, when a purely geometric description for its Coulomb branch exists. 

\end{itemize}

\acknowledgments
The author thanks Xin Gao, Sung-Soo Kim, Xiao Liu, Go Noshita, Peihe Yang, Bohao Zhuang for discussions. This work is supported by National Natural Science Foundation of China under Grant No. 12422503. AI tools were used for assistance in the project.

\paragraph{Data Availability} The ancillary data files are downloadable on the Zenodo webpage \href{https://doi.org/10.5281/zenodo.24784080}{https://doi.org/10.5281/zenodo.24784080}.

\appendix

\section{Proofs of the propositions}
\label{app:proofs}

In this appendix, we prove the propositions of section~\ref{sec:algorithm}. Throughout, $X$ is an affine representative of the singularity and $\pi\colon\tX\to X$ is projective. Since $X$ is Gorenstein and $\pi$ is crepant, $K_{\tX}\sim0$. The compact divisors $S_i$ are prime divisors on the smooth threefold $\tX$, possibly non-normal, and $C_{ij}=S_j|_{S_i}$ are the gluing curves as Cartier divisors on $S_i$, which are reduced in all our phases. Intersection numbers on a non-normal surface are computed on its normalization. In the phases of section~\ref{sec:phases}, every normal surface $S_i$ is smooth, so that the surviving surface $V$ of a usable vertex is smooth.

We use the following standard results of the minimal model program~\cite{Kollar:1998}: the relative basepoint-free theorem; Kawamata-Viehweg vanishing for klt pairs, i.e.\ $R^i\rho_*\mc{O}_Y(N)=0$ for $i>0$ if $(Y,B)$ is klt, $\rho\colon Y\to Z$ is projective and $N$ is an integral $\mb{Q}$-Cartier Weil divisor such that $N-K_Y-B$ is $\rho$-nef and $\rho$-big; the negativity lemma; the facts that klt singularities are rational and that the boundary $\bar V$ of a plt pair $(Y,\bar V)$ is normal; and the fact that a pair is plt if it is the quotient of a plt pair by a finite group that acts freely in codimension one. Moreover, we use Demazure's description of normal graded rings~\cite{Demazure:1988}. For a normal projective variety $Z$ and an ample $\mb{Q}$-Cartier $\mb{Q}$-divisor $\bar D$ on $Z$, the ring
\be
\label{Demazure-ring}
R(Z,\bar D)=\bigoplus_{n\geq0}H^0\big(Z,\mc{O}_Z(\lfloor n\bar D\rfloor)\big)
\ee
is normal with $\Proj R(Z,\bar D)=Z$, every normal positively graded ring $R$ with $R_0=\mb{C}$ is of this form, $(R_f)_n=H^0(D_+(f),\mc{O}_Z(\lfloor n\bar D\rfloor))$ for homogeneous $f\in R_+$, and $H^{i+1}_{\mk{m}}(R)=\bigoplus_{n\in\mb{Z}}H^i(Z,\mc{O}_Z(\lfloor n\bar D\rfloor))$ for $i\geq1$. If $\bar D=\sum_l\frac{p_l}{q_l}\Gamma_l$ with coprime integers $p_l,q_l$, $q_l>0$, and $\bar D'=\sum_l\frac{q_l-1}{q_l}\Gamma_l$, then the graded canonical module of $R=R(Z,\bar D)$ is~\cite{Watanabe:1981}
\be
\label{Watanabe-KR}
K_R=\bigoplus_{n\in\mb{Z}}H^0\big(Z,\mc{O}_Z(\lfloor K_Z+\bar D'+n\bar D\rfloor)\big)\,.
\ee

\subsection{Single-surface vertices}
\label{app:proof-vertex}

Normalize $a_k=1$ and write $\bar V$ for the image of $V$ in the contraction $Y_a$. The section ring in the statement is
\[
R(V,\Delta)=\bigoplus_{n\geq0}H^0\Big(V,-nK_V-\sum_{j\neq k}\lceil na_j\rceil C_{kj}\Big).
\]
\begin{restatedproposition}{prop:vertex}
Let $a$ be a single-surface vertex with surviving surface $V=S_k$, let $C_j=C_{kj}$ be the gluing curves of $V$, and put $\Delta=\sum_ja_jC_j$.
\begin{enumerate}
\item Restriction to $V$ defines an injective homomorphism of graded rings from $\gr_a\mc{O}_X$ to the ring $R(V,\Delta)$ of eq.~\eqref{intro-RVDelta}.
\item Suppose that the pair $(Y_a,\bar V)$ is, locally analytically along $\bar V$, a cyclic quotient of $(\mb{C}^3,\{x_3=0\})$; i.e.\ $Y_a$ has only cyclic quotient singularities and transverse $A_{m-1}$ singularities along $\bar V$, and $\bar V$ is the image of a coordinate hyperplane in every local quotient chart. Then $\gr_a\mc{O}_X=R(V,\Delta)$. In particular, $X_a=\Spec R(V,\Delta)$ is a normal Gorenstein singularity with $a$-invariant~\cite{Goto:1978} $-1$, and $\Proj R(V,\Delta)=\bar V$.
\item Under the assumption of item 2, let $P\in\bar V$ be a point of type $\frac1n(w_1,w_2,w_3)$ with $\bar V=\{x_3=0\}$. The surfaces $S_j$ over $P$ correspond to the junior elements $g^l=\frac1n(\overline{lw_1},\overline{lw_2},\overline{lw_3})$ of $\mu_n$~\cite{Ito:1994zx,Reid:1987}, where $\overline{m}=m\ (\mathrm{mod}\ n)$, and the coefficient of $S_j$ is $a_j=\overline{lw_3}/n$. Along a curve of transverse $A_{m-1}$ singularities, the $m-1$ ruled surfaces have coefficients $\frac{m-1}m,\frac{m-2}m,\dots,\frac1m$, starting from the one adjacent to $V$.
\end{enumerate}
\end{restatedproposition}

Let $a$ be a single-surface vertex with surviving surface $V=S_k$, normalized to $a_k=1$, and let $\mathfrak{D}_a=\sum_ia_iS_i$ and $J_a=-\mathfrak{D}_a$ as in section~\ref{sec:filtration}. We first construct the contraction $g$ of section~\ref{sec:filtration}.

\begin{lemma}
\label{lem:contraction}
There is a projective birational morphism $g\colon\tX\to Y_a$ over $X$, with $Y_a$ normal and $g_*\mc{O}_{\tX}=\mc{O}_{Y_a}$, that contracts exactly the curves $\Gamma$ with $J_a\cdot\Gamma=0$. Let $\rho\colon Y_a\to X$ be the induced morphism and $\bar V=g(V)$. Then:
\begin{enumerate}
\item $\rho$ is an isomorphism over $X\setminus\{0\}$, and $\rho^{-1}(0)=g(E)=\bar V$ is a surface;
\item every $S_j$ with $j\neq k$ is mapped onto a curve or a point, and $g|_V\colon V\to\bar V$ is birational and contracts exactly the curves of $V$ on which $D=J_a|_V$ is trivial; if $V$ is normal, the normalization of $\bar V$ is the contraction of these curves;
\item $\bar V$ is $\mb{Q}$-Cartier, $-\bar V$ is $\rho$-ample and $g^*\bar V=\mathfrak{D}_a$;
\item $K_{Y_a}\sim0$, $g$ is crepant, and $Y_a$ has canonical, hence rational, singularities.
\end{enumerate}
\end{lemma}

\begin{proof}
Since $K_{\tX}\sim0$, $J_a$ is $\pi$-nef, and every divisor is $\pi$-big for the birational morphism $\pi$, the relative basepoint-free theorem shows that $bJ_a$ is Cartier and $\pi$-generated for some $b>0$. Let $Y_a=\Proj_X\bigoplus_{n\geq0}\pi_*\mc{O}_{\tX}(nbJ_a)$ and let $g\colon\tX\to Y_a$ be the induced morphism. Then $Y_a$ is normal, $g_*\mc{O}_{\tX}=\mc{O}_{Y_a}$ and $bJ_a=g^*H$ for a $\rho$-ample Cartier divisor $H$, so that $g$ contracts exactly the curves with $J_a\cdot\Gamma=0$. Since $J_a$ is supported on $E$, $g$ is an isomorphism over $X\setminus\{0\}$, and $\rho^{-1}(0)=g(E)$.

For every $i$, $bJ_a|_{S_i}$ is the pull-back of the ample divisor $H|_{g(S_i)}$, so that $g(S_i)$ is a surface if and only if $\vol_i(a)=\frac12(J_a|_{S_i})^2>0$. By eq.~\eqref{single-surface}, $\bar V$ is a surface and every $S_j$ with $j\neq k$ is mapped onto a curve or a point. Since $g_*g^*H=H$ and $g_*\mathfrak{D}_a=\bar V$, we have $H\sim-b\bar V$, so that $\bar V$ is $\mb{Q}$-Cartier and $-\bar V$ is $\rho$-ample. The divisor $g^*\bar V-\mathfrak{D}_a$ is $g$-exceptional and numerically trivial on the fibers of $g$, hence zero by the negativity lemma. Since all $a_i>0$, the support $g^{-1}(\bar V)$ of $g^*\bar V$ is $E$, so that $g(E)=\bar V$, which completes items~1 and~3.

The curves of $V$ that $g$ contracts are those with $D\cdot\Gamma=0$, which are finitely many since $D$ is nef and big, and the other surfaces are mapped onto curves and points. By Zariski's main theorem, $g$ is an isomorphism over the complement of finitely many curves and points of $\bar V$, so that $g|_V$ is birational. If $V$ is normal, the Stein factorization of $g|_V$ identifies the normalization of $\bar V$ with the contraction of the $D$-trivial curves, which gives item~2. Finally, $K_{Y_a}=g_*K_{\tX}\sim0$ and $K_{\tX}=g^*K_{Y_a}$. Every divisor that is exceptional over $Y_a$ is either one of the $S_j$, with discrepancy zero, or exceptional over the smooth $\tX$, with positive discrepancy. Hence $Y_a$ is canonical, and in particular klt and rational.
\end{proof}

For $n\geq0$, we put
\be
\label{Ln}
\mc{L}_n=\mc{O}_{\tX}\big(-\lceil n\mathfrak{D}_a\rceil\big)=\mc{O}_{\tX}\Big(-nV-\sum_{j\neq k}\lceil na_j\rceil S_j\Big)\,,
\ee
so that $I_n(a)=H^0(\tX,\mc{L}_n)$. Since $\omega_V=\mc{O}_V(V)$ by adjunction, $\mc{L}_n|_V$ is the line bundle $\mc{O}_V(-nK_V-\sum_j\lceil na_j\rceil C_j)=\mc{O}_V(\lfloor nD\rfloor)$, and $R_n=H^0(V,\mc{L}_n|_V)$ is the degree-$n$ part of $R(V,\Delta)$; for a non-normal $V$, we take this as the definition of $R(V,\Delta)$. The multiplication of $R(V,\Delta)$ is induced by the inclusions $\mc{L}_m\otimes\mc{L}_n\subset\mc{L}_{m+n}$.

\begin{proof}[Proof of proposition~\ref{prop:vertex}]
\emph{Item 1.} Let $h$ be a non-zero function on an open subset $U\subset Y_a$, and write $\mathrm{div}(h)=c\bar V+B$ with $c=\mathrm{ord}_{\bar V}(h)=\mathrm{ord}_V(g^*h)$ and $B\geq0$ not containing $\bar V$. Since $\bar V$ is $\mb{Q}$-Cartier, so is $B$, and $g^*B\geq0$. By lemma~\ref{lem:contraction},
\be
\label{ord-ineq}
\mathrm{div}(g^*h)=c\,\mathfrak{D}_a+g^*B\geq c\,\mathfrak{D}_a\,,\qquad\text{i.e.}\qquad \mathrm{ord}_{S_j}(g^*h)\geq a_j\,\mathrm{ord}_V(g^*h)\,.
\ee
Hence a function belongs to $I_n(a)$ if and only if it vanishes to order at least $n$ along $V$. For $h\in I_n(a)$, the restriction $h|_V\in R_n$ is zero if and only if $\mathrm{ord}_V(h)\geq n+1$, i.e.\ if and only if $h\in I_{n+1}(a)$. Therefore restriction to $V$ induces injective maps $I_n(a)/I_{n+1}(a)\to R_n$, which are compatible with the products.

\emph{Item 2.} Let $B/\mu$ be a local chart of $(Y_a,\bar V)$ at a point $P\in\bar V$, where $B\subset\mb{C}^3$ is a ball and $\mu$ is a finite cyclic group that acts diagonally, with $\bar V$ the image of $H=\{x_3=0\}$. Dividing by the subgroup generated by quasi-reflections, we may assume that $\mu$ contains none, so that the quotient map $q\colon B\to B/\mu$ is unramified in codimension one, in particular at the generic point of $H$. Since $K_{Y_a}$ is Cartier, a generator of $\omega_{Y_a}$ pulls back to a $\mu$-invariant form $u\,dx_1\wedge dx_2\wedge dx_3$ with $u(0)\neq0$, and hence $\mu\subset SL(3,\mb{C})$. An element of $\mu$ that acts trivially on $H$ then acts trivially on $x_3$, so that $\mu$ acts faithfully on $H$.

The pair $(B,H)$ is plt, hence so is $(Y_a,\bar V)$. By lemma~\ref{lem:contraction}, $K_{\tX}+V+\sum_{j\neq k}a_jS_j=g^*(K_{Y_a}+\bar V)$, so that $(\tX,V+\sum_ja_jS_j)$ is plt as well. In particular all $a_j<1$, and $V$ is normal.

By eq.~\eqref{ord-ineq}, $g_*\mc{L}_n=\mc{O}_{Y_a}(-n\bar V)$, the reflexive sheaf of functions that vanish to order at least $n$ along $\bar V$, and $I_n(a)=H^0(Y_a,\mc{O}_{Y_a}(-n\bar V))$. Let $\mc{Q}_n=\mc{O}_{Y_a}(-n\bar V)/\mc{O}_{Y_a}(-(n+1)\bar V)$. Since $-(n+1)\bar V-K_{Y_a}$ is $\rho$-ample and $Y_a$ is klt, Kawamata-Viehweg vanishing gives $R^i\rho_*\mc{O}_{Y_a}(-(n+1)\bar V)=0$ for $i>0$. Since $X$ is affine, the map $I_n(a)\to H^0(\bar V,\mc{Q}_n)$ is onto with kernel $I_{n+1}(a)$, so that
\be
\label{grn-Qn}
\gr_a\mc{O}_X=\bigoplus_{n\geq0}H^0(\bar V,\mc{Q}_n)\,.
\ee
In the chart $B/\mu$, $\mc{O}_{Y_a}(-n\bar V)$ consists of the invariant functions that are divisible by $x_3^n$, since $q$ is unramified along $H$, and taking invariants is exact. Hence
\be
\label{Qn-local}
\mc{Q}_n|_{H/\mu}=\big(x_3^n\,\mc{O}_H\big)^\mu\,,
\ee
the sheaf of functions $f$ on $H$ such that $f\,x_3^n$ is invariant. It is a direct summand of the reflexive sheaf $(q|_H)_*\mc{O}_H$, so that $\mc{Q}_n$ is a reflexive sheaf of rank one on the normal surface $\bar V$.

Let $\nu=g|_V\colon V\to\bar V$. Restriction to $V$ defines a homomorphism $\mc{Q}_n\to\nu_*(\mc{L}_n|_V)$, which is injective by the argument of item~1 over open subsets of $Y_a$. Since $\nu_*(\mc{L}_n|_V)$ is torsion-free and $\mc{Q}_n$ is reflexive, it is an isomorphism if it is one at the generic point of every curve $\Gamma\subset\bar V$. If no surface $S_j$ is mapped onto $\Gamma$, then $g$ is an isomorphism near the generic point of $\Gamma$, and both sheaves are $\mc{O}_V(-nV)|_V$ there. If $S_j$ is mapped onto $\Gamma$, then near a general point of $\Gamma$ the chart is $B/\mu_m$, with $\mu_m$ acting with weights $(1,0,-1)$, i.e.\ a transverse $A_{m-1}$ singularity along $\Gamma=\{x_1=x_3=0\}/\mu_m$, and $g$ is the minimal resolution of the $A_{m-1}$ singularity times a disc, the only crepant resolution. It is toric, with the rays $v_l=(\frac lm,\frac{m-l}m)$, $0\leq l\leq m$, in the $(x_1,x_3)$-plane, where $v_0$ and $v_m$ correspond to $\{x_3=0\}$ and $\{x_1=0\}$, respectively. The divisor $E_l$ of $v_l$, $1\leq l\leq m-1$, has the coefficient $\frac1m\mathrm{ord}_{E_l}(x_3^m)=\frac{m-l}m$ in $g^*\bar V=\mathfrak{D}_a$, and only $E_1$ meets the strict transform of $\{x_3=0\}$, which is $V$. In the chart of the cone spanned by $v_0$ and $v_1$, with coordinates $(x_3x_1^{1-m},x_1^m)$, the sheaf $\mc{L}_n$ is generated by the monomial $x_1^{\bar n}x_3^n$, where $\bar n$ is the residue of $n$ modulo $m$: it vanishes to order $n$ along $V$ and to order $n-\lfloor n/m\rfloor=\lceil n\frac{m-1}m\rceil$ along $E_1$. By eq.~\eqref{Qn-local}, the same monomial generates $\mc{Q}_n$, so that $\mc{Q}_n=\nu_*(\mc{L}_n|_V)$ near $\Gamma$.

Hence $\mc{Q}_n=\nu_*(\mc{L}_n|_V)$. Since $D$ is trivial on the curves contracted by $\nu$, $D=\nu^*\bar D$ with $\bar D=\nu_*D=-K_{\bar V}-\bar\Delta$, $\bar\Delta=\nu_*\Delta$, and a rational function $f$ satisfies $\mathrm{div}(f)+nD\geq0$ if and only if $\mathrm{div}(f)+n\bar D\geq0$. Hence $\nu_*\mc{O}_V(\lfloor nD\rfloor)=\mc{O}_{\bar V}(\lfloor n\bar D\rfloor)$, and by eq.~\eqref{grn-Qn}
\be
\label{gr-R}
\gr_a\mc{O}_X=\bigoplus_{n\geq0}H^0\big(\bar V,\mc{O}_{\bar V}(\lfloor n\bar D\rfloor)\big)=R(\bar V,\bar D)=R(V,\Delta)\,.
\ee
Moreover, $b\bar D=H|_{\bar V}$ for the $\rho$-ample divisor $H$ of the proof of lemma~\ref{lem:contraction}, so that $\bar D$ is an ample $\mb{Q}$-Cartier divisor. By Demazure's theorem, $R(V,\Delta)$ is normal and $\Proj R(V,\Delta)=\bar V$.

By the computation above, every curve of $\bar\Delta$ is a curve of transverse $A_{m-1}$ singularities with the coefficient $1-\frac1m$ in $\bar\Delta$, so that its coefficient in $\bar D$ has the denominator $m$, and the other coefficients of $\bar D$ are integers. Hence $\bar D'=\bar\Delta$ and $K_{\bar V}+\bar D'+\bar D=0$, so that $K_R\cong R(-1)$ by eq.~\eqref{Watanabe-KR}. For $n\geq0$, $H^1(\bar V,\mc{Q}_n)$ lies between $H^1(Y_a,\mc{O}_{Y_a}(-n\bar V))$ and $H^2(Y_a,\mc{O}_{Y_a}(-(n+1)\bar V))$, which vanish by Kawamata-Viehweg vanishing, for $n=0$ together with the rationality of $Y_a$ and $X$. For $n<0$, Serre duality on the Cohen-Macaulay surface $\bar V$, applied to the reflexive and hence Cohen-Macaulay sheaf $\mc{O}_{\bar V}(\lfloor n\bar D\rfloor)$, gives
\be
\label{H1-duality}
H^1\big(\bar V,\lfloor n\bar D\rfloor\big)\cong H^1\big(\bar V,K_{\bar V}+\lceil -n\bar D\rceil\big)^\vee=H^1\big(\bar V,\lfloor (-n-1)\bar D\rfloor\big)^\vee=0\,,
\ee
where we used $\lceil x\rceil=\lfloor x+\frac{q-1}q\rfloor$ for $x\in\frac1q\mb{Z}$, so that $K_{\bar V}+\lceil -n\bar D\rceil=\lfloor K_{\bar V}+\bar D'-n\bar D\rfloor$. Hence $H^2_{\mk{m}}(R)=0$, $R$ is Cohen-Macaulay, and $X_a=\Spec R(V,\Delta)$ is Gorenstein with $a$-invariant $-1$.

\emph{Item 3.} Let $P\in\bar V$ be a point of type $\frac1n(w_1,w_2,w_3)$ with $\bar V=\{x_3=0\}$, where $\mu_n\subset SL(3,\mb{C})$ contains no quasi-reflections, as above. Since $Y_a\setminus\bar V\cong X\setminus\{0\}$ is smooth, no non-trivial element of $\mu_n$ fixes the $x_3$-axis, i.e.\ $\gcd(w_3,n)=1$. The prime divisors of $g^{-1}(U)$ that are exceptional over a small neighborhood $U\cong\mb{C}^3/\mu_n$ of $P$ are crepant divisors over $\mb{C}^3/\mu_n$, and conversely every crepant divisor over $\mb{C}^3/\mu_n$ appears on the crepant resolution $g^{-1}(U)$, since the divisors that are exceptional over the smooth $\tX$ have positive discrepancy. By the McKay correspondence of ref.~\cite{Ito:1994zx}, which for abelian groups is the toric description of ref.~\cite{Reid:1987}, these divisors correspond bijectively to the junior elements $g^l$ of $\mu_n$, i.e.\ to the elements of age $\sum_i\overline{lw_i}/n=1$, and the divisor of $g^l$ is the toric divisor of the primitive vector $v_l=\frac1n(\overline{lw_1},\overline{lw_2},\overline{lw_3})$ of the lattice $\mb{Z}^3+\mb{Z}\frac1n(w_1,w_2,w_3)$, i.e.\ the monomial valuation with the weights $v_l$. Its centre is $P$ if all entries of $v_l$ are positive, and the image of a coordinate axis of $H$ otherwise. Since $x_3^n$ is invariant and $q$ is unramified along $H$, $n\bar V=\mathrm{div}(x_3^n)$ near $P$, so that the coefficient of the divisor of $g^l$ in $g^*\bar V=\mathfrak{D}_a$ is
\be
\label{coefficient-junior}
\frac1n\,v_l\big(x_3^n\big)=\frac{\overline{lw_3}}n\,,
\ee
which is the coefficient $a_j$ of the surface $S_j$ that contains it. The second statement of item~3 is the computation of item~2 at a general point of a curve of transverse $A_{m-1}$ singularities. Note that two different divisors $E_l$ cannot lie on the same surface $S_j$, since their coefficients differ.
\end{proof}

At a usable vertex, the hypothesis of item~2 of proposition~\ref{prop:vertex} can fail at the special points of section~\ref{sec:nc-special}. Precisely, a point $P\in\bar V$ is not special if, near $g^{-1}(P)$, the pair $(\tX,V)$ is the toric crepant resolution of a pair $(\mb{C}^3/\mu_n,\{x_3=0\})$, with $\mu_n\subset SL(3,\mb{C})$ acting diagonally, possibly trivially, along its fiber over the origin. We need the following properties of the Seifert cone $X_0=\Spec R(V,\Delta)$ and of its weighted blow-up $Y_0=\Proj_{R}\bigoplus_{d\geq0}R_{\geq d}$, with $R=R(V,\Delta)$.

\begin{lemma}
\label{lem:seifert}
Let $a$ be a usable vertex, let $\nu\colon V\to\bar V$ be the contraction of the curves on which $D$ is trivial, and put $\bar D=\nu_*D$ and $\bar\Delta=\nu_*\Delta$. Then:
\begin{enumerate}
\item every curve of $\bar\Delta$ has the coefficient $1-\frac1m$ for some $m\geq2$, and near a general point of this curve, $(Y_a,\bar V)$ is the quotient of $(\mb{C}^3,\{x_3=0\})$ by $\mu_m$ with weights $(1,0,-1)$;
\item $R(V,\Delta)=R(\bar V,\bar D)$ is a normal graded ring with $\Proj R(V,\Delta)=\bar V$, and $K_R\cong R(-1)$, i.e.\ $K_{X_0}$ is Cartier and the $a$-invariant is $-1$;
\item if the pair $(V,\Delta)$ is klt, e.g.\ if all $a_j<1$ and $\mathrm{supp}\,\Delta$ has normal crossings, then $X_0$ is Gorenstein;
\item there are finitely many special points. Over an open set $U\subset\bar V$ without special points, $(Y_0,\bar V)$ and $(Y_a,\bar V)$ are locally isomorphic, both given by the charts $(B/\mu,H/\mu)$ of item~2 of proposition~\ref{prop:vertex}, and $X_0$ is smooth along the $\mb{C}^*$-orbits over $U$.
\end{enumerate}
\end{lemma}

\begin{proof}
\emph{Item 1.} Let $C_j\subset V$ be a curve of $\Delta$ that is not contracted by $\nu$, and let $\Gamma=g(C_j)$, which is also $g(S_j)$. Since $Y_a$ is canonical, it is locally analytically the product $\Sigma\times\mb{D}$ of a Du Val surface singularity $\Sigma$ and a disc $\mb{D}$ near a general point $y\in\Gamma$~\cite{Reid:1987}. For general $t\in\mb{D}$, $\widetilde\Sigma=g^{-1}(\Sigma\times\{t\})$ is smooth and a crepant, hence the minimal, resolution of $\Sigma$. Let $F_1,\dots,F_s$ be the exceptional curves of $\widetilde\Sigma$, with intersection matrix $-M$ for the Cartan matrix $M$ of an ADE Dynkin diagram, and let $\widetilde B=V\cap\widetilde\Sigma$, a smooth curve germ that meets $F_l$ transversally in $\beta_l\geq0$ points, since $V$ is smooth and meets the surfaces $S_j$ transversally. Every $F_l$ is a component of a fiber of a surface $S_{j(l)}$ over $\Gamma$, and $(\widetilde B+\sum_la_{j(l)}F_l)\cdot F_{l'}=g^*\bar V\cdot F_{l'}=0$ gives
\be
\label{Cartan-coefficients}
(a_{j(1)},\dots,a_{j(s)})=M^{-1}\beta\,.
\ee
The entries of $M^{-1}$ are positive, and its diagonal entries are at least one except at the end nodes of $A_{m-1}$, where they are $\frac{m-1}m$. Since $a$ is usable, $a_{j(l)}<1$ whenever $\beta_l>0$, because $S_{j(l)}$ then meets $V$ along a curve that is mapped onto $\Gamma$. Hence the diagram is $A_{m-1}$, and $\beta=e_1$ for an end node, since $\beta_1\geq2$ would give $a_{j(1)}\geq\frac{2(m-1)}m\geq1$ and $\beta_1=\beta_{m-1}=1$ would give $a_{j(1)}=\frac{m-1}m+\frac1m=1$. By eq.~\eqref{Cartan-coefficients}, the coefficients are $\frac{m-1}m,\dots,\frac1m$, starting from $F_1$, and $C_j$ has the coefficient $a_j=1-\frac1m$. Moreover, in the coordinates $(x_3x_1^{1-m},x_1^m)$ of item~2 of proposition~\ref{prop:vertex} near $F_1$, a smooth curve germ that meets $F_1$ transversally at a point not on $F_2$ is $\{x_3=x_1^{m-1}\psi(x_1^m)\}$ with $\psi$ holomorphic, and the $\mu_m$-equivariant automorphism $x_3\mapsto x_3-x_1^{m-1}\psi(x_1^m)$ maps it to $\{x_3=0\}$. Applied to the curve germs $\bar V\cap(\Sigma\times\{t\})$, these automorphisms depend holomorphically on $t$, so that $(Y_a,\bar V)$ is the quotient of $(\mb{C}^3,\{x_3=0\})$ by $\mu_m$ with weights $(1,0,-1)$ near $y$.

\emph{Item 2.} As in the proof of proposition~\ref{prop:vertex}, $D=\nu^*\bar D$, $\nu_*\mc{O}_V(\lfloor nD\rfloor)=\mc{O}_{\bar V}(\lfloor n\bar D\rfloor)$ and $\bar D$ is ample, so that $R(V,\Delta)=R(\bar V,\bar D)$ is normal with $\Proj R(V,\Delta)=\bar V$ by Demazure's theorem. By item~1, $\bar D'=\bar\Delta$ and $K_{\bar V}+\bar D'+\bar D=0$, and eq.~\eqref{Watanabe-KR} gives $K_R\cong R(-1)$.

\emph{Item 3.} Since $K_V+\Delta=\nu^*(K_{\bar V}+\bar\Delta)$ and $(V,\Delta)$ is klt, the pair $(\bar V,\bar\Delta)$ is klt, and in particular $\bar V$ is $\mb{Q}$-factorial. For $n\geq0$, the identity of eq.~\eqref{H1-duality} gives
\be
\lfloor n\bar D\rfloor=K_{\bar V}+\lceil(n+1)\bar D\rceil=K_{\bar V}+(n+1)\bar D+B_n\,,
\ee
where $B_n=\lceil(n+1)\bar D\rceil-(n+1)\bar D$ has the coefficient $0$ or $1-\{\frac{n+1}m\}\leq1-\frac1m$ on a curve of $\bar\Delta$ with coefficient $1-\frac1m$, and zero elsewhere. Hence $B_n\leq\bar\Delta$, $(\bar V,B_n)$ is klt, and Kawamata-Viehweg vanishing gives $H^1(\bar V,\lfloor n\bar D\rfloor)=0$. For $n<0$, this follows by eq.~\eqref{H1-duality}. Hence $H^2_{\mk{m}}(R)=0$, and $X_0$ is Cohen-Macaulay and Gorenstein.

\emph{Item 4.} By item~1, the toric condition holds near general points of the curves of $\bar\Delta$. If $P$ lies neither on $\mathrm{supp}\,\bar\Delta$ nor on the image of a curve contracted by $\nu$, then $g$ is an isomorphism near $g^{-1}(P)$, and $(Y_a,\bar V)\cong(\tX,V)$ is smooth there. Hence the special points form a finite set. If $P$ is not special, the argument of the proof of proposition~\ref{prop:qh} below shows that $(Y_a,\bar V)$ is the quotient of $(\mb{C}^3,\{x_3=0\})$ by $\mu_n\subset SL(3,\mb{C})$ near $P$, and the proof of item~2 of proposition~\ref{prop:vertex} applies over $U$: $\mc{O}_{\bar V}(\lfloor n\bar D\rfloor)=\mc{Q}_n$ is given by eq.~\eqref{Qn-local}. By item~2 and Demazure's description of the charts $D_+(f)$,
\be
\label{Y0-Seifert}
Y_0=\mathbf{Spec}_{\bar V}\bigoplus_{n\geq0}\mc{O}_{\bar V}\big(\lfloor n\bar D\rfloor\big)\,,
\ee
whose zero section is the exceptional divisor $\bar V$, with $Y_0\setminus\bar V\cong X_0\setminus\{0\}$. Over a chart $H/\mu$ in $U$, $Y_0$ is therefore $\mathbf{Spec}\bigoplus_n(x_3^n\mc{O}_H)^\mu=(H\times\mb{C})/\mu$, with zero section $(H\times\{0\})/\mu$, i.e.\ the same chart as for $Y_a$. Since $\gcd(w_3,n)=1$, $\mu$ acts freely on $H\times\mb{C}^*$, so that $X_0\setminus\{0\}\cong Y_0\setminus\bar V$ is smooth over $U$.
\end{proof}

\subsection{Quasi-homogeneous Seifert cones}
\label{app:proof-qh}

For a single-surface vertex with surviving surface $V=S_k$ and $\Delta=\sum_{j\ne k}a_jC_j$, the hypotheses are
\begin{itemize}
\item[(Q1)] $0<a_j<1$ for all $j\neq k$;
\item[(Q2)] (\emph{toric condition}) at every point in the image of a collapsed surface, the germ of $(\tX,V)$ along the contracted fiber is analytically isomorphic to the corresponding germ of a toric crepant resolution of $(\mb C^3/\mu_n,\{x_3=0\}/\mu_n)$, with $\mu_n\subset SL(3,\mb C)$ acting diagonally. This includes the transverse $A_{m-1}$ model along a curve;
\item[(Q3)] (\emph{generality}) the only curves on which $D=-K_V-\Delta$ is trivial are curves $C_j$, i.e.\ $V$ has no $(-2)$-curves other than curves $C_j$, and $\Delta\cdot\Gamma<1$ for every $(-1)$-curve $\Gamma\subset V$.
\end{itemize}

\begin{restatedproposition}{prop:qh}
Under (Q1)--(Q3), $X_0=\Spec R(V,\Delta)$ is an isolated Gorenstein singularity with $a$-invariant $-1$. Its weighted blow-up, with the weights of a minimal set of homogeneous generators, is crepant, has exceptional divisor $\bar V=\Proj R(V,\Delta)$, and has the quotient germs of (Q2) along $\bar V$. If their toric resolutions satisfy the gluing hypothesis of section~\ref{sec:algorithm}, $X_0$ realizes the prescribed phase, and we call the family \emph{quasi-homogeneous}. Conversely, suppose that a quasi-homogeneous member has a crepant weighted blow-up dominated by a projective crepant resolution giving a zero-mass phase of the theory. The chamber of that phase has a single-surface vertex satisfying (Q1) and (Q2).
\end{restatedproposition}

\begin{proof}[Proof of proposition~\ref{prop:qh}]
Along a curve of transverse $A_{m-1}$ singularities, the group in (Q2) is $\mu_m$ with weights $(1,0,-1)$ after a permutation of the coordinates.

First, we show that $(Y_a,\bar V)$ satisfies the hypothesis of item~2 of proposition~\ref{prop:vertex}. Let $P\in\bar V$. If $P$ does not lie on the image of a collapsed surface, then by (Q3) $g$ contracts no curve of $V$ over $P$, so that $g^{-1}(P)$ is a point and $g$ is an isomorphism near it by Zariski's main theorem; hence $(Y_a,\bar V)\cong(\tX,V)$ is a smooth pair near $P$. If $P$ lies in the image of a collapsed surface, then by (Q3) the curves of $V$ that are contracted to $P$ are gluing curves, which belong to the toric model, so that $g^{-1}(P)$ corresponds to the fiber of the toric resolution over the origin. Since $Y_a$ is normal and $g_*\mc{O}_{\tX}=\mc{O}_{Y_a}$, holomorphic functions on the germ along $g^{-1}(P)$ descend to the germ $(Y_a,P)$ by properness, so that $(Y_a,\bar V)$ is isomorphic to $(\mb{C}^3/\mu_n,\{x_3=0\}/\mu_n)$ near $P$. Hence there are no special points, and proposition~\ref{prop:vertex} gives $\gr_a\mc{O}_X=R(V,\Delta)$, so that $X_0=\Spec R(V,\Delta)$ is a normal Gorenstein singularity with $a$-invariant $-1$ and $\Proj R(V,\Delta)=\bar V$. Note that (Q1) then follows from (Q2), by item~3 of proposition~\ref{prop:vertex}.

The weighted blow-up of $X_0$ with the weights of a minimal set of homogeneous generators is $Y_0=\Proj_R\bigoplus_dR_{\geq d}$, the strict transform of $X_0$ in the weighted blow-up of the ambient space. By item~4 of lemma~\ref{lem:seifert}, applied with $U=\bar V$, $(Y_0,\bar V)$ is locally isomorphic to $(Y_a,\bar V)$, with the quotient singularities of (Q2), and $X_0$ is isolated. A Cartier multiple of $\bar D$ is ample, so $R_n\ne0$ for all sufficiently large $n$ and the grading is effective. The weighted blow-up is crepant, since $K_{X_0}$ is generated by a form of weight $-a(R)=1$, which is a generator of $K_{Y_0}$ along $\bar V$ in these charts (see the proof of proposition~\ref{prop:deformation} below).

We now use the gluing hypothesis of section~\ref{sec:algorithm}. Write $h_\alpha\colon Z_\alpha\to U_\alpha$ for the chosen local resolutions of $Y_0$, using the identity off $\bar V$. On overlaps we require isomorphisms over $Y_0$ satisfying the cocycle condition, together with compatible identifications of relatively ample line bundles $L_\alpha$. More precisely, their section algebras $\bigoplus_{n\geq0}(h_\alpha)_*L_\alpha^{\,n}$ must descend to a finitely generated graded $\mc O_{Y_0}$-algebra. Its relative $\Proj$ restricts to $Z_\alpha$ on each chart and gives a projective morphism $\tX_0\to Y_0$, since a common Veronese subalgebra is generated in degree one and $Y_0$ is projective over an affine base.\footnote{See the \href{https://stacks.math.columbia.edu/tag/0B45}{Stacks Project, Tag~0B45}, for this projectivity criterion.} Smoothness and crepancy follow on the charts.

On the compact divisors the local identifications with the pieces of $E$ must commute with the transition maps. Along a double curve this includes the transitions of each ruled surface and its marked sections, with their monodromy. For a non-normal surface it also includes the identifications on the conductor of its normalization. The piecewise identifications then give an isomorphism of the marked exceptional divisor with $E$. By adjunction the restrictions of the zero-mass K\"ahler classes in eq.~\eqref{J-restricted} agree on the corresponding surfaces. Thus the resolution realizes the prescribed chamber, and the Rees family of section~\ref{sec:filtration} gives the flat degeneration from $X$ to $X_0$.

Conversely, let $X'$ be a quasi-homogeneous member, $X'=\Spec R'$ with $R'$ positively graded with respect to an effective $\mb{C}^*$-action, whose weighted blow-up $\rho'\colon Y'=\Proj_{R'}\bigoplus_dR'_{\geq d}\to X'$ is crepant. By Demazure's theorem, $R'=R(\bar V',\bar D')$ with $\bar V'=\Proj R'$, the exceptional divisor of $Y'$, and $Y'=\mathbf{Spec}_{\bar V'}\bigoplus_n\mc{O}(\lfloor n\bar D'\rfloor)$. Let $P\in\bar V'$, and let $x\in X'\setminus\{0\}$ be a point of the orbit over $P$, with finite stabilizer $\mu_n\subset\mb{C}^*$. Since $X'\setminus\{0\}$ is smooth, the holomorphic slice theorem gives a $\mu_n$-invariant smooth surface germ $S\ni x$ transverse to the orbit such that $\mb{C}^*\times_{\mu_n}S\to X'$ is a local isomorphism onto a neighborhood of the orbit, and by Cartan's linearization theorem, $\mu_n$ acts linearly on $S\cong\mb{C}^2$. Hence $(Y',\bar V')$ is locally the quotient of $(\mb{C}^2\times\mb{C},\mb{C}^2\times\{0\})$ by $\mu_n$, acting on the last factor through the inclusion $\mu_n\subset\mb{C}^*$. Effectiveness implies that $\mu_n$ acts faithfully on $S$, since an element fixing $S$ pointwise fixes a neighborhood of the orbit. Each nonidentity element therefore acts nontrivially both on $T_xS$ and on the last factor. The three-dimensional action has no quasi-reflections, although the slice action can fix a line. As $K_{Y'}=\rho'^*K_{X'}$ is Cartier, the invariant volume form gives $\mu_n\subset SL(3,\mb C)$ as in the proof of proposition~\ref{prop:vertex}. Hence $Y'$ has isolated cyclic quotient singularities and transverse $A_{m-1}$ singularities along $\bar V'$. 

By hypothesis there is a projective resolution $g'\colon\tX'\to Y'$ giving the stated zero-mass phase. Over a quotient germ $U$ this resolution is toric. Indeed, $U$ is $\mb Q$-factorial, so after taking a multiple of a $g'$-ample Cartier divisor and subtracting the pull-back of its pushforward, we obtain a $g'$-ample divisor $A=\sum_l c_lE_l$ supported on the exceptional primes. Their valuations $v_l$ are the junior monomial valuations of item~3 of proposition~\ref{prop:vertex}~\cite{Ito:1994zx,Reid:1987}. Thus $(g'_*\mc O_{\tX'}(nA))|_U$ is the monomial ideal of regular functions $h$ with $v_l(h)\geq-nc_l$ for every $l$. The relative $\Proj$ of the direct sum of these ideals recovers $g'$ over $U$, hence gives the germ of a toric modification with the strict transform of the coordinate hyperplane. This proves (Q2) on the given phase.

Write $g'^*\bar V'=V'+\sum_j a'_jS'_j$. If $w_3$ is the weight of the normal coordinate, its junior valuation gives $a'_j=\overline{lw_3}/n\in(0,1)$, since its character is faithful. This proves (Q1). The class $J'=-g'^*\bar V'$ is nef over $X'$ and is big on $V'$, since $-\bar V'|_{\bar V'}$ is ample. On a surface mapped to a point its restriction is trivial. On a surface mapped onto a curve it is the pull-back of an ample class on the curve, so it has square zero, vanishes on the ruling fibers and has positive degree on a multisection. Hence only $V'$ has positive volume. Adding a small positive multiple of an interior chamber class to $J'$ gives an interior class, so the ray of $J'$ is the single-surface vertex of eq.~\eqref{single-surface}.
\end{proof}

\subsection{Deformations of positive weight}
\label{app:proof-deformation}

A vertex is usable if $V$ is normal and each component of $\Delta$ that survives on $\bar V$ has coefficient less than one. A deformation of positive weight has weighted tangent cone $X_0$ for the generator weights $w_1,\ldots,w_e$.

\begin{restatedproposition}{prop:deformation}
Let $X_0$ be the Seifert cone of a usable vertex, suppose that $X_0$ is Gorenstein (lemma~\ref{lem:seifert}), let $X$ be a deformation of positive weight of $X_0$, and let $Y\to X$ be the weighted blow-up with the weights $w_1,\dots,w_e$. Then:
\begin{enumerate}
\item $Y\to X$ is crepant, and its exceptional divisor is $\bar V$;
\item near every point of $\bar V$ that is not special, $Y$ has the same singularity as the weighted blow-up $Y_0$ of $X_0$, i.e.\ a transverse $A_{m-1}$ singularity along the curves of $\Delta$ with coefficient $1-\frac1m$ and cyclic quotient singularities at the contracted points;
\item suppose that $X$ is isolated and choose, at each special point, a crepant resolution of the local model with the prescribed curves and surfaces. If these resolutions and the toric resolutions of item~2 satisfy the gluing hypothesis of section~\ref{sec:algorithm}, they give a projective crepant resolution of $X$ realizing the zero-mass phase. In particular, the triple intersection numbers and the geometric flavor rank agree with those of the phase.
\end{enumerate}
\end{restatedproposition}

\begin{proof}[Proof of proposition~\ref{prop:deformation}]
Let $F_j=\sum_{l\geq0}F_j^{(l)}$, where $F_j^{(l)}$ is weighted homogeneous of degree $d_j+l$ and $F_j^{(0)}$ are the equations of $X_0$. For a parameter $t$, put
\be
\label{Rees-family}
G_j(y,t)=t^{-d_j}F_j\big(t^{w_1}y_1,\dots,t^{w_e}y_e\big)=\sum_{l\geq0}t^l\,F_j^{(l)}(y)\,,
\ee
and $\mc{X}=\{G_1=\dots=G_m=0\}\subset\mb{C}^e\times\mb{C}_t$. The full initial-ideal equality $\operatorname{in}_w I_X=I_{X_0}$ identifies $R$ with the special fiber of the flat extended Rees algebra of section~\ref{sec:filtration}. By flatness its defining ideal reduces modulo $t$ to $I_{X_0}$. The $G_j$ lift generators of this ideal, so by Nakayama's lemma they define the Rees family near the central fiber. For $t\neq0$ the rescaling in eq.~\eqref{Rees-family} gives $\mc X_t\cong X$. Since $X_0$ is normal and Gorenstein, the loci where the fibers are normal and Gorenstein are open, and by the $\mb{C}^*$-action $X$ is normal and Gorenstein near the origin.

In the chart $Y_i=\lambda^{w_i}$, $Y_l=\lambda^{w_l}\tilde y_l$ ($l\neq i$) of the weighted blow-up, modulo $\mu_{w_i}$ acting by $(\lambda,\tilde y_l)\mapsto(\zeta\lambda,\zeta^{-w_l}\tilde y_l)$, the total transform of $F_j$ is $\lambda^{d_j}G_j(\tilde y,\lambda)$ with $\tilde y_i=1$. We claim that the chart of the strict transform is
\be
\label{Y-chart}
\mc{W}_i/\mu_{w_i}\,,\qquad \mc{W}_i=\mc{X}\cap\{y_i=1\}\,,\quad\text{with $t=\lambda$}\,,
\ee
and the chart of $Y_0$ is $(W_i\times\mb{C}_\lambda)/\mu_{w_i}$ with $W_i=X_0\cap\{y_i=1\}$, the fiber of $\mc{W}_i$ at $\lambda=0$. Since $y_i-1$ is a non-zerodivisor on the special fiber $R$, the slice $\mc W_i$ is flat over $\lambda$ near zero. Its ideal is therefore saturated with respect to $\lambda$, which proves eq.~\eqref{Y-chart}. Adjoining a $w_i$-th root of $y_i$ gives the finite \'etale cover $W_i\times\mb C^*\to X_0\cap\{y_i\ne0\}$. Thus $W_i$ is normal. Normality lifts across the flat parameter $\lambda$ and passes to the finite quotient, so $Y$ is normal along $\bar V$.

\emph{Item 1.} The exceptional divisor of $Y$ is $\{\lambda=0\}$, which in the chart~\eqref{Y-chart} is the fiber $W_i/\mu_{w_i}$, i.e.\ a chart of $\Proj R=\bar V$. To compute the discrepancy, consider the family $\mc{Y}\to\mc{X}$ of weighted blow-ups with the weights $(w,0)$ on $\mb{C}^e\times\mb{C}_u$, where we replace $t$ by $u$ in eq.~\eqref{Rees-family}. Before taking the finite quotient, the chart of $\mc Y$ is the base change of $\mc W_i$ along $(\lambda,u)\mapsto\lambda u$. Flatness of this base change over $(\lambda,u)$ and exactness of finite-group invariants give flatness of $\mc Y$ over $u$. Its central fiber is $Y_0$, its nonzero fibers are isomorphic to $Y$, and its exceptional divisor is $\bar V\times\mb C_u$. We compute the discrepancy at a general point of $\bar V$ with trivial stabilizer for the effective grading. Here $\mc Y\to\mb C_u$ is smooth near $u=0$, by flatness and smoothness of its central fiber at this point. Since $\mc X\to\mb C_u$ is Gorenstein near the vertex of the central fiber, we can choose a relative canonical generator restricting to the weight-one generator $\omega_0$ of $K_{X_0}$. Its pull-back under $\mc Y\to\mc X$ has divisor $c\{\lambda=0\}$ in this chart, since the map is an isomorphism off the exceptional divisor. After dividing by $\lambda^c$ we have a unit times a relative volume form, so restriction to each nearby fiber gives the same order $c$.

On $Y_0$ take local coordinates $z_1,z_2$ on the slice. The pull-back of $\omega_0$ has the form $h\,d\lambda\wedge dz_1\wedge dz_2$. The grading scales $\lambda$ with weight one and fixes $z_1,z_2$, so $h$ has weight zero and is independent of $\lambda$. It is a unit for $\lambda\ne0$, hence $c=0$. Since $\bar V$ is the only exceptional prime and $Y$ is normal, $Y\to X$ is crepant.

\emph{Item 2.} Let $P\in\bar V$ be a point that is not special, and $\tilde P\in W_i$ a point over it. By item~4 of lemma~\ref{lem:seifert}, $X_0$ is smooth along the orbit over $P$, so that $W_i$ is smooth at $\tilde P$. Since $\mc{W}_i$ is flat over $\mb{C}_\lambda$ with a fiber that is smooth at $\tilde P$, $\mc{W}_i$ is smooth at $\tilde P$ and $\lambda$ is part of a system of coordinates. Let $G\subset\mu_{w_i}$ be the stabilizer of $\tilde P$. The tangent representations of $G$ on $\mc{W}_i$ and on $W_i\times\mb{C}_\lambda$ at $\tilde P$ are both the direct sum of $T_{\tilde P}W_i$ and the character of $\lambda$. By Cartan's linearization theorem, both germs are isomorphic to this representation, by $G$-equivariant isomorphisms that preserve $\{\lambda=0\}$, since $\lambda$ is a semi-invariant coordinate. Hence $(Y,\bar V)$ and $(Y_0,\bar V)$ are isomorphic near $P$, and by item~4 of lemma~\ref{lem:seifert} both are isomorphic to $(Y_a,\bar V)$: a transverse $A_{m-1}$ singularity along the curves of $\bar\Delta$ with coefficient $1-\frac1m$ and cyclic quotient singularities at the images of the contracted curves.

\emph{Item 3.} Item~2 supplies the local resolutions away from the special points. At a special point we use the chosen crepant resolution of the local model. Applying the gluing argument of appendix~\ref{app:proof-qh} to this cover of $Y$ gives a projective crepant resolution with marked exceptional divisor $E$. Adjunction on each component, with the conductor on its normalization when it is non-normal, gives the triple products in eq.~\eqref{triple}. The identification of the glued divisor preserves $b_2(E)$, so eq.~\eqref{euler} gives the same geometric flavor rank $f=b_2(E)-r$.
\end{proof}

\subsection{Deformed tangent cones}
\label{app:proof-tangent}

Here $E=\sum_i S_i$. In this subsection, (A0)--(A3) mean that the surfaces and gluing curves are rational, the surfaces are smooth, they meet with simple normal crossings along at most one smooth curve per pair, and $-\sum_i\varphi_iS_i$ is $\pi$-ample for some $\varphi_i>0$.

\begin{restatedproposition}{prop:tangent}
Suppose that $(1,\dots,1)$ lies in the closure of a chamber, i.e.\ $-E$ is $\pi$-nef, and put $d=E^3$. Then:
\begin{enumerate}
\item $\omega_E=\mc{O}_E(E)$, and $\gr_{(1,\dots,1)}\mc{O}_X=\bigoplus_nH^0(E,\omega_E^{-n})$ is the anticanonical ring of the Gorenstein surface $E$;
\item $Y=\Proj_X\bigoplus_n\pi_*\mc{O}(-nE)$ is obtained from $\tX$ by contracting the curves $\Gamma$ with $E\cdot\Gamma=0$. A surface on which $-E$ is not big is contracted onto a curve, along the fibers of a fibration, or to a point. On a smooth surface $S_i$ on which $-E$ is big, these curves are the $(-1)$-curves that meet exactly one gluing curve once, the $(-2)$-curves that do not meet the gluing curves and the gluing curves $C$ with $E\cdot C=0$. Under the conditions (A0)--(A3) of section~\ref{sec:enumeration}, no $(-2)$-curve occurs, and a gluing curve occurs if and only if it passes through two triple points. If $-E$ is big on all surfaces that meet such a gluing curve, it is a $(-1)$-curve on the two surfaces that contain it, and $Y$ has an ordinary double point at its image. In rank two and three, no gluing curve passes through two triple points, so that only the $(-1)$-curves occur. The exceptional divisor $E'$ of $Y$ is the anticanonical model of $E$, a Gorenstein del Pezzo surface of degree $d$, which is reducible if at least two surfaces survive and non-normal where two gluing curves are identified through a contracted surface;
\item if $d\geq3$, then $\pi_*\mc{O}(-nE)=\mathfrak{m}^n$, $Y=\Bl_0X$, the tangent cone of $X$ is the affine cone over $E'\subset\mb{P}^d$, $\mult_0X=d$ and $\ed X=d+1$. For $d=2$ ($d=1$), the weighted blow-up with weights $(1,1,1,2)$ (resp.\ $(1,1,2,3)$) plays the role of $\Bl_0X$, and $X$ is a hypersurface of multiplicity two.
\end{enumerate}
\end{restatedproposition}

\begin{proof}[Proof of proposition~\ref{prop:tangent}]
\emph{Item 1.} Since $E=\sum_iS_i$ is a reduced Cartier divisor on the smooth $\tX$ with $K_{\tX}\sim0$, it is Gorenstein and $\omega_E=\mc{O}_E(E)$ by adjunction. For $a=(1,\dots,1)$, $\mathfrak{D}_a=E$ and $I_n=\pi_*\mc{O}_{\tX}(-nE)$. Since $-(n+1)E-K_{\tX}$ is $\pi$-nef and $\pi$-big for $n\geq0$, Kawamata-Viehweg vanishing gives $R^i\pi_*\mc{O}_{\tX}(-(n+1)E)=0$ for $i>0$, and the exact sequence $0\to\mc{O}_{\tX}(-(n+1)E)\to\mc{O}_{\tX}(-nE)\to\mc{O}_E(-nE)\to0$ gives
\be
\label{gr-anticanonical}
I_n/I_{n+1}=H^0\big(E,\mc{O}_E(-nE)\big)=H^0\big(E,\omega_E^{-n}\big)\,,
\ee
compatibly with the products. Together with the rationality of $X$, the same sequence gives $H^i(E,\omega_E^{-n})=0$ for $i>0$ and $n\geq0$, and $H^0(E,\mc{O}_E)=\mb{C}$.

\emph{Item 2.} Since $-E$ is $\pi$-nef, the relative basepoint-free theorem shows that $-E$ is $\pi$-semiample, and $h\colon\tX\to Y=\Proj_X\bigoplus_n\pi_*\mc{O}_{\tX}(-nE)$ is the contraction of the curves $\Gamma$ with $E\cdot\Gamma=0$, with $Y$ normal and $h_*\mc{O}_{\tX}=\mc{O}_Y$. On $S_i$, $-E|_{S_i}=L_i$ with $L_i=-K_{S_i}-\sum_jC_{ij}$, which is nef. If $L_i$ is not big, then $S_i$ is contracted onto a curve, along the fibers of the fibration defined by a multiple of $L_i$, or to a point if $L_i\equiv0$. Now let $S_i$ be smooth with $L_i$ big, and let $\Gamma\subset S_i$ be a curve with $L_i\cdot\Gamma=0$, so that $\Gamma^2<0$ by the Hodge index theorem. If $\Gamma$ is not a gluing curve, then $s=\sum_jC_{ij}\cdot\Gamma=-K_{S_i}\cdot\Gamma\geq0$, and adjunction gives $2p_a(\Gamma)-2=\Gamma^2-s<-s$, so that $p_a(\Gamma)=0$ and $\Gamma^2=s-2$ with $s\leq1$. Hence $\Gamma$ is a $(-1)$-curve that meets exactly one gluing curve once, or a $(-2)$-curve that does not meet the gluing curves. If $\Gamma=C_{ij}$ is a smooth rational gluing curve, then $L_i\cdot C_{ij}=2-t_{ij}$, where $t_{ij}$ is the number of triple points on $C_{ij}$. Now assume (A0)--(A3). Then $J$ is ample, so that no $(-2)$-curve is disjoint from the gluing curves, since $J$ would be trivial on it, and every gluing curve is smooth and rational, so that $C_{ij}$ is contracted if and only if $t_{ij}=2$. Since the dual complex of $E$ is acyclic, the two triple points lie on two further surfaces, so that this does not happen in rank two and three. Suppose that $-E$ is big on all surfaces that meet $C_{ij}$. A gluing curve that is contracted by $h$ and lies on two surfaces on which $-E$ is big has negative self-intersection on both, since the curves of $S_i$ on which $L_i$ is trivial span a negative definite lattice, and since the two self-intersection numbers add up to $-2$, it is a $(-1)$-curve on both. In particular, the normal bundle of $C_{ij}$ in $\tX$ is $\mc{O}(-1)\oplus\mc{O}(-1)$. A curve that is contracted by $h$ and meets $C_{ij}$ lies on $S_i$ or $S_j$, or passes through a triple point of $C_{ij}$ on a third surface; in the latter case it is a gluing curve of that surface through the triple point, since a $(-1)$-curve through a triple point meets two gluing curves, and hence it lies on $S_i$ or $S_j$ as well. In both cases it is a $(-1)$-curve that meets $C_{ij}$ on $S_i$ or $S_j$, which is impossible, since two $(-1)$-curves that meet do not span a negative definite lattice. Hence $C_{ij}$ is a connected component of the exceptional locus of $h$, which contracts it to an ordinary double point of $Y$.

The divisor $-E$ is numerically trivial on the fibers of $h$, and $-E-K_{\tX}=-E$ is $h$-nef and $h$-big. By the relative basepoint-free theorem for $h$, $-bE$ is $h$-generated for all $b\gg0$, and an $h$-generated line bundle that is trivial on the fibers of $h$ is the pull-back of a line bundle on $Y$. Hence $\mc{O}_{\tX}(-bE)=h^*M_b$ and $\mc{O}_{\tX}(-(b+1)E)=h^*M_{b+1}$, so that $\mc{O}_{\tX}(-E)=h^*M$ with $M=M_{b+1}\otimes M_b^{-1}$, which is ample over $X$. Hence $E'=h_*E=\sum_{L_i\text{ big}}h(S_i)$ is a Cartier divisor with $\mc{O}_Y(-E')=M$ and $h^*E'=E$. As in lemma~\ref{lem:contraction}, $K_Y\sim0$, so that $E'$ is a reduced, connected Gorenstein surface with $\omega_{E'}=\mc{O}_{E'}(E')$, i.e.\ $\omega_{E'}^{-1}=M|_{E'}$ is ample, of degree $(\omega_{E'}^{-1})^2=(-E)^2\cdot E=E^3=d$. Kawamata-Viehweg vanishing for $h$ gives $R^1h_*\mc{O}_{\tX}(-E)=0$, so that $h_*\mc{O}_E=\mc{O}_{E'}$, and $H^0(E,\omega_E^{-n})=H^0(E',\omega_{E'}^{-n})$. Hence $E'=\Proj\bigoplus_nH^0(E,\omega_E^{-n})$ is the anticanonical model of $E$, a Gorenstein del Pezzo surface of degree $d$ in the sense of ref.~\cite{Reid:1994}. It is reducible if at least two of the $L_i$ are big, and two gluing curves of the surviving surfaces are identified in $E'$ if they are the two sections of a surface that is contracted onto a curve.

\emph{Item 3.} By Riemann-Roch on the Gorenstein surface $E$ and item~1, $\dim I_n/I_{n+1}=h^0(E,\omega_E^{-n})=1+\frac{n(n+1)}2d$. For a Gorenstein del Pezzo surface of degree $d$, including the reducible and the non-normal ones, $H^1(E',\omega_{E'}^{-n})=0$ for all $n$, a general section of $\omega_{E'}^{-1}$ is a non-zerodivisor, and the anticanonical model has the usual projective properties of a non-singular del Pezzo surface~\cite{Reid:1994}. In particular, for $d\geq3$ the anticanonical ring is generated in degree one and $E'\subset\mb{P}^d$, while $E'$ is a quartic in $\mb{P}(1,1,1,2)$ for $d=2$ and a sextic in $\mb{P}(1,1,2,3)$ for $d=1$. For $d\geq3$, generation in degree one gives $I_n=I_1^n+I_{n+1}$, and hence $I_n=\mk{m}^n+I_{n+N}$ for all $N$, with $I_1=\mk{m}$. Since the algebra $\bigoplus_nI_n$ is generated in degrees at most some $c$, and $I_k\subset\mk{m}$ for $k\geq1$, we have $I_k\subset\mk{m}^{\lceil k/c\rceil}$. Hence $I_{n+N}\subset\mk{m}^n$ for large $N$, and $I_n=\mk{m}^n$. Hence $Y=\Proj\bigoplus_n\mk{m}^n=\Bl_0X$, the tangent cone is $\Spec\bigoplus_nH^0(E',\omega_{E'}^{-n})$, the affine cone over $E'\subset\mb{P}^d$, $\mult_0X=d$ from the leading term of $\dim\mk{m}^n/\mk{m}^{n+1}$, and $\ed X=\dim\mk{m}/\mk{m}^2=d+1$. For $d=2$ ($d=1$), $\gr\mc{O}_X=\mb{C}[x,y,z,w]/(F)$ with weights $(1,1,1,2)$ and $\deg F=4$ (resp.\ $(1,1,2,3)$ and $\deg F=6$), where $F$ contains $w^2$, since $\omega_{E'}^{-1}=\mc{O}_{E'}(1)$ is invertible. Lifts of $x,y,z,w$ to $\mc{O}_X$ generate the local ring, and since the initial ideal of the ideal of relations is generated by $F$, $X$ is a hypersurface $\{F+(\text{terms of higher weight})=0\}\subset\mb{C}^4$ of multiplicity two. The filtration $I_n$ is then the filtration by weight, so that $Y$ is the weighted blow-up with these weights.
\end{proof}

\section{Constructions of the deformations}
\label{app:constructions}

In this appendix, we give the details of the constructions of sections~\ref{sec:deformation}--\ref{sec:tangent} and of the checks of section~\ref{sec:checks}.

\subsection{Deformations of positive weight}
\label{app:deformation}

We prove proposition~\ref{prop:deformation} in appendix~\ref{app:proof-deformation}. The local models of table~\ref{t:local} have crepant resolutions, toric for the conifold quotients with $k=2,3$ and for $A_2\times\mb{C}$, whose exceptional curves, and for the cyclic quotient points of \#210, \#211 and \#219 the two compact exceptional divisors, are the remaining curves and surfaces of the zero-mass phase, as required locally in item~3 of the proposition. Realizing the phase also requires the marked gluing of appendix~\ref{app:proof-qh}. We do not recompute the triple intersection numbers of the models independently from the equations; we describe the resolutions explicitly in the examples of section~\ref{sec:examples}. Since the deformation terms have positive weight, the models are in general not quasi-homogeneous, and indeed $\mu>\tau$ for all the deformed Seifert cones that are hypersurfaces or complete intersections and not quotients.

\subsection{Deformed Seifert cones}
\label{app:dsc}

We now describe the constructions of the deformed Seifert cones of section~\ref{sec:constructions}, ordered by the type of special point. When a boundary curve survives, the vertices that we use are of the following types: $(1,2,1)$, with coefficient $\frac12$ on the curve $C'$; $(1,2,3)$ or $(1,3,2)$, with coefficient $\frac23$ on $C'$, so that the two other surfaces collapse onto $C'$ and resolve a transverse $A_2$ singularity; $(1,2,4)$, $(2,4,1)$, $(3,6,2)$ or $(2,6,3)$, which have in addition points with coefficients $\frac14$ or $\frac13$; and $(1,2,2)$ for \#259, with coefficient $\frac12$ on $C'$. For \#210, \#211 and \#219, the rays are $(2,4,5)$, $(1,2,3)$ and $(1,2,4)$, respectively, and the entire gluing chain on $V$ contracts to a point. In rank two, all vertices have $s=\frac12$ and coefficient $\frac12$ on the gluing curve of the surviving surface $S_2'$.

\paragraph{Type A.}
\label{app:typeA}
For the rank-three theories \#190--\#205 and \#207--\#209 of eq.~\eqref{double-cover}, $C'$ is a cycle of two smooth rational curves. When $C'$ is not anticanonical, we compute the invariant ring of eq.~\eqref{typeA} degree by degree from the Cox ring, as in eq.~\eqref{Rn}; this gives the $G_2$ theories \#58--\#62, $Sp(2)_0+2\AS$ (\#64) and, in rank three, \#230--\#237, \#242--\#245 and \#256--\#258. The theory \#32 has the same local model, and we construct its deformation below. When $\bar V=\mb{P}^2$, or $\bar V=\mb{F}_0$ with $C'\in|-K_{\bar V}|$, the invariant ring is a finite quotient of a hypersurface or a complete intersection, which gives short presentations; for instance, $Sp(2)_0+2\AS$ is $\{w^2=q_4+\eta_6\}/\mb{Z}_2$ (section~\ref{sec:Sp2}).

\paragraph{Type A with an extra special point.}
For \#238--\#241 the contraction of a $(-1)$-curve meeting $C_{LM}$ three times gives an ordinary triple point of $C'$ on $\bar V$ at the vertex $(1,2,1)$. In local coordinates $a,b$ at this point, put $t=\lambda^2$ and $U=\lambda c$, where the involution changes the signs of the exceptional coordinate $\lambda$ and the cover coordinate $c$. The invariant equation is
\[
 U^2=t\big(q(a,b)+t\eta(a,b)+t^3g(a,b)\big)\,,\qquad
 q=q_3+O((a,b)^4)\,,\quad \mult_0\eta\geq3\,,\quad g(0)=1\,.
\]
Here $q_3$ has three distinct linear factors. For example, \#238 is $w^2=q_5+x^6+y^6+x^2y^2z^2+z^8$. For \#240 we take $\eta=0$ and $g=z^6(x-z)^4$ in plane coordinates before setting $z=1$. The $(1,1,1,2)$-weighted blow-up of $(a,b,t,U)$ gives the degree-two del Pezzo surface $U^2=t(q_3+t^3)$ with three $A_1$ points at the intersections of the line and the smooth cubic.

For \#259 the corresponding $(-1)$-curve meets $C_{LM}$ four times and the vertex is $(1,2,2)$. In the chart $(x,y,z,w)=(\lambda^2a,\lambda^2b,\lambda^2,\lambda^5c)$ the equation of appendix~\ref{app:equations} gives
\be
\label{259-chart}
 Y=\big\{c^2=q_5(a,b,1)+\lambda^2\eta_6(a,b,1)+\lambda^4(a^7+b^7+1)\big\}/\mb Z_2\,,
\ee
where the involution again negates $\lambda,c$. The $(1,1,2,3)$-weighted blow-up in $(a,b,t,U)$ gives the degree-one del Pezzo surface
\[
 U^2=t\big[t^2+(a^2+2ab-b^2)t+ab(a+2b)(a-b)\big]\,.
\]
The discriminant $(a^2-b^2)^2+4ab^3$ of the quadratic in $t$ is squarefree and has no common zero in $\mb P^1$ with its constant term. Thus there are precisely four $A_1$ points, all at $t=0$. In both constructions the extraction is crepant and the surface nodes are resolved with the transverse $A_1$ locus.

For \#246--\#253, the vertex $(3,6,2)$ of \#246, \#248, \#250 and \#252 has a $\frac13(1,1)$ point of $\bar V$, from a contracted $(-3)$-curve, and the vertex $(2,4,1)$ of \#247, \#249, \#251 and \#253 has an $A_1$ point of $\bar V$ on $C'$, from a contracted $(-2)$-curve. This is in addition to the rational curve $C'=C_{LM}$ with coefficient $\frac12$, whose arithmetic genus, i.e.\ its number of nodes, is $3$, $2$ and $1$ for \#246/\#247, \#248/\#249 and \#250/\#251, and $7$ and $6$ for \#252 and \#253 (appendix~\ref{app:summary}), and the Cox ring has two branch variables. For example, the models of \#252 and \#253 are $u^2=g_9+\eta_{10}$ and $u^2=g_7+\eta_8$ with leading weights $(2,2,6,9)$ and $(2,2,4,7)$, i.e.\ $\bar V=\mb{P}(1,1,3)$ and $\bar V=\mb{P}(1,1,2)$, respectively.

\paragraph{A node of two gluing curves: \#32.} In the chamber 32a, $S_1=\mb{F}_6[e,f^2]$, $S_2=\mb{F}_0[e{+}2f,f]$ and $S_3=\mb{F}_2[f,e]$. Writing $S_2=\mb{P}^1_x\times\mb{P}^1_y$ with bidegrees, $C_{21}\in|(1,2)|$, $C_{23}\in|(0,1)|$ and $-K_{S_2}=(2,2)$, so that $-E|_{S_2}=(1,-1)$ is negative on the curves of bidegree $(1,0)$: $-E$ is not nef on any chamber of \#32. The smallest cycle $Z=\sum_iz_iS_i$ with $-Z$ nef is $Z=S_1+2S_2+S_3$; $-Z|_{S_2}=(3,1)$ embeds $S_2$ as the scroll $S(3,3)\subset\mb{P}^7$, while $S_1$ and $S_3$ are contracted onto $C_{21}$ and $C_{23}$ with transverse $A_1$ singularities. Hence the $S_2$-adic graded ring of $\mc{O}_X$ is
\be
A=\bigoplus_{k\geq0}H^0\big(S_2,\lfloor kD\rfloor\big)\,,\qquad D=-K_{S_2}-\tfrac12C_{21}-\tfrac12C_{23}\,,
\ee
a Gorenstein ring with $a$-invariant $-1$, i.e.\ the ring $R(S_2,\Delta)$ of the single-surface vertex $(1,2,1)$ with $\Delta=\frac12C_{21}+\frac12C_{23}$. Its Seifert cone $\Spec A$ is not isolated: the local quotient chart $\mb{C}^3/(\mb{Z}_2)^2=\{uvw=r^2\}$ has three singular axes. Along the orbit over $p=C_{21}\cap C_{23}$, where $w\ne0$, the transverse singularity is $A_1$. With $C_{21}=\{x_0y_1^2=x_1y_0^2\}$ and $C_{23}=\{y_1=0\}$, which are invariant under $(x_1,y_1)\mapsto(\lambda^2x_1,\lambda y_1)$, $A$ has 8 generators of degree two and 5 of degree three, and 54 relations. Its first-order deformation of bidegree $(2,0)$ is unique, it smooths the singular ray (locally $uvw=r^2+\epsilon w^2$), and it lifts to all orders. The result is quasi-homogeneous with weights $(3,\dots,10;\,6,8,10,12,14)$, 54 equations with integer coefficients and $a$-invariant $-3$. It is isolated with $\mult_0X=12$ and $\ed X=13$, and its tangent cone is a double structure on the cone over $S(3,3)$. The $(2,3)$-weighted blow-up is crepant with exceptional divisor $\mb{P}^1\times\mb{P}^1$; it has transverse $A_1$ singularities along $C_{21}$ and $C_{23}$ without degenerations and the singular point $\{r^2=q^2+s_1s_2q\}$ over $p$, with $C_{21}=\{s_1=0\}$ and $C_{23}=\{s_2=0\}$. This is the conifold$/\mb{Z}_2$ of the type A constructions: $p$ is a node of $C'=C_{21}+C_{23}$ with coefficient $\frac12$, and the deformation has weight $+2$, so that \#32 is a deformed Seifert cone of type A. Blowing up $C_{21}$ and then $C_{23}$ gives the chamber 32a, with $T=(6,4,0,-6,1,-2,8,-2,0,8)$, and $\chi(E)=9$ gives $f=2$.

\paragraph{Type B.}
\label{app:typeB}
In the weighted blow-up chart of eq.~\eqref{typeI} at the node, with the exceptional coordinate $\lambda$, the strict transform is $w'^3+\lambda bw'=\sigma_{C'}$, modulo the $\mb{Z}_3$ that acts by $(w',\lambda)\mapsto(\zeta^{-1}w',\zeta\lambda)$ with $\zeta=e^{2\pi i/3}$. Since $\sigma_{C'}=\alpha\beta$ in local coordinates of $\bar V$ at the node and $b$ does not vanish there, it is the conifold $\alpha\beta=\gamma\delta$ with $\gamma=w'$ and $\delta=w'^2+\lambda b$, on which $\mb{Z}_3$ acts by $(\gamma,\delta)\mapsto(\zeta^{-1}\gamma,\zeta\delta)$. Its toric diagram is the $3\times1$ rectangle, so that its crepant resolutions add curves but no compact divisor, and the two surfaces over $C'$ come from the transverse $A_2$ singularity along $C'$. For \#263, the same construction applies to $\bar V=\mb{P}^2$ with a quartic $C'$ with three nodes and $D=\frac13\ell$, which gives the hypersurface of eq.~\eqref{X59m1}.

\paragraph{The rank-three $E_n$ theories.} The theories \#220--\#228, i.e.\ the descendants $\mb{F}_{10}^{(9-m)+1}-\mb{F}_1-\mb{F}_7^1$, $1\le m\le9$, of the KK theory of the rank-three E-string, with two L--R curves and $f=10-m$ (table~\ref{t:rank3-summary}), are the rank-three $E_{9-m}$ theories~\cite{Bergman:2015dpa}. For example, \#220 is the rank-three $E_8$ theory $Sp(3)+1\AS+7\Fl$, with $f=9$ and the UV flavor symmetry algebra $\mk{e}_8\oplus\mk{su}(2)$. At the vertex $\varphi=(1,3,2)$ of its zero-mass phase, the middle surface survives as a del Pezzo surface $\bar V$ of degree one, while the other two surfaces collapse onto a nodal anticanonical curve $C'$ and resolve a transverse $A_2$ singularity along it, so that $\Delta=\frac23C'$ and $D=-\frac13K_{\bar V}$. We take
\be
\label{E8-V}
\ba
&\bar V=\big\{v^2=z^3+a_4(x,y)\,z+a_6(x,y)\big\}\subset\mb{P}(1,1,2,3)\,,\\
&a_4=x^4+xy^3-3y^4\,,\qquad a_6=x^6+xy^5+2y^6\,,
\ea
\ee
and $C'=\bar V\cap\{x=0\}=\{v^2=(z-y^2)^2(z+2y^2)\}$, which has its node at $p=(0{:}1{:}1{:}0)$. Then $W$ is the rank-one $E_8$ cone, with $\mu(W)=50$, and the Seifert cone $\{v^2=z^3+a_4(w^3,y)z+a_6(w^3,y)\}$, with the weights $(1,3,6,9)$ of $(w,y,z,v)$, has a transverse $A_2$ singularity along the orbit over $p$. Eq.~\eqref{typeI} with $\sigma_{C'}=x$ and $b=y$ replaces $x=w^3$ by $x=w^3+yw$ and gives the hypersurface
\be
\label{intro-E8}
v^2=z^3+a_4(w^3+yw,y)z+a_6(w^3+yw,y)\,.
\ee
 In the weighted blow-up chart $(w,y,z,v)=(\lambda w',\lambda^3,\lambda^6z',\lambda^9v')$, its strict transform reads $v'^2-3(z'-1)^2=2w'(w'^2+\lambda)$ near the point over $p$, up to higher-order terms, which is the conifold$/\mb{Z}_3$ point with $\alpha,\beta=v'\pm\sqrt3(z'-1)$, and the two surfaces over $C'$ are ruled over the normalization of $C'$ and non-normal over $p$. We find that $X$ is isolated, with $\mu=171$ and $\tau=156$, and since $X$ is a hypersurface, $\Gamma^{(1)}=0$, as for the geometry. For \#221--\#228, $\bar V$ is a del Pezzo surface of degree $m\geq2$, and the models are hypersurfaces for $m=2,3$, a complete intersection for $m=4$ and a Pfaffian for $m=5$; for $m\geq3$ they have codimension $m-2$, as the rank-one cones over del Pezzo surfaces of degree $m$. For \#228, with $m=9$, $\bar V=\mb{P}^2$ and $W=\mb{C}^3/\mb{Z}_3$, and the model is also the free quotient
\be
\label{X47m9}
\big\{w^3+z^3w=y^2z-x^3-x^2z\big\}\big/\mb{Z}_3\,,
\ee
where the $\mb{Z}_3$ acts by $e^{2\pi i/3}$ on $(x,y,z)$ and trivially on $w$, with $\Gamma^{(1)}=\mb{Z}_3$.

\paragraph{Quadric trick.} For \#254 and \#255, i.e.\ $SO(7)+N_v\,\mbf{7}$ with $N_v=4,3$, the quadric relation $AC-B^2$ of the Cox ring of $\bar V$ is deformed. For \#254, we deform it to $AC-B^2=\epsilon u$ and eliminate $u$, which gives a $\mb{Z}_2$-quotient of a hypersurface with local model $\mb{C}^3/\mb{Z}_3$ at the special point; for \#255, the model is $\{AC-B^2=z^2+u(A+2C),\ u^2=z^2+zQ_4+Q_8+\eta\}/\mb{Z}_2$, with local model conifold$/\mb{Z}_2$.

\paragraph{Smoothing families.} For \#182--\#189, $V$ is $\mb{F}_2$ blown up at $8-m$ points, $1\le m\le8$, a weak del Pezzo surface of degree $m$, and $\bar V$ is the del Pezzo surface with one $A_1$ point $p_0$ obtained by contracting $e$; for \#206, $\bar V$ is $\mb{P}^2$ blown up at three collinear points with the line contracted to $p_0$. In both cases $C'\in|-K_{\bar V}|$ has its node at $p_0$, and $D\sim_{\mb Q}-\frac12K_{\bar V}$. The double cover $\{w^2=\sigma_{C'}\}\cap W$ is then not isolated along the orbit over $p_0$, because the cone $W$ over $(\bar V,-K_{\bar V})$ is itself singular there, and the fix is to smooth $p_0$ together with the cone direction. Let $\bar V_\epsilon$ be a one-parameter family with $\bar V_0=\bar V$ and $\bar V_\epsilon$ smooth for $\epsilon\neq0$, with a family of curves $C'_\epsilon\in|-K_{\bar V_\epsilon}|$, and let $\mc{W}$ be the total space of the anticanonical cones $W_\epsilon$. Then
\be
\label{smoothing-family}
X=\mc{W}|_{\epsilon=t^\nu}\cap\big\{\sigma_{C'}=w^2\big\}\,,
\ee
where $t$ is a coordinate of the cone $W$ that does not vanish at $p_0$. We take $\nu=2$ for \#182--\#189 and $\nu=1$ for the moving-point family of \#206. Since $w$ has weight one and $t$ weight two, the leading corrections have weight $+4$ and $+2$, respectively. The model is isolated when $\bar V_\epsilon$ and $C'_\epsilon$ are smooth for small $\epsilon\neq0$. For \#184 ($m=3$), we use a family of cubic surfaces, which gives the hypersurface of appendix~\ref{app:equations}: over $p_0$, its weighted blow-up has a singular point whose tangent cone is the cone over a del Pezzo surface of degree four with two $A_1$ points, and whose crepant resolution inserts the surface that collapses to $p_0$. For $m=1,2$ we use families of degree-one and degree-two del Pezzo surfaces, for $4\le m\le7$ families of quadric cones blown up at $8-m$ points, and for $m=8$ the model is $\{AC-B^2=z^6,\ u^2=zB+q_2\}/\mb{Z}_2$.

For \#206 we take the three points $[1:0:0]$, $[0:1:0]$ and $[1:1:\epsilon]$ and set $\epsilon=V_1$. In the $V_1$-chart put $t=V_1$, $p=w^2/t$, $A=V_2/t$ and $B=V_3/t$. The two quadrics of the tangent cone at the point over $p_0$ are
\[
 w^2=tp\,,\qquad B^2+AB+A^2-Ap+t(B-A)=0\,.
\]
Completing the square in $A,B$ gives a smoothing term quadratic in $t$ at $p=0$. The projective complete intersection has only the two $A_1$ points on $t=p=w=0$, as required. Resolving them gives the degree-four weak del Pezzo surface $S_R$, with $-K_{S_R}=2C+S_L|_{S_R}$ and $C=S_M|_{S_R}$ of square zero.

\paragraph{Degree-one deformations at $A_1$ points.} For \#212--\#218, \#260--\#262 and \#264, the vertex $(1,2,3)$ has $A_1$ points of $\bar V$, from $(-2)$-curves with coefficient $\frac13$, on the curve $C'$ with coefficient $\frac23$. Over an $A_1$ point the weighted blow-up of $X_0$ has the chart $\mb{C}^3/\mb{Z}_6(1,3,2)$ in coordinates $(u,v,\lambda)$, with $\lambda$ the exceptional coordinate. On the punctured $\lambda$-axis the stabilizer has order two. Its invariants $(a,b,c)=(u^2,uv,v^2)$ satisfy $ac=b^2$. The term of weight $+1$ smooths this transverse $A_1$ and gives the local model $\{ac-b^2=\lambda\}/\mb{Z}_3(1,2,0,1)\cong A_2\times\mb{C}$ of $Y$ (section~\ref{sec:214}). For \#212--\#218, the members $\mb{F}_{11}^{(9-m)+1}-\mb{F}_5-\mb{F}_2^1$ of the series of ref.~\cite{Bhardwaj:2019jtr} with $3\le m\le9$, $\bar V_9$ is the toric surface with rays $(1,0)$, $(1,2)$, $(-1,0)$, $(-1,-1)$ and two $A_1$ points, $\bar V_m$ is $\bar V_9$ blown up at $9-m$ points of $C'$, and $X_0$ is generated by one element of weight one, one of weight two and $m-1$ of weight three, so it has codimension $m-2$. We construct the deformations as follows:
\begin{itemize}
\item for \#212 ($m=3$), \#213 ($m=4$) and \#260, $X_0$ is a hypersurface or a complete intersection, of degree 8 in $\mb{C}^4_{(1,2,3,3)}$, of degrees $(5,6)$ in $\mb{C}^5_{(1,2,3,3,3)}$ and of degrees $(6,8)$ in $\mb{C}^5_{(2,3,3,3,4)}$, respectively, and we add general terms of degree $+1$;
\item for \#214 ($m=5$), $X_0$ is the Pfaffian $\Pf_4(N_0)=0$ of a skew-symmetric $5\times5$ matrix $N_0$, and the deformation shifts entries of weight two of $N_0$ by terms of degree $+1$ (section~\ref{sec:214});
\item for \#215 ($m=6$), we unproject in parallel (appendix~\ref{app:unprojection}) the three divisors $D_k$ that are the cones over the exceptional curves of $\bar V_3\to \bar V_6$ from the deformed hypersurface of \#212, and for \#216 and \#217 ($m=7,8$) the $m-4$ divisors of $\bar V_4\to \bar V_m$ from the deformed complete intersection of \#213. The deformation terms are chosen in $\bigcap_kI(D_k)$, and their restriction to $C'$, a binary quartic for $m=7,8$, vanishes at the $m-4$ points $D_k\cap C'$ but not at the two $A_1$ points;
\item for \#218 ($m=9$), the same construction would need a binary quartic that vanishes at five points of $C'$, which vanishes identically. We therefore start from the Pfaffian $X(5)=\{\Pf_4(N)=0\}$ of \#214 and unproject the four divisors $D_0,\dots,D_3$. The deformations $N_1$ of degree $+1$ that keep the $D_k$ to first order form a 39-dimensional space, whose general element smooths both $A_1$ orbits, and a correction $N_2$ of degree $+2$, found by linear algebra, restores $D_k\subset X(5)'=\{\Pf_4(N+N_1+N_2)=0\}$ exactly. The parallel unprojection then has 10 variables and 27 equations: 5 Pfaffians, 16 linear and 6 quadratic unprojection relations, the latter found by solving a linear system of size $10\,216\times7\,620$ for each pair of divisors;
\item for \#261 and \#262, the generators of weight three map $\bar V$ onto a surface $S$ with nodes at the $A_1$ points: the Cayley cubic surface with four nodes for \#261, and the complete intersection $\{y_1y_3=y_2^2,\ y_0y_4=y_2^2\}\subset\mb{P}^4$ for \#262. The generator $p$ of weight two satisfies $p^3=\Lambda(y)$, and $X_0$ is the normalization of $Z_0=\{p^3=\Lambda(y)\}\cap\{\text{equations of }S\}$. For \#261 we deform the cubic by $p^2$ times a quadric nonzero at the four nodes. In the coordinates $(x,y,z,t)=(y_1,y_2,y_3,y_4)$ the equation is
\[
 xzt+xy^2-y^2t-4xyz+4y^2z=p^2(x^2+y^2+xz+z^2-yt+t^2)\,.
\]
For \#262 we take $y_1y_3-y_2^2=p^2(y_0+y_4)$ and $y_0y_4-y_2^2=2p^2(y_1+y_3)$. Each linear form is nonzero at the nodes where the corresponding quadric is singular. In both cases the deformation has weight $+1$, and $X$ is the normalization of the deformed $Z$.
\end{itemize}
For \#215--\#218, the computations are done over $\mb{F}_{32\,003}$. Since every step is linear algebra over the prime field, we expect the same constructions to work over $\mb{Q}$.

\paragraph{The theories \#3 and \#16.}
\label{sec:vertexrings} The unique chamber 3a and the chamber 16b have the vertex $(x,y)=(\frac12,\frac32)$, at which $S_1\cup S_2$ collapses and $V=S_3$ survives with $\Delta=\frac13C_{13}+\frac23C_{23}$, where $V=\mb{F}_2[e,h{+}f]$ for \#3 and $V=\mb{F}_1[e^1,h{+}f]$ for \#16. This vertex satisfies (Q1) but not (Q2), and the Seifert cone $\Spec R(V,\Delta)$ is a Gorenstein cone with $a$-invariant $-1$, singular along one coordinate axis. Its special point is the $A_1$ point of $\bar V$, the image of the $(-2)$-curve $C_{13}$, on the curve $C_{23}$ with coefficient $\frac23$, as for \#212--\#218. We choose $C_{23}=\{g=0\}$ invariant under a $\mb{C}^*\subset\operatorname{Aut}(V)$ that preserves $C_{13}=e$: $g=u_0w+vu_1^3$ on $\mb{F}_2$, and $g=u_0w+vu_1^2$ on $\mb{F}_1$ blown up at the point $e\cap\{u_1=0\}$. Then $R(V,\Delta)$ is bigraded by the vertex grading $a$ and the weight $b$ of the torus, with 13 (resp.\ 12) generators. Its first-order deformations of $a$-degree $+1$ form a one-dimensional space, of bidegree $(1,-4)$ (resp.\ $(1,-3)$), and this deformation lifts to all orders. The result is homogeneous for $4a+b$ (resp.\ $3a+b$), with weights $(3,4,\dots,15)$ and 54 equations (resp.\ $(3,4,\dots,14)$ and 44 equations), and its Hilbert series is
\be
\frac{1+t^5+t^6+\dots+t^{14}+t^{19}}{(1-t^3)(1-t^4)(1-t^{15})}\qquad\text{resp.}\qquad\frac{1+t^5+t^6+\dots+t^{13}+t^{18}}{(1-t^3)(1-t^4)(1-t^{14})}\,.
\ee
These members are quasi-homogeneous with $a$-invariant $-3$, so that the weighted blow-up with respect to their $\mb{C}^*$-action is not crepant, in agreement with proposition~\ref{prop:qh}. The tangent cone has degree 12 (resp.\ 11), and $\Bl_0X$ has a transverse $A_2$ singularity along the double line of $E'$ with 0 (resp.\ 1) degeneration, as required by series A of appendix~\ref{app:tangent} with $n=10$ (resp.\ $n=9$).

\paragraph{Cyclic quotient points.} At a $\frac1{20}(1,11)$ point of $\bar V$ onto which both other surfaces collapse, a deformation of weight $+1$ gives the local model $\frac15(1,2,2)$, whose smooth crepant toric resolution has compact divisors $\mb{F}_3$ and $\mb{P}^2$. For \#210, the ray $(2,4,5)$ has $V=S_R$ and $\Delta=\frac25(E_1+E_2)+\frac45C'$, with $D^2=\frac15$. The contracted chain $E_1-C'-E_2$ has self-intersections $(-2,-6,-2)$ and gives this special point. The Seifert cone is a hypersurface of degree 14 in weights $(1,2,5,7)$, and adding $z^3$ of degree 15 gives eq.~\eqref{X210}. On the covering $z$-chart of its weighted blow-up, the exceptional coordinate enters linearly, leaving the quotient $\frac15(1,2,2)$.

For \#211 ($m=2$), the ray $(1,2,3)$ gives $D=-K_V-\frac13(E_1+E_2)-\frac23C'$ on $V=S_R$. The gluing curves form the chain $E_1-C'-E_2$ with self-intersections $(-2,-4,-2)$. Since $D$ has degree zero on all three curves and $[2,4,2]=12/7$, their image is a single $\frac1{12}(1,7)$ point of $\bar V$. The hypersurface in \texttt{rank3\_equations.m2} is $F_{10}+F_{11}=0$, where the subscripts are the degrees in weights $(1,2,3,5)$. On the covering $Z_3$-chart of the weighted blow-up, set $(Z_1,Z_2,Z_3,Z_4)=(sx,s^2y,s^3,s^5w)$. The strict transform has equation $G=F_{10}(x,y,1,w)+sF_{11}(x,y,1,w)=0$ modulo $\mb Z_3(1,2,2,2)$ on $(x,y,w,s)$. Its initial form in weights $(1,2,2,2)$ is a quadric $Q(H,y,w,s)$, where $H=x^2$. For the coefficients of \texttt{Id\#211}, $Q$ has rank four, its restrictions to $H=0$ and $s=0$ have rank three, and its restriction to $H=s=0$ has rank two. Thus $X_0$ has transverse type $A_3$ along the punctured $Z_3$-axis, and equivariant splitting in the three quadratic variables gives the local model
\be
\label{Y211}
Y_{211}=\{x^4+u^2+v^2+t^2=0\}/\mb Z_3(1,2,2,2)\,.
\ee

To keep track of $\bar V=\{s=0\}$, we resolve $G=0$ in the original chart. Star subdivisions of the ambient quotient at $\frac13(1,2,2,2)$ and then $\frac13(2,1,1,1)$ are crepant on $G=0$ by adjunction, since the orders of $G$ are $\frac43$ and $\frac23$, respectively. In the degree-two coordinates $[H:y:w:s]$, the first exceptional surface is the smooth quadric $S_M=\{Q=0\}\subset\mb P^3$. The remaining singularity is transverse $A_1$ along the conic $H=0$. The second subdivision resolves it and gives a ruled surface $S_L$ over the conic. Its section $S_L\cap S_M$ has square $2$ on $S_M$ and hence $-4$ on $S_L$ by adjunction, so $S_L=\mb F_4$. The strict transform $V$ meets $S_M=\mb F_0$ in the conic $s=0$ and meets $S_L$ in the two fibers over $Q=H=s=0$. These are the marked curves $C'$ and $E_1,E_2$, respectively.

For \#219, both collapsed surfaces come from the orbit over a $\frac18(1,5)$ point of $\bar V$, and a deformation of weight $+2$ gives the local model conifold$/\mb{Z}_4$, with the complete intersection given in appendix~\ref{app:equations}. In the covering $C=1$ chart, eliminating $A$ gives a node with $\mb{Z}_4$ weights $(3,1,1,1)$ on $(w,B_1,B_2,s)$, where $s$ is the exceptional coordinate. Blowing up the node and dividing by the central sign gives locally the total space of $K_Q$ for the exceptional quadric $Q=\mb{P}^1\times\mb{P}^1$. The residual involution exchanges the rulings, with quotient $Q/\mb{Z}_2=\mb{P}^2$. Its fixed diagonal has normal bundle $\mc{O}(2)\oplus\mc{O}(-4)$ in the threefold. Resolving the transverse $A_1$ gives $\mb{F}_6$, glued along its negative section to the branch conic in $\mb{P}^2$.

\paragraph{Negative-weight families and substitution.}
\label{app:negative}
The construction of eq.~\eqref{smoothing-family}, and that of \#264 in section~\ref{sec:59}, are instances of a general mechanism. Let $\mc{W}\to B$ be a flat family of negative weight over $X_0$, i.e.\ its parameters $t$ have weights $e>0$, and let $B'\subset B$ be a smooth $\mb C^*$-invariant one-dimensional base through the origin, with parameter $t$. For functions $g$ of weight $e+k$ with $k>0$ on the ambient space, $X=\mc{W}|_{B'}\cap\{t=g\}$ is a deformation of $X_0$ of positive weight $k$: locally along the central fiber, $\mc O(\mc W|_{B'})[\epsilon]/(t-\epsilon g)$ is flat over the $\epsilon$-line by the local flatness criterion, since $t$ is a non-zerodivisor, and $X_\epsilon\cong X$ for $\epsilon\neq0$ by the $\mb{C}^*$-action. For singular or multivariable bases, the base equations and flatness require separate checks; reducedness alone is insufficient. For \#264 the equations on the restricted base are $t_\Psi t_{Z_4\Theta}=t_\Psi t_\Theta=0$. These mixed obstructions allow the $t_\Psi$-axis used in section~\ref{sec:59}. For \#218 every nonzero direction of weight $-2$ is obstructed at second order, which is why we use unprojection there.

\subsection{Deformed tangent cones}
\label{app:tangent}

We prove proposition~\ref{prop:tangent} in appendix~\ref{app:proof-tangent}. Put $L_i=-K_{S_i}-\sum_j C_{ij}$. If $L_i^2>0$, the image $\bar S_i$ of $S_i$ in $E'$ has degree $L_i^2$. If $L_i^2=0$, the image is a curve or, for $L_i\equiv0$, a point. On a smooth rational gluing curve the degree of $L_i$ is two minus the number of triple points.

\paragraph{Deformations in normal form.} We write $X=V(F_0+F_1+F_2+\dots)$, with $F_0$ the equations of the cone over $E'$ and $F_k$ terms of degree $\deg F_0+k$, and we keep the format of $F_0$: arbitrary higher-order terms for hypersurfaces and complete intersections, $\Pf_4(N+Q)$ for Pfaffians (with $N$ the linear skew-symmetric matrix of $E'$ and $Q$ a skew-symmetric matrix of higher-order terms, whose deformations are unobstructed~\cite{Buchsbaum:1977,Waldi:1979}), and the deformations of ref.~\cite{Stevens:2001} for the rolling factors format. The singularities~\eqref{local-model} are imposed in normal form: for nodes on a double curve $\{u=v=0\}$, the first-order term restricted to the curve is a general section that vanishes at the prescribed number of points; for a transverse $A_m$, the terms of order less than $m+1$ only deform the two branches $u\mapsto u+\dots$, $v\mapsto v+\dots$, and the first term that is not of this form has order $m+1$. For each candidate we compute the singular locus of the charts of the (weighted) blow-up and its primary decomposition. At a simple degeneration $uv=r^{m+1}s$ with $m\geq1$, the singular ideal modulo $(u,v)$ is $(sr^m,r^{m+1})=(r^m)\cap(s,r^{m+1})$. The transverse multiplicity is $m$, the displayed embedded primary component has length $m+1$ and the torsion supported at the point has length one. The nodes give isolated reduced points. The counts must agree with the resolution, and the total numbers of nodes and degenerations found in the charts must be the ones predicted, so that nothing is hidden at the points outside the charts.

\paragraph{Examples.} The rank-two theory \#44, $SU(3)_{1/2}+7\Fl$, has the chambers $\mb{P}^2[2\ell]\cup\mb{F}_6[e]_8$ and $\mb{F}_0[e+f]\cup\mb{F}_4[e]_7$, with $E^3=3$. The anticanonical model is a plane and a quadric meeting along a conic, $E'=\{xQ_2=0\}\subset\mb{P}^3$, and
\be
\label{X44}
X_{44}:\quad x\,Q_2(x,y,z,w)+F_4(x,y,z,w)=0\,.
\ee
The blow-up of the origin has 8 nodes on the conic, at $\{x=Q_2=F_4=0\}$. Resolving all of them into the quadric gives $\mb{P}^2[2\ell]\cup\mb{F}_6[e]_8$, resolving them into the plane gives $\mb{F}_0[e+f]\cup\mb{F}_4[e]_7$, and the two chambers differ by the flop of 8 curves. Here $\mu=28$ and $\tau=26$. In rank three, the single chamber of \#169 is the triangle $S_1=\mb{F}_1[f^3,e^2]_2$, $S_2=\mb{P}^2[\ell,\ell^4]$, $S_3=\mb{P}^2[\ell,\ell]$ with $E^3=3$. All three surfaces map to planes, so that $E'=\{xyz=0\}\subset\mb{P}^3$, and $X_{169}$ is the hypersurface~\eqref{intro-169}. The blow-up has 12 nodes, four on each of the lines $\{x=y=0\}$, $\{x=z=0\}$ and $\{y=z=0\}$, at the zeros of $g_4$; here $\mu=33$ and $\tau=30$.

\paragraph{Series.} In rank three, 52 of the theories \#1--\#181 have no model of class I, and for 50 of them $(x,y)=(1,1)$ lies in the closure of a chamber. Their anticanonical models fall into a few series, along which $d=E^3$ decreases by one when $f$ increases by one:
\begin{itemize}
\item series A: $E'$ is $\mb{F}_n$ embedded by $|e+(n+1)f|$ and projected so that $e$ and a fiber are identified, with a transverse $A_2$ singularity along the double line with $10-n$ degenerations, $d=n+2$ and $f=10-n$. The tangent cone is in rolling factors format,
\be
\label{rolling}
\operatorname{rank}\bp Y_1&Y_2&\cdots&Y_{n}\\ Y_2&Y_3&\cdots&Y_{n+1}\ep\le1\,,\qquad Y_1Y_k-S\,Y_{k+1}+X_0\,Y_{k+2}=0\quad(1\le k\le n-1)\,,
\ee
in the coordinates $(X_0,S,Y_1,\dots,Y_{n+1})$; for $n=1$ it is the single cubic $Y_1^3-SY_1Y_2+X_0Y_2^2$, Cayley's ruled cubic;
\item series B: $E'=\bar S_1\cup\Pi$, with $\Pi$ the plane spanned by two lines of $\bar S_1$ through a point, a transverse $A_1$ singularity along one of them and nodes on the other;
\item series C, D and E: as series B, with the plane replaced by a quadric, cubic or quartic surface;
\item series N: $E'$ is the union of three surfaces meeting pairwise along lines through a point, and the blow-up has only nodes;
\item series K (chains): two surfaces glued along a conic with a transverse $A_1$ singularity, or one surface with a curve folded two-to-one and a transverse $A_3$ singularity.
\end{itemize}
The deformations in normal form give explicit equations for 21 of them, 10 hypersurfaces, 6 complete intersections and 5 Pfaffians, which we list in table~\ref{t:nonqh}, and 27 others are obtained by parallel unprojection in appendix~\ref{app:unprojection}.

\subsection{Parallel unprojection}
\label{app:unprojection}

We now give the formulas of the parallel unprojection of section~\ref{sec:unprojection}. Let $X_{\rm anc}\subset\mb{C}^{n}$ be a Gorenstein threefold germ, the ancestor, a hypersurface $\{F=0\}$ ($n=4$) or a complete intersection $\{F_1=F_2=0\}$ ($n=5$), and let $D\subset X_{\rm anc}$ be a smooth surface germ through $0$, written as a graph over two of the coordinates,
\be
D=\{\,l_c:=Y_c-G_c(X_1,X_2)=0,\ c=1,\dots,n-2\,\}\,,\qquad G_c(0)=0\,.
\ee
Writing the equations of $X_{\rm anc}$ in the ideal $(l_c)$ gives
\be
\text{hypersurface: }\ F=l_1A+l_2B\,,\qquad\text{complete intersection: }\ F_j=\sum_cM_{jc}\,l_c\quad(j=1,2)\,,
\ee
and we put $P=M_{1\bullet}\times M_{2\bullet}\in\mc{O}^3$ in the second case. The Kustin-Miller unprojection of $D\subset X_{\rm anc}$ is the Gorenstein germ $X\subset\mb{C}^{n+1}$ given by
\be
\label{unprojection}
T\,l_2=A\,,\quad T\,l_1=-B\qquad(\text{resp.\ } T\,l_c=P_c\,,\ c=1,2,3)\,,
\ee
where the equation of $X_{\rm anc}$ is redundant in the hypersurface case. For $k$ surfaces $D_1,\dots,D_k$ with $D_i\cap D_j=\{0\}$, the parallel unprojection~\cite{Neves:2013} adds one variable $T_i$ for each surface and one relation for each pair,
\be
\label{pair-relation}
\ba
&T_iT_j=a_{ij}+b_{ij}T_i+c_{ij}T_j\,,\cr
&b_{ij}=T_j|_{D_i}\,,\qquad c_{ij}=T_i|_{D_j}\,,\qquad a_{ij}=\frac{P^iP^j-b_{ij}P^il^j-c_{ij}P^jl^i}{l^il^j}\ \bmod I(X_{\rm anc})\,.
\ea
\ee
Here $T_j|_{D_i}$ extends holomorphically across $0$ by Hartogs' theorem. In our polynomial graphs we compute the polynomial extension by bivariate division and $a_{ij}$ by a lift modulo $(l^il^j)+I(X_{\rm anc})$, where $P^i,l^i$ denote any of the representations $T_i=P^i_c/l^i_c$. For the initial ideals of the models below, the multiplicity is $d=d_0+k$, with $d_0=3$ for a hypersurface and $d_0=4$ for an ancestor with two quadratic initial equations. The number of minimal quadrics is $\binom{k+2}{2}-1$ in the first case and $2+3k+\binom{k}{2}$ in the second, i.e.\ $\frac{d(d-3)}2$ in both cases.

\paragraph{Decoupling surfaces.} As explained in section~\ref{sec:unprojection}, a flavor of $X_{\rm anc}$ is decoupled by a surface $D$ whose tangent plane is the cone over a line $L\subset E_0'$ through a degeneration or a node of $\Bl_0X_{\rm anc}$. The ancestors and the lines are the following:
\begin{itemize}
\item series A, from \#171, with $F_0=X_0Y_2^2-SY_1Y_2+Y_1^3$ and a transverse $A_2$ singularity along $\{Y_1=Y_2=0\}$ with 9 degenerations: the surface $D_m$ with tangent plane $Y_1=m(S-mX_0)$, $Y_2=m^2(S-mX_0)$ passes through the degeneration $(X_0{:}S)=(1{:}m)$, and $k$ surfaces give the member with $n=k+1$, i.e.\ \#124, \#103, \#78, \#54 and \#29 for $k=3,\dots,7$;
\item series B, from \#173, with $F_0=x(yz+xw)$, $E_0'=\Pi\cup Q$, a transverse $A_1$ singularity along $\{x=y=0\}$ with 7 degenerations and 3 nodes on $\{x=z=0\}$: the planes $\{x=-cy,\ z=cw\}$ (type A), i.e.\ the second ruling of $Q$ through the degeneration $(0{:}0{:}c{:}1)$, give \#133, \#111, \#88, \#63 and \#30 for $k=3,\dots,7$; adding one plane $\{x=0,\ y=\lambda(z-cw)\}$ through a degeneration and a node (type B), which raises the degree of $\Pi$ by one, gives \#89 and \#31;
\item series C, D and E, from \#158, with $F_1=uv+\dots$, $F_2=pq+(u+v)s+\dots$, $E_0'=Q_A\cup Q_B$, a transverse $A_1$ singularity along $\{u=v=p=0\}$ with 6 degenerations and 2 nodes on $\{u=v=q=0\}$: the planes $\{u=0,\ v=-cp,\ q=cs\}$ and $\{v=0,\ u=-cp,\ q=cs\}$, the second rulings of $Q_A$ and $Q_B$ through the degeneration $q=cs$, are pairwise disjoint; $k_A$ and $k_B$ of them give $E'$ with components of degrees $(2+k_A,2+k_B)$, which are the twelve theories \#134, \#112, \#64, \#125, \#113, \#90, \#65, \#33, \#79, \#66, \#34 and \#27;
\item series N, from \#169, with $F_0=xyz$ and 4 nodes on each double line: a line in one plane that joins a node on each of its two double lines removes both nodes. One such line in each plane gives \#122, and two lines in the same plane that share a node give \#138 and \#110; in the latter case the surfaces must be curved, so that $D_i\cap D_j=\{0\}$.
\end{itemize}

\paragraph{Ancestors that contain the surfaces.} We look for $F$ (resp.\ $F_1,F_2$) with fixed initial forms and with the higher-order terms restricted so that the transverse type along the double line is kept, together with graphs $Y_c=\mathrm{lin}_c+\varphi_c(X_1,X_2)$ such that $F(D_i)=0$. Once the lower degrees are fixed, the conditions are linear in the unknowns of a given degree, and we solve them degree by degree. Planar surfaces work for up to 3 surfaces (for \#171, and for \#158 on each side) or 4 (for \#173). Beyond that, the ancestor acquires a non-isolated singularity or an extra singular curve in the blow-up, and the extra surfaces must be curved: we use quadratic graphs, and one cubic graph when all degenerations are used. In the latter case the first step is obstructed, i.e.\ the solvability in the next degree is a quadratic condition on the data of the first step. Along the planar directions this condition is affine-linear, and solving it removes the obstruction. The ancestors that we use have degrees 4 to 10.

As an example, three planes $D_m$ ($m=2,3,-5$) in a member of \#171 of degree six give a member of \#124 with nine equations in $\mb{C}^7$: two equations of the form~\eqref{unprojection} for each surface and three pair relations~\eqref{pair-relation}, while the equation of $X_{\rm anc}$ is redundant. The blow-up has a transverse $A_2$ singularity along the double line of the non-normal surface $E'$, whose normalization is $\mb{F}_4$, with the remaining $9-3=6$ degenerations, as required by the two chambers of \#124. We list the 27 members, together with \#3, \#16, \#32 and \#166, in table~\ref{t:new31}.

\subsection{A hypersurface of multiplicity two}
\label{app:special}

We now construct the model of the rank-three theory \#166 of section~\ref{sec:special}. The unique chamber 166a is the chain $S_1=\mb{F}_0[e{+}f]$, $S_2=\mb{F}_0[f^4,f^3]_2$ and $S_3=\mb{P}^2[\ell]$, with $T=(8,-4,0,2,0,0,-1,1,-3,9)$. Here $S_2$ is blown up at $x_1,\dots,x_9$, with $C_{12}=f-x_1-\dots-x_4$ and $C_{23}=f-x_5-x_6-x_7$, and
\be
-E|_{S_2}=-(C_{12}+K_{S_2}+C_{23})=2e-x_8-x_9=\Gamma_8+\Gamma_9\,,\qquad \Gamma_i=e-x_i\,.
\ee
Hence $-E\cdot\Gamma_i=-1$ on the two disjoint $(-1)$-curves $\Gamma_8$ and $\Gamma_9$, with $v=(S_j\cdot\Gamma_i)_j=(1,-1,1)$, and these are the only obstructions to the nefness of $-E$. Flopping them crosses the wall $\varphi_1+\varphi_3=\varphi_2$ and leads to a phase in which $S_1'$ and $S_3'$ meet along the two flopped curves. By eq.~\eqref{flop},
\be
T'=T-2v^{\otimes3}=(6,-2,-2,0,2,-2,1,-1,-1,7)\,,\qquad K_{S_i'}^2=(6,1,7)\,,\qquad E^3=2\,,
\ee
and $-E|_{S_2'}\equiv0$. Hence the contraction to $Y$ maps $S_2'$ to a point, $S_1'$ onto a curve and $S_3'$ birationally onto $E'$. The degree-one sections give the double cover $E'\to\mb{P}^2$. By proposition~\ref{prop:tangent}, $X$ is a hypersurface of multiplicity $E^3=2$ and $Y$ is the $(1,1,1,2)$-weighted blow-up. The conic bundle $S_1'$ with two singular fibers lies over a transverse $A_1$ curve with two degenerations, and $S_2'$ lies over a point of that curve. A crepant divisor whose center is a point lies over a point that is not a compound Du Val point~\cite{Reid:1987}, so this point is not a degeneration of the $A_1$ curve; we take it to be a point with a crepant weighted blow-up whose exceptional divisor is a del Pezzo surface of degree one, a sextic in $\mb{P}(2,1,1,3)$. Let $v_1=(1,1,1,2)$, $v_3=(2,1,1,3)$ and $v_2=(3,2,1,5)$ be weights on $(x,y,z,w)$, and
\be
\label{X166}
\ba
&F=w^2-x^2q+h\,,\qquad q=xz-y^2+x\,\ell_1(x,y,z)\,,\cr
&\operatorname{ord}_{v_1}h\geq5\,,\qquad \operatorname{ord}_{v_3}h\geq6\,,\qquad \operatorname{ord}_{v_2}h\geq10\,.
\ea
\ee
Then $\operatorname{ord}_vF=4,6,10$ for $v=v_1,v_3,v_2$, so all three weighted blow-ups are crepant. For a general $h$ the hypersurface is isolated, with $\mu=85$ and $\tau=70$. The ordinary tangent cone is $\{w^2=0\}$. The exceptional divisor $E'=\{w^2=x^2q\}\subset\mb{P}(1,1,1,2)$ of the $v_1$-blow-up is non-normal along $C=\{x=w=0\}$, with normalization $\mb{P}^1\times\mb{P}^1$. The threefold has a transverse $A_1$ singularity along $C$ with exactly two degenerations and a non-cDV point $P=(0{:}0{:}1{:}0)$ on $C$. The $v_2$-initial form at $P$ defines an irreducible sextic in $\mb{P}(2,1,1,3)$ with an $A_1$ point on the strict transform of $C$. Blowing up $P$ and then $C$ gives a crepant resolution with three smooth divisors with $K^2=(6,1,7)$ and $T'$ as above, i.e.\ the chamber 166a after the flop of $\Gamma_8$ and $\Gamma_9$, and $\chi(E)=16$ gives $f=9$. Hence $X$ belongs to \#166. Consistently, among the other theories \#167--\#173 with $f=9$, \#167, \#168, \#170 and \#172 have embedding dimension five and \#169, \#171 and \#173 are hypersurfaces of multiplicity three.

\subsection{Checks}
\label{app:checks}

For the 43 quasi-homogeneous models of rank two and the 129 of rank three, the computed Hilbert functions agree with eq.~\eqref{RR} through degrees 120 and 60, respectively. We also check the degree of $\bar V$, isolatedness and the quotient strata of the weighted blow-up.

For the 31 models of appendices~\ref{app:dsc}, \ref{app:unprojection} and~\ref{app:special}, we recover the exceptional surfaces from the initial forms and the singularities along their double curves from the local equations. Resolving these singularities reproduces the triple intersection numbers in all applicable chambers of the 29 theories whose chamber closures contain $(1,1)$. The weighted blow-ups for \#32 and \#166 are described in appendices~\ref{app:dsc} and~\ref{app:special}.

For the remaining deformed Seifert cones, \#49--\#64 in rank two and \#182--\#264 in rank three, we check isolatedness using the Jacobian criterion, explicit blow-up charts or the smoothing and unprojection constructions. Flatness follows from the construction where applicable. For the other models we compare initial ideals or Hilbert--Samuel functions to the computed order. The six rank-two and 31 rank-three complete intersections, including hypersurfaces and excluding quotients, satisfy $\tau<\mu$ and $\mu\equiv f\pmod 2$ (section~\ref{sec:nc-milnor}). The nontrivial 1-form symmetry groups agree with the cyclic quotient groups (section~\ref{sec:oneform}).

\section{Summary of the rank-two and rank-three theories}
\label{app:summary}

In this appendix, we list all 68 rank-two theories in table~\ref{t:rank2-summary} and all 270 rank-three theories in table~\ref{t:rank3-summary}: a phase at zero mass with its triple intersection numbers, the flavor rank, the flavor symmetry algebra, the dimension of the Higgs branch, and the class of the model, i.e.\ the branch of the algorithm (section~\ref{sec:procedure}), with its format and the places where its equations are given. The theories \#1--\#48 and \#1--\#181 have a phase that satisfies (A0)--(A3) and are ordered by flavor rank, and \#49--\#68 and \#182--\#270 are ordered by the series of ref.~\cite{Bhardwaj:2019jtr} (section~\ref{sec:comparison}). When the equations of a model are given in several forms, e.g.\ a sparse member of a complete intersection, a compact free quotient or the cover~\eqref{double-cover} or~\eqref{typeI} of a rank-one cone, all of them are listed. The ancillary files contain the model and deformation data for both ranks (appendix~\ref{app:files}).

\paragraph{Triple intersection numbers of \#49--\#68 and \#182--\#270.} For these theories, we compute $T$ from the resolution geometry. We write the geometry of ref.~\cite{Bhardwaj:2019jtr} with its gluing curves, and we flop the curves of negative volume at zero mass as in section~\ref{sec:phases}: the blow-ups that move from $S_L$ to $S_M$ and from $S_M$ to $S_R$, the $(-1)$-curves that meet a gluing curve twice, and the $(-1)$-curves that meet the two gluing curves of $S_M$ once each. The flop of a curve with charges $v$ changes $T$ by $-v\otimes v\otimes v$, eq.~\eqref{flop}. We list the phase whose chamber contains the vertex $a$ of the singularity in its closure; for \#259 the vertex $(1,2,3)$ of \#260--\#262. Every $T$ satisfies $\vol_j(a)=0$ for the collapsed surfaces and is consistent with the surviving surface $V$, the curve $C'$ and the flavor rank of sections~\ref{sec:rank2-other} and~\ref{sec:rank3-other}. For \#220--\#227 and \#254--\#257, i.e.\ $Sp(3)+1\AS+(8-m)\Fl$ and $SO(7)+(5-m)\,\mbf{7}$, and for the rank-two $E_n$ theories $Sp(2)+1\AS+(n-1)\Fl$, it moreover agrees with the cubic prepotential of the gauge theory at zero mass in the Weyl chamber; for \#254 and \#255, whose singularities come from the quadric trick, we list this phase of the gauge theory. For \#246--\#253 and \#263, \#264, i.e.\ eqs.~(4.162), (4.165) and~(4.185) of ref.~\cite{Bhardwaj:2019jtr}, we also flop the blow-up of $S_R=\mb{F}_2^{2+1}$ that moves to $S_L$, the L--R curves that are $(-1)$-curves on both sides, and all the curves with the charges $(2,-1,0)$, $(1,1,-1)$ and $(-1,2,-1)$. The curves with these three charges have zero volume at the vertex, but their charges are those of $-f_L$, $-f_L-f_M$ and $-f_M$, with the fibers $f_L=(-2,1,0)$ and $f_M=(1,-2,1)$ of $S_L$ and $S_M$, so that the chambers in which they have positive volume are empty. For \#246--\#253, the curves $(2,-1,0)$ are the $(-1)$-curves of $S_M$, a blow-up of $\mb{F}_0$, that meet $C_{LM}$ twice: $A-x_i$, where $A$ is the ruling of $\mb{F}_0$ with $A\cdot C_{LM}=3$ and the $x_i$ are the blow-ups moved from $S_L$, and, for \#252 and \#253 only, $2A+B-t_j-\sum_{i=1}^4x_i$, where $B$ is the other ruling and $t_j$ runs over the blown-up triple points. Their flops make $S_L$ non-normal and give the nodes of the rational curve $C'=C_{LM}$, whose arithmetic genus is $3$, $2$ and $1$ for \#246/\#247, \#248/\#249 and \#250/\#251, and $7$ and $6$ for \#252 and \#253. The vertex is $(3,6,2)$, with $S_R=\mb{P}^2[\ell]$ (pattern T4), when $S_R=\mb{F}_2^{2+1}$, and $(2,4,1)$, with $S_R=\mb{F}_2[e,f]$ (pattern T6), when $S_R=\mb{F}_2^{2}$. For \#263 and \#264, we take the curve of $S_R$ glued to $S_M$ to be $e+2f-x_1-x_2$, which reproduces the prepotential of ref.~\cite{Bhardwaj:2019jtr} (with $e+f$, $S_LS_MS_R$ would be $2$ instead of $3$). The curves $(1,1,-1)$ are $e-x_1$, $e-x_2$ and, for \#263, $e-z$, where $z\in C_{MR}$ is the blow-up of $S_L$ moved through $S_M$. After their flops, the L--R curves that they meet have the charges $(-1,2,-1)$, and their flops give the nodes of $C'=C_{MR}$; the curves $(2,-1,0)$ are the strict transforms of the fibers of $S_M$ through the points at which the curves $(1,1,-1)$ meet $S_M$. For all ten theories, $V$ and $C'$ agree with the models of section~\ref{sec:59} and appendix~\ref{app:dsc}: $D^2$ is the degree of the weighted tangent cone, and $C'$ has as many nodes as the corresponding curve of the model.

\paragraph{Flavor symmetry of \#49--\#68 and \#182--\#270.} The compact-surface calculation in algorithm~\ref{alg:flavor} gives the same root system in all recorded chambers satisfying (A0)--(A3). In the other phases the roots visible on individual smooth surfaces can form a proper subalgebra. For example, the phase of \#182 in table~\ref{t:rank3-summary} gives $E_7A_3$, while the phase obtained from it by flopping a $(-1)$-curve in a singular fiber of $S_R$ gives $E_7A_2{+}\mk{u}_1$. The norm $-2$ calculation detects simply-laced factors. The full fiber--divisor pairing can also detect roots of different lengths. For the theories with a simple gauge description we use ref.~\cite{Bhardwaj:2020avz}, which determines $\mk{g}_F$ for the 5d SCFTs with a simple gauge algebra that descend from 5d KK theories; there, $\mk{g}_F$ is the classical flavor symmetry, with a $\mk{u}(1)$ instanton factor, unless an enhancement is listed. In rank two, this gives $\mk{e}_n\oplus\mk{su}(2)$ for the rank-two $E_n$ theories with $n\geq2$, $\mk{u}(2)$ and $\mk{su}(2)$ for $n=1$ and $n=0$, $\mk{sp}(6)$, $\mk{sp}(4)\oplus\mk{su}(2)$, $\mk{sp}(3)\oplus\mk{u}(1)$, $\mk{sp}(2)\oplus\mk{u}(1)$ and $\mk{u}(2)$ for $G_2+N_f\Fl$ with $N_f=5,\dots,1$, $\mk{so}(4)$ for $Sp(2)_0+1\AS$ and $SU(3)_{1/2}+1\,\mbf{Sym}$, and $\mk{sp}(3)$ for $Sp(2)_0+2\AS$. In rank three, we identify the gauge theories by matching the zero-mass triple intersection numbers with the cubic prepotential at zero mass~\cite{Intriligator:1997pq}, as in section~\ref{sec:rank3}. In terms of the parameters $m$ and $p$ of ref.~\cite{Bhardwaj:2019jtr}, \#182--\#204 are $SU(4)_{(m-p)/2}+2\AS+(8-m-p)\Fl$, with $p=0$ for \#182--\#189, \#205 is $SU(4)_0+2\AS$, \#210--\#218 are $Sp(3)+\frac12\Lambda^3+\frac{19-2m}{2}\Fl$, which are also $SU(4)_{(3+m)/2}+2\AS+(7-m)\Fl$ for $m\le7$, cf.\ ref.~\cite{Bhardwaj:2020avz}, \#220--\#227 are $Sp(3)+1\AS+(8-m)\Fl$, \#229 is $Sp(3)+1\AS$, and \#254--\#257 are $SO(7)+(5-m)\,\mbf{7}$; here $\Lambda^3$ is the representation $\mbf{14}'$ of $Sp(3)$. We expect \#227 to have $\theta=\pi$ and \#229, whose model is a free $\mb{Z}_2$-quotient, to have $\theta=0$, as for $Sp(2)_\pi+1\AS$ and $Sp(2)_0+1\AS$ in rank two. We list the algebras of ref.~\cite{Bhardwaj:2020avz} for these theories in tables~\ref{t:rank2-summary} and~\ref{t:rank3-summary}. Each of them contains the subalgebra found on our phase, and where they differ, a non-simply-laced factor replaces a simply-laced subalgebra of the same rank: $\mk{e}_7\oplus\mk{so}(7)$ for \#182, whose phase gives $\mk{e}_7\oplus\mk{su}(4)$, $\mk{e}_6\oplus\mk{sp}(2)\oplus\mk{u}(1)$ for \#190, whose phase gives $\mk{e}_6\oplus\mk{su}(2)^{\oplus2}\oplus\mk{u}(1)$, and $\mk{sp}(5)$ for \#254, whose phase gives no root. Section~\ref{sec:flavor} gives the additional gauge theory identifications and the mass deformations used for the other entries of table~\ref{t:rank3-summary}. Where only a subalgebra is established, we write $\supseteq$. The theories \#206, \#207 and \#208 have the triple intersection numbers of \#187, \#195 and \#201, respectively, but for \#206 and \#207 our subalgebras are not contained in the algebras of the latter, so that these are different theories. For \#206, \#209 and \#219, the root system has rank $f$, but by the same token $\mk{g}_F$ may have non-simply-laced factors.

{\scriptsize\setlength{\tabcolsep}{1.25pt}\renewcommand{\arraystretch}{1.15}
\begin{longtable}{|r|>{\raggedright\arraybackslash}p{2.45cm}|>{\raggedright\arraybackslash}p{2.9cm}|>{\raggedright\arraybackslash}p{2.2cm}|r|>{\raggedright\arraybackslash}p{2.3cm}|r|c|>{\raggedright\arraybackslash}p{2.45cm}|}
\caption{All 68 rank-two theories. Theory: a five-dimensional IR gauge description when known. In a quiver $[n]$ denotes $n$ end fundamentals, a link denotes one full bifundamental hypermultiplet, and a subscript on $SU(2)$ denotes its discrete theta angle. A dash in this column means that no ordinary IR gauge frame is identified. Phase at zero mass: a chamber with smooth surfaces glued along a single curve, written as $N$x: $S_1$, $S_2$ in the notation~\eqref{surface-notation}, where $N$a, $N$b are the chambers of the theory \#$N$ in the order of the ancillary file \texttt{rank2\_chambers.m2} (section~\ref{sec:conventions}), namely the chamber of the quasi-homogeneous model or the first chamber; for \#49--\#68, the geometry $S_1\cup S_2$ of ref.~\cite{Bhardwaj:2019jtr}, where e.g.\ $e\sim h+2f$ means that the curve $e$ of $S_1$ is glued to the curve $h+2f$ of $S_2$, and the feature of its phases at zero mass (non-normal: a surface becomes non-normal by the flops of section~\ref{sec:phases}; self-glued: a surface is glued to itself already in this geometry). $T=(S_1^3,S_1^2S_2,S_1S_2^2,S_2^3)$ of this phase, for \#49--\#68 computed in appendix~\ref{app:summary}; --: not reconstructed. $\mk{g}_F$: UV flavor symmetry algebra (algorithm~\ref{alg:flavor}). The $d_H$ column gives quaternionic Higgs branch dimensions. Unions list the dimensions of distinct cones, and parentheses give known intersection dimensions on the reduced deformation base (section~\ref{sec:higgs}). A dash denotes an undetermined dimension. Class: how the model is constructed (section~\ref{sec:procedure}). I: quasi-homogeneous Seifert cone (section~\ref{sec:qh}), with $(V,c)$ given in \texttt{rank2\_equations.m2}; II: deformed Seifert cone (sections~\ref{sec:nc-special}--\ref{sec:constructions}), listed in table~\ref{t:rank2-models}; III: deformed tangent cone (section~\ref{sec:tangent}), listed in table~\ref{t:nonqh}; --: no model constructed. Equations: the format, i.e.\ toric, hypersurface (hyp.), complete intersection of codimension two (c.i.), Pfaffian of codimension three (Pf.) or codimension $c$ (cod.~$c$), with $/\mb{Z}_k$ for a quotient by $\mb{Z}_k$ acting freely away from the origin; then the places in this paper where the equations are given. The equations of all models are given in the ancillary files.}\label{t:rank2-summary}\\
\hline
\# & theory & phase at zero mass & $T$ & $f$ & $\mk{g}_F$ & $d_H$ & class & equations\\
\hline\hline
\endfirsthead
\hline
\# & theory & phase at zero mass & $T$ & $f$ & $\mk{g}_F$ & $d_H$ & class & equations\\
\hline\hline
\endhead
\hline
\endfoot
1 & $\mb{C}^3/\mb{Z}_5$ & 1a: $\mb{P}^2[\ell]$, $\mb{F}_{3}[e]$ & $(9,\allowbreak -3,\allowbreak 1,\allowbreak 8)$ & 0 & -- & 0 & I & toric\\
2 & -- & 2a: $\mb{P}^2[2\ell]$, $\mb{F}_{6}[e]$ & $(9,\allowbreak -6,\allowbreak 4,\allowbreak 8)$ & 0 & -- & 0 & I & cod.~9\\
3 & $SU(2)$ gauging of the $E_1$ instanton symmetry & 3b: $\mb{F}_{1}[f]$, $\mb{F}_{2}[e]$ & $(8,\allowbreak -2,\allowbreak 0,\allowbreak 8)$ & 1 & $\mk{u}(1)$ & 0 & I & toric\\
4 & $SU(3)_4$ & 4b: $\mb{F}_{1}[h{+}f]$, $\mb{F}_{5}[e]$ & $(8,\allowbreak -5,\allowbreak 3,\allowbreak 8)$ & 1 & $\mk{u}(1)$ & 0 & I & cod.~8\\
5 & $SU(3)_1$ & 5a: $\mb{F}_{0}[f]$, $\mb{F}_{2}[e]$ & $(8,\allowbreak -2,\allowbreak 0,\allowbreak 8)$ & 1 & $\mk{u}(1)$ & 0 & I & toric\\
6 & $SU(3)_3$ & 6a: $\mb{F}_{0}[e{+}f]$, $\mb{F}_{4}[e]$ & $(8,\allowbreak -4,\allowbreak 2,\allowbreak 8)$ & 1 & $\mk{su}(2)$ & 1 & I & cod.~8\\
7 & $SU(3)_5\cong Sp(2)_\pi$ & 7a: $\mb{F}_{0}[e{+}2f]$, $\mb{F}_{6}[e]$ & $(8,\allowbreak -6,\allowbreak 4,\allowbreak 8)$ & 1 & $\mk{u}(1)$ & 0 & I & cod.~8\\
8 & $SU(3)_7=G_2$ & 8a: $\mb{F}_{0}[e{+}3f]$, $\mb{F}_{8}[e]$ & $(8,\allowbreak -8,\allowbreak 6,\allowbreak 8)$ & 1 & $\mk{u}(1)$ & 1 & I & cod.~10\\
\end{longtable}}

{\scriptsize\setlength{\tabcolsep}{1.02pt}\renewcommand{\arraystretch}{1.15}
\begin{longtable}{|r|>{\raggedright\arraybackslash}p{2.45cm}|>{\raggedright\arraybackslash}p{2.6cm}|>{\raggedright\arraybackslash}p{2.45cm}|r|>{\raggedright\arraybackslash}p{2.12cm}|r|c|>{\raggedright\arraybackslash}p{2.2cm}|}
\caption{All 270 rank-three theories. Theory: the geometry of ref.~\cite{Bhardwaj:2019jtr}, in the frame $S_L-S_M-S_R$ (``$k$ L--R'': $S_L$ and $S_R$ are glued along $k$ curves), and an IR gauge description when identified (sections~\ref{sec:flavor} and~\ref{sec:rank3}). A geometry listed alone has no assigned gauge frame in our tables. Quiver notation follows table~\ref{t:rank2-summary}. The product descriptions specify the gauge algebra and matter representations. We give a discrete theta angle when fixed by the identification. For \#24, \#49 and \#246--\#253, $(t,s)$ specifies the matter in eq.~\eqref{eq:g2-su2-matter}. We write $\Lambda^3$ for the representation $\mbf{14}'$ of $Sp(3)$; for \#32, only the gauge theory description; for \#70, \#95, \#117 and \#138, the cyclic triangle in the notation of ref.~\cite{Bhardwaj:2019jtr}, and for \#86 and \#109, the chamber from which they follow by integrating out a $(-1)$-curve (section~\ref{sec:comparison}); for \#25/\#26 and \#48/\#51, the map between the two geometries and the two theories is not fixed. Phase at zero mass: a chamber with smooth surfaces glued along single curves, written as $N$x: $S_1$, $S_2$, $S_3$ in the notation~\eqref{surface-notation}, where $N$a, $N$b, \dots\ are the chambers of the theory \#$N$ in the order of the ancillary file \texttt{rank3\_chambers.m2} (section~\ref{sec:conventions}), namely the chamber of the quasi-homogeneous model, of the model of table~\ref{t:new31} or the first chamber; or the features of the phase whose $T$ is given (multi: smooth surfaces, two of them glued along several curves; non-normal: a surface is non-normal; self-glued: a surface is glued to itself). $T$ as in eq.~\eqref{T-vector}; for a phase that is not a listed chamber, in the frame $(S_L,S_M,S_R)$ (appendix~\ref{app:summary}); --: not reconstructed. The flavor algebra $\mk{g}_F$ and the Higgs branch dimensions $d_H$ use the notation of table~\ref{t:rank2-summary}. A dash in the $d_H$ column marks a dimension left undetermined by our geometric calculations and the magnetic quivers used here. For 60 deformed models we lack a grading with $a$-invariant $-1$ to select the negative-weight deformations, and $d_H=(\mu+f)/2$ requires $X$ itself to be a complete intersection. The other six theories have self-glued surfaces and no constructed model. The symbol $\supseteq$ denotes a subalgebra obtained from the listed phase. For \#258 the algebra follows from the blowdown in section~\ref{sec:flavor}. A dagger marks our predictions from the untwisted KK parent for \#246--\#253. A double dagger marks the proposed full algebras for \#259--\#262, conditional on the lift of the four-curve gluing to the parent currents. The equations of class I are given in \texttt{rank3\_equations.m2}, the constructions of class II in section~\ref{sec:constructions} and table~\ref{t:constructions}, and the models of class III in tables~\ref{t:nonqh} and~\ref{t:new31}.}\label{t:rank3-summary}\\
\hline
\# & theory & phase at zero mass & $T$ & $f$ & $\mk{g}_F$ & $d_H$ & class & equations\\
\hline\hline
\endfirsthead
\hline
\# & theory & phase at zero mass & $T$ & $f$ & $\mk{g}_F$ & $d_H$ & class & equations\\
\hline\hline
\endhead
\hline
\endfoot
1 & $\mb{F}_5-\mb{F}_3-\mathrm{dP}$ & 1a: $\mb{F}_{5}[e]$, $\mb{F}_{3}[h,e]$, $\mb{P}^2[\ell]$ & $(8,\allowbreak 3,\allowbreak 0,\allowbreak -5,\allowbreak 0,\allowbreak 0,\allowbreak 8,\allowbreak 1,\allowbreak -3,\allowbreak 9)$ & 0 & $0$ & 0 & I & toric, cod.~11\\
2 & $\mb{F}_8-\mb{F}_6-\mathrm{dP}$ & 2a: $\mb{F}_{8}[e]$, $\mb{F}_{6}[h,e]$, $\mb{P}^2[2\ell]$ & $(8,\allowbreak 6,\allowbreak 0,\allowbreak -8,\allowbreak 0,\allowbreak 0,\allowbreak 8,\allowbreak 4,\allowbreak -6,\allowbreak 9)$ & 0 & $0$ & 0 & I & cod.~11\\
3 & $\mb{F}_{10}-\mb{F}_6-\mb{F}_2$, triangle & 3a: $\mb{F}_{10}[e,f]$, $\mb{F}_{6}[h{+}f,e]$, $\mb{F}_{2}[e,h{+}f]$ & $(8,\allowbreak 8,\allowbreak -2,\allowbreak -10,\allowbreak 1,\allowbreak 0,\allowbreak 8,\allowbreak 4,\allowbreak -6,\allowbreak 8)$ & 0 & $0$ & -- & II & cod.~10; app.~\ref{sec:vertexrings}, tab.~\ref{t:new31}\\
4 & $\mb{F}_6-\mb{F}_2-\mb{F}_2$, triangle & 4a: $\mb{F}_{6}[e,f]$, $\mb{F}_{2}[h{+}f,e]$, $\mb{F}_{2}[e,f]$ & $(8,\allowbreak 4,\allowbreak -2,\allowbreak -6,\allowbreak 1,\allowbreak 0,\allowbreak 8,\allowbreak 0,\allowbreak -2,\allowbreak 8)$ & 0 & $0$ & 0 & I & cod.~10\\
5 & $\mb{F}_2-\mb{F}_2-\mb{F}_2$, cyclic triangle & 5a: $\mb{F}_{2}[e,f]$, $\mb{F}_{2}[f,e]$, $\mb{F}_{2}[e,f]$ & $(8,\allowbreak 0,\allowbreak -2,\allowbreak -2,\allowbreak 1,\allowbreak 0,\allowbreak 8,\allowbreak 0,\allowbreak -2,\allowbreak 8)$ & 0 & $0$ & 0 & I & toric, cod.~10\\
6 & $\mb{F}_{2}-\mb{F}_{0}-\mb{F}_{2}$; pure $SU(4)_{0}$ & 6a: $\mb{F}_{2}[e]$, $\mb{F}_{0}[f,f]$, $\mb{F}_{2}[e]$ & $(8,\allowbreak 0,\allowbreak 0,\allowbreak -2,\allowbreak 0,\allowbreak 0,\allowbreak 8,\allowbreak -2,\allowbreak 0,\allowbreak 8)$ & 1 & $\mk{u}(1)$ & 1 & I & toric, cod.~10\\
\end{longtable}}

\section{Equations of selected singularities}
\label{app:nonqh}

In this appendix, we give the equations of selected singularities. In appendix~\ref{app:eq-families}, we list the equations of the deformed tangent cones in normal form, five of rank two and 21 of rank three, in table~\ref{t:nonqh}, and the models of 31 further rank-three theories of appendices~\ref{sec:vertexrings}, \ref{app:unprojection} and~\ref{app:special} in table~\ref{t:new31}. In appendix~\ref{app:equations}, we give the equations of the deformed Seifert cones of rank two that are hypersurfaces, complete intersections or their free quotients, and of a selection of those of rank three. The full ideals of all singularities are in the ancillary files.

\clearpage
\subsection{Normal forms and unprojections}
\label{app:eq-families}

{\footnotesize\setlength{\tabcolsep}{2.5pt}
\begin{longtable}{|r|l|>{\raggedright\arraybackslash}p{6.2cm}|>{\raggedright\arraybackslash}p{5.2cm}|}
\caption{Equations of the models of class III in normal form, which are not quasi-homogeneous (general members): the five rank-two theories \#42, \#44 and \#46--\#48, and 21 rank-three theories. Letters $a_k,b_k,\dots$ denote general forms of (weighted) degree $k$, $\ell,\ell_i$ linear forms, $Q_2,B_2,G_2$ quadrics and $q_i$ binary quadrics in $(x,y)$; for the Pfaffians, $N$ is skew-symmetric (upper triangle shown), $Q$ is a skew-symmetric matrix of higher-order terms and $\Pf_4$ denotes the five $4\times4$ Pfaffians. Series: the series of appendix~\ref{app:tangent}; blow-up: the singularities of the (weighted) blow-up, and in rank two the chambers that they reproduce.}\label{t:nonqh}\\
\hline
\# & series & equations & blow-up\\
\hline\hline
\endfirsthead
\hline
\# & series & equations & blow-up\\
\hline\hline
\endhead
\hline
\endfoot
\multicolumn{4}{|l|}{rank two}\\
\hline
42 & -- & $\ell_1\ell_2+G_3=0,\quad Q_2+H_3=0$ in $\mb{C}^5$ & $\Bl_0X$: two quadrics meeting along the conic $\{\ell_1=\ell_2=Q_2=0\}$, with 6 nodes at the zeros of $G_3$; chamber $\mb{F}_0[e{+}f]\cup\mb{F}_4[e]_6$ and its mirror.\\
44 & -- & $x\,Q_2+F_4=0$ in $\mb{C}^4$ & $\Bl_0X$: the plane $\{x=0\}$ and the quadric $\{Q_2=0\}$ meeting along a conic with 8 nodes at $\{x=Q_2=F_4=0\}$; chambers $\mb{P}^2[2\ell]\cup\mb{F}_6[e]_8$ and $\mb{F}_0[e{+}f]\cup\mb{F}_4[e]_7$.\\
46 & -- & $w^2=G_2^2-h_5$, $\mathrm{wt}(w,x,y,z)=(2,1,1,1)$, plus terms of weight $\geq6$ & weighted blow-up: the planes $\{w=\pm G_2\}$ meeting along a conic with 10 nodes at $h_5=0$; chamber $\mb{P}^2[2\ell]\cup\mb{F}_6[e]_9$.\\
47 & -- & $w^2-\ell^2B_2+w\,a_3+\ell\,b_4+b_6=0$, $\mathrm{wt}(w,x,y,z)=(2,1,1,1)$ & weighted blow-up: normalization $\mb{F}_0$ glued to itself along $\{w=\ell=0\}$, with a transverse $A_1$ degenerating at the 8 zeros of $B_2(a_3^2-4b_6)-b_4^2$; chamber $\mb{F}_0[e{+}f]\cup\mb{F}_4[e]_8$.\\
48 & -- & $w^2-G^2H+w\,a_4+G\,b_5+c_8=0$, $G=z-q_1$, $H=z-q_2$, $\mathrm{wt}(w,z,x,y)=(3,2,1,1)$ & weighted blow-up: normalization $\mb{P}^2$, a transverse $A_1$ along $\{w=G=0\}$ degenerating at the 10 zeros of $H(a_4^2-4c_8)-b_5^2$; chamber $\mb{P}^2[2\ell]\cup\mb{F}_6[e]_{10}$.\\
\hline
\multicolumn{4}{|l|}{rank three}\\
\hline
145 & A ($n=3$) & $\operatorname{Pf}_4(N+Q)=0,\qquad N=\left(\begin{smallmatrix}0&0&-Y_4&Y_3&-Y_2\\ &0&Y_3&-Y_2&Y_1\\ &&0&Y_1&-S\\ &&&0&X_0\\ &&&&0\end{smallmatrix}\right)$ & $\Bl_0X$: transverse $A_2$ along $\{Y_1=\dots=Y_4=0\}$ with $7$ degenerations (checked for a member with the entries of $Q_1,Q_4$ in $\mb{C}[X_0,S]$ and $Q_{35}=Q_{45}=0$, after eliminating $Y_3,Y_4$ in the chart $X_0=1$).\\
149 & N & $\operatorname{Pf}_4(N+Q)=0,\qquad N=\left(\begin{smallmatrix}0&0&0&z_{e}&-z_{d}\\ &0&z_{b}&-z_{a}&0\\ &&0&z_{O}&-z_{c}\\ &&&0&z_{O}\\ &&&&0\end{smallmatrix}\right)$ & $\Bl_0X$: $8$ nodes, $3$ on $\langle O,a\rangle$, $3$ on $\langle O,e\rangle$, $2$ on $\langle O,c\rangle$; smooth at the triple point $O$.\\
150 & B ($d=5$) & $\operatorname{Pf}_4(N+Q)=0,\qquad N=\left(\begin{smallmatrix}0&-y_3&0&y_2&-y_1\\ &0&-y_2&0&x_1\\ &&0&-y_1&y_0\\ &&&0&-x_0\\ &&&&0\end{smallmatrix}\right)$ & $\Bl_0X$: transverse $A_1$ along $e$ with $5$ degenerations; $3$ nodes on $f_0$.\\
152 & C ($d=5$) & $\operatorname{Pf}_4(N+Q)=0,\qquad N=\left(\begin{smallmatrix}0&0&0&y_2&-y_1\\ &0&z&-y_1&y_0\\ &&0&x_1&-x_0\\ &&&0&x_0 + 2x_1 + 3y_0 + 5z\\ &&&&0\end{smallmatrix}\right)$ & $\Bl_0X$: transverse $A_1$ along $e$ with $5$ degenerations; $2$ nodes on $f_0$.\\
154 & N & $\operatorname{Pf}_4(N+Q)=0,\qquad N=\left(\begin{smallmatrix}0&-z_{e}&0&z_{d}&-z_{a}\\ &0&-z_{d}&0&z_{O}\\ &&0&-z_{c}&0\\ &&&0&-z_{b}\\ &&&&0\end{smallmatrix}\right)$ & $\Bl_0X$: $9$ nodes, $4$ on $\langle O,a\rangle$, $2$ on $\langle O,b\rangle$, $3$ on $\langle O,e\rangle$; smooth at $O$.\\
158 & C ($d=4$) & $x_1x_2+x_3C_2+G_4=0,\qquad x_3x_4+x_1\ell_1+x_2\ell_2+H_3=0$ & $\Bl_0X$: transverse $A_1$ along $\{x_1=x_2=x_3=0\}$ with $6$ degenerations; $2$ nodes on $\{x_1=x_2=x_4=0\}$.\\
159 & A ($n=2$) & $Y_2^2-Y_1Y_3+Y_2\,q_2+g_5=0,\qquad Y_1^2-S\,Y_2+X_0Y_3+Y_2\,q_2^{\prime}+h_5=0$ & $\Bl_0X$: transverse $A_2$ along $\{Y_1=Y_2=Y_3=0\}$ with $8$ degenerations (checked in the chart $X_0=1$ after eliminating $Y_3$, for a member with $q_2^{\prime},h_5$ independent of $Y_3$).\\
163 & N & $x_1x_2+G_3=0,\qquad x_3x_4+x_2x_5+H_3=0$ & $\Bl_0X$: $10$ nodes ($3$, $3$ and $4$ on the three double lines).\\
164 & B ($d=4$) & $y_1^2-y_0y_2+G_3+G_4=0,\qquad x_1y_1-x_0y_2+H_3+H_4=0,\qquad G_3,H_3\in(y_0,y_1,y_2)$ & $\Bl_0X$: transverse $A_1$ along $e$ with $6$ degenerations; $3$ nodes on $f_0$.\\
165 & B ($d=4$) & $y_1^2-y_0y_2+G_3+G_4=0,\qquad x_1y_1-x_0y_2+H_3+H_4=0,\qquad G_3,H_3\in(x_1,y_1,y_2)$ & $\Bl_0X$: transverse $A_1$ along $f_0$ with $7$ degenerations; $2$ nodes on $e$.\\
169 & N & $xyz+g_4(x,y,z,w)=0$ & $\Bl_0X$: $12$ nodes, $4$ on each of the three lines $\{x=y=0\},\{x=z=0\},\{y=z=0\}$.\\
170 & K & $x_1x_2+G_4=0,\qquad Q_2+H_3=0$ & $\Bl_0X$: transverse $A_1$ along the conic $\{x_1=x_2=Q_2=0\}$ with $8$ degenerations.\\
171 & A ($n=1$) & $x\,(xz+yw+b_3)+y^3+g_6=0$ & $\Bl_0X$: transverse $A_2$ along $\{x=y=0\}$ with $9$ degenerations (the zeros of $w^3g_6-b_3^3$ on the line).\\
173 & B ($d=3$) & $x\,(yz+x\ell_1+a_3)+y\,b_3+g_5=0$ & $\Bl_0X$: transverse $A_1$ along $\{x=y=0\}$ with $7$ degenerations; $3$ nodes on $\{x=z=0\}$.\\
175 & A ($n=0$) & $(w-xz+a_3)(w+xz+b_3)-x^3\ell_1+c_7=0$ & weighted blow-up: transverse $A_2$ along $\{w=x=0\}$ with $10$ degenerations.\\
176 & B ($d=2$) & $w^2-x^2y^2+w\,a_3+xy\,b_3+y\,d_4+c_6=0$ & weighted blow-up: $4$ nodes on $\{w=x=0\}$ and transverse $A_1$ along $\{w=y=0\}$ with $8$ degenerations.\\
177 & K & $(x+a_2)(Q_2+b_3)+g_5=0$ & $\Bl_0X$: transverse $A_1$ along the conic $\{x=Q_2=0\}$ with $10$ degenerations.\\
178 & K & $w^2+w\,a-x^2q+x\,b+c=0,\quad a=a_3+a_4+a_5,\ b=q\beta_2+b_5+b_6,\ c=\tfrac14(a_3^2-q\beta_2^2)+\tfrac12(a_3a_4-\beta_2b_5)+c_8$ & weighted blow-up: transverse $A_3$ along $\{w=x=0\}$ with $10$ degenerations (and two pinch points of $E^{\prime}$).\\
179 & A ($\mb{P}^2$) & $(w-xz+a_4)(w+xz+b_4)+z^3+c_9=0$ & weighted blow-up: transverse $A_2$ along $\{z=w=0\}$ with $12$ degenerations.\\
180 & K & $w^2-G_2^2+w\,a_3+G_2\,b_4+c_6=0$ & weighted blow-up: transverse $A_1$ along the conic $\{w=G_2=0\}$ with $12$ degenerations (the zeros of $c_6-a_3^2/4$ on the conic).\\
181 & K & $w^2+w\,(a_4+a_5)-G^2H+G\,(H\beta_3+b_6)+\tfrac14(a_4^2-H\beta_3^2)+\tfrac12(a_4a_5-\beta_3b_6)+c_{10}=0$ & weighted blow-up: transverse $A_3$ along $\{w=G=0\}$ with $12$ degenerations.\\
\end{longtable}}

{\scriptsize\setlength{\tabcolsep}{2.5pt}
\begin{longtable}{|r|l|l|r|l|>{\raggedright\arraybackslash}p{1.9cm}|>{\raggedright\arraybackslash}p{2.6cm}|>{\raggedright\arraybackslash}p{1.3cm}|c|}
\caption{The models of the 31 rank-three theories constructed in appendices~\ref{sec:vertexrings}, \ref{app:unprojection} and~\ref{app:special}. eqs: minimal number of equations (the embedding dimensions and multiplicities are given in \texttt{rank3\_equations.m2}); $E^\prime$: degrees of the components of the projectivized tangent cone (for series A, the normalization of the non-normal component); surfaces: the unprojected surfaces, P a plane, q a quadratic graph, c a cubic graph and P$_B$ a plane of type B; $\Bl_0X$: the singularities found directly from the equations (ODP: ordinary double points, on the double lines; transverse $A_m$ lines with the number of simple degenerations); chambers: the chambers whose triple intersection numbers are reproduced; field: $\mb{Q}$ or $\mb{F}_p$ with $p=32\,003$, in which case we expect the member to be the reduction of a member over $\mb{Q}$.}\label{t:new31}\\
\hline
\# & series & ancestor & eqs & $E^\prime$ & surfaces & $\Bl_0X$ & chambers & field\\
\hline\hline
\endfirsthead
\hline
\# & series & ancestor & eqs & $E^\prime$ & surfaces & $\Bl_0X$ & chambers & field\\
\hline\hline
\endhead
\hline
\endfoot
3 & A ($n{=}10$) & Seifert cone & 54 & $\mb{F}_{10}$ & --- & $A_2$, 0 deg. & 3a & $\mb{F}_p$\\
16 & A ($n{=}9$) & Seifert cone & 44 & $\mb{F}_{9}$ & --- & $A_2$, 1 deg. & 16a, 16b & $\mb{Q}$\\
29 & A ($n{=}8$) & \#171 & 35 & $\mb{F}_{8}$ & 3P+3q+1c & $A_2$, 2 deg. & 29a, 29b & $\mb{F}_p$\\
54 & A ($n{=}7$) & \#171 & 27 & $\mb{F}_{7}$ & 3P+3q & $A_2$, 3 deg. & 54a, 54b & $\mb{F}_p$\\
78 & A ($n{=}6$) & \#171 & 20 & $\mb{F}_{6}$ & 3P+2q & $A_2$, 4 deg. & 78a, 78b & $\mb{F}_p$\\
103 & A ($n{=}5$) & \#171 & 14 & $\mb{F}_{5}$ & 3P+1q & $A_2$, 5 deg. & 103a, 103b & $\mb{Q}$\\
124 & A ($n{=}4$) & \#171 & 9 & $\mb{F}_{4}$ & 3P & $A_2$, 6 deg. & 124a, 124b & $\mb{Q}$\\
\hline
133 & B & \#173 & 9 & 5+1 & 3P & $A_1$, 4 deg.; 3 ODP & 133a--d & $\mb{Q}$\\
111 & B & \#173 & 14 & 6+1 & 4P & $A_1$, 3 deg.; 3 ODP & 111a--d & $\mb{Q}$\\
88 & B & \#173 & 20 & 7+1 & 4P+1q & $A_1$, 2 deg.; 3 ODP & 88a--d & $\mb{F}_p$\\
63 & B & \#173 & 27 & 8+1 & 4P+2q & $A_1$, 1 deg.; 3 ODP & 63a--d & $\mb{F}_p$\\
30 & B & \#173 & 35 & 9+1 & 4P+2q+1c & $A_1$, 0 deg.; 3 ODP & 30a, 30b & $\mb{F}_p$\\
\hline
134 & C & \#158 & 9 & 4+2 & 2P & $A_1$, 4 deg.; 2 ODP & 134a--d & $\mb{Q}$\\
112 & C & \#158 & 14 & 5+2 & 3P & $A_1$, 3 deg.; 2 ODP & 112a--d & $\mb{Q}$\\
89 & C & \#173 & 20 & 6+2 & 4P+1P$_B$ & $A_1$, 2 deg.; 2 ODP & 89a--d & $\mb{Q}$\\
64 & C & \#158 & 27 & 7+2 & 3P+2q & $A_1$, 1 deg.; 2 ODP & 64a--d & $\mb{F}_p$\\
31 & C & \#173 & 35 & 8+2 & 4P+1c+1q +1P$_B$ & $A_1$, 0 deg.; 2 ODP & 31a, 31b & $\mb{F}_p$\\
\hline
125 & D & \#158 & 9 & 3+3 & 2P & $A_1$, 4 deg.; 2 ODP & 125a, 125b & $\mb{Q}$\\
113 & D & \#158 & 14 & 4+3 & 3P & $A_1$, 3 deg.; 2 ODP & 113a--d & $\mb{Q}$\\
90 & D & \#158 & 20 & 5+3 & 4P & $A_1$, 2 deg.; 2 ODP & 90a--d & $\mb{Q}$\\
65 & D & \#158 & 27 & 6+3 & 4P+1q & $A_1$, 1 deg.; 2 ODP & 65a--d & $\mb{F}_p$\\
33 & D & \#158 & 35 & 7+3 & 4P+2q & $A_1$, 0 deg.; 2 ODP & 33a, 33b & $\mb{F}_p$\\
\hline
79 & E & \#158 & 20 & 4+4 & 4P & $A_1$, 2 deg.; 2 ODP & 79a, 79b & $\mb{Q}$\\
66 & E & \#158 & 27 & 5+4 & 5P & $A_1$, 1 deg.; 2 ODP & 66a--d & $\mb{Q}$\\
34 & E & \#158 & 35 & 6+4 & 5P+1q & $A_1$, 0 deg.; 2 ODP & 34a, 34b & $\mb{F}_p$\\
27 & E & \#158 & 35 & 5+5 & 6P & $A_1$, 0 deg.; 2 ODP & 27a & $\mb{Q}$\\
\hline
122 & N & \#169 & 9 & 2+2+2 & 3P & ODP $(2,2,2)$ & 122a & $\mb{Q}$\\
138 & N & \#169 & 9 & 3+1+2 & 2q+1P & ODP $(2,2,3)$ & 138b--g & $\mb{Q}$\\
110 & N & \#169 & 14 & 3+1+3 & 4q & ODP $(2,2,2)$ & 110b--d & $\mb{F}_p$\\
\hline
166 & --- & --- & 1 & (weighted) & --- & $A_1$ curve, 2 deg., non-cDV point & flop of 166a & $\mb{Q}$\\
32 & --- & Seifert cone & 54 & $2\times S(3,3)$ & --- & $A_1$ along $C_{21},C_{23}$; one point & 32a & $\mb{Q}$\\
\end{longtable}}

\subsection{Deformed Seifert cones}
\label{app:equations}

Here we give the equations of the deformed Seifert cones of rank two that are hypersurfaces, complete intersections or their free quotients, and of a selection of those of rank three, which contains all such free quotients except \#254 (appendix~\ref{app:dsc}). We do not repeat those that are given in the main text and in appendix~\ref{app:dsc}: \#55~\eqref{intro-E6}, \#64~\eqref{X-Sp2}, \#220~\eqref{intro-E8}, \#228~\eqref{X47m9} and \#263~\eqref{X59m1}; the models of \#214 and \#264 are eqs.~\eqref{X214} and~\eqref{X59m2}. For a free quotient by $\mb{Z}_k$, we write $\mb{Z}_k(a_1,\dots,a_e)$ for the action $Y_i\mapsto e^{2\pi ia_i/k}Y_i$ on the coordinates of the cover. All models are isolated, and the other models are given in the ancillary files.

\paragraph{Rank two.}
\begin{itemize}
\item \#49, pure $SU(3)_6$: $\{w^2=x^3+y^3+xyz+z^6\}/\mb{Z}_3(1,1,1,0)$ in the coordinates $(x,y,z,w)$.
\item \#54, $SU(3)_{7/2}+5\Fl$: $\{Q_1=Q_2=0\}\subset\mb{C}^5_{(w,u_1,\dots,u_4)}$ with $u_0=w^2-u_4^2$ in
\be
\ba
Q_1&=u_0^2+2u_0u_1+2u_1^2+2u_0u_2-u_0u_3-u_1u_3+u_2u_3+u_0u_4\,,\\
Q_2&=2u_0^2+2u_0u_1+u_1^2+2u_0u_2-u_1u_2+u_2^2+u_0u_3-2u_1u_3+u_3^2+u_1u_4\,,
\ea
\ee
where $\{Q_1=Q_2=0\}\subset\mb{P}^4$ is a smooth del Pezzo surface of degree four, and the hyperplane $u_0=0$ is tangent to it at $(0{:}0{:}0{:}0{:}1)$.
\item \#56, $SU(3)_{5/2}+7\Fl$: $v^2=q_4(w^2-z^2,y,z)$ with
\be
q_4(x,y,z)=-3x^4-2x^3y+x^2y^2-xy^3+y^4+2x^3z+3x^2yz-x^2z^2+2xyz^2+y^2z^2+xz^3\,.
\ee
\item \#57, $SU(3)_2+8\Fl$: $v^2=z^3+a_4(w^2-y^2,y)\,z+a_6(w^2-y^2,y)$, with $a_4$ and $a_6$ of eq.~\eqref{E8-V}.
\item \#61, $G_2+4\Fl$: $\{Y_2Y_3=Y_1Y_4,\ Y_5^2=c_3(Y)+Y_1^4+Y_2^4+Y_3^4+Y_4^4\}$, with
\be
\ba
c_3={}&26Y_1^3+78Y_1^2Y_2+79Y_1Y_2^2+31Y_2^3-37Y_1^2Y_3+30Y_1Y_3^2-9Y_3^3\\
&-155Y_1^2Y_4-199Y_1Y_2Y_4-76Y_2^2Y_4+106Y_1Y_3Y_4-24Y_3^2Y_4\\
&+122Y_1Y_4^2+44Y_2Y_4^2-20Y_3Y_4^2-8Y_4^3\,,
\ea
\ee
which restricts to a $(3,3)$-curve with four nodes on the quadric $\{Y_2Y_3=Y_1Y_4\}$.
\item \#62, $G_2+5\Fl$: $w^2=q_5(x,y,z)+x^6+y^6+z^6$, with the quintic
\be
\ba
q_5={}&73x^5+23x^4y-378x^3y^2-133x^2y^3-149xy^4-113y^5\\
&+13x^4z+25x^3yz-17x^2y^2z\\
&-152xy^3z+145y^4z-31x^3z^2-17x^2yz^2+182xy^2z^2-22y^3z^2\\
&+23x^2z^3-20xyz^3-10y^2z^3-5xz^4-yz^4+z^5\,,
\ea
\ee
which has six nodes.

\item \#63, $Sp(2)_0+1\AS$: $\{xy=zt,\ w^2=zt+x^2+y^2+xz+t^4\}/\mb{Z}_2(1,1,1,1,0)$ in the coordinates $(x,y,z,t,w)$.
\end{itemize}

\paragraph{Rank three.}
\begin{itemize}
\item \#182: $y^2=x^3-x\,(w^8-2w^6t-w^4t^2-w^2t^3+3t^4)+w^{12}+2w^{10}t-w^8t^2+3w^6t^3+w^4t^4-w^2t^5+2t^6+t^8$.
\item \#183: $v^2=B_4(w^2,y,z)+z^6$ with
\be
B_4(x,y,z)=x^4+x^3z+3x^2y^2+2x^2yz+x^2z^2-xy^3+xyz^2+y^4-y^3z+2y^2z^2\,,
\ee
which has a node at $(0{:}0{:}1)$.
\item \#184: $t\,(yz-w^4)+C_3(w^2,y,z)+t^5=0$ with
\be
C_3(x,y,z)=x^3+3x^2z-xy^2+xyz+2y^3+yz^2-z^3\,,
\ee
i.e.\ eq.~\eqref{smoothing-family} for the cubic surfaces $\bar V_\epsilon=\{t\,(yz-x^2)+C_3+\epsilon\,t^3=0\}\subset\mb{P}^3$ and their sections $C'_\epsilon=\bar V_\epsilon\cap\{x=0\}$, where $\bar V_0$ has an $A_1$ point at $(0{:}0{:}0{:}1)$, at which $C'_0$ has a node.
\item \#189: $\{AC-B^2=z^6,\ u^2=zB+A^2+3AB-2AC+5BC+7C^2\}/\mb{Z}_2(1,1,1,1,0)$ in the coordinates $(A,B,C,z,u)$.
\item \#201: $\{ad=bc,\ w^2=a^2+ab+bd-ad+c^4\}/\mb{Z}_2(1,1,1,1,0)$ in the coordinates $(a,b,c,d,w)$.
\item \#205: $\{ad=bc,\ w^2=(a+2b-c+d)(a-b+3c+2d)+(a^2+d^2)^2\}/\mb{Z}_2(1,1,1,1,0)$.
\item \#209: $\{w^2=(xz-y^2)(x+y+2z)+(x^3+y^3+z^3)^2\}/\mb{Z}_3(1,1,1,0)$, where $C'$ is the union of a conic and a line in $\mb{P}^2$.
\item \#210: the hypersurface
\be
\label{X210}w^2+z^3+(x^4-y^2)z^2+y^7-128x^{14}=0\,,\qquad \mathrm{wt}(x,y,z,w)=(1,2,5,7)\,.
\ee
\item \#219: $\{AC+B_1B_2+w^6+C^2=0,\ w^2C+A^3+B_1^2+B_2^2+2C^2=0\}$ in the coordinates $(w,A,B_1,B_2,C)$ of weights $(1,2,3,3,4)$. Without the terms $C^2$ of weight eight, it is the Seifert cone, i.e.\ the anticanonical cone over a log del Pezzo surface with a single $\frac18(1,5)$ point, at $(0{:}0{:}0{:}0{:}1)$, and these terms give the conifold$/\mb{Z}_4$ point of the weighted blow-up over it.
\item \#229: $\{ad=bc,\ w^3+a^2w=ad+b^2+c^2+d^2+2cd+3bd\}/\mb{Z}_2(1,1,1,1,0)$.
\item \#233 and \#237: $\{w^2=q_4+g_3^2\}/\mb{Z}_2(1,1,1,1)$ in the coordinates $(x,y,z,w)$, with $g_3=x^3+2y^3+3z^3+xyz$ and
\be
\ba
q_4^{(233)}={}&x^4+3x^3y-2x^3z+xy^3+3y^4+x^2yz+3xy^2z-2y^3z-2xyz^2\,,\\
q_4^{(237)}={}&2x^4+5x^3y-15x^3z+6x^2y^2+5xy^3-2y^4\\
&-8x^2yz+24xy^2z+3y^3z+14x^2z^2\\
&-23xyz^2-10xz^3+19y^2z^2+17yz^3+3z^4\,.
\ea
\ee
The ancillary files give the invariant rings, with nine generators and 20 equations.
\item \#241: in the coordinates $(x,y,z,w)$,
\be
 X=\big\{w^2=zxy(x-y)+x^4+y^4+(x+y)^6+z^{10}\big\}/\mb{Z}_2(1,1,1,1)\,,
\ee
where the quartic has an ordinary triple point at $(0{:}0{:}1)$. The cover has $(\mu,\tau)=(51,46)$.
\item \#255: $\{AC-B^2=z^2+u(A+2C),\ u^2=z^2+z^3+z(A^2+AB+BC+2C^2)+B^2z^2+Q_4+A^6+C^6\}/\mb{Z}_2(1,1,1,0,1)$ in the coordinates $(A,B,C,z,u)$, with
\be
\ba
Q_4={}&-\tfrac34A^4-\tfrac{11}2A^3B-13A^3C-\tfrac{45}4A^2BC+9A^2C^2\\
&+\tfrac{153}4ABC^2+\tfrac{65}2AC^3-17BC^3-26C^4\,.
\ea
\ee
\item \#258: $\{u^2=z^2+z(x^3+xy^2+y^3)+q_6+\eta_{10}\}/\mb{Z}_4(1,1,3,1)$ in the coordinates $(x,y,z,u)$, with
\be
\ba
q_6&=-\tfrac34x^5y+\tfrac34x^3y^3+\tfrac52x^2y^4+\tfrac52xy^5-\tfrac{11}4y^6\,,\\
\eta_{10}&=x^{10}+y^{10}+x^7z+x^4z^2-y^4z^2+xz^3+3yz^3\,.
\ea
\ee
\item \#259: $w^2=q_5+\eta_6+x^7+y^7+z^7$, with
\be
\ba
q_5&=x^5+3x^4y-x^2y^3+2y^5+x^3yz+x^2y^2z-2xy^3z\,,\\
\eta_6&=x^6+y^6+x^2y^2z^2+x^3z^3-y^3z^3+x^2z^4+2xyz^4-y^2z^4\,,
\ea
\ee
where $q_5$ has a quadruple point at $(0{:}0{:}1)$ and $\eta_6$ vanishes to order two there.
\end{itemize}

\section{Description of the ancillary files}
\label{app:files}

The ancillary files on the Zenodo webpage \href{https://doi.org/10.5281/zenodo.24784080}{https://doi.org/10.5281/zenodo.24784080} contain the equations of all models, the chambers and the Higgs branch dimensions, in the format of Macaulay2~\cite{M2}.
{\sloppy
\begin{itemize}
\item \texttt{rank2\_equations.m2} and \texttt{rank3\_equations.m2}: the models of the rank-two theories \#1--\#64 and of the rank-three theories \#1--\#264. After loading one of the files, the ring \texttt{Rg\#N} and the ideal \texttt{Id\#N} define a model $X_N=\Spec(\texttt{Rg\#N}/\texttt{Id\#N})$ of the theory \#$N$ with an isolated singular point at the origin, and \texttt{Info\#N} is a one-line summary: the class and the construction, the embedding dimension, the multiplicity, the codimension, the Milnor and Tjurina numbers of the complete intersections, the flavor symmetry algebra and the Higgs branch dimensions defined in section~\ref{sec:higgs}; for the theories without a model, \texttt{Info\#N} gives the reason. For the quasi-homogeneous models, the variables carry the weights, and the comments give the surface $V$ with the explicit points and curves and every generator in the Cox coordinates of $V$, and in rank three also the degrees of the relations and the Hilbert series. For the free quotients, \texttt{Rg\#N} is the invariant ring and \texttt{Cover\#N} gives the cover and the group $\mb{Z}_k(a_1,\dots,a_e)$. Further keys are \texttt{"Ns"} for the sparse members of the quasi-homogeneous hypersurfaces and complete intersections of table~\ref{t:spectra3}, \texttt{"214b"} for a second member of \#214, and \texttt{"8gen"} for a general member of the rank-two theory \#8. The coefficient field is $\mb{Q}$, except for 18 rank-three models, which are given over $\mb{F}_{32\,003}$ and require lifts and checks of the defining identities for a characteristic-zero realization; the comments state the construction and the checks of each model.
\item \texttt{rank2\_chambers.m2} and \texttt{rank3\_chambers.m2}: the 71 chambers of \#1--\#48 and the 508 chambers of \#1--\#181 (section~\ref{sec:chambers}). \texttt{Chamber\#"Na"} gives the surfaces in the notation of section~\ref{sec:conventions}, the triple intersection numbers $T$, and the range of $s=\varphi_1/\varphi_2$ in rank two or the vertices in the $(\varphi_1/\varphi_2,\varphi_3/\varphi_2)$-plane in rank three, \texttt{ChambersOf\#N} lists the chambers of \#$N$, and \texttt{Walls} lists the 22 walls of rank-three chambers that lead outside (A2). The additional keys \texttt{SupplementalPhase} and \texttt{SupplementalPhasesOf} record multiply glued resolutions and the phases used for their weighted blow-ups; these do not enlarge the 508-chamber enumeration.
\item \texttt{rank2\_higgs\_branches.m2} and \texttt{rank3\_higgs\_branches.m2}: the Higgs branch dimensions of all theories, with the source conventions of section~\ref{sec:higgs}. \texttt{HB\#N} gives the dimensions $\dim T^1_{-k}$ of the quasi-homogeneous models, the structure of $\Def^-(X)$ in rank two and the weights of the equations of its base in rank three (section~\ref{sec:higgs}), the Higgs branch component dimensions, the dimensions of the pairwise intersections on $\Def^-(X)_{\rm red}$ and the Milnor and Tjurina numbers of the complete intersections. The source for $d_H$ is $\Def^-(X)$, $(\mu+f)/2$ or the magnetic quivers of ref.~\cite{VanBeest:2020kxw}.

\end{itemize}
}

\bibliographystyle{JHEP}
\bibliography{refs}

\end{document}